\documentclass[11pt,letterpaper]{article}
\usepackage[T1]{fontenc}
\usepackage{lmodern}
\usepackage[letterpaper,left=0.9in,right=0.9in,top=0.9in,bottom=0.95in]{geometry}
\usepackage{setspace}
\usepackage{microtype}
\usepackage{amsmath,amssymb,amsthm}
\usepackage{graphicx}
\graphicspath{{../Figures/}{Figures/}{multi-agent_new/Figures/}}
\usepackage{booktabs,multirow,tabularx}
\usepackage[font=small,labelfont=bf]{caption}
\usepackage{subcaption}

\makeatletter
\renewcommand{\p@subfigure}{\thefigure}
\makeatother
\usepackage{algorithm,algpseudocode}
\usepackage{enumerate}
\usepackage{natbib}
\bibpunct[, ]{(}{)}{,}{a}{}{,}
\renewcommand{\bibsection}{\section*{\refname}\addcontentsline{toc}{section}{\refname}}
\renewcommand{\bibfont}{\small}
\usepackage[hidelinks,pdfencoding=auto]{hyperref}
\hypersetup{pdftitle={BATTLE: Belief-Augmented Two-Timescale Learning Algorithm for General-Sum Stochastic Games and its Application in Algorithmic Collusion},pdfauthor={Nan Chen, Yumin Xu, Ruixun Zhang, and Mingyue Zhong},pdfkeywords={Multi-agent reinforcement learning, Nash equilibrium, Collusion, Convergence, Algorithmic belief}}

\renewcommand{\v}{\mathbf}
\newtheorem{thm}{Theorem}[section]
\newtheorem{dfn}[thm]{Definition}
\newtheorem{lem}[thm]{Lemma}
\newtheorem{asm}[thm]{Assumption}
\theoremstyle{remark}
\newtheorem{remark}{Remark}

\algrenewcommand\algorithmicend{\strut\textbf{end}}
\algrenewcommand\algorithmicwhile{\strut\textbf{while}}
\algrenewcommand\algorithmicfor{\strut\textbf{for}}
\algrenewcommand\algorithmicforall{\strut\textbf{for all}}
\algrenewcommand\algorithmicloop{\strut\textbf{loop}}
\algrenewcommand\algorithmicrepeat{\strut\textbf{repeat}}
\algrenewcommand\algorithmicuntil{\strut\textbf{until}}
\algrenewcommand\algorithmicfunction{\strut\textbf{function}}
\algrenewcommand\algorithmicif{\strut\textbf{if}}
\algrenewcommand\algorithmicthen{\strut\textbf{then}}
\algrenewcommand\algorithmicelse{\strut\textbf{else}}

\algrenewcommand\algorithmicprocedure{\strut}
\algrenewcommand\algorithmicrequire{\strut\textbf{Input:}}
\algrenewcommand\algorithmicensure{\strut\textbf{Output:}}
\let\oldState\State
\renewcommand{\State}{\oldState\strut}

\title{\bfseries BATTLE: Belief-Augmented Two-Timescale Learning Algorithm for General-Sum Stochastic Games and its Application in Algorithmic Collusion}
\author{Nan Chen\textsuperscript{a}, Yumin Xu\textsuperscript{b},
  Ruixun Zhang\textsuperscript{b}, and Mingyue Zhong\textsuperscript{a}\\[6pt]
  {\small \textsuperscript{a}Department of Systems Engineering and Engineering Management,}\\
  {\small Faculty of Engineering, The Chinese University of Hong Kong, Hong Kong.}\\[2pt]
  {\small \textsuperscript{b}School of Mathematical Sciences, Peking University, Beijing.}}
\date{}

\begin{document}
\maketitle
\begin{abstract}
We propose a belief-augmented two-timescale learning (BATTLE) algorithm for general-sum multi-agent reinforcement learning. Rather than solving a Nash equilibrium each episode as in the traditional Nash Q-learning, our approach combines a perturbed best-response rule, a fictitious-play belief estimator that requires observing only rivals' actions, and a two-timescale schedule that updates Q-values faster than policies and beliefs to tame non-stationarity. We prove that, from any initialization in the basin of a Lyapunov-stable rest point, the process converges with high probability to an $\epsilon$-Nash equilibrium, without the global-optimum or saddle-point conditions the literature typically imposes. Applying BATTLE to the numerical examples of Bertrand oligopoly and algorithmic market making, we find that collusion is contingent, not universal. We isolate several decisive factors behind collusion formation. Initial policies and agents' patience determine which equilibrium the market reaches. Explicit belief modeling separates robust reward–punishment collusion from fragile pseudo-collusion. In market making, we identify adverse selection as a novel disciplining force—as informed trading intensifies, learned quotes retreat toward the competitive benchmark, so tacit collusion is likeliest in markets dominated by uninformed liquidity traders.

\medskip\noindent\textbf{Keywords.} Multi-agent reinforcement learning, Nash equilibrium, Collusion, Convergence, Algorithmic belief

\medskip\noindent\textbf{Funding.} Nan Chen and Mingyue Zhong are supported by the Research Grants Council of Hong Kong [GRF 14211023 and 14205824]. Ruixun Zhang and Yumin Xu are supported by the Scientific Research Innovation Capability Support Project for Young Faculty [SRICSPYF-ZY2025170], the National Natural Science Foundation of China [72342004 and 12271013], and the National Key R\&D Program of China [2022YFA1007900].
\end{abstract}
\clearpage

\section{Introduction}
\label{sec:intro}

The rapid advancement of machine learning has led to the widespread adoption of AI-powered algorithms for pricing goods and services, including ride-hailing, over-the-counter (OTC) drugs \citep{bm2023}, electric power \citep{al2023}, and market making and liquidity provision in OTC financial markets \citep{ccmo2022,Cont2024,Colliard2026}. This new generation of algorithms distinguishes itself from its predecessors in two notable respects. First, they rely on sophisticated AI systems to autonomously learn optimal pricing strategies. Once the programmers set a goal such as profit maximization, the algorithms engage in self-guided exploration through active experimentation, with little or no human intervention. Second, the rise of online markets allows these algorithms to readily access and monitor their competitors' prices. Incorporating this information into the decision-making process, as many algorithms do in practice, effectively intensifies the tacit interactions among them.

This market reality has raised a pointed concern for competition policy in the age of AI: autonomous pricing algorithms may learn to sustain supra-competitive prices on their own, arriving at collusive outcomes without any explicit agreement and hence without the communication that antitrust enforcement traditionally targets. A growing body of work investigates this possibility computationally. Its methodological workhorse is mainly the use of simple reinforcement learning algorithms---Q-learning in particular---to model firms' learning behavior. Take a recent influential work by \citet{Calvano2020} as an example. The authors demonstrate that independent Q-learning agents can autonomously converge to supra-competitive prices supported by reward–punishment strategies in a simulated Bertrand competitive market. In a similar vein, \citet{wk2008} establish that Q-learning leads to collusive prices in an infinitely repeated Cournot competition, while \citet{kl2021} finds through extensive simulation experiments that competing Q-learning algorithms often coordinate on collusive outcomes. Empirically, \citet{assad2024} document supporting evidence that the adoption of algorithmic pricing significantly raises profit margins for gas stations operating in duopoly or triopoly markets in the German retail-gasoline sector as a consequence of intensified tacit interactions among stations. Using high-frequency data on Amazon's Buy Box, \citet{musolff2026} shows that widely used rule-based repricers generate price-war-and-reset cycles that sustain supra-competitive prices in practice.

Despite the rich insights it has generated, Q-learning is an imperfect proxy for agent behavior in the study of algorithmic collusion, for two related reasons. First, it is by design a single-agent method that presumes a stationary environment. In a multi-agent market, however, rivals' strategies co-evolve over time. This endogenous non-stationarity impedes agents from accurately inferring the underlying probabilistic structure and gives rise to well-documented numerical instability issues (see, e.g., \citet{lwtham2017}). Moreover, the convergence guarantees that hold for single-agent Q-learning are lost in multi-agent settings. Indeed, \citet[Section II.B]{Calvano2020} acknowledge that some simulation sample paths fail to converge to stable outcomes. \citet[Section C.3]{al2023} and \citet[Section A.3]{Colliard2026} note that no general theoretical convergence results are available for independent Q-learning agents in multi-agent learning. They warn that, because apparent convergence in these experiments often reflects vanishing learning rates rather than genuine equilibration, collusive results must be interpreted with caution.

Second, and more fundamentally for economics, Q-learning does not explicitly equip agents with \emph{belief} systems. In the computer science and robotics literature, beliefs refer to the internal representations that agents maintain about their environment and rivals; see, e.g., \citet{as2018}. According to \citet{assad2024}, many pricing algorithms in the German retail-gasoline market build on the Belief–Desire–Intention (BDI) architecture proposed by \citet{rg1995} to collect data from the market and rivals to form beliefs that guide action selection. Tacit collusion may therefore emerge precisely through this channel of interdependent beliefs. Modeling beliefs explicitly thus allows us to separate two economically distinct outcomes that look identical in the data: genuine collusion, sustained by a belief-based reward–punishment (\citet{Calvano2023}), and pseudo-collusion, a residue of incomplete exploration in which agents never learn that undercutting pays (\citet{al2023}).

Motivated by the challenges outlined above, we propose a novel Belief-Augmented Two-Timescale LEarning (BATTLE) approach with convergence guarantees for general-sum multi-agent environments. In this framework, each agent simultaneously learns three objects through repeated interaction with the environment and with rivals. First, agents maintain and refine beliefs about their rivals' policies, updated by fictitious play from observed actions. Second, agents learn which policies to play, updated by a perturbed best response to those beliefs. Third, agents learn Q-values, which are used to assess actions given the environment state and the agent's beliefs.

To preserve mathematical tractability, we model belief evolution through fictitious play and its associated best-response functions. The existing literature, such as \citet{br1951}, \citet{rob1951}, \citet{fk1993}, \citet{fl1998}, and \citet{hs2002}, studies primarily the convergence of such models to Nash equilibria in repeated normal-form games, in which an environmental state is absent. We instead synthesize fictitious play with Q-learning to compute approximate Nash equilibria of general-sum stochastic games, a class of repeated games with state transitions. To address the non-stationarity challenge in multi-agent reinforcement learning (MARL) described above, our approach assigns two distinct learning rates (two time scales) to the updating of Q-values on the one hand and of policies and beliefs on the other, following \citet{AC1}, \citet{lc2003}, and \citet{sayin2021,sayin2022}. Specifically, policies and beliefs are updated far more slowly than Q-values. This keeps the evolution of the former relatively stable and ensures that agents can fully assess the consequences of their actions through rapidly converging Q-value estimates. On this basis, we establish a convergence guarantee for our approach, which constitutes the main technical contribution of the paper.

Leveraging this approach and the accompanying theoretical results, we numerically simulate two collusion models in Section \ref{sec:numerical} to investigate the channels through which collusion forms. The first is a variation of the product-market model of \citet{Calvano2020} (see also \citet{denBoer2026}). The second considers algorithmic market making in financial markets, following \citet{Colliard2026}, \citet{Cont2024}, and \citet{dgj2025}, in which adverse selection is the central concern. As elaborated in the contribution discussion below, the key insight from these experiments is that convergence to a collusive equilibrium is contingent rather than the universal phenomenon suggested by some of the algorithmic collusion literature. In particular, our findings highlight the essential role of belief, especially the ability of pricing algorithms to characterize opponents, in driving collusive outcomes. The contributions of our paper are threefold.
\begin{itemize}
    \item \textbf{Modeling.} We propose BATTLE as a new decentralized MARL algorithm for the general-sum setting. Unlike the more mature literature on zero-sum or cooperative games, the agents in our algorithm are not presumed to be fully cooperative or fully competitive. Driven by the self-interest encoded in their rewards, they autonomously learn policies by taking (randomly perturbed) best responses to their current belief estimates and Q-values, without any communication or coordination mechanism. Compared with Nash Q-learning \citet{hw2003} and correlated Q-learning \citet{greenwald2003}, our approach does not require agents to observe their opponents' Q-value functions; only the observability of opponents' actions is needed. Learning is asynchronous and permits heterogeneous rates across agents. Crucially, beliefs about opponents are explicitly modeled in our framework. This lets us treat opponent characterization as an experimental variable. These features are appealing for the study of algorithmic collusion and potentially useful for other economic and financial applications.

    \item \textbf{Theory.} We establish local convergence for our BATTLE algorithm. We prove that, from any initialization in the basin of a Lyapunov-stable rest point, the learning process converges with high probability to an \(\epsilon\)-approximate Nash equilibrium of the stochastic game. The proof does not require the restrictive global-optimum or saddle-point conditions used in Nash Q-learning; see \citet{hw2003} for a discussion of these conditions. In contrast, naively designed algorithms for decentralized MARL often fail to converge to a Nash equilibrium (\citet{tan1993,m2012,m2020}). The two-timescale results closest to our paper are those of \citet{sayin2021,sayin2022}, which cover zero-sum games. Our contribution is to establish convergence in the general-sum case. To do so, we combine two sets of tools. On the fast time scale, we use stochastic-approximation techniques with controlled Markov and martingale-difference sequences (\citet{kb2018}); on the slow time scale, we use the quasi-Fej\'{e}r analysis developed by \citet{d2023} and \citet{mhc2024}. To the best of our knowledge, this technical route is new.

    The convergence holds in the presence of multiple equilibria. This is highly relevant to algorithmic collusion because many collusion models admit at least two equilibria: a competitive Nash equilibrium and a collusive one. Our result highlights the role of initialization in the selection of them. The experiments in the paper illustrate this dependence by varying initial policies. A full characterization of the basins of attraction is left for future work.

    \item \textbf{Economic insights.} We develop several new economic insights into the study of algorithmic collusion. The first is about the role of belief, in particular, a pricing algorithm's ability to characterize opponents, in driving and stabilizing collusion. Because beliefs in our framework are explicit, we can switch them off in simulation, reducing a ``sophisticated'' belief-forming agent to a ``naive'' bandit learner. This flexibility allows us to find a rich structure that emerges when agents of differing algorithmic sophistication interact in a common market. We find that two naive learners can drift into supra-competitive prices, but this seemingly collusive behavior is fragile. A burst of exploration can collapse it to the competitive outcome, echoing the works of \citet{al2023} and \citet{Abada2024}. Collusion between two sophisticated agents, by contrast, is robust to the same perturbation, because each has learned that deviation triggers punishment. This confirms the mechanism identified by \citet{Calvano2020}. Our contribution here is to show that an observed supra-competitive outcome can arise either from genuine reward–punishment collusion or as an artifact of incomplete learning, and that beliefs are the driving force behind this distinction. Moreover, when one sophisticated agent competes with a naive one, no mutual collusion forms and the former can steer the latter to its own advantage.

    Second, our local-convergence result implies that algorithm initialization is not a neutral technicality because the initial beliefs and policies determine which equilibrium, competitive or collusive, the market ultimately reaches. This basin-of-attraction phenomenon carries a direct regulatory implication. In practice, firms often initialize pricing algorithms from similar historical data or shared vendor defaults. Such commonalities can synchronize rivals into the collusive basin, calling for mitigation strategies that encourage firm-specific initialization.

    Third, demand noise degrades the informativeness of realized rewards and makes collusion harder for learning agents to achieve. This finding complements the insights of \citet{porter1983} and \citet{green1984}. Their works show that, with trigger-price strategies, firms can collude even when the demand is uncertain. In their setup, although such random shocks prevent the firms from distinguishing rivals' defections from bad market conditions, the price wars triggered by low demand serve as a punishment mechanism to sustain collusion. Their analysis takes these strategies as given and does not ask how firms come to play them. In our simulations, agents must learn their strategies from experience. Volatility in the market makes learning more difficult.

    Finally, in the market-making application, we identify adverse selection as a novel disciplining force against collusion among algorithmic market makers. Collusive rents can be extracted only from uninformed order flow. Hence, as informed trading intensifies, the learned policies retreat toward the competitive benchmark. Tacit algorithmic collusion is more likely in markets dominated by uninformed liquidity traders.
\end{itemize}

\subsection{Literature Review}
\label{sec:literature}

Our work is closely related to the literature on MARL in settings including zero-sum games, potential games, and mean-field games. In the zero-sum setting, \citet{litt1994} introduces Markov games as a framework for MARL together with the minimax Q-learning algorithm. \citet{szepesvari1999} develop asymptotic convergence guarantees for the algorithm using fixed-point arguments. The works of \citet{guo2021} and \citet{sayin2021} focus on decentralized learning in zero-sum games and its convergence properties. Policy optimization for zero-sum linear quadratic games and sample complexity of model-based MARL algorithms for zero-sum Markov games have been studied by \citet{zhang2019, zhang2020}.  Decentralized algorithms can also learn weaker solution concepts, such as coarse correlated equilibria, with finite-sample guarantees for multiplayer general-sum settings, as shown in \citet{jlwy2024}. For potential games, the incentives of all agents are captured by a single potential function (\citet{ms1996}), so the dynamic of learning an equilibrium for this game can be reduced to finding best responses to potential function (see, e.g., \citet{smk2018}). Recently, \citet{guo2025, guo2026} introduce Markov $\alpha$-potential games, a broader class in which the potential function only approximately tracks agents' incentives. They show that simple algorithms find approximate equilibria in this class. Another fruitful approach to MARL is the mean-field perspective with an infinite number of homogeneous agents; see, e.g., \citet{huang2003}, \citet{ll2007}, \citet{b2013}, \citet{yang2018}, \citet{cd2019}, \citet{sub2019}, among many others.

In this paper, we focus on general-sum games in MARL rather than the specific game classes discussed above, because pricing agents in collusion settings, the primary application of this paper, are neither fully competitive nor fully cooperative. As an important source of inspiration of the current work, \citet{hw2003} propose Nash Q-learning as an extension of single-agent Q-learning to general-sum stochastic games. Compared with their approach, our algorithm does not require solving for a Nash equilibrium at every update, which is computationally expensive. In addition, by introducing a belief component into the learning process, we relax their requirement that each agent needs to observe the other agents' Q-value functions. \citet{l2026} replace the exact Nash-equilibrium step with an approximation based on population dynamics, enabling a controllable trade-off between computational cost and equilibrium accuracy. Both works impose strong technical conditions that are not satisfied by many applications to ensure the convergence.

Several core techniques underlying our algorithm have deep roots in the MARL literature. Two time-scale, for example, has been investigated for a long time. In this setup, different components of the learning dynamics are updated with their own step-size sequences. \citet{borkar2002} studies a population of agents who learn through a two-timescale actor–critic scheme in a Markovian evolutionary game. Each agent forms value estimates on the fast timescale and searches over mixed policies on the slow timescale. He shows that weighted empirical measures of the policy iterates, rather than policies themselves, converge to the set of approximate generalized Nash equilibria. \citet{prasad2015} and \citet{perolat2018} also propose actor-critic algorithms with fast value-function updates through temporal difference (TD) learning and slow policy updates. The former establishes convergence to stationary Nash equilibria in general-sum stochastic games, but its gradient-based policy update requires each agent to observe the other agents' rewards. The framework of the latter work is fully decentralized, but its convergence guarantees cover only zero-sum two-player and cooperative multistage games. More recently, \citet{mwps2025} prove convergence of independent two-timescale learning with asynchronous, heterogeneous step sizes in Markov potential games. \citet{mws2024} extend this result to general-sum Markov games through a Markov near-potential function. In contrast to these works, the convergence guarantee in our paper applies to general-sum games without potential structure. It rests on Lyapunov stability of the associated perturbed best-response dynamics. To capture the learning behavior of pricing algorithms, our framework explicitly incorporates belief learning\footnote{Other algorithms include the decentralized Q-learning algorithm for acyclic Markov games that require agent coordination \citep{ars2017}, linear stochastic approximation algorithms (variants of the TD algorithm) \citep{gupta2019}, and actor-critic based on the policy gradient for Markov decision processes \citep{wu2020}.}.

The BATTLE algorithm proposed in this paper is most closely related to that of \citet{sayin2022}. Both use two-timescale learning and belief systems to model the opponent's strategy. However, their dynamics are built for two-player zero-sum games, whereas our work focuses on general-sum games. The timescale arrangement also differs. Their work updates beliefs about the opponent's strategy on the fast timescale and Q-functions on the slow timescale. In our dynamics, the beliefs on opponents' strategies and the policies are updated more slowly than the Q-values. As explained earlier, this arrangement makes the opponents' policies look essentially frozen from the viewpoint of the fast Q-update, which tames the non-stationarity issue of MARL. Our work also differs from \citet{sayin2021}. There, each agent has access only to a minimal information set; that is, her own immediate reward and the current state. She observes neither the opponent's actions nor the opponent's rewards, and thus will not maintain belief systems. That work is also restricted to zero-sum games.

Finally, algorithmic collusion has drawn considerable attention in recent years. It has been investigated in different contexts such as algorithmic pricing of goods and services (\citet{Aouad2021, kl2021, ks2022, Banchio2023, Johnson2023, assad2024, werner2026}) and algorithmic market making (AMM) in discrete time \citep{han2022, MeylahnBoer2022, Loots2023, Abada2024, dgj2025, Colliard2026} and continuous time (\citet{Cartea2022b, Cont2024}) models.

In this line of research, the behavior of algorithmic agents is typically modeled using Q-learning and its variants, such as infinitesimal Q-learning with $\epsilon$-greedy exploration, stylized Q-learning, and deep Q-learning. The prisoner's dilemma is widely used as a canonical setting for studying algorithmic collusion; see, e.g., \citet{Wunder2010, Cartea2022a, Cartea2022b, Cartea2026, Meylahn2022, Barfuss2023}, and \citet{Meylahn2026}. An influential study from \citet{Calvano2020} shows that collusion can emerge from the interaction of self-learning pricing agents, specifically Q-learning agents. In their simulations, agents that seek to maximize long-term profits through trial-and-error exploration consistently learn that undercutting rivals triggers punitive price wars, and they therefore independently converge on high, collusive prices. However, no general convergence guarantees were provided for their setup.

This gap has led several studies to question whether the collusion phenomenon observed by \citet{Calvano2020} reflects equilibrium behaviors that the agents have genuinely learned. \citet{al2023} and \cite{Abada2024} contend that seemingly collusive outcomes can be attributed to imperfect exploration rather than the result of sophisticated learning. \citet{emz2022} argue that reinforcement-learning agents that learn collusive policies during training in economic games such as Bertrand pricing often break down when they face different rivals or environments. \citet{Asker2024} find that pricing outcomes are also sensitive to the learning protocols used by agents. Compared with these results, our algorithm comes with a general theoretical convergence for general-sum MARL games with multiple equilibria. With this theoretical result, we find that whether the interaction among pricing algorithms leads to a competitive or a collusive equilibrium is largely determined by the algorithms' initial configuration, and we discuss the regulatory implications.  Also our work highlights the importance of belief, i.e., the ability of AI agents to characterize rivals, and demonstrates how the coupled belief shapes up collusion outcomes.

\subsection{Paper Organization}
Section \ref{sec:multiagent} describes the basic setup of MARL problems and reviews Nash Q-learning, a fundamental MARL algorithm, to motivate our approach. We develop the two-timescale evolutionary game algorithm in Section \ref{sec:evolutionary} and provide the related convergence analysis in Section \ref{sec:convergence}. The numerical experiments are discussed in Section \ref{sec:numerical}. We defer all technical proofs to the Appendix.

\section{Multi-agent Q-Learning}
\label{sec:multiagent}

We outline the fundamental setup of MARL problems in Section \ref{sec:formulation} and introduce Nash Q-learning, one of the most widely used algorithms for general-sum MARL, in Section \ref{sec:nash}. This discussion serves as the motivation for our proposed BATTLE algorithm.

\subsection{Mathematical Setup}
\label{sec:formulation}

\begin{figure}[htbp]
\centering
\includegraphics[width = .5\textwidth]{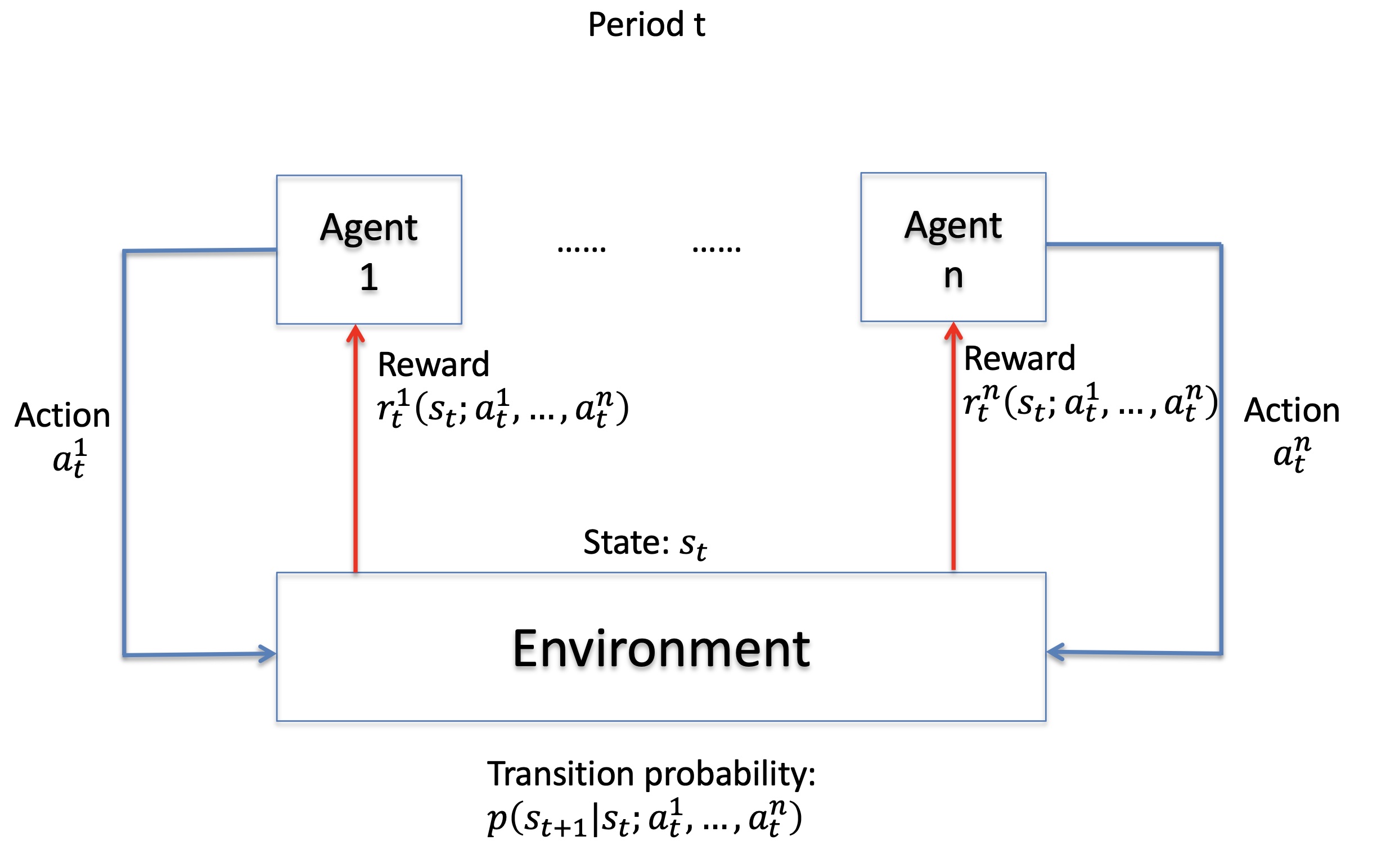}
\caption{The event flow in one episode of the multi-agent learning problem.}
\label{fig:MARL}
\end{figure}

We consider a multi-agent system with $n$ agents operating in a common environment. Each agent is indexed by $k \in \mathbb{N}=\{1, \cdots, n\}$. The environment evolves over a discrete $d$-dimensional state space $\mathbb{S}\subseteq \mathbb{R}^d$ across the time grid $\mathbb{T}=\{0, 1, 2, \cdots\}$. During each learning episode $t \in \mathbb{T}$, observing the state $\v{s}_{t} \in \mathbb{S}$, each agent $k$ chooses an action $\v a^k$ from its action space $\mathbb{A}^{k} \subseteq \mathbb{R}^m$ simultaneously and receives an immediate reward $r^k_t = r^k_t\left(\v s_t,\v a^1, \cdots, \v a^n \right)$ for all $k \in \mathbb{N}$. We assume that $r^k_t$ is a random quantity generated from a probability distribution that depends only on $\v s_t$ and the joint actions $\{\v a^1, \cdots, \v a^n\}$. Following this, the environment transits to a new state for the next episode according to a set of fixed transition probabilities
\begin{equation*}
\left\{\mathbb{P}(\v s_{t+1}|\v s_t, \v a^1, \cdots, \v a^n): \v s_t, \v s_{t+1} \in \mathbb{S}\ \textrm{and}\ (\v a^1, \cdots, \v a^n) \in \mathbb{A}\right\},
\end{equation*}
where $\mathbb{A}\stackrel{\textrm{\tiny def}}{=}\prod_{k=1}^n\mathbb{A}^{k}$. Figure \ref{fig:MARL} displays the event flow in a typical episode of the model.

This setup involves two key layers of interaction. First, the actions taken by all agents jointly influence the state transition probabilities, representing the interaction between the agents and the environment. Second, the reward received by each agent depends not only on its own action but also on the actions of all other agents, capturing the interaction among agents. For simplicity, hereafter we make the following assumptions:
\begin{asm}[Discrete State and Action Spaces]
\label{asm:finite}
The state and action spaces $\mathbb{S}$ and $\mathbb{A}$ are both finite. Additionally, there exists a sufficiently large $B>0$ such that the support sets of $r^k(\v s, \v a)$ are bounded by $B$ for all $k \in \mathbb{N}$, $\v s \in \mathbb{S}$, and $\v a=(\v a^1, \cdots, \v a^n) \in \mathbb{A}$.
\end{asm}

We focus only on stationary mixed policies in this paper. Specifically, let $\pi^k=\{\pi^k(\v s, \v a): \v s \in \mathbb{S},\ \v a \in \mathbb{A}^k\}$ denote a policy adopted by agent $k$, indicating that agent $k$ chooses an action $\v a \in \mathbb{A}^{k}$ with probability $\pi^{k}(\v s, \v a)$ when the environment is in state $\v s$. Clearly, $\pi^{k}$ satisfies $\pi^{k}(\v s, \v a)\ge 0$ and $\sum_{\v a \in \mathbb{A}^{k}}\pi^{k}(\v s, \v a)=1$ for all $\v s \in \mathbb{S}$. We write $\boldsymbol{\pi}=(\pi^1, \cdots, \pi^n)$ as the joint policy configuration taken independently by all agents. Then, the expected payoff of agent $k$ under $\boldsymbol{\pi}$ should equal
\begin{eqnarray}\label{eq:val}
\label{vk}
v^{k}_{\boldsymbol{\pi}}(\v s)&=&\mathbb{E}\left[\sum_{t=0}^{+\infty}\beta^tr^k(\v s_t, \boldsymbol{\pi}(\v s_t))\Big|\v s_{0}=\v s\right]\nonumber\\
&\stackrel{\textrm{def}}{=}&\sum_{t=0}^{+\infty}\beta^t\mathbb{E}\left[\sum_{\v a=(\v a^1, \cdots, \v a^n) \in \mathbb{A}}r^k(\v s_t, \v a^1, \cdots, \v a^n)\prod_{k=1}^n\pi^k(\v s_t,
\v a^k)\Big|\v s_{0}=\v s\right],
\end{eqnarray}
where $\beta \in (0, 1)$ is the discount factor and
\begin{eqnarray*}
\prod_{k=1}^n\pi^k(\v s_t, \v a^k)=\pi^{1}(\v s_t, \v a^1)\cdot\ \cdots\ \cdot
\pi^{n}(\v s_t, \v a^n)
\end{eqnarray*}
defines a joint probability measure over $\mathbb{A}$. The expectation in (\ref{vk}) is taken with respect to both the distribution of reward $r^k$ and the transition probabilities of state trajectory $\{\v s_t: t \ge 0\}$. Denote the set of all mixed policies available for agent $k$ by $\Pi^k$, $k \in \mathbb{N}$.

Following the framework of stochastic games (e.g., \citet{t1992}, \citet{fv2012}, and \citet{hw2003}), we define a Nash equilibrium as
\begin{dfn}[Nash Equilibrium]\label{nedef}
A Nash equilibrium for the multi-agent system is a collection of policies $\boldsymbol{\pi}_*$ such that
\begin{eqnarray*}
    v^k_{\boldsymbol{\pi}_*}(\v s) \geq v^k_{(\pi^k, \boldsymbol{\pi}^{-k}_*)}(\v s),\quad \forall k\in\{1,2,\cdots,n\},\ \v s\in \mathbb{S},\ \pi^k\in\Pi^k.
\end{eqnarray*}
\end{dfn}
This paper extends the stochastic game framework to cases in which agents' rewards are random. Some papers, including \citet{dewolf1997,dem2009,ravat2011,xu2013,Jad2015}, also consider the Nash equilibrium in the presence of random rewards. \citet{f1964} shows the existence of stationary Nash equilibrium policies for a general multi-agent stochastic game.

Unlike cooperative or competitive settings, this general-sum MARL framework places no restrictions on the relationships among agents. Such flexibility makes it widely used in the literature on algorithmic collusion to model interactions between AI pricing agents that are not explicitly designed to be fully cooperative or competitive. For example, \cite{Calvano2020} employ this framework by defining the action space as the set of all possible prices available to the pricing agents, while using the history of past prices as the system’s state.

\subsection{Nash Q-Learning Algorithm}
\label{sec:nash}

To search for equilibrium policies, the majority of algorithmic collusion literature directly applies Q-learning to model the learning behavior of individual pricing algorithms. One may refer to \citet{wd1992} and \citet{sb2018} for an introduction to Q-learning methods. However, as noted in Section \ref{sec:intro}, it is well known that doing so in the multi-agent setup will lead to numerical instability problems (see, e.g., \citet{lwtham2017}) and, more importantly, the loss of convergence guarantee (see, e.g., \citet{hw2003}) because Q-learning is not designed to capture the intrinsically non-stationary features of inter-agent interactions. To address this issue, \citet{hw2003} extend the single-agent Q-learning framework to general-sum multi-agent systems by proposing the Nash Q-learning algorithm to compute the equilibrium policy $\boldsymbol{\pi}_*$. At the core of their learning approach is the following concept of Nash Q-values:
\begin{dfn}[Nash Q-Values]
    For any agent $k$, state $\v s$, and joint action configuration $(\v a^{1}, \cdots, \v a^{n}) \in \mathbb{A}$, the Nash Q-value of agent $k$ is defined as
    \begin{eqnarray*}
        Q^k_*(\v s,\v a^{1}, \cdots, \v a^{n}) = \mathbb{E}\left[r^k(\v s,\v a^{1}, \cdots, \v a^{n})\right] + \beta \sum_{\v s^\prime\in \mathbb{S}}\mathbb{P}(\v s^\prime|\v s,\v a^{1}, \cdots, \v a^{n})v^k_{\boldsymbol{\pi}_*}(\v s^\prime),
    \end{eqnarray*}
    where $v^k_{\boldsymbol{\pi}_*}(\v s^\prime)$ is the value of agent $k$'s payoff function at $\v s'$ under the Nash equilibrium $\boldsymbol{\pi}_*$.
\end{dfn}
In words, the Nash Q-value for agent $k$ in state $\v s$ under a joint action configuration $(\v a^{1}, \cdots, \v a^{n})$ is the sum of the immediate expected reward for the agent and the discounted future rewards that the agent expects to receive when all agents follow the equilibrium policy $\boldsymbol{\pi}_*$ from the next episode onward.

The Nash Q-learning algorithm iteratively improves Nash Q-value estimation. Suppose that at the start of the $m$-th iteration of the algorithm, the Q-value estimates for all agents are represented by $(Q^{1}_m, \cdots, Q^{n}_m)$, where $Q^k_m: \mathbb{S} \times \mathbb{A} \rightarrow \mathbb{R}$ maps state-action pairs to real numbers for agent $k \in \mathbb{N}$. The $m$-th iteration consists of two key steps:
\begin{itemize}
    \item[-] \textit{Action selection}: The algorithm uses a proper protocol to select a state $\v s_m \in \mathbb{S}$ and a joint action configuration $\v a_m=(\v a^1_m, \cdots, \v a^n_m) \in \mathbb{A}$ (see Assumption \ref{asm:inf} for the requirement on such state-action selection protocol). Each agent $k$ executes its selected action. The environment transits to a new state $\v s'_m$.
    \item[-] \textit{Q-value update}: After observing the resulting state $\v s'_m$ and the received reward $r^k_m$, each agent $k$ updates its Q-value estimate at $(\v s_m, \v a_m)$ using the following rule based on the Bellman equation and a learning rate $\alpha_m$:
    \begin{eqnarray}
    \label{nq}
    Q^k_{m+1}(\v s, \v a)=\left\{
    \begin{array}{@{}ll@{}}
    (1-\alpha_m)Q^k_{m}(\v s, \v a) +\alpha_m\left[r^k(\v s, \v a) + \beta \operatorname{NashQ}^k_m(\v s'_m)\right], &\textrm{if}\ (\v s, \v a)=(\v s_m, \v a_m);\\
    \\
    Q^k_m(\v s, \v a), & \textrm{Otherwise}.
    \end{array}
    \right.
    \end{eqnarray}

In (\ref{nq}), $\operatorname{NashQ}^k_m(\v s'_m)$ is used to estimate the value of future rewards that agent $k$ expects to receive after the environment transits to $\v s'_m$. It is calculated based on the Nash equilibrium value of an auxiliary stage game defined by $(Q^{1}_m, \cdots, Q^{n}_m)$. Suppose that $\boldsymbol{\varpi}_m=(\varpi^1_m, \cdots, \varpi^n_m)$ stands for a Nash equilibrium of this stage game. In other words, each element $\varpi^k_m$ defines a probability distribution over $\mathbb{A}^k$ and at state $\v s'_m$, $\boldsymbol{\varpi}_m$ satisfies
    \begin{eqnarray*}
    u^k_{\boldsymbol{\varpi}_m}(\v s^\prime_m) \geq u^k_{(\hat{\varpi}^k,\boldsymbol{\varpi}^{-k}_m)}(\v s^\prime_m),\quad \forall k\ \textrm{and}\ \hat{\varpi}^k\in\Pi^k,
    \end{eqnarray*}
    where
    \begin{eqnarray}
    \label{u}
    u^k_{\boldsymbol{\varpi}_m}(\v s'_m) = \sum_{(\v a^{1}, \cdots, \v a^{n})\in \mathbb{A}}\left(\prod_{k=1}^n
    \varpi_m^k(\v a^k)\right)\cdot Q_m^k(\v s_m^\prime,\v a^{1}, \cdots, \v a^{n}),
    \end{eqnarray}
    and
    \begin{eqnarray*}
    u^k_{(\hat{\varpi}^k,\boldsymbol{\varpi}^{-k}_m)}(\v s^\prime_m) = \sum_{(\v a^{1}, \cdots, \v a^{n})
    \in \mathbb{A}}\left(\hat{\varpi}_m^k(\v a^k)\cdot\prod_{k'\neq k, k'=1}^n \varpi_m^{k'}
    (\v a^{k'})\right)\cdot Q_m^k(\v s_m^\prime,\v a^1,...,\v a^n).
    \end{eqnarray*}
    Then, $\operatorname{NashQ}^k_m(\v s'_m)$ is defined as the value of the right-hand side of (\ref{u}).
\end{itemize}

\citet[Theorem 17]{hw2003} establish the convergence property of the above Nash Q-learning algorithm for the case where the rewards $\{r^{k}(\v s,\v a): k \in \mathbb{N}\}$ are deterministic. In particular, they show that $\{(Q^1_m,\cdots, Q^n_m): m=0, 1, 2, \cdots\}$ converges to the Nash Q-values $(Q^1_{*}, \cdots, Q^n_{*})$ under the following three main technical assumptions:
\begin{asm}
\label{asm:lr}
The sequence of learning rates $\{\alpha_m\}_{m=0}^{\infty}$ satisfies
    \begin{eqnarray*}
    \sum_{m=0}^\infty \alpha_m=\infty\quad \textrm{and}\quad \sum_{m=0}^\infty\alpha_m^2<\infty.
    \end{eqnarray*}
\end{asm}
\begin{asm}
\label{asm:inf}
The state-action selection protocol in the first move ensures that all state and action configurations $(\v s, \v a^1,\dots, \v a^n) \in \mathbb{S} \times \mathbb{A}$ will be visited infinitely often.
\end{asm}

\begin{asm}
\label{asm:global}
In each iteration, the Nash equilibrium $\boldsymbol{\varpi}_m=(\varpi^1_m, \cdots, \varpi^n_m)$ of the corresponding stage game exists and satisfies either \emph{global optima} or \emph{saddle point} conditions.
\begin{enumerate}
\item (\textbf{Global optima}). For any other joint policy $\boldsymbol{\sigma}\in\prod_{k=1}^n\Pi^k$, we have $u^k_{\boldsymbol{\varpi_m}} \geq u^k_{\boldsymbol{\sigma}}$ for all $k$. In words, the equilibrium offers every agent its highest payoff.
\item (\textbf{Saddle point}). For any $k$ and $\boldsymbol{\sigma}^{-k}\in\prod_{j=1,j\neq k}^n\Pi^j$, we have
$u^k_{\boldsymbol{\varpi}_m} \leq u^k_{(\varpi_m^k,\boldsymbol{\sigma}^{-k})}$. In words, each agent will receive a higher payoff when at least one of the other agents deviates from the equilibrium. %
\end{enumerate}
\end{asm}

Despite its theoretical appeal, the Nash Q-learning algorithm has several limitations, especially when used for algorithmic collusion studies. First, it imposes a stringent requirement on the agents' information structure. To determine the Nash equilibria of the stage game, agents must know the Q-value functions of all other agents. In practice, pricing algorithms can observe competitors' prices (i.e., their actions) but not the underlying decision-making processes; see, e.g., \citet{assad2024} for more empirical evidence about how algorithmic pricing software operates in the German retail gasoline market. Therefore, it is not realistic to assume that $Q$-values are observable for all agents in such studies. Second, Assumption \ref{asm:global} is often not met in practical applications; see a counterexample in Appendix~\ref{sec:counterexample}. The convergence properties of the Nash Q-learning algorithm remain under-explored in the absence of Assumption \ref{asm:global}. Finally, it requires solving Nash equilibria in each step. However, such computation is numerically expensive. \citet{cdt2009} and \citet{dgp2009} have shown that this problem is PPAD-complete. \citet{dgz2023} extend such hardness results to stationary Markov equilibria in stochastic games.

\section{BATTLE: The Two Timescale Evolutionary Game Approach}
\label{sec:evolutionary}

The considerations outlined above motivate us to propose a novel BATTLE approach to MARL problems. In this framework, each agent simultaneously learns its own equilibrium policy, estimates the policies of its rival agents (its \emph{belief}), and evaluates the corresponding $Q$-values through interactions with both the environment and the other agents. Our algorithm consists of three key design components:

\begin{enumerate}
\item \textbf{Belief estimation via fictitious play}. Augmenting the standard Nash Q-learning framework, BATTLE equips each agent with a belief estimator, enabling it to incorporate rivals' actions into its decision-making. This component is inspired by \citet{assad2024}. Their empirical study documents how A2i Systems, a widely adopted algorithmic pricing software in the German gasoline market, operates on the basis of the influential BDI architecture of \citet{rg1995}. A crucial aspect of its functionality is the collection of data on the market environment and competitors' prices to form beliefs about competitors' strategies.

In BATTLE, we model belief dynamics explicitly. Each agent maintains belief estimates characterizing the policies of the other agents and updates these beliefs via fictitious play \citep{br1951,rob1951} based on observations of rivals' actions. This substantially relaxes the stringent assumption underlying Nash Q-learning that all agents' Q-value functions are observable. The numerical experiments in Section \ref{sec:numerical} further demonstrate the essential role of algorithmic beliefs in driving collusive outcomes.

\item \textbf{Perturbed best response protocol}. BATTLE updates agents' policies through a perturbed best response protocol. Unlike Nash Q-learning, this approach circumvents the computationally intensive task of solving for an equilibrium at each iteration.

\item \textbf{Differentiated timescales}. BATTLE uses two distinct timescales to manage the learning rates of policies, beliefs, and Q-values. Specifically, Q-functions are learned at a faster timescale compared to the agents' policies and beliefs. This differentiation in timescales is key to establishing the convergence of our algorithm, as shown in Section \ref{sec:convergence}.
\end{enumerate}

\medskip

Specify two sequences of positive real numbers $\{N^k_m, m \ge 0\}$ and $\{\alpha^k_m, m \ge 0\}$ for each agent $k \in \mathbb{N}$. We now use a generic iteration, the $m$-th, to illustrate how BATTLE works. At the start of this iteration, all agents observe the current state $\v s_m \in \mathbb{S}$ and carry forward their current estimates of the following three objects.

- \textit{Policy}: Let $\v X^k_m(\cdot)=\{\v X^{k}_m(\cdot,\v a), \v a \in \mathbb{A}^k\} \in \Pi^k$ denote the policy learned by agent $k$ from the past experience up to iteration $m$. Each element $\v X^{k}_m(\v s,\v a)$ assigns the probability weight that agent $k$ plays action $\v a$ in state $\v s \in \mathbb{S}$.

- \textit{Belief about other agents' policies}: Let $\widehat{\v X}^{k, j}_m(\cdot) = \{\widehat{\v X}^{k, j}_m(\cdot,\v a), \v a \in \mathbb{A}^j\} \in \Pi^j$ denote agent $k$'s belief about the policy of agent $j$. For any given $\v s \in \mathbb{S}$, it is a probability distribution over $\mathbb{A}^j$, with $\widehat{\v X}^{k,j}_m(\v s, \v a)$ representing the probability that agent $k$ believes agent $j$ takes action $\v a$ in state $\v s$. We further let $\widehat{\v X}^{-k}_m(\cdot) = \{\widehat{\v X}^{k, j}_m(\cdot): j \in \mathbb{N}, j \neq k\}$ denote the collection of agent $k$'s beliefs about the policies of all other agents.

- \textit{$Q$-values}: Let $\v Q_m^k(\cdot, \cdot): \mathbb{S} \times \mathbb{A} \rightarrow \mathbb{R}$ denote agent $k$'s latest estimate of the $Q$-value for each state--action pair.

When iteration $m$ starts, each agent $k$ selects an action $\v a^k_m$ according to the distribution defined by $\v X^k_m(\v s_m)$. Once these actions are executed, the environment transits to a new state $\v s'_{m}$ according to the unknown transition probability $\mathbb{P}(\v s'_m \,|\, \v s_m,\v a^1_m,\ldots,\v a^n_m)$, and each agent $k \in \mathbb{N}$ receives a reward $r^k_m(\v s_m, \v a_m)$ during this transition. We set $\v s_{m+1}=\v s'_{m}$ for the next iteration. Based on such new information, the algorithm then takes the following three steps to update the agents' beliefs, policies, and $Q$-values.

\subsection{Fictitious Play}

After observing its opponents' actions in the current iteration, each agent $k$ updates its belief about the policy of every other agent $j \in \mathbb{N}$, $j \neq k$, according to the following rule: for a constant $c>0$,
\begin{equation}
\label{hatx}
\widehat{\v X}_{m+1}^{k, j}(\v s, \cdot) =
\begin{cases}
 \widehat{\v X}_{m}^{k, j}(\v s, \cdot) + \dfrac{1}{c N^k_m} \left( \pi^{\text{pure}}(\v a_m^j) - \widehat{\v X}_{m}^{k, j}(\v s, \cdot) \right), & \text{if } \v s = \v s_m;\\[2ex]
 \widehat{\v X}_{m}^{k, j}(\v s, \cdot), & \text{otherwise},
\end{cases}
\end{equation}
where $\pi^{\text{pure}}(\v a_m^j)$ denotes the pure strategy that assigns all probability mass to action $\v a_m^j$. The sequence $\{1/(c N^k_m),\ m \ge 0\}$ specifies the rate at which agent $k$ incorporates new observations of its opponents' actions into its beliefs. Note that we allow the agents to adopt heterogeneous learning rates. The specification of $c$ will be discussed in Section \ref{sec:convergence}.

To relate this updating rule to classical fictitious play \citep{br1951,rob1951}, consider the empirical frequency with which agent $j$ has played action $\v a \in \mathbb{A}^j$ up to iteration $m$:
\begin{equation*}
\hat{F}^j_{m}(\v a) = \frac{1}{m}\sum_{i=1}^m \mathbf{1}_{\{\v a^j_i=\v a\}}.
\end{equation*}
It admits the recursive representation
\begin{equation}
\label{fic}
\hat{F}^j_{m+1}(\cdot) = \hat{F}^j_{m}(\cdot)+ \lambda_{m+1} \left( \pi^{\text{pure}}(\v a^j_{m+1}) - \hat{F}^j_{m}(\cdot) \right),
\end{equation}
with $\lambda_{m+1}=1/(m+1)$. Clearly, the sequence $\{\lambda_m\}$ satisfies $\sum_{m}\lambda_m = +\infty$ and $\sum_{m}\lambda^2_m < +\infty$. In classical fictitious play literature, each player best responds to the empirical frequencies $\hat{F}^j_{m}$ of its opponents' past play. In this sense, the updating rule in \eqref{hatx} can be viewed as a generalization of fictitious play by replacing the number-of-play-based learning rates with a more general one. \citet{bs1997} study a variant of the recursion \eqref{fic} in the context of Cross learning, in which players' payoffs determine the learning rates. \citet{sayin2022} combine fictitious play with $Q$-learning to solve zero-sum stochastic games.

\subsection{Perturbed Best Response}

Next, all the agents proceed to update their own policies in response to the current $Q$-value and their beliefs. To this end, define
\begin{eqnarray}
\label{F}
    & &F^k(\v b; \v s_m,\widehat{\v X}^{-k}_m(\v s_m), \v Q^{k}_m)\nonumber\\
    &\stackrel{\textrm{def}}{=}& \underset{\v a^{-k} \in \mathbb{A}^{-k}}{\sum}\left(\underset{1 \leq j \leq n, j \neq k}{\prod} \widehat{\v X}_m^{k, j}(\v s_m,\v a^{j})\right)\cdot \v Q_m^k(\v s_m,\v a^1,\cdots,\v a^{k-1},\v b, \v a^{k+1},\cdots, \v a^n),\ \forall \v b\in \mathbb{A}^k.
    \end{eqnarray}
This function $F^k$ evaluates the Q-value that agent $k$ expects to receive if it chooses to play pure action $\v b$ under the belief that all the other agents follow the mixed policies given by $\widehat{\v X}^{-k}_m(\v s_m)$. Use such $F^k$ to define the following randomized optimization problem:
\begin{eqnarray}
\label{random_uti}
\max_{\v b\in\mathbb{A}^k} \left\{F^k(\v b; \v s_m,\widehat{\v X}^{-k}_m(\v s_m), \v Q^{k}_m)+ \varepsilon^k(\v b)\right\},
\end{eqnarray}
where $\{\varepsilon^k(\v b): \v b \in \mathbb{A}^k\}$ is a family of i.i.d random variables indexed by the actions in $\mathbb{A}^k$, with the common distribution given by
\begin{eqnarray}
\label{gumbel}
\mathbb{P}(\varepsilon^k(\v b)\leq c) = \exp(-\exp(-\eta^{-1}c - \gamma)),\ \forall c \in \mathbb{R},
\end{eqnarray}
for some positive constant $\eta$. Here, $\gamma$ is known as the Euler–Mascheroni constant. It is easy to see that $\varepsilon^k(\v b)$ follows the Gumbel distribution $\textrm{Gumbel}(-\eta \gamma, \eta)$ and thus $\mathbb{E}\left[\varepsilon^k(\v b)\right]=0$. The variance of $\textrm{Gumbel}(-\eta \gamma, \eta)$ is known to be $\pi^2\eta^2/6$. The higher $\eta$ is, the more dispersed this distribution.  See \citet{gum1935,gum1941} for more properties about this distribution. In Theorem \ref{thm:con} and its proof, we will be more specific about how to choose $\eta$ as an algorithm hyperparameter.

The optimization problem in (\ref{random_uti}) is known as the multinomial logit discrete choice model. \citet{mcf1973} introduces a theoretical framework of this class of models within the utility theory of discrete choices; see also \citet{apt1992}. For any $\v b \in \mathbb{A}^k$, the probability that $\v b$ is the maximizer of (\ref{random_uti}) is given by
\begin{eqnarray}
\label{softmax}
\rho^k(\v b; \v s_m,\widehat{\v X}^{-k}_m(\v s_m), \v Q^{k}_m)&\stackrel{\textrm{def}}{=}&\mathbb{P}\left( \v b  = \arg\max_{\v b\in\mathbb{A}^k}F^k(\v b; \v s_m,\widehat{\v X}^{-k}_m(\v s_m), \v Q^{k}_m)+ \varepsilon^k(\v b)\right)\nonumber\\
&=&\frac{\exp\left(F^k(\v b; \v s_m,\widehat{\v X}^{-k}_m(\v s_m), \v Q^{k}_m)/\eta\right)}{\sum_{\v b' \in \mathbb{A}^k}\exp\left(F^k(\v b'; \v s_m,\widehat{\v X}^{-k}_m(\v s_m), \v Q^{k}_m)/\eta\right)}.
\end{eqnarray}
This distribution, known as the Gumbel-softmax distribution in the literature of machine learning, provides a smooth approximation for categorical sample distributions (\citet{jgp2017,mmt2017}). Note that as $\eta \rightarrow +\infty$, the distribution \eqref{softmax} behaves more like a uniform distribution over the action space $\mathbb{A}^k$. In this sense, the hyperparameter $\eta$ determines the extent that agents explore alternative actions different from the current best responses. We will investigate in Section \ref{sec:pd_intel} how algorithm exploration affects the emergence of collusion by changing $\eta$ in the numerical experiments.

There are two ways to sample the solution to the optimization problem (\ref{random_uti}). First, agent $k$ can simulate $\v b^k_m$ directly from the distribution (\ref{softmax}). However, this approach involves evaluating the sum in the denominator of (\ref{softmax}), which can be computationally expensive when the number of action candidates available to agents is large. Alternatively, we can sample one $\varepsilon^k(\v b)$ for each alternative action $\v b$ in $\mathbb{A}^k$ from the Gumbel distribution (\ref{gumbel}) and let agent $k$ choose $\v b^k_m$ as the maximizer of realized $F^k(\v b)+\varepsilon^k(\v b)$. Note that when $\eta>0$, $\rho^k(\v b)>0$ for all $\v b \in \mathbb{A}^k$. This ensures that all actions can be chosen with strictly positive probability. Once the maximizer $\v b^k_m$ is determined for each agent $k$, we update its mixed policy $\v X_{m+1}^{k}$ as follows:
\begin{eqnarray}
\label{best_res}
\v X_{m+1}^{k}(\v s,\v a) =
\begin{cases}
 \v X_{m}^{k}(\v s,\v a) + \frac{1}{cN^k_m}, & \textrm{if $\v s=\v s_m$ and $\v a=\v b^k_m$};\\
 \v X_{m}^{k}(\v s,\v a) - \frac{1}{cN^k_m}, & \textrm{if $\v s=\v s_m$ and $\v a=\v a^k_m$};\\
 \v X_{m}^{k}(\v s,\v a), & \textrm{otherwise}.
\end{cases}
\end{eqnarray}
Here, the action $\v b^k_m$ is the best response under $F^k(\cdot; \v s_m,\widehat{\v X}^{-k}_m(\v s_m), \v Q^{k}_m)$, subject to a random perturbation captured by $\{\varepsilon^k(\v b): \v b \in \mathbb{A}^k\}$. The learning mechanism (\ref{best_res}) shifts a probabilistic weight of $1/(cN^k_m)$ to this perturbed best response away from a suboptimal action $\v a^k_m$.

Another useful representation of the above Gumbel-softmax distribution \eqref{softmax} can be derived by perturbing the best response with a Shannon entropy penalty. In particular, at state $\v s_m$ with the current belief and $Q$-value $(\widehat{\v X}^{-k}_m, \v Q^k_m)$, consider the following optimization problem for agent $k$:
\begin{eqnarray}
\label{entropy_penal}
\max_{\substack{
    \v y^k_m =(y^k_m(\v b): \v b \in \mathbb{A}^k) \geq \mathbf{0} \\
    \sum_{\v b \in \mathbb{A}^k} y_m^k(\v b) = 1
}}\left\{\sum_{\v b \in \mathbb{A}^k}y^k_m(\v b) F^k(\v b; \v s_m,\widehat{\v X}^{-k}_m(\v s_m), \v Q^{k}_m) -\eta\sum_{\v b \in \mathbb{A}^k}y^k_m(\v b)\log y^k_m(\v b)\right\}.
\end{eqnarray}
We can show that the optimal mixed policy $\v y^k_m$ for the problem \eqref{entropy_penal} is given by $\rho^k(\v b; \v s_m,\widehat{\v X}^{-k}_m(\v s_m), \v Q^{k}_m)$; one may refer to \cite{r1970}, \cite{apt1992}, \cite{fl1998}, and \citet[Theorem 2.1]{hs2002}. We will use this representation of the perturbed best response in the proof of the main convergence theorem in Appendix~\ref{app:proof}.

Under the above learning protocol defined in \eqref{random_uti} and \eqref{best_res}, solving for a Nash equilibrium is not required. Perturbed best response dynamics are one of the most important classes of dynamics in evolutionary game theory; for an overview, see Chapter 6 of \citet{s2010}. Recently, \citet{lmr2022} explore a broader class of deterministic perturbations beyond the Shannon entropy, generalizing perturbed best response dynamics to population games with a continuum of strategies. Most of the literature on population games focuses on developing approximate deterministic dynamics to describe strategic interactions among a large number of agents. In contrast, our framework involves a fixed and finite number of agents, each of whom employs the perturbed best response protocol in their learning process.

\subsection{Update of Q-values with a Different Timescale}

Finally, we discuss how to update $Q$-values in iteration $m$. After observing the new state of the environment and the received rewards, agent $k$ updates its Q-value by using the following temporal-difference learning rule:
\begin{eqnarray}
    \label{q}
    \v Q^k_{m+1}(\v s, \v a)=\left\{
    \begin{array}{ll}
    (1-\alpha^k_{m})\v Q^k_{m}(\v s, \v a) +\alpha^k_{m}\left[r^k(\v s, \v a) + \beta \operatorname{Popu}^k_m(\v s'_m)\right], &\textrm{if}\ (\v s, \v a)=(\v s_m, \v a_m);\\
    \\
    \v Q^k_m(\v s, \v a), & \textrm{otherwise},
    \end{array}
    \right.
\end{eqnarray}
where $\v a_m=(\v a^1_m, \cdots, \v a^n_m) \in \mathbb{A}$ represents the joint actions taken by the agents in this iteration, and
\begin{eqnarray}
\label{popu}
    \operatorname{Popu}_m^k (\v s'_m)= \sum_{\v a=\left(\v a^{1}, \cdots, \v a^{n}\right) \in \mathbb{A}} \v X_m^{k}(\v s'_{m},\v a^k)\left(\prod_{j \neq k}\widehat{\v X}_m^{k, j}(\v s'_{m},\v a^j)\right)\cdot \v Q_m^k(\v s'_{m},
    \v a).
\end{eqnarray}

The update rule in \eqref{q} is similar to the Nash Q-learning update iteration (\ref{nq}), but with two notable differences. First, we replace the computationally intensive operation $\operatorname{NashQ}^k_m$ with $\operatorname{Popu}^k_m$, which is significantly easier to compute since it does not require solving the Nash equilibrium. Second, the computation of $\operatorname{Popu}^k_m$ involves only each agent's own policy and belief. Hence, the framework is suitable for decentralized learning setups in which the opponents' Q-values are not observable. In summary, we encapsulate our BATTLE algorithm in Algorithm \ref{alg:dmco} in Appendix~\ref{app:algo}.
\begin{remark}
For any $\v s \in \mathbb{S}$ and $\v a = (\v a^1, \cdots, \v a^n) \in \mathbb{A}$, define a counter
\begin{eqnarray*}
\nu_m(\v s, \v a) \stackrel{\textrm{def}}{=} \sum_{u=0}^m\mathbb{I}_{\{\v s_u = \v s,\ \v a^1_u = \v a^1,\cdots,\ \v a^n_u = \v a^n\}}.
\end{eqnarray*}
to record the number of visits that our algorithm has made on a specific state-action pair $(\v s, \v a)$ up to iteration $m$. If each agent updates the Q-value using a learning rate indexed by this count, i.e., replacing $\alpha^k_m$ in (\ref{q}) with $\alpha^k_{\nu_m}$, numerical experiments show that this updating process achieves a faster rate of convergence. $\hfill \Box$
\end{remark}

\section{Convergence Analysis}
\label{sec:convergence}

In this section, we show that the triplet of policy, belief, and Q-values $(\v X_m, \widehat{\v X}_m, \v Q_m)$ generated by our algorithm converges, under certain regularity conditions, to an approximate Nash equilibrium defined as follows:
\begin{dfn}[$\epsilon$-approximate Nash equilibrium]
\label{dfn:appro-Nash} Given $\epsilon>0$, a collection of mixed policies $\boldsymbol{\sigma}=
(\boldsymbol{\sigma}^1, \cdots, \boldsymbol{\sigma}^n)$ is called an $\epsilon$-approximate Nash equilibrium, if $\boldsymbol{\sigma}^k \in \Pi^k$ and
\begin{eqnarray*}
    v^k_{\boldsymbol{\sigma}}(\v s)\geq v^k_{(\boldsymbol{\sigma}',\boldsymbol{\sigma}^{-k})}
    (\v s)-\epsilon,\quad \forall k\in \mathbb{N},\ \v s\in \mathbb{S},\
    \boldsymbol{\sigma}'\in\Pi^k,
\end{eqnarray*}
where $v^k_{\boldsymbol{\sigma}}(\v s)$ and $v^k_{(\boldsymbol{\sigma}',\boldsymbol{\sigma}^{- k})}(\v s)$ are the payoffs that agent $k$ expects to receive for a system initially starting from state $\v s$ when all agents take the joint policies $\boldsymbol{\sigma}$ and $(\boldsymbol{\sigma}', \boldsymbol{\sigma}^{-k})$, respectively.
\end{dfn}
In contrast to Definition \ref{nedef}, this notion of equilibrium allows for policy profiles under which the equilibrium condition is violated by at most a small margin $\epsilon$. As noted earlier, computing an exact Nash equilibrium is computationally challenging. Consequently, the search for approximate Nash equilibria has become a prominent goal in the literature; see, for example, \citet{cdt2006} and \citet{dp2015}.

Our algorithm operates on two distinct timescales defined by $\{1/N_m, m \ge 1\}$ and $\{\alpha_m, m \ge 1\}$. To ensure its convergence, we require that they satisfy
\begin{asm}
\label{asm:learning rate} Let $\alpha_m := \max_{1 \le k \le n}\alpha^k_m$ and $1/N_m := \max_{1 \le k \le n} 1/N^k_m$. Both $\{\alpha_m\}$ and $\{1/N_m\}$ are nonincreasing.
\begin{enumerate}
\item[(i)] For all $k \in \mathbb{N}$, both limits
\begin{equation*}
\lim_{m \to +\infty}\frac{\alpha^k_m}{\alpha_m}%
\quad \textrm{and}\quad
\lim_{m \to +\infty}\frac{1/N_m^k}{1/N_m}
\end{equation*}
exist and are strictly positive. Denote these two limits by $\vartheta_k$ and $\theta_k$, respectively. Moreover,
\begin{equation}\label{eq:slow_ratio_rate}
\frac{1/N_m^k}{1/N_m}-\theta_k=O\!\left(\frac1{N_m}\right),\qquad k\in\mathbb N.
\end{equation}
\item[(ii)]
\begin{eqnarray*}
\sum_{m=1}^\infty \alpha_m = \infty,\quad \sum_{m=1}^\infty \alpha^2_m < \infty;\quad \sum_{m=1}^{+\infty}\frac{1}{N_m}=+\infty,\quad \sum_{m=1}^{+\infty}\frac{1}{N^2_m}<+\infty.
\end{eqnarray*}
\item[(iii)]
\begin{eqnarray*}
\lim_{m \to +\infty}\frac{1/N_m}{\alpha_m} = 0.
\end{eqnarray*}
\end{enumerate}
\end{asm}

In the above assumption, condition (i) implies that while the learning rates may vary across different agents, they remain within the same asymptotic order. Condition (ii) extends Assumption \ref{asm:lr}---standard in convergence proofs for stochastic approximation---to a two-timescale setting. Condition (iii) is the most crucial one for establishing the algorithm's convergence. It stipulates that agents learn Q-values at a significantly faster rate than they update their policies and beliefs. In the MARL setup, the strategies of other agents evolve over time. This endogenous non-stationarity can hinder agents from accurately assessing the impacts of their actions, as their expected rewards depend on the joint policy choices of all the agents; see, e.g., \citet{lwtham2017}. By imposing (iii), our algorithm accelerates the learning of Q-values relative to the evolution of policies. This renders the policies ``quasi-static" on the timescale of the Q-values, while the Q-values appear nearly equilibrated on the timescale of the policies. Similar two-timescale approaches have been employed to derive asymptotic properties for single-agent actor-critic algorithms \citet[Assumption (A1)]{AC1}. More recently, multi-timescale algorithms have been developed for zero-sum, potential, and weakly acyclic games \citep{sayin2021, sayin2022, yongacoglu2025,guo2026}.

Furthermore, we assume
\begin{asm}
\label{asm:irreducible}
Given any pair of states $(\v s,\v s')$, there exists at least one sequence of actions such that $\v s'$ is reachable from $\v s$ with some positive probability within a finite number of stages.
\end{asm}
Note that Assumption \ref{asm:irreducible} is standard in the existing literature on reinforcement learning (e.g. \cite{sayin2021, QYYW2021, KDRM2022}). It guarantees that each state is visited infinitely often. This condition ensures sufficient exploration and is crucial for the proof of convergence.

A complete proof of the convergence result, Theorem \ref{thm:con}, is provided in \ref{app:proof}. Due to space constraints, we present only an outline here. Reflecting the algorithm's two-timescale structure, the proof proceeds in two steps. First, we analyze the faster timescale governed by $\{\alpha_m\}$. The discrete dynamics of $(\v X_m, \widehat{\v X}_m, \v Q_m)$ constitute three coupled recursions driven by controlled Markov noise and martingale difference sequences. By applying techniques from \citet{kb2018}, we prove that this triplet converges to the limit set of the following ordinary differential equation (ODE) system:
\begin{eqnarray}
\label{fast_ode}
\dot{\mathcal{X}}_t=0;\quad \dot{\widehat{\mathcal{X}}}_t=0;\quad \dot{{\mathcal{Q}}}_t= \widehat{\v G}({\mathcal{X}_t}, \mathcal{\widehat{X}}_t, {\mathcal{Q}_t}),
\end{eqnarray}
where function $\widehat{\v G}$ is defined in \eqref{eq:tilde_G}. Here, $\mathcal{X}_t$ and $\widehat{\mathcal{X}}_t$ evolve in the policy and belief space, respectively.

Intuitively, under the timescale $\{\alpha_m\}$, the evolution of policies and beliefs $(\v X_m, \widehat{\v X}_m)$ appears almost static and thus can be approximated by constant policy $\mathcal{X}_t$ and belief $\widehat{\mathcal{X}}_t$. Noting that $\widehat{\v G}(\mathcal{X}, {\widehat{\mathcal{X}}}, \mathcal{Q})$ is linearly dependent on $\mathcal{Q}$, we further establish that the limit set of (\ref{fast_ode}) can then be characterized by $\{(\mathcal{X}, {\widehat{\mathcal{X}}}, \mathcal{Q}): \mathcal{Q}=\boldsymbol{\lambda}(\mathcal{X}, \widehat{\mathcal{X}})\}$ with $\boldsymbol{\lambda}$ being given by \eqref{eq:lambda}. This $\mathcal{Q}$ represents the Q-value functions obtained when agents employ the fixed policies and beliefs $\mathcal{X}$ and ${\widehat{\mathcal{X}}}$, respectively.

In the second part of our proof, we zoom out to the timescale of dynamic of $\v X_m$ and $\widehat{\v X}_m$ defined by $\{1/N_m\}$. Observe that, under (\ref{softmax}), if the configuration of the agent system is given by the policy-belief pair $(\mathcal{X}, \widehat{\mathcal{X}})$ with corresponding Q-value $\boldsymbol{\lambda}(\mathcal{X}, \widehat{\mathcal{X}})$, then the probability that a specific action $\v b \in \mathbb{A}^k$ is the best response for agent $k$ at state $\v s$ equals $\rho^k(\v b; \v s,\widehat{\mathcal{X}}^{-k}, \boldsymbol{\lambda^k}(\mathcal{X}, \widehat{\mathcal{X}}))$. Additionally, Assumptions \ref{asm:finite} and \ref{asm:irreducible} imply that, if the agents consistently play policies $\mathcal{X}$, there exists a unique invariant distribution $v_{\mathcal{X}}$ for the state process $\{\v s_t: t \ge 0\}$. For any $k \in \mathbb{N}$, $\v s \in \mathbb{S}$, and $\v b \in \mathbb{A}$, define an ODE
\begin{eqnarray}
\label{eq:ODE_slow_policy}
\dot{\mathcal{X}}^{k}_t(\v s, \v b) = \theta_k \,v_{\mathcal {X}_t}(\v s)\cdot\left[\rho^k(\v b; \v s,\widehat{\mathcal{X}}^{-k}_t, \boldsymbol{\lambda^k}(\mathcal{X}_t, \widehat{\mathcal{X}}_t))-\mathcal{X}^{k}_{t}(\v s, \v b)\right].
\end{eqnarray}
Heuristically, the trajectory of $\mathcal{X}^{k}_t(\v s, \v b)$ describes the change in probability weight assigned to action $\v b$ by agent $k$: at time $t$, probability mass flows into action $\v b$ at rate $\rho^k$ and flows out at rate $\mathcal{X}^{k}_{t}$, weighted by the probability of visiting state $\v s$ under the stationary distribution induced by $\mathcal{X}_t$. Similarly, for any $k, j \in \mathbb{N}$ (with $j \neq k$), $\v s \in \mathbb{S}$, and $\v b \in \mathbb{A}$, we introduce an ODE describing the temporal evolution of agent $k$'s belief regarding agent $j$:
\begin{eqnarray}
\label{eq:ODE_slow_belief}
\dot{\widehat{\mathcal{X}}}^{k, j}_t(\v s, \v b) = \theta_k \,v_{\mathcal {X}_t}(\v s)\cdot\left[\mathcal{X}^{j}_{t}(\v s, \v b)-\widehat{\mathcal{X}}^{k,j}_{t}(\v s, \v b)\right].
\end{eqnarray}

To make the expressions more compact, we introduce a new function $\Upsilon$ representing the terms on the right-hand sides of \eqref{eq:ODE_slow_policy}-\eqref{eq:ODE_slow_belief}. In other words, for any $\mathcal{X} \in \prod_{k=1}^n [0, 1]^{|\mathbb{S}| \times |\mathbb{A}^k|}$ and $\widehat{\mathcal{X}} \in \prod_{k=1}^n \prod_{j \neq k}\mathbb{R}^{|\mathbb{S}| \times |\mathbb{A}^j|}$, let $\Upsilon(\mathcal{X}, \widehat{\mathcal{X}})=(\Upsilon_1(\mathcal{X}, \widehat{\mathcal{X}}),\Upsilon_2(\mathcal{X}, \widehat{\mathcal{X}}))$. Here $\Upsilon_1(\mathcal{X}, \widehat{\mathcal{X}})=(\Upsilon^k_1(\mathcal{X}, \widehat{\mathcal{X}}), k \in \mathbb{N}) \in\prod_{k=1}^n [0, 1]^{|\mathbb{S}| \times |\mathbb{A}^k|}$ with the $(\v s, \v b)$-element of $\Upsilon^k_1(\mathcal{X}, \widehat{\mathcal{X}})$ being defined by
\begin{equation*}
\Upsilon^k_1(\mathcal{X}, \widehat{\mathcal{X}})(\v s, \v b)\stackrel{\Delta}{=} \theta_k v_{\mathcal{X}}(\v s)\left[\rho^k(\v b; \v s,\widehat{\mathcal{X}}^{-k}, \boldsymbol{\lambda^k}(\mathcal{X}, \widehat{\mathcal{X}}))-\mathcal{X}^{k}(\v s, \v b)\right].
\end{equation*}
And $\Upsilon_2(\mathcal{X}, \widehat{\mathcal{X}})=(\Upsilon^{k, j}_2(\mathcal{X}, \widehat{\mathcal{X}}), k, j \in \mathbb{N}, j \ne k)\in\prod_{k=1}^n \prod_{j\neq k}^n \mathbb{R}^{|\mathbb{S}| \times |\mathbb{A}^j|}$ with the $(\v s, \v b)$-element of $\Upsilon^k_2(\mathcal{X}, \widehat{\mathcal{X}})$ being defined by
\begin{equation*}
\Upsilon^{k, j}_2(\mathcal{X}, \widehat{\mathcal{X}})(\v s, \v b)\stackrel{\Delta}{=} \theta_k v_{\mathcal{X}}(\v s)\left[\mathcal{X}^{j}(\v s, \v b)-\widehat{\mathcal{X}}^{k, j}(\v s, \v b)\right].
\end{equation*}

Let $(\mathcal{X}^*, \widehat{\mathcal{X}}^*)$ be a stationary point of the ODE system given by \eqref{eq:ODE_slow_policy}-\eqref{eq:ODE_slow_belief}; that is, $\Upsilon(\mathcal{X}^*, \widehat{\mathcal{X}}^*)=0$. Intuitively, once $(\v X_m, \widehat{\v X}_m)$ stabilizes near $(\mathcal{X}^*, \widehat{\mathcal{X}}^*)$, its asymptotic behavior is well-approximated by this ODE system. Based on this observation, we impose the following assumption:
\begin{asm}[Lyapunov Stability]
\label{asm:lyap}
 All the eigenvalues of the Jacobian matrix of $\Upsilon(\mathcal{X}^*, \widehat{\mathcal{X}}^*)$ have strictly negative real parts.
\end{asm}
This assumption is a standard local regularity condition in the stochastic approximation literature; see, e.g., \citet{borkar2008, benaim1999}. Although it may not hold in general for arbitrary games, it is straightforward to check for a given game instance by computing the eigenvalues of $D\Upsilon$ at the equilibrium.

Leveraging the quasi-Fej\'{e}r analysis developed in \citet{d2023} and \citet{mhc2024}, we establish our main convergence results below.
\begin{thm}\label{thm:con}
Suppose that Assumptions \ref{asm:finite}, \ref{asm:irreducible}, \ref{asm:inf}, and \ref{asm:learning rate} hold. For any given $\epsilon>0$ and $p \in (0, 1)$, let $\eta$ be sufficiently small (e.g., satisfying \eqref{eq:condition_eta}) and the scaling factor $c$ be sufficiently large (e.g., satisfying \eqref{eq:condition_c}) to construct the perturbation term in \eqref{random_uti}-\eqref{gumbel} and the learning sequence $\{1/(cN^k_m)\}$.

Suppose there exists a stationary point $(\mathcal{X}^*, \widehat{\mathcal{X}}^*)$ satisfying Assumption \ref{asm:lyap}. Then, there exists a neighborhood of $(\mathcal{X}^*, \widehat{\mathcal{X}}^*)$ such that, for every initial configuration $(\v X_0, \widehat{\v X}_0)$ in this neighborhood, the system converges with probability at least $1-p$:
\begin{equation*}
\mathbb{P}\left( \lim_{m \rightarrow \infty} (\v X_m, \widehat{\v X}_m) = (\mathcal{X}^*, \widehat{\mathcal{X}}^*) \mid \v X_0, \widehat{\v X}_0 \right) > 1-p.
\end{equation*}
Furthermore, under these conditions, $\mathcal{X}^*$ is an $\epsilon$-Nash equilibrium of the game.
\end{thm}

For Theorem \ref{thm:con} to hold, we do not require the Nash equilibrium of the original dynamic game to be unique. This feature is appealing for the study of algorithmic collusion because such settings often admits multiple equilibria (e.g., at least one competitive Nash equilibrium and one collusive equilibrium). Theorem \ref{thm:con} shows that each equilibrium is surrounded by a basin of attraction. Whenever the agents' initial policies lie in this basin, the learning dynamics converge to the corresponding equilibrium. We elaborate on the regulatory implications of this result in the next section.

\begin{remark}
By the definition of a stationary point for $\Upsilon$, the limiting belief $\widehat{\mathcal{X}}^*$ satisfies $\widehat{\mathcal{X}}^{*, k, j}=\mathcal{X}^{*, j}$ for all $k, j \in \mathbb{N}$. In other words, each agent's belief regarding the policies of other agents eventually matches with the true policies employed by their opponents. $\hfill\Box$
\end{remark}

\section{Numerical Experiments}
\label{sec:numerical}

In this section, we conduct numerical experiments with our BATTLE algorithm in two applications: Bertrand oligopoly competition and algorithmic market making. Across both settings, the experiments deliver a consistent message. That is, algorithmic collusion is a contingent outcome rather than a universal one. Whether learning agents converge to a collusive or a competitive equilibrium depends systematically on economic and algorithmic primitives, including the initial policies, the agents' discount factors, the magnitude of demand noise, the number of competing firms, and, in the market-making application, the severity of adverse selection. Equally importantly, the experiments reveal that, the algorithmic belief, in other words, their levels of sophistication in characterizing opponents, play a decisive role in the emergence of collusion.

Moreover, the convergence guarantee established in Theorem \ref{thm:con} lends robustness to these findings. Because our algorithm provably converges to (approximate) Nash equilibria, the supra-competitive outcomes we document reflect genuine equilibrium behavior sustained by reward--punishment schemes, rather than artifacts of unstable learning dynamics or incomplete exploration that have been shown to confound conclusions drawn from standard Q-learning experiments. This distinction allows us to cleanly identify the conditions under which tacit collusion forms, persists, or unravels.

\subsection{Bertrand Oligopoly Competition}
\label{sec:pd}

Following \citet{Calvano2020} and \citet{denBoer2026}, we consider an infinitely repeated pricing game in which several competing firms determine prices for their products to attract price-sensitive demand. Specifically, there are $n$ substitute products (one per firm) and an additional outside option. At the beginning of each period $t \in \mathbb{T}$, each firm $k\in \{1, \cdots, n\}$ selects an action $p_t^k$ (the price at which the firm sells its product in this period) from a finite action space $\mathbb A^k$. Subsequently, a demand $d_k = d_k(p_t^k, p_t^{-k})$ is realized simultaneously for each firm according to the following perturbed multinomial logit model
\begin{eqnarray}
\label{eq:demand}
d_k(p_t^k, p_t^{-k}) = \frac{\exp\left(\frac{b_k - p_t^k}{\mu}\right)}{\exp\left(\frac{b_0}{\mu}\right) + \sum_{j=1}^{n}\exp\left(\frac{b_j - p_t^j}{\mu}\right) } +\sigma \epsilon_t.
\end{eqnarray}
Here, $\{b_k, k=1, \cdots, n\}$ are the vertical differentiation indices of the products, capturing quality differences. Parameter $\mu$ is the index of horizontal differentiation: when $\mu \rightarrow 0$, these products are perfect substitutes. Product $0$ is the outside good and $b_0$ stands for its index. Under this model, all else equal, the demand of product $k$ will increase if firm $k$ chooses a lower price or the other firms choose higher prices.

In contrast to \citet{Calvano2020} and \citet{denBoer2026}, we incorporate stochastic demand shocks into the model through the term $\sigma \epsilon_t$ in (\ref{eq:demand}). The shocks $\{\epsilon_t\}$ are assumed to be i.i.d.\ across periods, with $\epsilon_t \sim N(0,1)$. This term aims to capture exogenous randomness in the market demands. The parameter $\sigma$ characterizes the magnitude of such demand volatility. This modeling choice is motivated by the seminal contributions of \citet{porter1983} and \citet{green1984}, who demonstrate that collusive outcomes can be sustained even in the presence of demand uncertainty. Different from their setup that firms are all intially endowed with trigger strategies, our analysis in Section \ref{sec:noise} examines how stochastic fluctuations shape the dynamics of collusion when agents \emph{must} discover strategies through learning. The interaction between environmental uncertainty and adaptive strategic behavior remains underexplored in the algorithmic collusion literature.

Firms do not know the demand system \eqref{eq:demand}, including its functional form and the parameter values. They only observe their realized demand $d_k$ each period after setting prices. Also, we assume that they can observe the prices chosen by the other firms in the previous round and may condition their current pricing decisions on this information. Accordingly, the state variable in this game is the lagged price vector consisting of the choices of all the firms in the previous period\footnote{Note that the state in this game is simply the action profile played in the previous period. Consequently, under pure strategies only a subset of states will be visited, and Assumption \ref{asm:irreducible} fails. To address this, we introduce exogenous state dynamics in the experiments via the following transition kernel. Let $\mathbb S=\{(p^1, \cdots, p^N): p^i \in \mathbb{A}^i, 1 \le i \le N\}$ denote the state space, and let $(p^1_t, \cdots, p^N_t)$ be the actions chosen at time $t$. Then the state at $t+1$ evolves as
\begin{eqnarray*}
s_{t+1} =
\begin{cases}
    (p^1_t, \cdots, p^N_t) & \text{ with probability } 1-\delta,\\
    \tilde{s}_{t+1} &\text{ with probability } \delta,
\end{cases}
\end{eqnarray*}
where $\tilde{s}_{t+1}$ is drawn uniformly at random from  $\mathbb{S}$. This transition can be interpreted as occasional random exploration by the firms, which restores irreducibility by ensuring that all states are reachable with positive probability. In the following, we set $\delta = 0.1$. Similar exploration devices appear in \citet{Calvano2020} and \citet{Colliard2026} that incorporate $\epsilon$-greedy–type components into firms’ strategy specifications.}. In period $t$, each firm receives a payoff $r^k(p_t^k, p_t^{-k}) = (p_t^k - c_k) \cdot d_k(p_t^k, p_t^{-k})$, where $c_k$ represents the marginal production cost of product $k$. With discount factor $\beta_k \in (0, 1)$, the expected present value of firm $i$'s profit stream is $\mathbb{E}\left[\sum_{t=1}^{+\infty}\beta^t_k r^i(p_t^k, p_t^{-k})\right]$.

We first compute two key prices for later reference. Suppose the firms engage in this pricing game only once. Then, the expected total profit of these $n$ firms can be expressed as:
\begin{eqnarray*}
\sum_{k=1}^n \mathbb{E}\left[r^k(p^k, p^{-k})\right]&=&\sum_{k=1}^n (p^k-c_k)\cdot
\mathbb E \left[d_k(p^k, p^{-k})\right]\\
&=& \sum_{k=1}^n \left\{(p^k-c_k)\cdot \frac{\exp\left(\frac{b_k - p^k}{\mu}\right)}{\exp\left(\frac{b_0}{\mu}\right) + \sum_{j=1}^{n}\exp\left(\frac{b_j - p^j}{\mu}\right) } \right\}
\end{eqnarray*}
when the firms select price vector $\v p = (p^1,\cdots,p^n)$. Note that the random demand shock $\sigma\epsilon_t$ does not affect this expectation because $\mathbb{E}\left[\epsilon_t\right]=0$. Define
\begin{equation*}
\v p_M = (p_M^1,\cdots, p_M^n)=\arg\max_{\v p=(p^1, \cdots, p^n)}\sum_{i=1}^n \mathbb{E}\left[r^i(p^i, p^{-i})\right].
\end{equation*}
In other words, $\v p_M$ is the vector of monopolistic prices that maximize the joint profit in this one-shot pricing game. The result from \citet{lh2011} establishes that
\begin{equation*}
p_M^k = \mu \left[ 1 + W\left(\sum_{k=1}^n A_k\right)\right]
+ c_k
\end{equation*}
for all $k$, where $A_k = \exp\left\{(b_k - b_0 - c_k)/\mu - 1\right\}$ and $W(x)$ is the Lambert W function (i.e., $W(x)$ is the solution $w$ satisfying $x = w {\rm e}^w$). Furthermore, we call $\v p_N = (p_N^1, \cdots, p_N^n)$ the Bertrand–Nash equilibrium prices of the one-shot game if $\v p_N$ satisfies
\begin{equation*}
p^k_N = \arg\max_{p^i}\mathbb{E}\left[r^i(p^i, \v p^{-i}_N)\right],\quad \textrm{for all $k$},
\end{equation*}
The explicit expression of $\v p_N$ is also available in the literature (e.g. Theorem 4 in \citet{lh2011}):
\begin{equation*}
p_N^k = \frac{\mu}{1 - V(A_i B_0)} + c_i
\end{equation*}
for all $i$, where $V(x)$ is the unique solution $v \in (0, 1)$ satisfying $v\exp \left(v/(1-v)\right) = x$ and $B_0$ is the unique solution to $B_0 + \sum_{i=1}^n V(A_i B_0) = 1$. Note that $p^k_N<p^k_M$ for all $i$.

Following \citet{Calvano2020} and \citet{denBoer2026}, we take a parameter $\xi \in [0,\min_{k}p^k_{N}/(p^k_M-p^k_N)]$ and assume that the feasible action space $\mathbb{A}^k$ for firm $k$ is the collection of $m$ equally spaced points in the interval $[p_N^i - \xi(p_M^i - p_N^i), p_M^i + \xi(p_M^i - p_N^i)]$. This action space contains both monopolistic price $p^i_M$ and one-shot Bertrand-Nash equilibrium price $p^i_N$ by construction. To build economic insights, our first set of experiments considers a baseline case in which $n=m=2$ and $\xi = 0$. In this setup, two firms compete with binary action sets $\mathbb{A}^k=\{p^k_N, p^k_M\}$, $k=1, 2$. Section \ref{sen:PD_moreplayers} report additional experiments with more than two firms. The experiments with more than two price levels can be found in Appendix~\ref{sec:PD_moreactions}. However, the main insights from the baseline setting remain qualitatively unchanged.

Let $b_1 = b_2 = 2$, $b_0 = 0$, $c_1 = c_2 = 1$, and $\mu = 1/4$, identical to those used in \citet{Calvano2020}. Under these parameters, we can compute that $p^1_N=p_N^2 = 1.4729$ and $p^1_M= p_M^2= 1.9250$. This 2-player-2-action game reduces to a repeated prisoner's dilemma (PD) with the following expected payoff structure:
\begin{eqnarray*}
(\mathbb{E}\left[r^1(a^1, a^2)\right], \mathbb{E}\left[r^2(a^1, a^2)\right]) =
\begin{tabular}{cccll}
& C  & D &  &  \\ \cline{2-3}
\multicolumn{1}{c|}{C} & \multicolumn{1}{c|}{(0.3375, 0.3375)}   & \multicolumn{1}{c|}{(0.1180, 0.3679)}   &  &  \\ \cline{2-3}
\multicolumn{1}{c|}{D} & \multicolumn{1}{c|}{(0.3679, 0.1180)} & \multicolumn{1}{c|}{(0.2229, 0.2229)} &  &  \\ \cline{2-3}
\multicolumn{1}{l}{}   & \multicolumn{1}{l}{}     & \multicolumn{1}{l}{}     &  &
\end{tabular}
\end{eqnarray*}
In this table, we relabel actions as C (Cooperate) $=p_M$ and D (Defect) $=p_N$ for notational simplicity. If the game is only played once, the one-shot Nash equilibrium is obviously (D,D), where both firms choose not to collude with each other.

In the repeated game setup, the state space is $\mathbb{S}=\{(\textrm{C},\textrm{C}),(\textrm{C},\textrm{D}),(\textrm{D},\textrm{C}),(\textrm{D},\textrm{D})\}$, the choices that the two firms made in the last period. A pure strategy assigns action C or D to each state. That yields a total of $2^4 =16$ possible pure strategies for each firm. Exhaustively enumerating all pairs of pure strategies, \citet{denBoer2026} identify three symmetric pure-strategy Nash equilibria of the dynamic game as summarized in Table~\ref{tab:nash_PD}. The first row in Table \ref{tab:nash_PD} indicates that both firms play the Bertrand–Nash price $p_N$ in every state (All Defect, AD). Thus it is a non-collusive equilibrium. The other two equilibria---Grim Trigger (GT) and Win-Stay-Lose-Shift (WSLS)---exhibit collusive tendencies. Both firms will maintain the monopoly price (playing C) as long as they observe collusion in the previous round.
\begin{table}[htbp]
    \centering
    \begin{tabular}{c|cccc}
        State & (C, C) & (C, D) & (D, C) & (D, D)\\
        \hline
       All Defect (AD) & D & D & D & D\\
       Grim Trigger (GT) & C & D & D & D\\
       Win-Stay-Lose-Shift (WSLS) & C & D & D & C\\
    \end{tabular}
    \caption{Three symmetric pure strategy Nash equilibria in the
    two-player-two-action Bertrand oligopoly game with state-dependent strategies. Each row is an equilibrium policy.}
    \label{tab:nash_PD}
\end{table}
In addition, both GT and WSLS embed a punishment mechanism. Any unilateral deviation from collusion in the last round (i.e., in the state $(\textrm{C},\textrm{D})$ or $(\textrm{D},\textrm{C})$) will trigger the collusive firm to switch to D to undercut the defector. As noted by \citet{denBoer2026}, the only distinction between GT and WSLS lies in that GT prescribes permanent play of D after a single defection, whereas WSLS allows a return to collusion once $(\textrm{D}, \textrm{D})$ is reached. Hereafter, we denote the policies corresponding to three Nash equilibria by $\v X_{\text{AD}}$, $\v X_{\text{GT}}$, and $\v X_{\text{WSLS}}$, respectively.

\subsubsection{Initial policy dependence}
\label{sec:initial}
Theorem \ref{thm:con} indicates that firms’ initial policies are pivotal in determining which equilibrium the market ultimately reaches. Our first set of experiments is designed to corroborate this result. We fix $\sigma = 0$ in the experiments and initialize each firm’s policy as a convex combination
\begin{equation*}
    \v X^k_0 = \gamma \v X_{\text{AD}} + \omega_1\v X_{\text{GT}} + \omega_2\v X_{\text{WSLS}}, \ k=1,2,
\end{equation*}
where three constants satisfy $\gamma, \omega_1, \omega_2 \geq 0$ and $\gamma + \omega_1 + \omega_2 = 1$. In other words, for given $\gamma, \omega_1, \omega_2$, with policy $\v X^k_0$, at state (C, C), firm $k$ initially chooses D with probability $\gamma$ and C with probability $\omega_1+\omega_2$; the action probabilities at the other states follow analogously. Clearly, these weights encode the proximity of the initial policy to each equilibrium in Table \ref{tab:nash_PD}. For example, the higher the weight $\gamma$, the closer the corresponding initial policy is to AD.

\begin{figure}[H]
    \centering
    \includegraphics[width=0.8\linewidth]{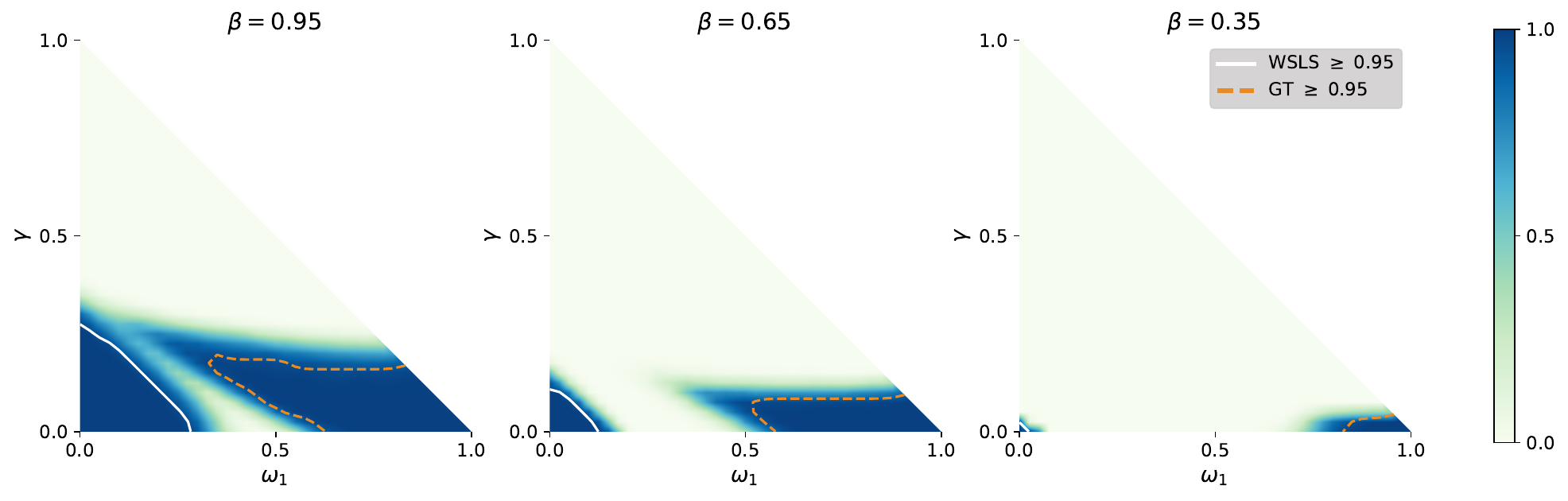}
    \caption{Convergence to collusion under varying initial policies and discount factors. Each grid cell corresponds to one initialization defined by \eqref{eq:grid}. The color reports the fraction of 500 simulated paths that converge to either GT or WSLS. The white solid contours near the lower-left region and the orange dashed contours near the lower-right region indicate initializations for which at least 95\% of simulations converge to WSLS and GT, respectively.
    The three panels correspond to $\beta = 0.95$, $\beta = 0.65$, and $\beta = 0.35$, from left to right. The simulations use $\eta = 0.04$, learning rates $\alpha_m=10\,(500+m)^{-0.6}$ and $1/N_m=0.65\,(500+m)^{-0.8}$. Initial beliefs about competitors' actions are uniform over $\{\mathrm C,\mathrm D\}$, and initial Q-values are set to zero.}
    \label{fig:pd_convex}
\end{figure}

We vary $(\gamma, \omega_1, \omega_2)$ to generate different starting policies. From each initialization, we simulate 500 sample paths, each with $T=150,000$ episodes. Figure \ref{fig:pd_convex} reports the ratio of sample paths that converge to the collusive equilibria (GT or WSLS). In all three panels, the horizontal axis is  $\omega_1 \in [0, 1]$ and the vertical axis is $\gamma \in [0,1]$. Each panel is partitioned into a $40 \times 40$ triangular grid
\begin{eqnarray}
\label{eq:grid}
(\omega_1, \gamma) \in \{(i/40, j/40) : i,j \ge 0,\ i+j \le 40\}\subseteq [0,1]^2.
\end{eqnarray}
Accordingly, the two lower vertices of the triangle correspond to the two collusive equilibria WSLS and GT, respectively, while the top vertex corresponds to AD.

The color of each grid cell in Figure \ref{fig:pd_convex} indicates the proportion of sample paths (out of 500) that converge to GT or WSLS from the corresponding initial policy. In particular, darker shades denote a higher likelihood of converging to  collusion. The outcome of the firms' interaction---collusion or not---is clearly sensitive to the initial condition. Collusion arises only when both firms begin sufficiently inclined toward cooperation (i.e., they start with an initial policy with relatively small $\gamma$). Conditional on collusion emerging, the weights $\omega_1$ and $\omega_2$ determine which collusive equilibrium (GT or WSLS) the agents converge to.

These numerical experiments point to a potential regulatory concern. Figure~\ref{fig:pd_convex} demonstrates the possibility that firms may learn to collude through tacit coordinated initialization for learning algorithms. In practice, firms may initialize pricing algorithms using similar historical data, common vendor-provided tools, or shared default parameters, priors, and exploration schedules. Such commonalities may synchronize learning across rivals and increase the likelihood of tacit collusion. This suggests that initial policies and model hyperparameters, including priors and exploration rules, may be relevant objects of regulatory scrutiny. One mitigation strategy is to encourage firm-specific initialization and to discourage the use of shared defaults or pooled priors unless sufficient heterogeneity is introduced across firms.

This concern echoes \citet{harrington2022, harrington2026}, who shows theoretically that outsourcing pricing to a common third-party algorithm can raise prices. \citet{cwk2024} provide related empirical evidence from algorithmic revenue management in multifamily rentals. These papers stress shared infrastructure, such as common algorithm or shared third-party platform, as one channel to coordinated pricing. Our experiments identify a complementary, initialization-based channel. Collusion can emerge when the initial parameters of algorithms fall into the attraction basins of collusive equilibria. This can happen because of independent calibration to shared historical data.

\subsubsection{The role of patience} The discount factor $\beta$ in \eqref{q} captures the extent to which agents value future payoffs relative to current rewards. As shown in Figure~\ref{fig:pd_convex}, increasing $\beta$ from the rightmost ($\beta=0.35$) to the leftmost panel ($\beta=0.95$) substantially expands the set of initial policies that converge to collusive outcomes. When
$\beta=0$, the dynamic interaction reduces to a one-shot prisoner's dilemma, in which $(\mathrm D,\mathrm D)$ is the unique Nash equilibrium. For small values of $\beta$, firms behave myopically, placing relatively little weight on future payoffs. Therefore, they are less likely to sustain collusive pricing. As $\beta$ increases, future losses associated with defections from collusion weigh more heavily, which enhances the stability of collusive outcomes.

\begin{figure}
    \centering
    \includegraphics[width=0.4\linewidth]{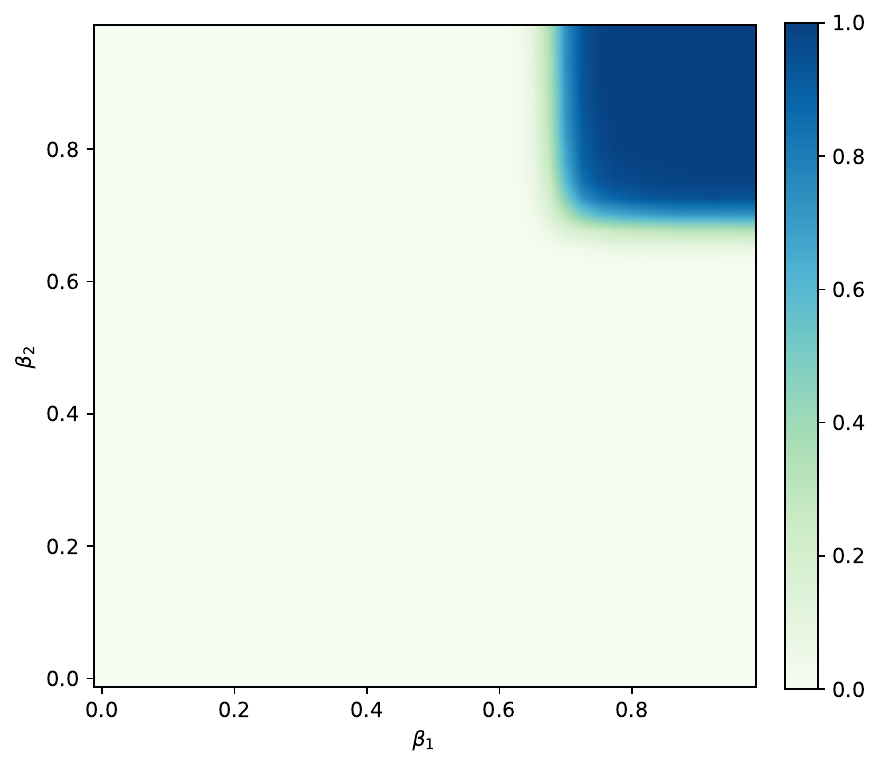}
    \caption{Convergence to collusion under heterogeneous discount factors. Each grid cell corresponds to a pair \((\beta_1,\beta_2)\) defined in \eqref{eq:beta_grid}; the color reports the fraction of 500 simulated paths that converge to either GT or WSLS. The initial policy is \(\mathbf X^k_0=0.2\mathbf X_{\mathrm{AD}}+0.8\mathbf X_{\mathrm{WSLS}}\) for \(k=1,2\). The other learning parameters are identical to Figure \ref{fig:pd_convex}.}
    \label{fig:pd_different_beta}
\end{figure}

Figure \ref{fig:pd_different_beta} extends the analysis to settings with heterogeneous discount factors. The horizontal and vertical axes correspond to the two firms' discount factors, $\beta_1$ and $\beta_2$, respectively. Each takes values in $[0,1)$. We discretize the parameter space using the following \(40\times40\) grid
\begin{equation}
\label{eq:beta_grid}
(\beta_1,\beta_2)
\in
\{(i/40,j/40): 0\leq i,j\leq 39\}
\subseteq [0,1)^2.
\end{equation}
For each pair of discount factors, we simulate 500 sample paths of length \(T=150{,}000\). The color darkness of each cell indicates the fraction of trajectories that converge to one of the two collusive equilibria, GT or WSLS. The results highlight the important role of heterogeneity in intertemporal incentives in collusion formation: collusion emerges only when both firms are sufficiently patient. Even if one firm has a high discount factor, cooperative pricing generally fails to materialize when the other firm behaves myopically.

\subsubsection{Level of Sophistication}
\label{sec:pd_intel}

Our model allows us to examine how interactions among agents with heterogeneous levels of sophistication affect the dynamics of collusion. Here we distinguish between two types of players: a \emph{naive} player and a \emph{sophisticated} one. A naive player ignores the presence of other algorithmic competitors and updates value estimates for its own price choices without conditioning on opponents' behavior. Such behavior may arise, for example, because the player faces an informational constraint and lacks access to the opponent's historical data, or because the player employs a bandit-like algorithm that, by design, does not incorporate rivals' actions into the decision rule. In contrast, a sophisticated player observes opponents' actions and forms beliefs that account for their strategic behavior, according to the learning algorithm developed in Section~\ref{sec:evolutionary}.

To embed naive learners in our framework, we modify the learning rule for selected agents along two dimensions. Consider a representive agent \(k\). We impose the following modifications on its learning.
\begin{enumerate}[(i)]
    \item \emph{Frozen beliefs about opponents}. We initialize agent $k$'s belief about each opponent's policy as the uniform distribution and replace the corresponding belief learning rate $1/(cN^k_m)$ in \eqref{hatx} with zero. As a result, agent \(k\)'s belief about opponent \(j\)'s policy remains fixed throughout the learning process; that is, $\widehat{\v X}^{k,j}_{m}(\v s,\cdot)\equiv \left(1/|\mathbb A|,\ldots,1/|\mathbb A|\right)^\top$ for all \(m\), all \(j\ne k\), and all \(\v s\in\mathbb S\). Under this modification, the maximizer of \(F^k\) defined in \eqref{F} is independent of the belief vector \(\widehat{\v X}^{k,j}\). Agent \(k\) therefore does not incorporate beliefs about opponents' strategies into its decisions.

    \item \emph{Opponent-independent policy and Q-value updates}. Recall that the state vector in this example $\v s_m=\{p^i_{m-1}: i\in\mathbb N\}$ records the prices chosen by all agents in the previous period. We modify agent \(k\)'s policy update so that it depends only on its own previous choice rather than other opponents'. Specifically, suppose in period \(m\), agent \(k\) chooses price \(p^k_m\) and identifies \(\tilde p^k_m\) as its perturbed best response according to \eqref{random_uti}. Agent \(k\) then increases the weight assigned to \(\tilde p^k_m\), namely \(x^k_m(\v s',\tilde p^k_m)\), by \(1/(cN^k_m)\), and decreases the weight assigned to \(p^k_m\), namely \(x^k_m(\v s',p^k_m)\), by the same amount, for every state $\v s'=\{q^i:i\in\mathbb N\}\in\mathbb S$ with \(q^k=p^k_{m-1}\). In other words, agent \(k\) updates its policy \emph{blockwise} over all states in which its previous price coincides with \(p^k_{m-1}\). The resulting policy therefore does not condition on the opponent's actions. Likewise, we change the TD-learning rule for $\v Q^k$ in (\ref{q}). Whereas the baseline algorithm updates the entry associated with the realized state \(\v s_m\) and the opponent action profile \(\v p^{-k}_m\), the naive learner applies the following blockwise update:
    \begin{equation*}
\v Q^k_{m+1}(\v s',p^k_m,\v p^{-k})=
    (1-\alpha^k_m)\v Q^k_m(\v s',p^k_m,\v p^{-k})+\alpha^k_m
    \left[
        r^k+\beta\,\mathrm{Popu}^k_m
    \right],
\end{equation*}
    for every pair \((\v s',\v p^{-k})\in\mathbb S\times\mathbb A^{-k}\) such that \(\v s'=\{q^i:i\in\mathbb N\}\) satisfies \(q^k=p^k_{m-1}\). Hence, the update of \(\v Q^k\) is associated only with agent \(k\)'s own current and lagged price choices, and not with the realized actions of its opponents.

    \end{enumerate}
Together, modifications (i) and (ii) render agent \(k\)'s learning rule opponent-independent. Although the state space continues to record the full history of lagged prices, the naive agent updates and selects actions as if only its own pricing history were payoff relevant.

In the first set of experiments, we simulate 500 sample paths of play between two naive firms, all initialized identically. To quantify the extent to which the simulation outcomes deviate from the Nash-competitive benchmark, we follow \citet{Calvano2020} and compute, in each learning period, the per-period extra-profit index
\begin{equation}
\label{eq:Delta_path}
\Delta^i_m=\frac{\bar{r}^i(p^1_m, p^2_m)-r^i(\v p_N)}{r^i(\v p_M)-r^i(\v p_N)},\qquad \textrm{for firm } i=1,2.
\end{equation}
Here, $r^i(p^1_m, p^2_m)$ denotes the profit earned by firm $i$ in period $m$ when the firms set prices $p^1_m$ and $p^2_m$, respectively, and the bar in $\bar{r}^i$ indicates that this profit is averaged across all 500 sample paths. For ease of comparison, the index normalizes $\bar{r}^i(p^1_m, p^2_m)$ by two benchmarks: $r^i(\v p_N)$, the profit of firm $i$ in the one-shot game when both firms play the Bertrand--Nash equilibrium price $\v p_N$; and $r^i(\v p_M)$, the firm's profit under the monopoly price $\v p_M$. Thus, $\Delta^i_m=0$ corresponds to the fully competitive outcome, whereas $\Delta^i_m=1$ corresponds to the fully collusive outcome. Note that \eqref{eq:Delta_path} is recorded period by period along the learning path.
\begin{figure}[htbp]
  \centering
  \includegraphics[width=0.5\textwidth]{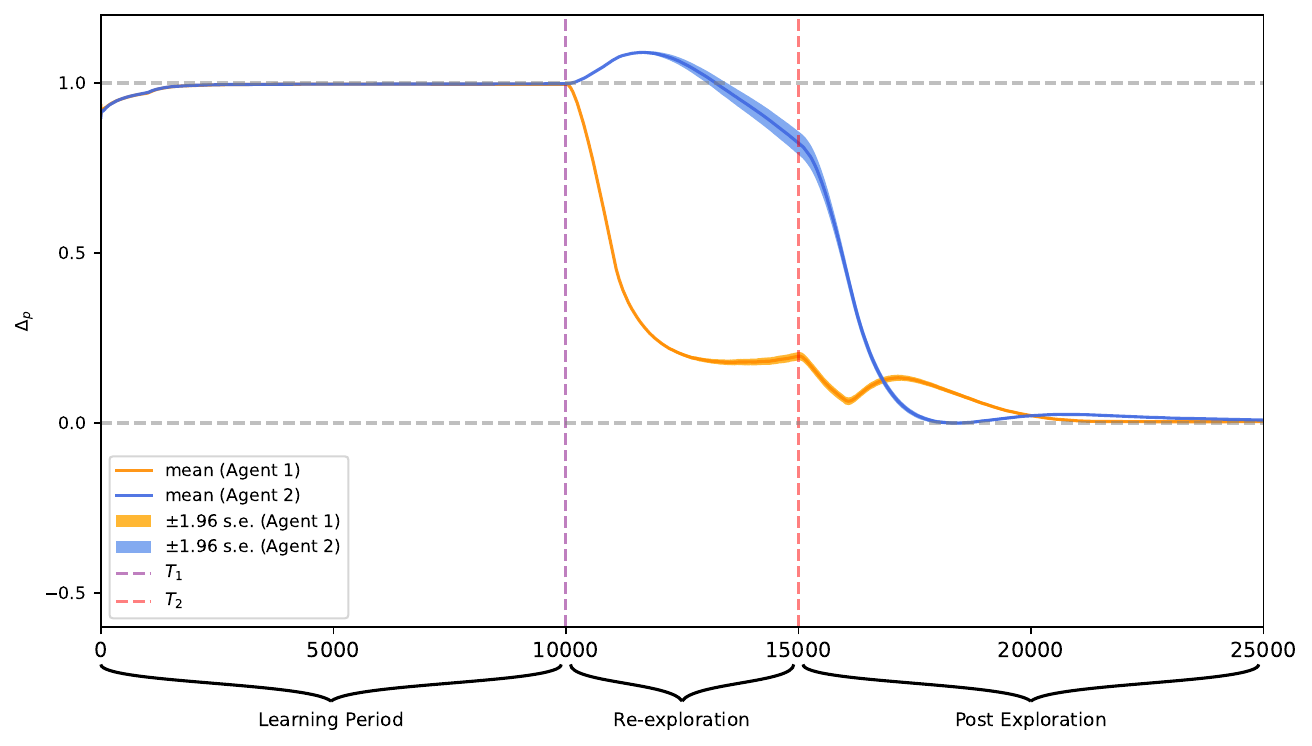}
  \caption{
    Evolution of the per-period extra-profit index $\{\Delta_m, m \ge 1\}$ arising from the interplay between two naive firms. The horizontal axis denotes the learning period. We simulate 500 sample paths, starting from an initial policy in which both firms play $C$ with probability $0.95$ and $D$ with probability $0.05$. The curve reports the 1,000-step rolling average of $\{\Delta_m, m \ge 1\}$, with the shaded regions indicating the 95\% confidence bands. Set $\beta=0.95$. Other simulation setups are identical to those in Figure \ref{fig:pd_convex}.}
  \label{fig:pd_nn_12}
\end{figure}

Figure \ref{fig:pd_nn_12} displays the evolution of \(\Delta_m\) for both naive players, orange for firm 1 and blue firm 2. It contains three phases. In the first phase, from period $0$ to $T_1=10{,}000$, the two players begin their interaction from an initial policy that assigns probability $0.95$ to C and probability $0.05$ to D. Owing to this collusion-biased initialization, both players stabilize by $T_1$ around policies that play C with higher probability than D. As a result, we observe $\Delta_{T_1}^1>0$ and $\Delta_{T_1}^2>0$; that is, both firms earn supra-competitive profits at $T_1$ because they choose C with high probability.

However, this seemingly collusive behavior is fragile to exploration. To show this, we add a second phase after $T_1$ in which firm 2 (blue) is forced to adopt a larger exploration parameter $\eta$ in the Gumbel-softmax rule~\eqref{softmax}. Namely, we change it from $\eta_1=0.01$ to $\eta_2=3$. Under the new value $\eta_2$, firm~2 increases the probability of choosing D. Because firm~1 still plays C with high probability at the beginning of this phase, the prisoner's-dilemma payoff structure implies that, relative to playing C, playing D yields a higher one-period profit for firm~2. That explains why we see from Figure \ref{fig:pd_nn_12} that there is a temporary increase in the extra-profit index for firm 2 shortly after $T_1$ and a decrease for firm 1. But, as both firms are more and more likely to play D in the interaction within the re-exploration period, firm 2's extra-profit index declines.

The more intensive exploration also leads to some changes in the firms' Q-values. In particular, we find that the Q-value of firm~2 associated with D keeps increasing in the re-exploration phase and soon exceeds the Q-value associated with C. It is worth noting that \citet{Abada2024} reports a similar finding. They consider two memory-less algorithms playing a repeated prisoner's dilemma. When they fix the probabilities of playing C and D to maintain exploration intensity on both actions for sufficiently long time, their theoretical results show that the agent will learn eventually that playing D dominates.

At $T_2=15,000$, the second phase ends, and we start the third post-exploration phase by turning $\eta$ down from $\eta_2=3$ back to $\eta_3=0.01$. Since the Q-value at $T_2$ now favors action D, the two firms quickly converge to the Bertrand-Nash competitive equilibrium, as indicated by the near-zero extra-profit indices. In other words, the collusion established by $T_1$ unravels as a result of sufficient exploration in the stage $[T_1, T_2]$.

\begin{figure}[htbp]
  \centering
  \includegraphics[width=0.5\linewidth]{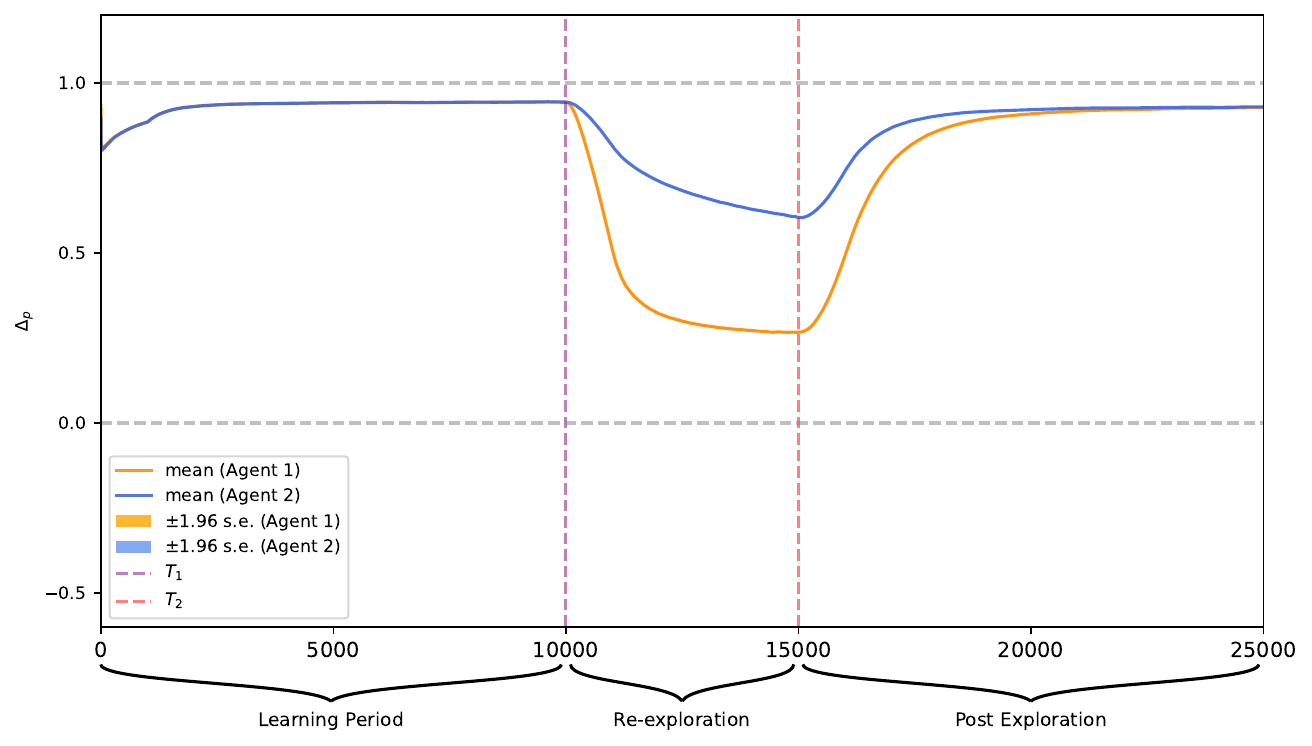}
  \caption{
  Evolution of the per-period extra-profit index $\{\Delta_m, m \ge 1\}$ arising from the interplay between two sophisticated firms. We simulate 500 sample paths, starting from an initial policy $0.95 \v X_{\text{WSLS}} + 0.05 \v X_{\text{AD}}$.  Other simulation setups are identical to those in Figure \ref{fig:pd_nn_12}.}
  \label{fig:pd_ss_12}
\end{figure}

As a sharp comparison, collusion between two sophisticated firms is more robust to exploration perturbations. Figure \ref{fig:pd_ss_12} repeats the above experiment, with the same exploration shock, after two sophisticated firms have converged to a collusive equilibrium. In the simulation, by $T_1=10,000$, both firms reach WSLS. As in the case of two naive players, when subjected to a larger degree of exploration, firm 2 learns that playing D yields higher single-period profits at the beginning of the re-exploration phase. Accordingly, we again observe that its Q-value for D increases. Unlike a naive player, however, a sophisticated player can internalize its influence on its opponent by conditioning its action on the opponent's choice in the previous round. We find that the increase in firm~2's Q-value for D in state (C,C) soon slows down and never exceeds the Q-value of action C in the same state. This clearly reflects the role of the punishment component embedded in the WSLS equilibrium strategy: playing D in state (C,C) triggers retaliation by the opponent and is therefore detrimental to firm~2's long-run profits. Firm 2 gradually learns this in the second phase. When the re-exploration ends at $T_2$, the two firms return to the collusive equilibrium under the threat of retaliation.

\begin{figure}[!ht]
    \centering
    \includegraphics[width=0.5\linewidth]{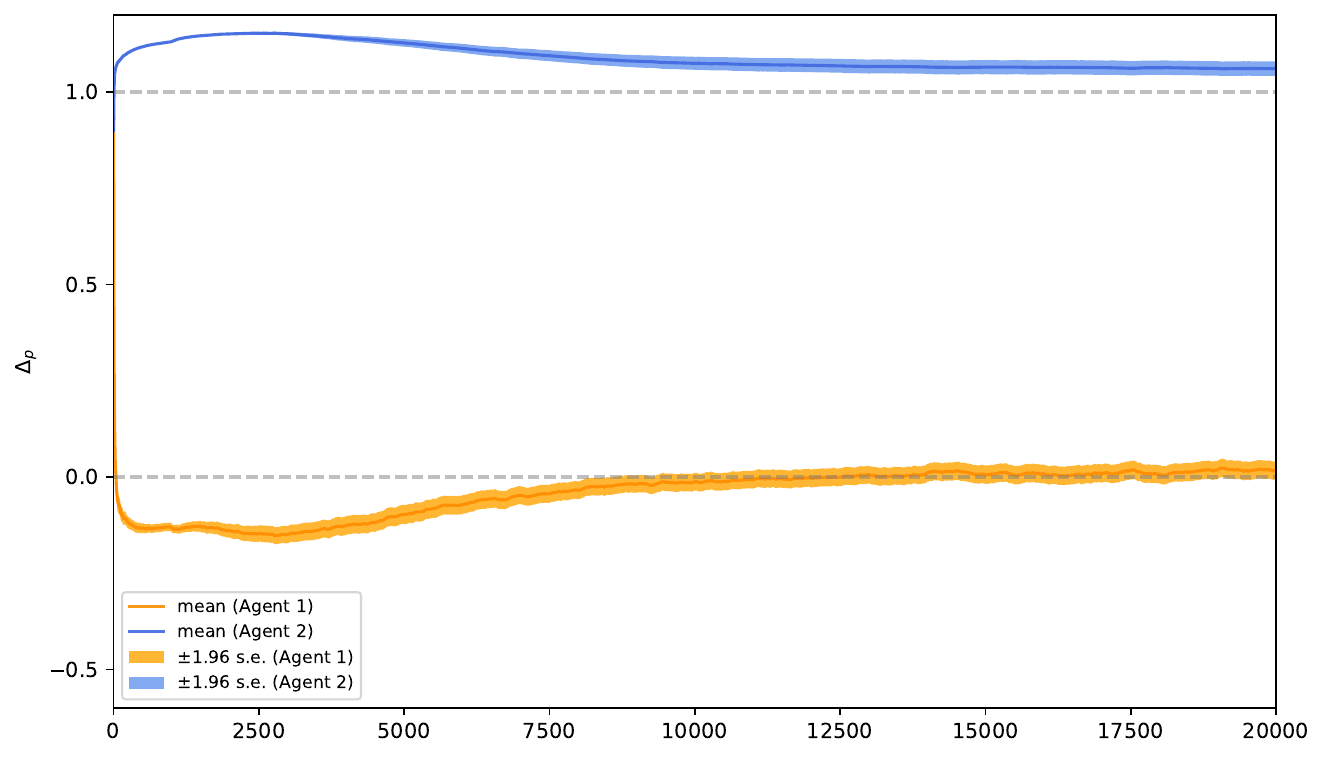}
    \caption{
    Evolution of the per-period extra-profit index $\{\Delta_m, m \ge 1\}$ arising from the interplay between naive firm (Agent 1, orange) and sophisticated firm (Agent 2, blue). We simulate 500 sample paths, starting from an initial policy where Agent 1 plays $C$ and $D$ with probabilities of 0.95 and 0.05, respectively, while Agent 2 plays $0.95 \mathbf{X}_{\text{WSLS}} + 0.05 \mathbf{X}_{\text{AD}}$. Set $\eta = 0.01$. All other simulation setups are identical to those in Figure \ref{fig:pd_nn_12}.}
    \label{fig:pd_ns}
\end{figure}

Furthermore, as illustrated in Figure \ref{fig:pd_ns}, the interaction between a naive agent (orange) and a sophisticated agent (blue) does not lead to genuine cooperation, even though each agent chooses C with probability 0.95 in the initial phase\footnote{Both extra-profit indices are initially positive, but the naive agent’s rolling average soon falls below zero as it frequently plays C against the sophisticated agent’s D.}. After their strategies stabilize beyond $T=15,000$, the extra-profit index of the sophisticated player remains slightly above 1, whereas that of the naive player remains slightly above 0. We find that the sophisticated player converges to a randomized policy. The effect of this policy is twofold. First, it offers the naive player a payoff higher than the zero profit obtained when both players are trapped in the competitive equilibrium. In this way, the sophisticated agent induces the naive one to choose C with high probability. Second, by exploiting the resulting predictability of the opponent's cooperative choice, the randomized policy occasionally switches to D. Recall $\Delta=1$ when both players simultaneously choose C. Playing D from time to time against the naive agent's cooperative action leads to $\Delta >1$ for the sophisticated one.

This set of experiments identifies \emph{opponent characterization} (that is, the ability of forming beliefs about rivals' policies) as a potential driver of algorithmic collusion. This channel has received little attention in the existing literature. \citet{al2023} study a setting in which rivals' actions do not enter any belief system.  They find that seemingly collusive outcomes arising from agent interaction are largely an artifact of imperfect exploration. \citet{Abada2024} sharpen this point theoretically. Taking a basic framework of prisoner’s dilemma played by Q-learning algorithms, they further show that cooperation can arise ``by mistake'' when exploration decays too quickly for agents to learn that defection is dominant. These findings are consistent with the mechanism behind the unraveling of collusion we document in the re-exploration phase of our naive-vs-naive experiment in Figure~\ref{fig:pd_nn_12}.

\citet{Calvano2020}, in contrast, allow agents' actions to depend on rivals' past choices, but only implicitly. Rather than equipping agents with belief systems to characterize their opponents, they include rivals' past prices in the state and make decisions state-contingent. They document that independent Q-learning algorithms autonomously converge to supra-competitive prices sustained by reward--punishment strategies. They also conjecture that more sophisticated learning algorithms will make collusion even more likely, without specifying what sophistication means. \citet{Abada2024} find the opposite: more sophisticated algorithms (e.g., REINFORCE and Exp3) make seeming collusion disappear. In their setting, however, sophistication refers to the algorithm's ability to learn under exploration, and the agents still do not model their rivals. Our sophisticated-vs-sophisticated experiment in Figure~\ref{fig:pd_ss_12} suggests that a different dimension of sophistication---opponent characterization---can make collusive outcomes more resilient to exploration than in the naive-vs-naive case.

\subsubsection{The Impact of Noise}
\label{sec:noise}
\begin{figure}[!ht]
    \centering
    \includegraphics[width=0.7\linewidth]{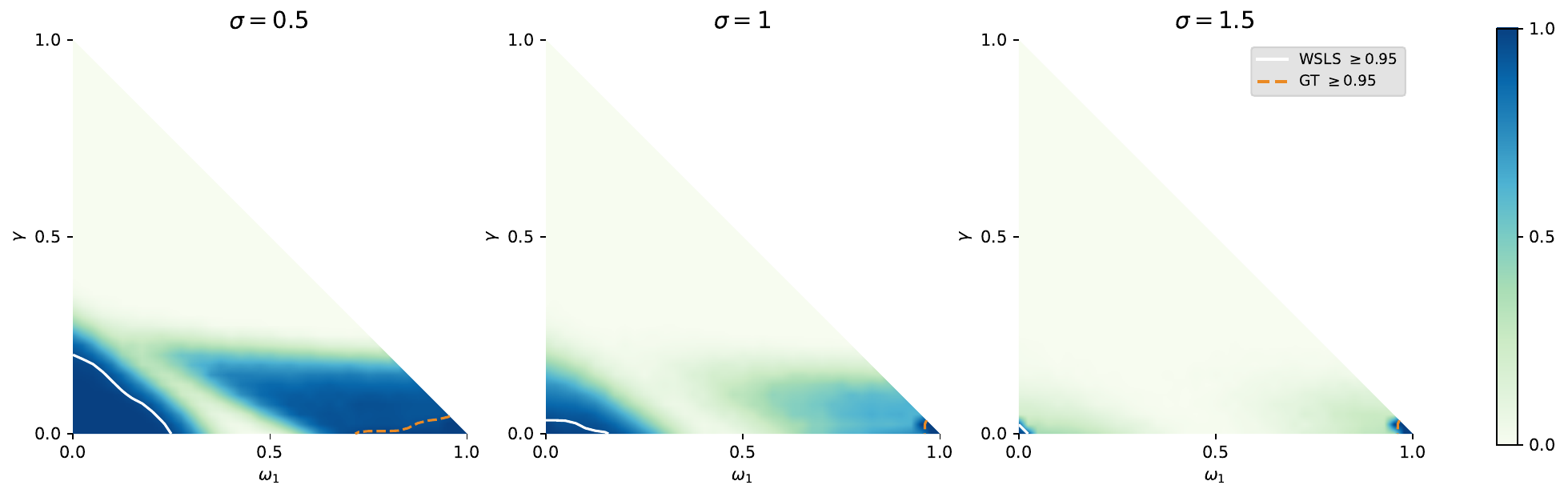}
    \caption{Convergence to collusion under different levels of demand noise. Each grid cell corresponds to an initial policy defined as in \eqref{eq:grid}. The color darkness reports the fraction of 500 simulated paths that converge to either GT or WSLS. The white solid contours near the lower-left region and the orange dashed contours near the lower-right region indicate initializations for which at least 95\% of simulations converge to WSLS and GT, respectively. The other learning parameters are identical to Figure \ref{fig:pd_convex}.}
    \label{fig:pd_sigma}
\end{figure}

We next examine how demand noise affects collusive learning by varying $\sigma$ in \eqref{eq:demand}. Figure~\ref{fig:pd_sigma} is constructed analogously to Figure~\ref{fig:pd_convex}, using the same learning parameters. As \(\sigma\) increases from the leftmost to the rightmost panel, the set of initial policies that converge to collusive outcomes shrinks substantially. Thus, collusion becomes more difficult to form and sustain in more volatile market environments.

This result complements the findings of \citet{green1984} and \citet{porter1983}. In the Green-Porter model, firms are assumed to follow an implicit trigger-price rule. Under it, stochastic demand shocks triggers price wars that discipline defections. In our setting, however, firms are not endowed with such trigger strategies. They must discover reward--punishment patterns through adaptive learning. Demand noise therefore has a different effect: it degrades the informativeness of realized payoffs and makes it more difficult for agents to coordinate on stable collusive behavior.

\subsubsection{More Players (\texorpdfstring{$n \geq 2$}{n ≥ 2})} \label{sen:PD_moreplayers}
Increasing the number of firms tends to intensify competitive pressure and thereby reduces the likelihood of sustaining collusive outcomes. Table~\ref{tab:PD_moreagents} supports this prediction, where we vary the number of firms from 2 to 5. As discussed in Section~\ref{sec:initial}, equilibrium selection can be sensitive to firms' initial policies. To assess whether the pattern documented here is robust to initialization, we also consider several different initial policy configurations. Specifically, each firm is initialized with a mixed policy $\theta \v X_{\text{GT}} + (1 - \theta) \v X_{\text{AD}}$.\footnote{We can similarly define GT for $n \geq 2$: choose C with probability 1 if every agent's state is C, choose D with probability 1 otherwise.} In the table, we vary $\theta$ from 0.6, corresponding to a relatively low initial propensity to cooperate, to 0.9, a relatively high initial propensity to cooperate.

For each cell, we simulate 500 sample paths. Since convergence is substantially slower in setups with more than two firms, we extend each sample path to $T=500,000$ episodes to ensure convergence. After learning terminates at episode $T$, we fix the learned policies and run a separate evaluation simulation for $H=500$ periods with uniformly distributed initial state. The firms simply draw prices from their fixed policies, and the state evolves according to the realized prices. We report the averaged discounted extra-profit index $\tilde \Delta_\beta = \frac1n \sum_{k=1}^n \tilde{\Delta}^k_\beta$, where $\tilde{\Delta}^k_\beta$ is defined as
\begin{equation}
\label{eq:Delta_disc}
\tilde{\Delta}^k_\beta = \frac{\sum_{t = 0}^{H - 1}\beta^{t}\bar r^k_t - \sum_{t = 0}^{H - 1}\beta^{t}r^k(\v p_N)}{\sum_{t = 0}^{H - 1}\beta^{t}r^k(\v p_M) - \sum_{t = 0}^{H - 1}\beta^{t}r^k(\v p_N)},\qquad \textrm{for firm } k
\end{equation}
Here $\bar r^k_t$ is the profit of firm $i$ in period $t$ of the evaluation simulation, averaged across the 500 sample paths. Different from \eqref{eq:Delta_path}, this new metric $\tilde{\Delta}^k_\beta$ assesses how collusive the learned policy is. Table~\ref{tab:PD_moreagents} shows that, across all initializations, the extra profits $\tilde{\Delta}_\beta$ decline as the number of firms increases.\footnote{With uniformly distributed initial state in evaluation, GT has $\tilde{\Delta}_\beta = 25\%$ in 2-player 2-action game.} Moreover, for a fixed number of firms, \(\tilde{\Delta}_\beta\) tends to increase with \(\theta\). The latter pattern is consistent with the results in Section~\ref{sec:initial}: when initial policies assign greater probability to cooperative actions, the learning dynamics are more likely to converge to collusive outcomes.
\begin{table}[htbp]
\centering
\begin{tabular}{@{}lcccccccc@{}}
\toprule
 & \multicolumn{4}{c}{Initial Policies} & \multicolumn{4}{c}{Benchmarks} \\ \cmidrule(lr){2-5} \cmidrule(lr){6-9}
 & $\theta=0.6$ & $\theta=0.7$ & $\theta=0.8$ & $\theta=0.9$ & $r(\v p_N)$ & $r(\v p_M)$ & $p_N$ & $p_M$ \\ \midrule
2 players & 0.16\% & 0.45\% & 20.37\% & 24.86\% & 4.46 & 6.75 & 1.47 & 1.93 \\
3 players & 0.09\% & 0.18\%  & 1.94\% & 6.44\% & 2.40 & 5.00 & 1.37 & 2.00 \\
4 players & 0.05\% & 0.09\% & 0.24\% & 0.77\% & 1.63 & 4.02 & 1.33 & 2.05 \\
5 players & 0.03\%  & 0.04\% & 0.08\% & 0.16\% & 1.23 & 3.39 & 1.31 & 2.10 \\
\bottomrule
\end{tabular}
\caption{
Discounted extra-profit index $\tilde \Delta_\beta$ for different number of firms and different $\theta$. We take $\eta = 0.01$, $\beta = 0.95$
. The index is computed by evaluating the learned policies over $H=500$ periods. The other learning parameters are identical to Figure \ref{fig:pd_convex}.}
\label{tab:PD_moreagents}
\end{table}

\subsection{Algorithmic Market Making}
\label{subsec:AMMs}

Market making is overwhelmingly automated today. Many algorithmic and high-frequency trading firms continuously quote two-sided bid and ask prices to supply liquidity in major equity, futures, and foreign-exchange markets. While this wide adoption of algorithmic market making has undoubtedly increased the operational efficiency of markets in many ways, it also gives rise to new concerns about collusion; see, e.g.,  \citet{xc2021}, \citet{dgj2025}, and \citet{Colliard2026}. We apply our BATTLE algorithm in this subsection to an algorithmic market making model. The numerical experiments focus on investigating how adverse selection affects the collusive behaviors between algorithmic market makers (AMMs).

Following \citet{Colliard2026}, consider a market in which one risky asset is traded over a sequence of periods $t=1, 2, \cdots$. Two AMMs operate in the market. Each period consists of a single trading round. The asset payoff follows a binary distribution with probability $\mu_H=\mathbb{P}(v=v_{H})=1-\mathbb{P}(v=v_{L})$, where $v_{H}>v_{L}$. The payoff is independently realized prior to trading in each period and is publicly disclosed to market participants at the end of the round. In each period, a new investor arrives to purchase one share of the asset. Upon arrival, the investor observes her private valuation $v^B_t=v_{t}+L_{t}$, where $L_t \sim N(0, \sigma^2)$ is independent of $v_t$. The term $L_t$ captures idiosyncratic liquidity shocks affecting the investor’s demand. On the other hand, the two AMMs simultaneously quote ask prices $\v a_t=(a_{1t}, a_{2t})$, where $a_{it}$, $i=1, 2$, denotes the price at which AMM $i$ is willing to sell the asset. The investor purchases from the AMM offering the lowest ask price, provided that this price does not exceed her private valuation. If both AMMs quote the same lowest price and this price is less than the investor’s valuation, the investor's demand is split evenly between them. Otherwise, no trade occurs in the period.

Formally, the trading volume of AMM $i$ at period $t$ can be represented by
\begin{equation*}
I^i_t(a_{it}, a^{\min}_t, v_t^B) = \frac{1}{|D(a_{1t}, a_{2t})|}\cdot\mathbb{I}_{\{a_{it} = a^{\min}_t \leq v_t^B\}},
\end{equation*}
where $a^{\min}_t=\min\{a_{1t}, a_{2t}\}$ and $D(a_{1t}, a_{2t})=\{i \in \{1,2\}: a_{it}=a^{\min}_t\}$. Accordingly, AMM $i$ realizes
\begin{equation}
\label{eq: one-shot-obj}
r^i_t(a_{it}, a_{-it}, v_t^B) = I^i_t(a_{it}, a^{\min}_t, v_t^B) (a_t^{\min} - v_t)
\end{equation}
at the end of each period. Holding the best ask price $a^{\min}$ constant, the investor is more likely to buy the asset if its payoff $v$ is higher. Therefore, the AMMs are exposed to adverse selection risk. We use the difference between the two possible payoff values $\Delta v = v_H - v_L$ in the subsequent analysis to indicate the severity of adverse selection in the market.

We assume that the AMMs do not know the market primitives $(v_L, v_H, \mu_H, \sigma)$ ex ante. Instead, they learn pricing strategies through repeated interactions with investors and their rivals. As a key departure from the setup in \citet{Colliard2026}, we define the system's state as the prices posted by the two AMMs in the previous period; that is, the state for period $t+1$ is given by $\v s_{t+1} = (a_{1t}, a_{2t})$. Each AMM seeks to learn a pricing policy $\pi_i(\cdot \mid s_t)$ over a discrete action space to maximize its expected discounted profit $\mathbb{E}\left[\sum_{t=0}^{\infty} \beta^{t}\, r^i_t \;\middle|\; \pi_i, \pi_{-i}\right]$, where $\beta \in (0,1)$ is the discount factor. Under this setup, each agent's quotes can be conditioned on its rival's past behavior in our experiments. In contrast, the algorithmic players in \citet{Colliard2026} face a stateless decision problem akin to a multi-armed bandit. Like the naive players in the previous subsection, players in their setup maintain Q-value estimates as a function of their own price choices alone and do not react to the rival's past quotes. Table~\ref{tab:model_parameters} in Appendix~\ref{sec:amm_nomemory_appendix} summarizes the experimental parameters.

\citet{Colliard2026} derive the Bertrand--Nash competitive equilibrium prices from the condition that both AMMs earn zero expected profit in a fully competitive market. Following their calculation, we compute these prices as a key benchmark for the subsequent experiments. For ease of reference, Table~\ref{tab:nash_equilibrium_sigma_delta} in Appendix~\ref{sec:amm_nomemory_appendix} reports them for various combinations of $\Delta v$ and $\sigma$. We refer to these prices as the Glosten-Milgrom (G-M) prices, since \citet{gm1985} were among the first to obtain the competitive, zero-profit quotes that account for adverse selection. Comparing the learned prices against this benchmark allows us to measure supra-competitive behavior, as any persistent markup of the learned quotes above the Glosten-Milgrom level signals a departure from competition.

We restrict both AMMs to quoting prices on a discrete grid $\mathbb{A} = \{1, 2, \dots, 7\}$. This grid contains the G-M price as well as several supra-competitive prices above it. The minimum tick size of $\mathbb{A}$ is \$1. In the numerical experiments, we also report two additional measures in each learning period. The first is the expected quoted spread (QS), the unconditional markup of the best ask over the asset's expected value,
\begin{equation}
\label{eq:qs_def}
\mathrm{QS}_t
= \mathbb{E}\!\left[a^{\min}_t - v_t\right]
= \mu_H\!\left(a^{\min}_t - v_H\right) + (1-\mu_H)\!\left(a^{\min}_t - v_L\right).
\end{equation}
The second is the expected realized spread (RS), the markup conditional on a trade actually occurring,
\begin{equation}
\label{eq:rs_def}
\mathrm{RS}_t
= \mathbb{E}\!\left[a^{\min}_t - v_t \,\middle|\, a^{\min}_t \le v^B_t\right].
\end{equation}

These two measures are standard in the market-microstructure literature and capture different aspects of an AMM's compensation \citep{foucault2023}. The QS reflects the difference between the best ask AMMs post and the asset's expected value in a given period, regardless of whether a trade ultimately occurs. In our model, if an investor wishes to trade immediately for liquidity reasons (driven by, for example, a high $L_t$), the QS is exactly the cost she pays for that immediacy. The QS is typically positive, because AMMs use it to recoup the losses they incur from adverse selection when trading with better-informed investors. The RS, on the other hand, is the markup an AMM actually earns on the trades that do execute. In the Bertrand--Nash benchmark, the RS is driven to zero, which is the zero-expected-profit condition that pins down the above G-M price. We therefore use the RS to measure the rents that the algorithms learn to extract by deviating from competition. Note that the RS is smaller than the QS. This is because informed investors are more likely to trade precisely when doing so is profitable for them, and hence costly for the AMMs. So conditioning on execution lowers the markup they actually earn. The gap between QS and RS captures the adverse-selection cost.

\subsubsection{Collusion between AMMs}
\label{sec:col_AMM}

\begin{figure}[!htbp]
\centering
\begin{subfigure}[b]{0.4\textwidth}
  \centering
  \includegraphics[width=\linewidth]{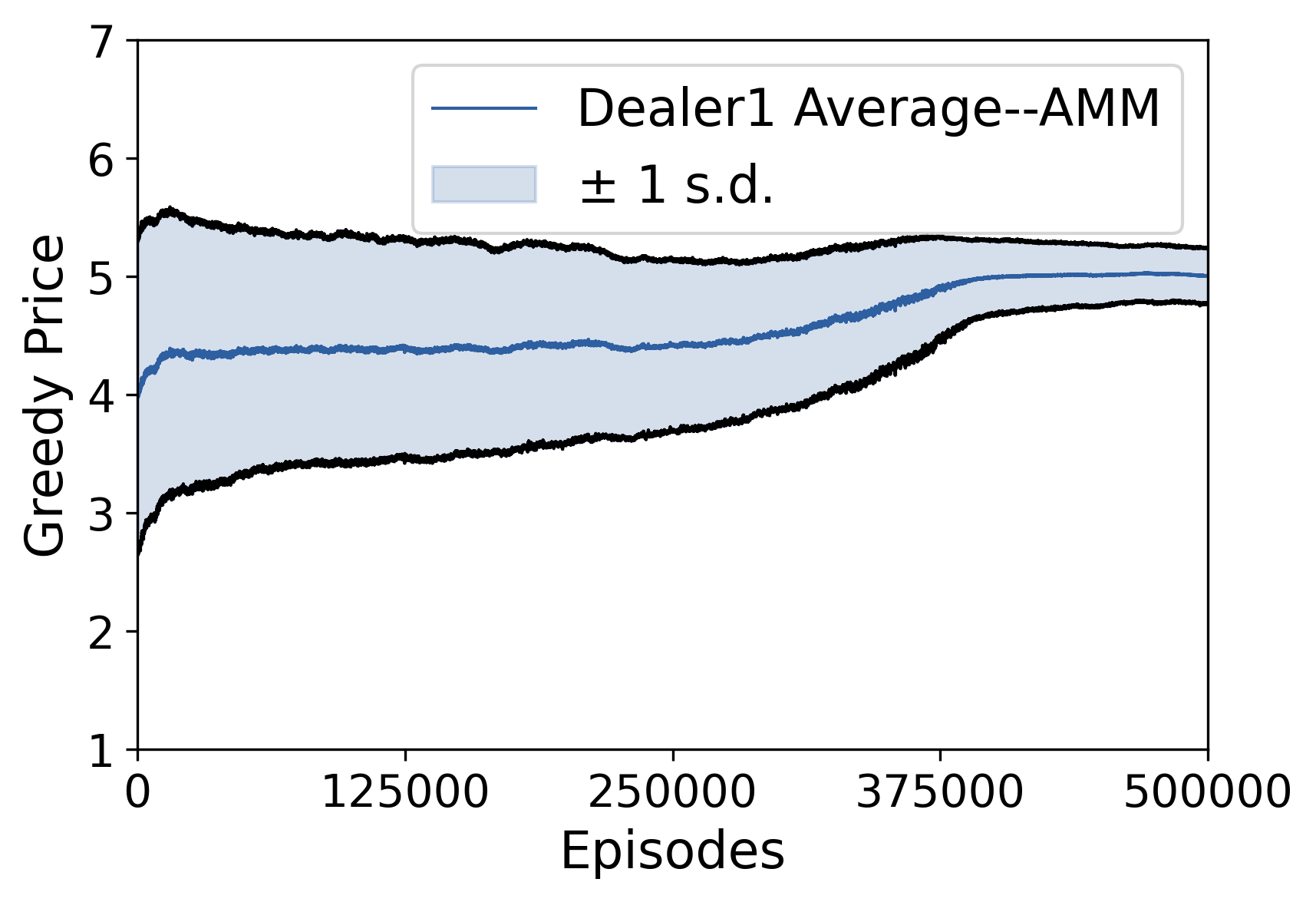}
  \caption{Expected price learning path}
  \label{fig:duopoly-state-baseline-greedy}
\end{subfigure}\hspace{.025\linewidth}
\begin{subfigure}[b]{0.35\textwidth}
  \centering
  \includegraphics[width=\linewidth]{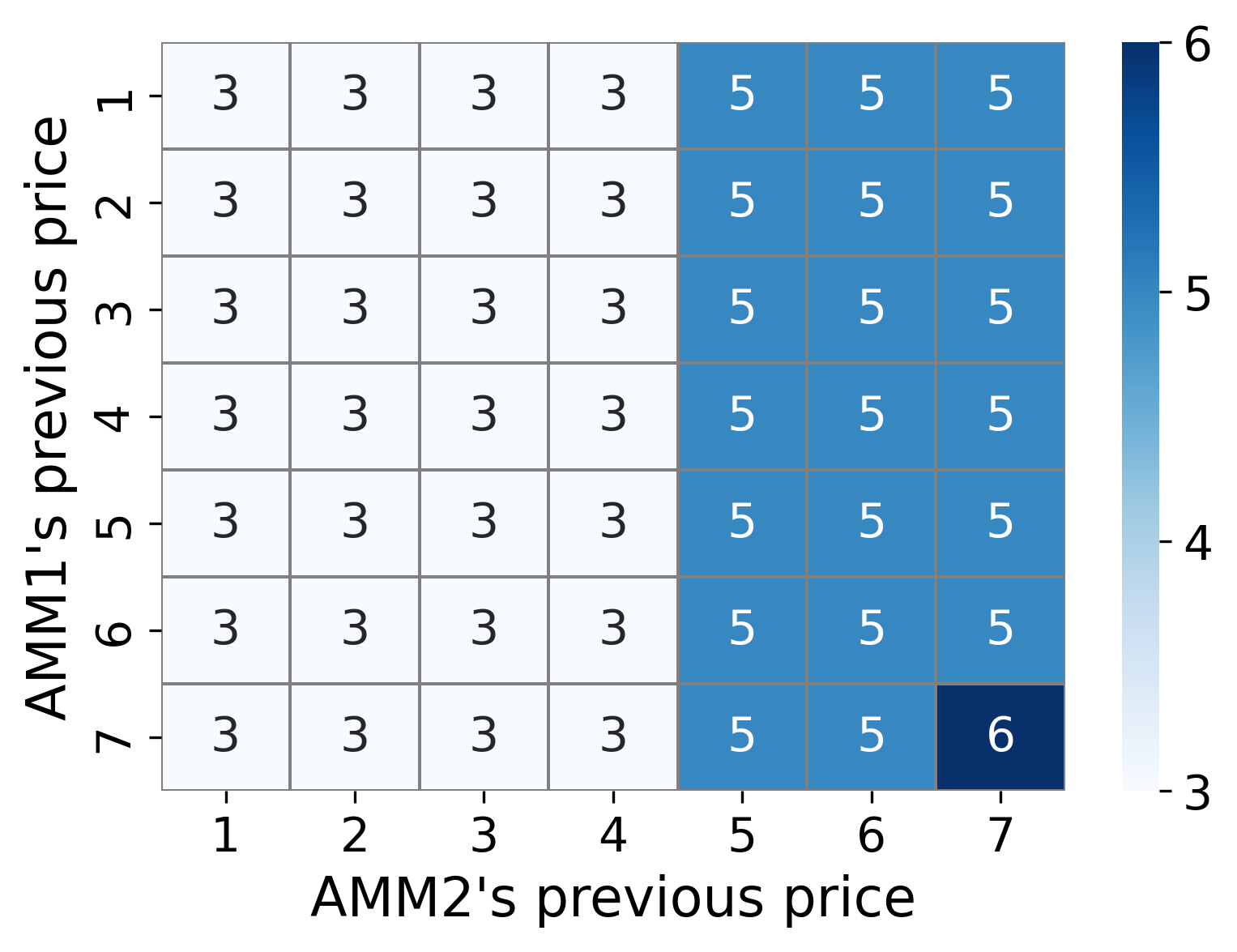}
  \caption{Quote with maximal probability}
  \label{fig:duopoly-state-baseline-policy}
\end{subfigure}
\caption{Baseline state-dependent duopoly with $\sigma=5$, $\Delta v=4$, and $\beta=0.95$. Panel (a) reports the average expected greedy price of AMM 1 with the corresponding mean $\pm$ one-standard-deviation band. Panel (b) reports, for each state $(a_{1,t-1},a_{2,t-1})$, the offer price with the highest probability under AMM 1's final average policy. The learning rates used in the simulation are given by $\alpha_m=(100+m)^{-0.55}$ and $1/N_m=(100+m)^{-0.6}$, respectively. We conduct 100 experimental runs with a uniform initial belief over actions, random policy initialization, and Q-values uniformly drawn from $[0,10]$.}
\label{fig:duopoly-state-baseline-example}
\end{figure}

We use the case $(\sigma,\Delta v)=(5,4)$ to illustrate the main features of our state-dependent learning, in comparison with the bandit-learning framework of \citet{Colliard2026}. Starting from a belief that assigns equal weight to each price grid point, and a policy that is randomly initialized from a uniform distribution, we simulate 100 sample paths and let the AMMs use BATTLE to learn until their pricing strategies converge. Since each maker learns a mixed policy, in every period we summarize its strategy by computing the expected price under the learned policy along each sample path. Panel~(a) of Figure~\ref{fig:duopoly-state-baseline-example} displays the evolution of this average expected price across the 100 sample paths, together with the corresponding one-standard-deviation band. The expected price of AMM~1 clearly converges to a supra-competitive level, given that the G-M price equals 3 or 4 in this case. Note that the non-uniqueness of this benchmark arises from the discretization of the quote space $\mathbb{A}$. Consistent with this, the average QS and RS under the converged policy are $2.58$ and $1.72$, respectively. Both values,  especially the strictly positive RS, indicate that the AMMs ultimately learn a pricing rule that deviates significantly from the G-M benchmark.

In the experiments of \citet{Colliard2026}, the AMMs also stabilize at a price above the competitive benchmark. They find, however, that the two players become trapped at the supra-competitive price not because they collude with each other, but because, as bandit learners, limited exploration and noisy feedback prevent them from ever learning that undercutting a rival is profitable. The supra-competitive outcome in their setup is thus an artifact of incomplete learning rather than genuine collusion.

Our experiments point to a different dynamic. The inclusion of states and a belief-updating mechanism enables the AMMs to condition their decisions on their rivals' past actions. So they can learn to punish defections and thereby sustain collusion. Panel~(b) of Figure~\ref{fig:duopoly-state-baseline-example} provides some evidence of this. Recall that, under each possible state $(a_1,a_2)\in\mathbb{A}\times\mathbb{A}$, an AMM's mixed policy defines a probability distribution over $\mathbb{A}$. The panel reports the mode of market maker~1's converged policy in every state. For example, the entry \$3 in the bottom-left cell indicates that AMM~1 quotes \$3 with the highest probability once it observes that its own and its rival's quotes in the previous period were \$7 and \$1, respectively. Panel~(b) thus reveals a clear state-contingent reaction: AMM~1 switches from the collusive quote of \$5 to the competitive quote of \$3 (the G-M price) whenever it detects that AMM~2 has deviated below the collusive level.

To establish that the above collusive behavior is genuinely sustained by the deterrent effect of the punishment component in the learned policy, we perform the following impulse-response analysis. For notational convenience, let $\pi=(\pi_1,\pi_2)$ denote the policy profile learned by the two AMMs after convergence. Starting from the collusive state $\v s=(5,5)$, suppose AMM~1 unilaterally undercuts its rival by one tick, from \$5 to \$4, and holds \$4 for $d$ consecutive periods before reverting to $\pi_1$. Formally, from period $0$ AMM~1 adopts
\begin{equation*}
\pi_1^{\mathrm{dev},d}(a\mid \v s_{\tau})
=
\begin{cases}
\mathbb{I}_{\{a=4\}}, & \tau=0,1,\ldots,d-1,\\[3pt]
\pi_1(a\mid \v s_{\tau}), & \tau=d,d+1,\ldots,
\end{cases}
\end{equation*}
while AMM~2 continues to play $\pi_2$.

We compute two quantities. The first is the one-shot expected gain to the undercutter in period~$0$. Because quotes within a period are posted simultaneously, AMM~2 has not yet observed the deviation and still plays its collusive quote $\pi_2(\cdot\mid(5,5))$, so
\begin{eqnarray*}
G_1\big((5,5);4\big)
&:=&\mathbb{E}\!\left[r^1\big(4,a_2,v_0^B\big)\,\middle|\,a_2\sim\pi_2(\cdot\mid(5,5))\right]\\
&&\quad-\mathbb{E}\!\left[r^1\big(a_1,a_2,v_0^B\big)\,\middle|\,(a_1,a_2)\sim\pi(\cdot\mid(5,5))\right]
=0.13.
\end{eqnarray*}
The first term is AMM~1's expected one-period payoff when it switches to \$4 while AMM~2 still uses the collusive policy $\pi_2$. The second is its expected payoff under no deviation. The gain $G_1=\$0.13>0$ shows that undercutting is strictly profitable in the period it occurs.

However, AMM~1's undercutting triggers AMM~2 to retaliate by quoting a significantly lower price in the following period. Empirically, the two AMMs converge to essentially the same policy. AMM 2 learns a symmetric policy as shown in Panel~(b) of Figure~\ref{fig:duopoly-state-baseline-example}. Under the state $(4,5)$, it  quotes \$3 with high probability in period~1. To capture the long-run effect, we compute the second quantity,
\begin{equation*}
\Gamma_1\big((5,5);4,d\big)
:=\;\mathbb{E}_{(\pi_1^{\mathrm{dev},d},\,\pi_2)}\!\left[
\sum_{\tau=0}^{H-1}\beta^{\tau} r_{\tau}^1
\,\Big|\, s_0=(5,5)\right]-\mathbb{E}_{(\pi_1,\,\pi_2)}\!\left[
\sum_{\tau=0}^{H-1}\beta^{\tau} r_{\tau}^1
\,\Big|\, s_0=(5,5)\right],
\end{equation*}
for a large horizon $H$. We call $\Gamma_1$ the \emph{continuation-value gap} for AMM~1. It measures AMM~1's total discounted loss from defecting for $d$ periods, relative to never defecting. Because the sum starts at $\tau=0$, it already nets out the one-shot gain $G_1$. We estimate the expectations from $100$ simulated sample paths. Table~\ref{tab:deviation_gain_value} reports $\Gamma_1$ for several deviation horizons $d$.
\begin{table}[!ht]
\centering
\small
\begin{tabular*}{\textwidth}{@{\extracolsep{\fill}}lccccc@{}}
\toprule
\textbf{Deviation horizon $d$}
& $1$ & $5$ & $10$ & $20$ & $50$ \\
\midrule
$\Gamma_1((5,5);4,d)$
& -0.35 & -0.84 & -1.81 & -3.27 & -6.08 \\
\bottomrule
\end{tabular*}
\caption{Continuation-value gap $\Gamma_i((5,5);4,d)$ for the deviation $5 \to 4$ for varying deviation horizon $d$. The one-shot gain $\Delta_i((5,5);4)$ is 0.13.}
\label{tab:deviation_gain_value}
\end{table}
All reported values are negative, and the loss deepens monotonically as the deviation persists. This confirms that AMM~2's punishment constitutes an effective deterrent. Faced with the prospect that the immediate gain from undercutting is outweighed by the long-run loss, AMM~1 does not deviate in the first place.

\subsubsection{Adverse Selection: Comparative Statics about \texorpdfstring{$\Delta v$}{Δv} and \texorpdfstring{$\sigma$}{σ}}
\label{sec:sta_AMM}

We vary the two primitives that govern the informational environment in the market---the liquidity-shock scale $\sigma$ and the payoff dispersion $\Delta v$---to examine how the severity of adverse selection shapes the strength of collusion the algorithms learn.

To study the effect of liquidity shock, we conduct 100 experimental simulation runs, each with 500,000 periods, for $\sigma\in\{0.5,1,3,5,7\}$ with $\Delta v=4$ fixed. We visualize the learning process by showing average greedy prices with one standard deviation for each specification in Figure~\ref{fig:duopoly-state-greedy-price-sigma-analysis}. All of them ultimately converge to a stable pricing strategy.

\begin{table}[!ht]
\centering
\small
\setlength{\tabcolsep}{2pt}
\begin{tabular*}{\textwidth}{@{\extracolsep{\fill}}lccccc@{}}
\toprule
\textbf{Metric}  & $\sigma=0.5$ & 1.0 & 3.0 & 5.0 & 7.0 \\
\midrule
QS & 2.00
   & 2.00
   & 2.46
   & 2.58
   & 2.85 \\
   & $(0.00)$ & $(0.00)$ & $(0.50)$ & $(0.49)$ & $(0.57)$ \\
\addlinespace[2pt]
RS & 0.00
   & 0.00
   & 1.00
   & 1.72
   & 2.26 \\
   & $(0.00)$ & $(0.00)$ & $(0.42)$ & $(0.45)$ & $(0.54)$ \\
\addlinespace[2pt]
QS$-$RS & 2.00
   & 2.00
   & 1.46
   & 0.86
   & 0.59 \\
   & $(0.00)$ & $(0.00)$ & $(0.08)$ & $(0.05)$ & $(0.03)$ \\
\addlinespace[2pt]
\hline
\hline
\addlinespace[2pt]
G-M price (Continuous) & 4.00
   & 4.00
   & 3.24
   & 2.68
   & 2.47 \\
G-M price (Discrete)
   & $4.00/5.00$
   & $4.00/5.00$
   & $4.00$
   & $3.00/4.00$
   & $3.00/4.00$ \\
Expected fundamental value ($\mathbb{E}\left[v\right]$)
   & 2.00
   & 2.00
   & 2.00
   & 2.00
   & 2.00 \\
\bottomrule
\end{tabular*}
\caption{QS, RS, and their differences: varying $\sigma$ and fixing $\Delta v=4$. MARL entries are reported as mean with one standard deviation (in parentheses) across runs. The benchmark reports the corresponding continuous and discrete Glosten-Milgrom (G-M) prices.}
\label{tab:qs_rs_sigma_with_memory}
\end{table}

Table~\ref{tab:qs_rs_sigma_with_memory} reports the corresponding QS and RS for the learned prices. It consists of two panels. The lower panel reports the benchmark quantities. Across all specifications, the expected fundamental value of the asset is $\mathbb{E}\left[v\right]=\$2.00$. Recall that the G-M price characterizes the fully competitive outcome, in which the realized profits of both AMMs are driven to zero; equivalently, it is a root of \eqref{eq:rs_def}. When the AMMs quote on a continuous grid, this root can be computed exactly, and we report it as the G-M price (Continuous). In our setup, however, the AMMs can only quote on the discrete grid $\mathbb{A}$, so we report the price(s) in $\mathbb{A}$ that minimize the absolute value of the expectation on the left-hand side of \eqref{eq:rs_def} as the G-M price (Discrete). As $\sigma$ increases, a larger share of order flow originates from liquidity shocks rather than informed demand, so the AMMs are less exposed to adverse selection. Consequently, in a fully competitive equilibrium, they should require a smaller markup to cover their adverse-selection costs. This explains why the table shows lower G-M prices at higher $\sigma$.

The upper panel in Table \ref{tab:qs_rs_sigma_with_memory} reports spreads QS and RS that characterize the AMMs' pricing once their learning has converged. Two patterns stand out. First, the spread difference QS$-$RS, which serves as our proxy for the adverse-selection cost embedded in the AMMs' quotes, declines monotonically from 2.00 to 0.59 as $\sigma$ rises from 0.5 to 7.0. This is consistent with the pattern that we observe in the G-M benchmark. In other words, through learning, the AMMs can effectively respond to the changes in the level of adverse selection risk. Second, and more importantly for our purposes, the intensity of collusion increases with $\sigma$. At $\sigma \in \{0.5,1.0\}$, the AMMs learn to quote exactly the G-M price of \$4.00 and realize RS=0. They behave fully competitively. Furthermore, the zero standard deviation under these two values of $\sigma$ indicates that every run converges to this outcome. As $\sigma$ grows to be above 3.0, the resulting RS becomes significantly different from 0 and  climbs to 2.26 at $\sigma=7$. This indicates that the AMMs earn positive collusive rents, even after accounting for the losses inflicted by informed traders. In short, weaker adverse selection makes collusion easier to establish.

In the second set of experiments, we fix $\sigma=5$ and instead vary the severity of asymmetric information $\Delta v$. As before, we simulate 100 learning sample paths, each run for 500,000 periods until convergence, for $\Delta v\in\{0, 2, 4, 6, 8\}$ with $\sigma=5$ fixed. Additionally, we visualize the learning process by showing average greedy prices with one standard deviation for each specification in Figure~\ref{fig:duopoly-state-greedy-price-delta-analysis}. Table~\ref{tab:qs_rs_delta_with_memory} reports the converged QS and RS together with the G-M benchmarks.

\begingroup
\begin{table}[!ht]
\centering
\small
\setlength{\tabcolsep}{2pt}
\begin{tabular*}{\textwidth}{@{\extracolsep{\fill}}lccccc@{}}
\toprule
\textbf{Metric}  & $\Delta v=0$ & 2 & 4 & 6 & 8 \\
\midrule
QS & 2.35
   & 2.46
   & 2.58
   & 3.00
   & 4.00 \\
   & $(0.48)$ & $(0.50)$ & $(0.49)$ & $(0.00)$ & $(0.00)$ \\
\addlinespace[2pt]
RS & 2.35
   & 2.33
   & 1.72
   & 1.12
   & 0.79 \\
   & $(0.48)$ & $(0.48)$ & $(0.45)$ & $(0.00)$ & $(0.00)$ \\
\addlinespace[2pt]
QS$-$RS & 0.00
   & 0.13
   & 0.86
   & 1.88
   & 3.21 \\
   & $(0.00)$ & $(0.01)$ & $(0.05)$ & $(0.00)$ & $(0.00)$ \\
\addlinespace[2pt]
\hline
\hline
\addlinespace[2pt]
G-M price (Continuous) & 2.00
   & 2.16
   & 2.68
   & 3.65
   & 5.02 \\
G-M price (Discrete)
   & $2.00/3.00$
   & $3.00$
   & $3.00/4.00$
   & $4.00/5.00$
   & $6.00$ \\
Expected fundamental value ($\mathbb{E}\left[v\right]$)
   & 2.00
   & 2.00
   & 2.00
   & 2.00
   & 2.00 \\
\bottomrule
\end{tabular*}
\caption{QS, RS, and their difference: varying $\Delta v$ with $\sigma=5$ fixed. MARL entries are reported as the mean across runs, with one standard deviation in parentheses. The benchmark rows report the corresponding continuous and discrete Glosten--Milgrom (G-M) prices.}
\label{tab:qs_rs_delta_with_memory}
\end{table}
\endgroup

Holding everything else fixed, a larger $\Delta v$ widens the dispersion of the asset's fundamental value and thus exposes the AMMs to informed traders whose private information is more valuable. As shown in the first row of Table \ref{tab:qs_rs_delta_with_memory}, the AMMs respond to this change in the informational environment by raising the quoted spread QS monotonically in the learned equilibrium, from \$2.35 at $\Delta v=0$ to \$4.00 at $\Delta v=8$. This increase is driven primarily by heightened adverse-selection risk rather than by collusive behavior. When facing better-informed investors, the AMMs must charge a larger markup to offset the losses they may incur. We can see this from QS-RS, the metric of adverse selection risk. For the same reason, the competitive G-M benchmark in Table~\ref{tab:qs_rs_delta_with_memory} exhibits a similar upward trend.

The realized spread RS, however, declines as $\Delta v$ grows. At $\Delta v=0$, $\text{RS}=\text{QS}=\$2.35$. There is no adverse selection in this case, and thus the entire spread is collusive rent, with the quote sitting far above the G-M benchmark of \$2--\$3. At $\Delta v=8$, the learned price equals $\text{QS}+\mathbb{E}\left[v\right]=\$6.00$, exactly the discrete G-M price of \$6.00\footnote{The RS at the learned price is not zero but a small positive number, 0.79. This residual is caused by the discrete grid.}. Moreover, the collapse of the cross-run standard deviation to zero at $\Delta v\in\{6,8\}$ confirms that every run settles on a near-competitive outcome when $\Delta v$ is high. In other words, collusion unravels as adverse selection intensifies, with the algorithms retreating to competitive pricing.

Taken together, Tables \ref{tab:qs_rs_sigma_with_memory} and \ref{tab:qs_rs_delta_with_memory} deliver a consistent message: adverse selection can be a disciplining force for algorithmic collusion in the market. In the above model, collusive rents must ultimately be extracted from uninformed order flow, while better-informed investors trade only when doing so is profitable for them. For example, when the true asset payoff is $v_L$ and the AMMs ask $a^{\textrm{min}}>v_L$ for selling it, the investor will agree to purchase only if $L$ is sufficiently large that $L>(a^{\textrm{min}}-v_L)$. In this case, the AMMs earn $a^{\textrm{min}}-v_L$. Under a smaller $L$, the investor's private valuation is closer to the true payoff, and she will not purchase the asset.

Given the above observation, as $\Delta v$ rises (or $\sigma$ falls), a larger share of executed trades is information-driven, so the profit that a supra-competitive quote can generate shrinks. Whenever such profit reduces to a low level, even with the reward–punishment scheme as shown in Section \ref{sec:col_AMM} in place to sustain collusion, the learned policies will collapse onto the Glosten–Milgrom benchmark. That is exactly what we see in the cases of  $\Delta v=8$ and $\sigma=0.5$, respectively.  This finding refines the policy concerns raised by the algorithmic-collusion literature. In product-market settings such as \citet{Calvano2020}, and in the bandit-learning environment of \citet{Colliard2026}, supra-competitive prices emerge either from genuine reward–punishment schemes or from incomplete learning. The experiments in this section identify adverse selection as a new factor that impacts collusive behaviors. Tacit collusion among market-making algorithms is likely to arise in markets dominated by uninformed liquidity traders.

\section{Conclusion}
\label{sec:conclusion}

We develop a decentralized, belief-augmented two-timescale learning algorithm (BATTLE) for general-sum stochastic games. We prove its local convergence to approximate Nash equilibria under conditions substantially weaker than those required by Nash Q-learning. BATTLE avoids per-step equilibrium computation and requires each agent to observe only its rivals' actions. Its defining feature is the explicit fictitious-play belief that each agent holds about its opponents, which lets the algorithm model opponents directly instead of inferring their behavior implicitly through the state. These features make BATTLE well suited to studying how AI pricing agents interact when they are neither fully cooperative nor fully competitive. The importance of belief modeling extends beyond reinforcement learning: \cite{bubble2026} show that frontier LLM agents also base their decisions on beliefs about the market and their counterparties, and that errors in these beliefs drive mispricing.

Our numerical experiments with BATTLE deliver a unifying message: algorithmic collusion is a contingent outcome, not an inevitable one. Three factors determine whether it arises and how durable it is. First, initial policies and discount factors shape the basin of attraction of the collusive equilibrium. Second, the belief held by AI pricing agents, which implements opponent characterization, separates robust reward--punishment collusion from fragile pseudo-collusion, which intensive exploration can dissolve. Third, in the market-making application, adverse selection erodes collusive rents as informed order flow grows. We also find that belief-augmented agents can steer naive counterparts toward outcomes that favor the sophisticated players. These findings carry concrete regulatory implications as discussed in the paper.

Several limitations point to future work. How to characterize basins of attraction analytically, rather than through simulation, remains open. The theory assumes finite state and action spaces. An extension to continuous spaces with the help of neural network architectures would be interesting. Finally, extending the belief updating beyond fictitious play, and testing these mechanisms against field data on algorithmic pricing, would sharpen both the positive and normative claims.

\begingroup\singlespacing

\endgroup

\clearpage
\appendix
\counterwithin{equation}{section}
\counterwithin{figure}{section}
\counterwithin{table}{section}
\counterwithin{remark}{section}
\section*{Appendix}
\addcontentsline{toc}{section}{Appendix}

\section{Summary of Notation}
\label{app:notation}

Table~\ref{tab:notation_model} summarizes the notation for the game and the learning algorithm introduced in Sections \ref{sec:multiagent} and \ref{sec:evolutionary} and in Algorithm~\ref{alg:dmco}.

\begin{table}[!ht]
\centering\small
\begin{tabular}{@{}l p{0.72\textwidth}@{}}
\toprule
Symbol & Description \\
\midrule
\multicolumn{2}{@{}l}{\textit{Game Setup (Section~\ref{sec:multiagent})}} \\
\midrule
$n$, $\mathbb{N}$ & number of agents and the index set $\{1, \cdots, n\}$, with agents indexed by $k$ \\
$\mathbb{S}$, $\v s_t$ & finite state space and the state observed in episode $t$ \\
$\mathbb{A}^k$, $\mathbb{A}$ & action space of agent $k$ and the joint action space $\prod_{k=1}^n \mathbb{A}^k$ \\
$\v a^k$, $\v a$ & action of agent $k$ and the joint action profile $(\v a^1, \cdots, \v a^n)$ \\
superscript $-k$ & objects associated with all agents other than $k$, as in $\v a^{-k}$, $\mathbb{A}^{-k}$, and $\widehat{\v X}^{-k}_m$ \\
$r^k(\v s, \v a)$ & random reward received by agent $k$ under state $\v s$ and joint action $\v a$ \\
$\mathbb{P}(\v s_{t+1} \mid \v s_t, \v a^1, \cdots, \v a^n)$ & state transition probabilities \\
$\beta$ & discount factor in $(0, 1)$ \\
$\pi^k$, $\boldsymbol{\pi}$, $\Pi^k$ & mixed policy of agent $k$, the joint policy $(\pi^1, \cdots, \pi^n)$, and the set of mixed policies available to agent $k$ \\
$v^k_{\boldsymbol{\pi}}(\v s)$ & expected discounted payoff of agent $k$ under $\boldsymbol{\pi}$ starting from state $\v s$, defined in \eqref{vk} \\
$\boldsymbol{\pi}_*$ & Nash equilibrium of the stochastic game in Definition~\ref{nedef} \\
$Q^k_*$ & Nash Q-value of agent $k$ \\
$\operatorname{NashQ}^k_m$ & equilibrium continuation value in the Nash Q-learning update \eqref{nq} \\
\midrule
\multicolumn{2}{@{}l}{\textit{Learning algorithm (Section~\ref{sec:evolutionary} and Algorithm~\ref{alg:dmco})}} \\
\midrule
$m$ & iteration index of the learning algorithm \\
$\v X^k_m(\v s, \v a^k)$ & probability that agent $k$ plays $\v a^k$ in state $\v s$ at iteration $m$, updated by \eqref{best_res}; $\v X_m$ collects the policies of all agents \\
$\widehat{\v X}^{k, j}_m(\v s, \v a^j)$ & agent $k$'s belief about the probability that agent $j$ plays $\v a^j$ in state $\v s$, updated by \eqref{hatx} \\
$\v Q^k_m$ & agent $k$'s estimate of its Q-value function, updated by \eqref{q} \\
$\v s_m$, $\v s'_m$ & state at iteration $m$ and the successor state \\
$\v a^k_m$ & action executed by agent $k$ at iteration $m$ \\
$\pi^{\text{pure}}(\v a^j)$ & pure strategy assigning all probability mass to action $\v a^j$ \\
$c$, $N^k_m$ & scaling constant and sequence defining the policy and belief learning rate $1/(cN^k_m)$ \\
$\alpha^k_m$ & Q-value learning rate of agent $k$ \\
$F^k(\v b; \v s_m, \widehat{\v X}^{-k}_m(\v s_m), \v Q^{k}_m)$ & agent $k$'s estimated Q-value of action $b$, averaged over opponents' actions under current belief, defined in \eqref{F} \\
$\varepsilon^k(\v b)$ & i.i.d. Gumbel perturbations of agent $k$, with distribution \eqref{gumbel} \\
$\eta$ & scale of the Gumbel perturbation, governing the degree of exploration \\
$\gamma$ & Euler–Mascheroni constant in \eqref{gumbel} \\
$\rho^k(\v b; \v s_m, \widehat{\v X}^{-k}_m(\v s_m), \v Q^{k}_m)$ & probability that $b$ is selected as agent $k$'s perturbed best response in \eqref{softmax} \\
$\v b^k_m$ & perturbed best response of agent $k$ at iteration $m$ \\
$\operatorname{Popu}^k_m$ & continuation value in the Q-value update, defined in \eqref{popu} \\
$\nu_m(\v s, \v a)$ & number of visits to the pair $(\v s, \v a)$ up to iteration $m$ \\
\bottomrule
\end{tabular}
\caption{Notation for the game and the learning algorithm.}
\label{tab:notation_model}
\end{table}

\section{Algorithm Description}
\label{app:algo}
\begin{algorithm}[htp!]
\caption{Population Game Algorithm for MARL}
\label{alg:dmco}
\begin{algorithmic}[1]
\small{\State \textbf{Initialization}:
       \State \quad - Set the initial population size of each agent as $N_0$;
       \State \quad - Initialize Q-values $\v Q^k_0(\v s, \v a^1, \cdots, \v a^n)=0$ for all $k \in \mathbb{N}$, $\v s \in \mathbb{S}$, and $(\v a^1, \cdots, \v a^n) \in \mathbb{A}$.
       \State \quad - Initialize belief $\widehat{\v X}_0^{-k}(\v s) = (\widehat{\v X}_0^{k, j}(\v s,\v a): \v a \in \mathbb{A}^j, j\neq k)$ and mixed strategy $\v {X}_0^{k}(\v s) = (\v X_0^{k}(\v s,\v a): \v a \in \mathbb{A}^k)$ for all $k$ and $\v s \in \mathbb{S}$.
       \State \quad - Initialize $m=0$.
       \State \quad - Initialize state $\v s_0$.
       \Repeat
     	\For{Agent $k=1, \cdots, n$} \Comment{Update the belief and mixed policies for all the agents}
     	\State - Select a member from population $k$ according to the mixed strategy $x^k_m(\v s_m)$ and denote her actions by $\v a^k_m$.
     	\State - For all $\v b \in \mathbb{A}_k$, calculate $F^k(\v b; \v s_m,\widehat{\v X}^{-k}_m(\v s_m), \v Q^{k}_m)$ according to (\ref{F}) and simulate independent $\varepsilon^k(\v b)$ from the Gumbel distribution (\ref{gumbel}).
    	\State - Find $\v b^k_m$ to maximize $\max_{\v b \in \mathbb{A}_k}(F^k(\v b; \v s_m,\widehat{\v X}^{-k}_m(\v s_m), \v Q^{k}_m)+\varepsilon^k(\v b))$.
     	\State - Change $\widehat{\v X}^{-k}_m(\v s_m)$ and $\v x^k_m(\v s_m)$ according to (\ref{hatx}) and (\ref{best_res}), respectively.
     	\EndFor \Comment{End of the belief and policy updating} \\
     	\State - Use the joint action $(\v a^1_m,...,\v a^n_m)$ to control the system. Observe the new state $\v s_{m+1}$ to which it transits. Meanwhile, record the rewards $\{r^k(\v s_m, \v a^1_m,...,\v a^n_m)\}_{k=1}^n$ received by all agents.\\
         \For{Agent $k=1, \cdots, n$} \Comment{Update $Q$-values}
         \State - Update $\v Q^k_{m+1}(\v s_m, \v a^1_m, \cdots, \v a^n_m)$ by (\ref{q}).
         \EndFor \Comment{End of $Q$-value updating}\\
         \State - Let $m \leftarrow m+1$.
      	\Until{All $\v X_m=(\v X^1_m, \cdots, \v X^n_m)$, $\widehat{\v X}_m=(\widehat{\v X}^{-1}_m, \cdots, \widehat{\v X}^{-n}_m)$ and $\v Q_m=(\v Q^1_m, \cdots, \v Q^n_m)$ converge}}
     \end{algorithmic}
\end{algorithm}

\section{Failure of the Global Optima and Saddle Point Conditions}
\label{sec:counterexample}
The following two-player game shows that neither condition in Assumption \ref{asm:global} holds at any of its Nash equilibria.

Each agent chooses an action from $\{\text{A,B}\}$, and the payoffs are given by the following table
\begin{eqnarray*}
    \begin{tabular}{c|cc}
         & A & B\\
         \hline
        A & (2,\ 1) & (0,\ 0)\\
        B & (0,\ 0) & (1,\ 2)\\
    \end{tabular}
\end{eqnarray*}
The game admits three Nash equilibria, the two pure profiles (A, A) and (B, B), and one mixed profile in which agent 1 plays A with probability $2/3$ and agent 2 plays A with probability $1/3$, with equilibrium payoffs $(2/3, 2/3)$. None of the three satisfies either condition in Assumption \ref{asm:global}.

Take the pure equilibrium (A,A) as an illustration. Agent 2 receives a payoff of $1$ there, whereas the joint action (B,B) would give it $2$, so the equilibrium is not a global optimum. Meanwhile, if agent 2 unilaterally deviates to B, agent 1's payoff drops from $2$ to $0$, which violates the saddle point condition. The equilibrium (B,B) fails both conditions by symmetry. At the mixed equilibrium, agent 1 again earns less than the $2$ available at (A,A), and a deviation of the opponent to the pure action $B$ lowers agent 1's payoff from $2/3$ to $1/3$, so both conditions fail there as well.

\section{Differential Inclusions and Fast-time Scale Approximation}
\label{app:diff}

In this paper, we extensively utilize stochastic approximation techniques, pioneered by \cite{benaim1999} and \cite{bhs2005}, to establish the convergence properties of our evolutionary game algorithm. In particular, the tool of multiple time-scaled stochastic approximation with controlled Markov noises, developed by \cite{kb2018}, play an important role in the first part of the main theorem proof. For the reader's convenience, we review some key findings from this literature in the appendix.

Following the notations in \cite{kb2018}, consider a coupled recursion with two time-scales
\begin{eqnarray}
&x_{n+1} = x_n + \alpha_n \left[h(x_n, y_n, Z_n^{1}) + M_{n+1}^{1}\right], \label{eq:two_time_x}\\
&y_{n+1} = y_n + \beta_n \left[g(x_n, y_n, Z_n^{2}) + M_{n+1}^{2}\right],
\label{eq:two_time_y}
\end{eqnarray}
where $x_n \in \mathbb{R}^d,\, y_n \in \mathbb{R}^k$, $\{Z_n^{i}\}$ are random processes taking values in a compact metric state space $S^{i}$, and $\{M_n^{i}\}$ is a stochastic process admitting the decomposition as follows: for $n \ge 1$,
\begin{equation*}
M_n^i = \widetilde{M}_n^i + b_n^i.
\end{equation*}
We define $\mathcal{F}_n=\sigma\left(x_m, y_m, M_m^{i}, Z_m^{i}, m \leq n, i=1,2\right)$ for each $n$. In the above decomposition, $\{\widetilde{M}_n^i\}$ constitutes a martingale difference sequence with respect to the filtration $\{\mathcal{F}_n\}$, satisfying
\begin{eqnarray}
\label{eq:martingale_diff_bounded}
\mathbb{E} \left[ \left\| \widetilde{M}_{n+1}^{i} \right\|^2 \big |\mathcal{F}_n\right] \leq K \left( 1 + \left\| x_n\right\|^2 + \left\| y_n \right\|^2 \right), \quad i=1,2
\end{eqnarray}
for $n \geq 0$ and a given constant $K>0$. The sequence $\{b^i_n\}$ converges to zero almost surely, i.e., $b_n^i \rightarrow 0, \, a.s.$ The time scales in \eqref{eq:two_time_x}-\eqref{eq:two_time_y} satisfy
\begin{equation*}
\sum \alpha_n = \sum \beta_n = \infty,\quad
\sum \left(\alpha_n^2 + \beta_n^2\right) < \infty,\quad
\frac{\alpha_n}{\beta_n}\rightarrow 0.
\end{equation*}
In comparison with the order of $\beta_n$, the magnitude of value updating in the process $\{x_n: n \ge 1\}$ is much slower. Henceforth, we will refer to the evolution of $\{x_n\}$ as the slow time scale and that of $\{y_n\}$ as the fast time scale.
\begin{remark}
In the original paper of \cite{kb2018}, they considered a pure martingale difference noise $\widetilde{M}^i_n$. We find that their proof can actually go through without much additional difficulty when we add a vanishing perturbation term $b^i_n$.
\end{remark}

Furthermore, the terms $\{Z_n^{i}\},\,i=1,2$ are controlled Markov processes whose transition probabilities are determined by the iterate sequences $\{x_n\}, \{y_n\}$, and another random action processes $\{A_n^{i}\}$ taking values in compact metric sets $U^{i}$. More specifically, we have
\begin{eqnarray*}
    \mathbb{P}(Z_{n+1}^{i}\in B^{i} \big| Z_m^{i}, A_m^{i}, x_m, y_m, m \leq n)
    = \int_{B^{i}} p^{i}(\text{d} z \big| Z_n^{i}, A_n^{i}, x_n, y_n),\,n \geq 0
\end{eqnarray*}
for any Borel set $B^{i}$ in $S^{i}$, $i=1, 2$.

For any $n \geq 1$, if we let $(x_n, y_n)$ be fixed at deterministic values $(x, y) \in \mathbb{R}^{d+k}$ and choose a given stationary randomized control $\pi^{i}(x, y)$ to drive $\{Z_n^{i}\},\,i=1,2$, these time-homogeneous Markov processes have (possibly non-unique) invariant distributions $\Psi^{i}_{x, y, \pi^{i}}$, $i = 1, 2$ under certain regularity conditions; see Lemmas 2.1 and 3.1 of \citet{borkar2006}. Such $\Psi^{i}_{x, y, \pi^{i}}$ induces an ergodic occupation measure for the prescribed $x$ and $y$ defined as
\begin{equation*}
\Psi^{i}_{x, y, \pi^{i}}(dz, da) := \Psi^{i}_{x, y, \pi^{i}}(dz) \pi^{i}(z, da)
\end{equation*}
for all $(z, a) \in S^i \times U^i$. Clearly, it satisfies
\begin{equation*}
\int_{S^{i}} f^{i}(z) \Psi^{i}_{x, y, \pi^{i}}(dz, U^{i}) = \int_{S^{i} \times U^{i}} \int_{S^{i}} f^{i}(z') p^{i}(dz' \mid z, a, x, y) \Psi^{i}_{x, y, \pi^{i}}(dz, da)
\end{equation*}
for any bounded continuous function $f^{i}: S^{i} \to \mathbb{R}$. We denote by $D^{i}(x, y), i = 1, 2$, the collection of all ergodic occupation measures for the prescribed $x$ and $y$ under the given control policy $\pi^i$.

In addition, we further assume the following technical conditions for the recursions \eqref{eq:two_time_x} and \eqref{eq:two_time_y}.
\begin{asm}
\begin{enumerate}[(a)]
    \item $h: \mathbb{R}^{d+k} \times S^{1} \rightarrow \mathbb{R}^d$ is jointly Lipschitz continuous in its first two arguments uniformly with respect to the third one. In other words, there exists a constant $L$, independent of $z^{(1)}$, such that
    \begin{equation*}
\forall z^{(1)} \in S^{1}, \quad\left\| h \left(x, y, z^{(1)}\right) - h\left(x^{\prime}, y^{\prime}, z^{(1)}\right) \right\| \leq L^{(1)} \left( \left\| x - x^{\prime} \right\| + \left\|y - y^{\prime} \right\|\right).
\end{equation*}
    Similar argument holds for function $g$, where the Lipschitz constant is $L^{(2)}$.
    \item The map $S^{i} \times U^{i} \times \mathbb{R}^{d+k} \ni\left(z^{(i)}, a^{(i)}, x, y\right) \rightarrow p^{(i)}\left(d y \mid z^{(i)}, a^{(i)}, x, y\right) \in \mathcal{P}\left(S^{i}\right)$ is continuous.
    \item Stability of the iterates: $\sup _n\left( \left\| x_n \right\| + \left\| y_n \right\| \right) < \infty$, a.s.
\end{enumerate}
\end{asm}

\medskip

To analyze the asymptotic behaviors of our learning algorithm, we need to approximate the discrete processes by a differential dynamical system. Let $F$ denote a set-valued function mapping each point $\v x \in \mathbb{R}^m$ to a set $F(\v x) \subset \mathbb{R}^m$. Define
\begin{dfn}
A solution for the differential inclusion
\begin{eqnarray}
\label{app:di}
    \frac{d \v x}{d t} \in F(\v x)
\end{eqnarray}
with initial point $\v x_{0} \in \mathbb{R}^m$ is an absolutely continuous mapping $\v x$: $[0, +\infty) \rightarrow \mathbb{R}^m$ such that
\begin{eqnarray*}
    \frac{d \v x_t}{d t} \in F(\v x_t)
\end{eqnarray*}
for all $t \ge 0$.
\end{dfn}
It is easy to see that the above differential inclusion is a natural extension of the ordinary differential equation when $F(\v x_t)$ is a singleton set for all $t \ge 0$. Under some regularity conditions, we can show that Eq. (\ref{app:di}) admits solutions starting from any initial point; see \cite{bhs2005} and the references therein.

To define a differential inclusion associated with the fast-time evolution \eqref{eq:two_time_y}, we introduce the following differential inclusion
\begin{equation}
\begin{cases}
    \dot{x}_t= 0\\
    \dot{y}_t \in \hat{g}(x_t, y_t),
\end{cases}
\label{eq:differential}
\end{equation}
with $(x_0, y_0)=(x, y)$. Here, $\hat{g}$ is a function transformed from $g$ in (\ref{eq:two_time_y}). In particular, take $v$ to be an ergodic occupation measure in $D^2(x, y)$ defined previously, denote
\begin{equation*}
\hat{g}(x, y) = \{\tilde{g}(x, y, v), v \in D^2(x, y)\},
\end{equation*}
with
\begin{equation*}
\tilde{g}(x, y, v) = \int_{S^2} g(x, y, z) v(\text{d}z, U^{2}).
\end{equation*}
Note that $\hat{g}(x, y)$ may be a set with multiple elements as the invariant distribution $\Psi^{2}_{x, y, \pi^{2}}$ can be non-unique.

Suppose that for each $x \in \mathbb{R}^d$, there exists a unique $\lambda(x)$ such that $\hat{g}(x, \lambda(x))=0$; that is, $(x, \lambda(x))$ is a fixed point of the differential inclusion \eqref{eq:differential}. In addition, assume that $\lambda: \mathbb{R}^d \rightarrow \mathbb{R}^k$, as a function defined on $\mathbb{R}^d$ is Lipschitz with constant $K$. Denote
\begin{eqnarray*}
\Phi^x_t(z)\stackrel{\textrm{def}}{=}\{z_t \in \mathbb{R}^k: \textrm{with given $x$},
z_t\ \textrm{is a solution to (\ref{eq:differential}) starting from}\ z_0=z\}.
\end{eqnarray*}
Suppose that there exists globally a Lyapunov function for the system \eqref{eq:differential} with\linebreak[3] $\Lambda=\left\{(x, \lambda(x)): x \in \mathbb{R}^d\right\}$ in the sense of the following definition:
\begin{dfn}[Lyapunov function]
\label{app:dfn_Lyapunov}
A continuous function $V: \mathbb{R}^{d+k} \rightarrow \mathbb{R}$ is called a Lyapunov function for $\Lambda$ if, for any given $x \in \mathbb{R}^d$, $V(x, y)<V(x, z)$ for all $(x, z) \in \mathbb{R}^{d+k}\backslash \Lambda$, $y \in \Phi_t^x(z)$, $t>0$, and $V(x, y)\le V(x, z)$ for all $(x, z) \in \Lambda$, $y \in \Phi_t^x(z)$, $t\ge 0$.
\end{dfn}
By the Lyapunov second method (see, for instance, Section 11.2.3 of \cite{borkar2008}), we can show that $(x, \lambda(x))$ must be globally asymptotically stable. Applying Lemma 2 in \cite{kb2018} yields that $(x, \lambda(x))$ is the global attractor of \eqref{eq:differential}.

To relate the discrete-time process \eqref{eq:two_time_y} with the above continuous-time differential inclusion, we need to interpolate (\ref{eq:two_time_y}) to obtain an associated continuous-time process. Let $\tau_0=0$ and $\tau_n=\sum_{i=1}^n \beta_i$ for $n \ge 1$. Clearly, the sequence $\{\tau_n: n=0,1, \cdots\}$ introduces a partition on $[0, +\infty)$. Define an interpolated process $y_t$ on $[0, +\infty)$ such that
\begin{eqnarray}
\label{eq:interpolate}
    y_{\tau_n+s}=y_n+\frac{y_{n+1}- y_n}{\tau_{n+1}-\tau_{n}}\cdot s,\quad s\in [0, \beta_{n+1}).
\end{eqnarray}
The following lemma, which links slow and fast timescales, establishes the fact that the dynamics \eqref{eq:two_time_y} (and \eqref{eq:interpolate}) converge to $\Lambda$. More specifically,
\begin{lem}[Lemma 10 of \cite{kb2018}]
\label{lem:kb2018_lem10}
Given that the aforementioned assumptions are satisfied, we have
\begin{equation*}
(x_n, y_n) \rightarrow \{(x, \lambda(x)), x\in \mathbb{R}^d\},\,a.s.
\end{equation*}
where $(x,\lambda(x))$ is a fixed point of the differential inclusion \eqref{eq:differential} for any $x \in \mathbb{R}^d$.
\end{lem}

\section{Proof of Theorem \ref{thm:con}}
\label{app:proof}

\subsection{Theorem Proof}
Before presenting the proof of Theorem \ref{thm:con}, we first choose $\eta$, which is the coefficient in Gumbel distribution \eqref{gumbel}, and $c$, which determines the learning rate $1/(cN_m^k)$, to be sufficiently small and large, respectively. Specifically, given $p$ and $\epsilon$, positive constants $\eta$ and $c$ satisfy
\begin{eqnarray}
\label{eq:condition_eta}
    \eta \leq e(1-\beta)\epsilon / \max_{k}|\mathbb A^k|,
\end{eqnarray}
and
\begin{equation}\label{eq:condition_c}
\tilde C\left(\frac1{c^2}+\frac1c\right)<p.
\end{equation}
where $\tilde{C}$ is a constant, defined in \eqref{eq:constant_tilde_C}.

For the purpose of notation compactness, we introduce three vector-valued processes to summarize the dynamics of agents' policies, beliefs, and the Q-values. Given agent $k \in \mathbb{N}$, let $\v {X}_m^k$ represent the vector $(x^k_{m}(\v s, \v a): (\v s, \v a) \in \mathbb{S} \times \mathbb{A}^k)$. Hence, $\v {X}_m^k \in \mathbb{R}^{\mathbb{S}\times \mathbb{A}^k}$. Using this notation, we can rewrite (\ref{best_res}) in the following form:
\begin{eqnarray}
\label{x-dyn}
\v X_{m+1}^{k} - \v X_m^{k}  = \frac{1}{cN_m^k}\left(\v e^k_{\v s_m, \v b^k_m} - \v e^k_{\v s_m, \v a^k_m}  \right),
\end{eqnarray}
where $\v e^k_{\v s_m, \v b^k_m}$ and $\v e^k_{\v s_m, \v a^k_m} \in \mathbb{R}^{\mathbb{S}\times \mathbb{A}^k}$ are two unit vectors whose elements are all zero except the $(\v s_m, \v b^k_m)$- and the $(\v s_m, \v a^k_m)$- elements that equal to $1$, respectively. Similarly, introduce a vector-valued process $\widehat{\v X}^{k,j}_m = (\widehat{x}^{k,j}_{m}(\v s, \v a): (\v s, \v a) \in \mathbb{S} \times \mathbb{A}^j) \in \mathbb{R}^{\mathbb{S}\times \mathbb{A}^j}$ to represent the dynamic of agent $k$'s belief. For any state $\v s \in \mathbb{S}$ and $j \in \mathbb{N}$, denote $\v D^j_{\v s}$ to be an $(\mathbb{S} \times \mathbb{A}^j) \times (\mathbb{S} \times \mathbb{A}^j)$-dimensional diagonal matrix such that its $((\v s', \v a'), (\v s'', \v a''))$-th element given by
\begin{eqnarray}
\label{eq:D^j_s}
\v D^j_{\v s}\left((\v s', \v a'), (\v s'', \v a'')\right)=
\begin{cases}
   1 & \mbox{if } \v s' = \v s''= \v s\mbox{ and }\v a'=\v a''\in \mathbb{A}^j,\\
   0 & \mbox{otherwise.}
\end{cases}
\end{eqnarray}
By (\ref{hatx}), we have
\begin{eqnarray}
\label{hat_x-dyn-fast}
\widehat{\v X}_{m+1}^{k, j} - \widehat{\v X}_m^{k, j} = \frac{1}{cN_m^k}
\left(
\v e^j_{\v s_m, \v a^j_m} - \v D^j_{\v s_m}\widehat{\v X}_m^{k, j}
\right).
\end{eqnarray}
We further denote the belief of agent $k$ regarding the other agents' policies as $\widehat{\v X}^{-k}_m = (\widehat{\v X}^{k, j}_m, j \neq k)$. In addition, let $\v Q^k_m=(Q^k_{m}(\v s, \v a): (\v s, \v a) \in \mathbb{S} \times \mathbb{A})$ collect the corresponding $Q$-values of agent $k$ for all state-action pairs. The dynamic (\ref{q}) implies
\begin{eqnarray*}
\v Q^k_{m+1} - \v Q^k_m
= \alpha_{m}^k \left\{
r^k(\v s_m, \v a_m) + \beta \operatorname{Popu}_m^k- Q_m^k(\v s_m, \v a_m)\right\}\cdot\v e_{\v s_m, \v a_m},
\end{eqnarray*}
where $\v e_{\v s, \v a} \in \mathbb{R}^{\mathbb{S} \times \mathbb{A}}$ is a unit vector whose elements are all zero except the $(\v s, \v a)$-th element that equals to 1, and
\begin{eqnarray*}
    \operatorname{Popu}_m^k = \sum_{\v a=\left(\v a^{1}, \cdots, \v a^{n}\right) \in \mathbb{A}}x_m^{k}(\v s_{m+1},\v a^k)\left(\prod_{j \neq k}\widehat{x}_m^{k, j}(\v s_{m+1},\v a^j)\right)\cdot Q_m^k(\v s_{m+1},
    \v a).
\end{eqnarray*}
Denote $\v X_m = (\v X_m^k, k \in \mathbb{N}),\,\widehat{\v X}_m = (\widehat{\v X}_m^{k,j}, k,j \in \mathbb{N},k \neq j)$ and $\v Q_m = (\v Q_m^k, k \in \mathbb{N})$.

\noindent \textbf{Step I: Establishing local dynamics at the fast timescale}

\noindent In this step, we plan to utilize the result established in \cite{kb2018} to show the convergence of the Q-values at the fast timescale; refer to Appendix~\ref{app:diff} for a brief overview. Let $N_m=\min_{1 \le k \le n}N^k_m$ and
\begin{equation*}
\mathcal{F}_m=\sigma\left( \v X_n, \widehat{\v X}_n, \v Q_n, \v s_n, n\le m, k \in \mathbb{N}\right).
\end{equation*}
From (\ref{x-dyn}), it is straightforward to see that
\begin{eqnarray}
\label{x-dyn-1}
\v X_{m+1}^{k} - \v X_m^{k}  = \frac{1}{cN_m}\left\{\theta_k\mathbb{E}\left[\v e^k_{\v s_m, \v b^k_m} - \v e^k_{\v s_m, \v a^k_m}|\mathcal{F}_m \right] + \v M^{x, k}_{m+1}\right\}
\end{eqnarray}
with $\v M^{x, k}_{m+1}=\widetilde{\v M}^{x, k}_{m+1}+\v b^{x, k}_{m+1}$, where
\begin{equation}
\label{eq:bias_x}
\begin{aligned}
\widetilde{\v M}^{x, k}_{m+1}&\stackrel{\textrm{def}}{=} \theta_k \left\{\v e^k_{\v s_m, \v b^k_m} - \v e^k_{\v s_m, \v a^k_m} - \mathbb{E}\left[\v e^k_{\v s_m, \v b^k_m} - \v e^k_{\v s_m, \v a^k_m}|\mathcal{F}_m \right]\right\}\\
\v b^{x, k}_{m+1}&\stackrel{\textrm{def}}{=}\left(\frac{N_m}{N^k_m}-\theta_k\right)\cdot (\v e^k_{\v s_m, \v b^k_m} - \v e^k_{\v s_m, \v a^k_m}).
\end{aligned}
\end{equation}
In (\ref{x-dyn-1}), we further denote
\begin{eqnarray}
\label{eq:h^1}
\v h^{x,k}(\v {X}_m^k, \widehat{\v X}^{-k}_m, \v Q^k_m, \v s_m)\stackrel{\textrm{def}}{=}\theta_k\mathbb{E}\left[\v e^k_{\v s_m, \v b^k_m} - \v e^k_{\v s_m, \v a^k_m}|\mathcal{F}_m \right].
\end{eqnarray}
Note that it is a function valued in the space $\mathbb{R}^{\mathbb{S} \times \mathbb{A}^k}$. Its $(\v s, \v a)$-element is given by
\begin{eqnarray*}
\left\{
\begin{array}{ll}
\theta_k(\rho^k(\v a; \v s, \widehat{\v X}^{-k}_m, \v Q^{k}_m)-x_m^k(\v s, \v a)),&  \textrm{if}\ \v s=\v s_m, \v a \in \mathbb{A}^k;\\
0,     & \textrm{otherwise}.
\end{array}
\right.
\end{eqnarray*}
for $(\v s, \v a) \in \mathbb{S}\times \mathbb{A}^k$; refer to \eqref{softmax} for the definition of function $\rho^k$.

In a similar way, we can rewrite (\ref{hat_x-dyn-fast}) in the following form:
\begin{eqnarray}
\label{hat_x-dyn-fast-1}
\widehat{\v X}_{m+1}^{k, j} - \widehat{\v X}_m^{k, j} = \frac{1}{cN_m} \left[\v h^{\hat x, k, j}(\v {X}_m^j, \widehat{\v X}^{k,j}_m, \v s_m) +\v M^{\hat{x}, k, j}_{m+1}\right],
\end{eqnarray}
where $\v h^{\hat x, k, j}(\v {X}_m^j, \widehat{\v X}^{k,j}_m, \v s_m) $ is another function valued in $\mathbb{R}^{\mathbb{S}\times \mathbb{A}^j}$ whose $(\v s, \v a)$-element equals
\begin{eqnarray}
\label{eq:h^2}
\left\{
\begin{array}{ll}
\theta_k(x^j_m(\v s, \v a)-\widehat{x}_m^{k, j}(\v s, \v a)),&  \textrm{if}\ \v s=\v s_m, \v a \in \mathbb{A}^j;\\
0,     & \textrm{otherwise},
\end{array}
\right.
\end{eqnarray}
and $\v M^{\hat{x}, k, j}_{m+1}\stackrel{\textrm{def}}{=}\widetilde{\v M}^{\hat{x}, k, j}_{m+1}+\v b^{\hat{x}, k, j}_{m+1}$ with
\begin{equation}
\label{eq:bias_hat_x}
\begin{aligned}
\widetilde{\v M}^{\hat{x}, k, j}_{m+1}&\stackrel{\textrm{def}}{=}\theta_k\left\{{\v e}_{\v s_m, \v a_m^{j}}^{j} - \v D^j_{\v s_m}\widehat{\v X}_m^{k, j} - \mathbb{E}\left[{\v e}_{\v s_m, \v a_m^{j}}^{j} - \v D^j_{\v s_m}\widehat{\v X}_m^{k, j}|\mathcal{F}_m \right]\right\}\\
\v b^{\hat{x}, k, j}_{m+1}&\stackrel{\textrm{def}}{=}\left(\frac{N_m}{N^k_m}-\theta_k\right)\cdot (\v e^j_{\v s_m, \v a^j_m} - \v D^j_{\v s_m}\widehat{\v X}_m^{k, j}).
\end{aligned}
\end{equation}
Conditioning on $\mathcal F_m$ and the current joint action gives
\begin{equation}\label{eq:popu_conditional}
\begin{aligned}
\mathbb E\left[\operatorname{Popu}_m^k\mid\mathcal F_m,\v a_m=\v a\right]=\sum_{\v s'\in\mathbb S}\sum_{\v b\in\mathbb A}
\mathbb P(\v s'\mid\v s_m,\v a)\,
 x_m^k(\v s',\v b^k)\left(\prod_{j\ne k}\widehat x_m^{k,j}(\v s',\v b^j)\right)Q_m^k(\v s',\v b).
\end{aligned}
\end{equation}
For any $(\v s, \v a) = (\v s, \v a^1, \cdots, \v a^n)\in \mathbb{S} \times \mathbb{A}$, define
\begin{eqnarray*}
&&g^k_{(\v s, \v a)}(\v X_m, \widehat{\v X}^{-k}_m, \v Q^k_m, \v s_m)\stackrel{\textrm{def}}{=}\nonumber\\
&&\left\{
\begin{array}{lc}
\vartheta_k\left(\mathbb{E}\left[r^k(\v s, \v a)\right] + \beta\mathbb{E}\left[\operatorname{Popu}_m^k \mid\mathcal F_m,\v a_m=\v a\right]-Q^k_{m}(\v s, \v a)\right) \prod_{j}x^j_m(\v s, \v a^j), & \textrm{if $\v s=\v s_m$ and $\v a \in \mathbb{A}$};\\
0, & \textrm{otherwise}.
\end{array}
\right.
\end{eqnarray*}
Note that in our model, agents receive random rewards even when the state $\v s$ and action profile $\v a$ are fixed. The expectation in $\mathbb{E}\left[r^k(\v s, \v a)\right]$ is taken with respect to the distribution of $r^k(\v s, \v a)$. Let
\begin{eqnarray}
\label{eq:g^k}
g^k(\v X_m, \widehat{\v X}^{-k}_m, \v Q^k_m, \v s_m) = \{g^k_{(\v s, \v a)}(\v X_m, \widehat{\v X}^{-k}_m, \v Q^k_m, \v s_m): \v s \in \mathbb{S}, \v a \in \mathbb{A}\}.
\end{eqnarray}
Using this function, we can easily rewrite the dynamic of $\v Q_m$ in the form of \eqref{eq:two_time_x}-\eqref{eq:two_time_y}. More specifically, for each $k \in \mathbb{N}$,
\begin{eqnarray}
\label{q-dyn-fast}
&&\v Q^k_{m+1}-\v Q^k_{m} = \alpha_m \left \{g^k(\v X_m, \widehat{\v X}^{-k}_m, \v Q^k_m, \v s_m)+ \v M^{q, k}_{m+1}\right\},
\end{eqnarray}
where $\v M^{q, k}_{m+1}\stackrel{\textrm{def}}{=}\widetilde{\v M}^{q, k}_{m+1}+\v b^{q, k}_{m+1}$ with
\begin{eqnarray*}
&&\widetilde{\v M}^{q, k}_{m+1}\stackrel{\textrm{def}}{=}\vartheta_k\Big[\left\{
r^k(\v s_m, \v a_m) + \beta \operatorname{Popu}_m^k- Q_m^k(\v s_m, \v a_m)\right\}\cdot\v e_{\v s_m, \v a_m}\Big] - g^k(\v X_m, \widehat{\v X}^{-k}_m, \v Q^k_m, \v s_m);\\
&&\v b^{q, k}_{m+1} \stackrel{\textrm{def}}{=}\left(\frac{\alpha^k_m}{\alpha_m}-\vartheta_k\right)\cdot \left\{
r^k(\v s_m, \v a_m) + \beta \operatorname{Popu}_m^k- Q_m^k(\v s_m, \v a_m)\right\}\cdot\v e_{\v s_m, \v a_m}.
\end{eqnarray*}

The formulation (\ref{x-dyn-1}, \ref{hat_x-dyn-fast-1}) and (\ref{q-dyn-fast}) correspond to a dynamic with fast and slow time scales. To utilize the results in the work of \cite{kb2018} to analyze this system, we establish
\begin{lem}
\label{prop:assumptions}
The recursions $\{(\v X_m, \widehat{\v X}_m, \v Q_m): m \ge 1\}$ satisfy all the assumptions outlined in Appendix~\ref{app:diff}. In particular, the following conditions hold:
\begin{itemize}
    \item[(i).] The processes $\v X_m$, $\widehat{\v X}_m$, and $\v Q_m$ are bounded.
    \item[(ii).] $\{\widetilde{\v M}_{m}^{x, k}\}$, $\{\widetilde{\v M}_{m}^{\hat{x}, k, j}\}$, and $\{\widetilde{\v M}_{m}^{q, k}\}$ are martingale difference sequences, and $\{\v b^{x, k}_{m}\}$, $\{\v b^{\hat{x}, k, j}_{m}\}$, and $\{\v b^{q, k}_{m}\}$ are asymptotically negligible parts. Furthermore, there exists a constant $C>0$ such that
    \begin{eqnarray*}
    \max\left\{\sup_m \mathbb{E}\left[ \| \widetilde{\v M}_{m+1}^{x, k}\|^2 \left|\right.\mathcal{F}_{m}\right], \sup_m \mathbb{E}\left[ \| \widetilde{\v M}_{m+1}^{\hat{x}, k, j}\|^2 \left|\right.\mathcal{F}_{m}\right],
    \sup_m\mathbb{E}\left[\|\widetilde{\v M}_{m+1}^{q, k}\|^2\left|\right.\mathcal{F}_{m}\right]\right\}< C.
    \end{eqnarray*}
    \item[(iii).] The functions $\v h^{x,k},\,\v h^{\hat x, k, j}$, and $g^k$, given by \eqref{eq:h^1}, \eqref{eq:h^2}, and \eqref{eq:g^k} respectively, are jointly Lipschitz continuous in $\v X_m,\,\widehat{\v X}_m,\,\v Q_m$, uniformly with respect to state $\v s_m$.
    \item[(iv).] Given $(\v X_m, \widehat{\v X}_m) = (\v X, \widehat{\v X})$, and $\v Q_m = \v Q$ with $\v X^k(\v s,\v a^k)>0$ for every $k$, $\v s$, and $\v a^k$, the resulting state process $\{\v s_m, m \geq 0\}$ is a finite irreducible Markov chain. Denote the unique stationary distribution of this process by $v_{\v X}$, which is strictly positive on $\mathbb S$.
\end{itemize}
\end{lem}

Consider any given $\mathcal{X} \in \prod_{k=1}^n \mathbb{R}^{\mathbb{S} \times \mathbb{A}^k}$, $\widehat{ \mathcal{X}} \in \prod_{k=1}^n  \prod_{j \neq k} \mathbb{R}^{\mathbb{S} \times \mathbb{A}^j}$, and $\mathcal{Q} \in \prod_{k=1}^n \mathbb{R}^{\mathbb{S} \times \mathbb{A}}$. Assume that
\begin{eqnarray}
\label{app:x}
\mathcal{X}^k(\v s, \v a^k) >\, 0,\quad \sum_{\v a^k \in \mathbb{A}^k}\mathcal{X}^{k}(\v s, \v a^k)=1;\quad \widehat{ \mathcal{X}}^{k, j}(\v s, \v a^j) \ge 0,\quad \sum_{\v a^j \in \mathbb{A}^j}\widehat{ \mathcal{X}}^{k, j}(\v s, \v a^j)=1.
\end{eqnarray}
According to Part (iv) of Lemma \ref{prop:assumptions}, we know that there exists a probability measure $v_{\mathcal{X}} \in \mathcal{P}(\mathbb S)$ under $(\mathcal{X}, \widehat{\mathcal X}, \mathcal{Q})$. For  $(\v s, \v a) \in \mathbb{S} \times \mathbb{A}$, let
\begin{eqnarray}
\label{app:v}
v(\v s, \v a)=v_{\mathcal{X}}(\v s)\cdot \prod_{k=1}^n\mathcal{X}^k(\v s, \v a^k).
\end{eqnarray}
Hence, $v$ defines a probability measure over $\mathbb S\times \mathbb{A}$. Furthermore, by Assumption \ref{asm:finite} and Assumption \ref{asm:irreducible}, we have $v(\v s, \mathbb{A})>0$ for all $\v s \in \mathbb S$. Take function $g^k$ (cf. \eqref{eq:g^k}) and we can define
\begin{equation}
\label{eq:tilde_G}
    \widehat{\v G}^k({\mathcal{X}}, \widehat{\mathcal{X}}, {\mathcal{Q}}) = \int g^k({\mathcal{X}}, \widehat{\mathcal{X}}, {\mathcal{Q}}, s^\prime) \, v(\text{d}\v s^\prime, \mathbb A),
\end{equation}
and $\widehat{\v G}({\mathcal{X}}, \mathcal{\widehat{X}}, {\mathcal{Q}}) = \{\widehat{\v G}^k({\mathcal{X}}, \mathcal{\widehat{X}}, {\mathcal{Q}}), k=1,\cdots,n\}$. Following (\ref{eq:differential}), introduce a system of differential inclusion as follows:
\begin{eqnarray}
\label{app:fast}
\dot{\mathcal{X}}_t=0;\quad \dot{\widehat{\mathcal{X}}}_t=0;\quad \dot{{\mathcal{Q}}}_t\in \widehat{\v G}({\mathcal{X}_t}, \mathcal{\widehat{X}}_t, {\mathcal{Q}_t}).
\end{eqnarray}

Investigate the fixed point set
\begin{eqnarray*}
\Lambda=\left\{(\mathcal{X}, \widehat{\mathcal{X}}, \mathcal{Q}): \widehat{\v G} (\mathcal{X}, \widehat{\mathcal{X}}, \mathcal{Q}) = 0\right\}
\end{eqnarray*}
for the dynamical system \eqref{app:fast}. Since $v(\v s,\v a)>0$ for every state--action pair in the domain specified above, the condition $\widehat{\v G}(\mathcal X,\widehat{\mathcal X},\mathcal Q)=0$ is equivalent to
\begin{equation}
\label{app:fix1}
\begin{aligned}
&\mathbb E\left[r^k(\v s,\v a)\right]+\beta\sum_{\v s'\in\mathbb S}\sum_{\v b\in\mathbb A}
\mathbb P(\v s'|\v s,\v a)\cdot x^k(\v s',\v b^k)\cdot\left(\prod_{j\ne k}\widehat x^{k,j}(\v s',\v b^j)\right)\cdot\mathcal Q^k(\v s', \v b)=\mathcal Q^k(\v s,\v a).
\end{aligned}
\end{equation}
for all $(\v s, \v a) \in \mathbb{S}\times\mathbb{A}$. Introduce more notations to make the expressions compact below. First, Let $\v R = (\v R^1, \cdots, \v R^n)$, with $\v R^k$ being a vector in $\mathbb{R}^{\mathbb{S} \times \mathbb{A}}$ indexed by $(\v s, \v a)=(\v s, \v a^1, \cdots, \v a^n) \in \mathbb{S} \times \mathbb{A}$ that satisfies $\v R^k_{(\v s, \v a)}\stackrel{\textrm{def}}{=}\mathbb{E}\left[r^k(\v s, \v a)\right]$. Second, let
\begin{equation*}
\v J(\mathcal{X}, \widehat{\mathcal{X}})=\operatorname{diag}\{\v J^1(\mathcal{X}, \widehat{\mathcal{X}}), \cdots, \v J^n(\mathcal{X}, \widehat{\mathcal{X}})\},
\end{equation*}
where each $\v J^k(\mathcal{X}, \widehat{\mathcal{X}})$ is a matrix indexed by $(\v s,\v a) \times (\v s', \v b) \in (\mathbb{S} \times \mathbb{A}) \times (\mathbb{S} \times \mathbb{A})$ with
\begin{eqnarray*}
\v J^k(\mathcal{X}, \widehat{\mathcal{X}})_{(\v s,\v a) \times (\v s', \v b)}
= \mathbb{P}(\v s'|\v s, \v a)\cdot
\left(x^k(\v s',\v b^k)\cdot
\prod_{j=1,j\neq k}^{n}\widehat{x}^{k, j}(\v s', \v b^j)\right).
\end{eqnarray*}
Then, define $\boldsymbol{\vartheta} = \operatorname{diag}\{\vartheta_kv(\v s,\v a)\}_{k,\v s,\v a}$, and $\v M(\mathcal{X}, \widehat{\mathcal{X}})\stackrel{\textrm{def}}{=}\beta \v J(\mathcal{X}, \widehat{\mathcal{X}})-\v I$, where $\v I$ is the identity matrix with the same dimension as $\v J(\mathcal{X}, \widehat{\mathcal{X}})$. Obviously, \eqref{app:fix1} can be rewritten in a matrix form as $\v R+\v M(\mathcal{X}, \widehat{\mathcal{X}})\mathcal{Q} = 0$, and
\begin{equation*}
\widehat{\v G}(\mathcal X,\widehat{\mathcal X},\mathcal Q)
=\boldsymbol{\vartheta}
\left[\v R+\v M(\mathcal X,\widehat{\mathcal X})\mathcal Q\right].
\end{equation*}
Note that
\begin{eqnarray*}
\sum_{(\v s', \v b)}\v J^k(\mathcal{X}, \widehat{\mathcal{X}})_{(\v s,\v a) \times (\v s', \v b)} \le 1.
\end{eqnarray*}
Since $\beta<1$, the matrix $\v I-\beta\v J(\mathcal X,\widehat{\mathcal X})$ is strictly diagonally dominant. Hence, $\v M(\mathcal X,\widehat{\mathcal X})$ is invertible and equation $\widehat{\v G} (\mathcal{X}, \widehat{\mathcal{X}}, \mathcal{Q})=0$ admits a unique solution for any given $\mathcal{X} \in  \prod_{k=1}^n \mathbb{R}^{\mathbb{S} \times \mathbb{A}^k}$, $\widehat{\mathcal{X}} \in  \prod_{k=1}^n \prod_{j \neq k} \mathbb{R}^{\mathbb{S} \times \mathbb{A}^j}$,
\begin{eqnarray}
\label{eq:lambda}
\boldsymbol{\lambda} (\mathcal{X}, \widehat{\mathcal{X}})\stackrel{\textrm{def}}{=}-\v M^{-1}(\mathcal{X}, \widehat{\mathcal{X}})\v R = -[\beta \v J(\mathcal{X}, \widehat{\mathcal{X}}) - \v I]^{-1} \v R.
\end{eqnarray}
In other words, the set $\Lambda$ of fixed points admits an alternative characterization $\Lambda =\{(\mathcal{X}, \widehat{\mathcal{X}}, \mathcal{Q}): \mathcal{Q}=\boldsymbol{\lambda}(\mathcal{X}, \widehat{\mathcal{X}})\}$.

Since $\boldsymbol{\vartheta}$ has strictly positive diagonal entries, $\boldsymbol{\vartheta}\,\v M(\mathcal X,\widehat{\mathcal X})$ is also strictly diagonally dominant and has negative diagonal entries. By the Gershgorin Circle Theorem (see, e.g., \citet{bell1965}), all its eigenvalues have strictly negative real parts. Therefore, there exists a unique symmetric positive definite matrix $\v O(\mathcal{X}, \widehat{\mathcal{X}})$ satisfying the following Lyapunov equation:
\begin{equation*}
\v M^T(\mathcal X,\widehat{\mathcal X})\,\boldsymbol{\vartheta}\,\v O(\mathcal X,\widehat{\mathcal X})+\v O(\mathcal X,\widehat{\mathcal X})\,\boldsymbol{\vartheta}\,\v M(\mathcal X,\widehat{\mathcal X})=-\v I,
\end{equation*}
see, e.g., \citet{bellman1970}. Based on such $\v O(\mathcal{X}, \widehat{\mathcal{X}})$, construct a function as follows:
\begin{eqnarray*}
V(\mathcal{X}, \widehat{\mathcal{X}}, \mathcal{Q})\stackrel{\textrm{def}}{=}(\mathcal{Q}-\boldsymbol{\lambda} (\mathcal{X}, \widehat{\mathcal{X}}))^T \v O(\mathcal{X}, \widehat{\mathcal{X}})
(\mathcal{Q}-\boldsymbol{\lambda} (\mathcal{X}, \widehat{\mathcal{X}})).
\end{eqnarray*}

Let $V_t=V(\mathcal{X}_t, \widehat{\mathcal{X}}_t, \mathcal{Q}_t)$ with $\mathcal{X}_0=\mathcal{X}$, $\mathcal{Q}_0=\mathcal{Q}$ and $\widehat{\mathcal{X}}_0=\widehat{\mathcal{X}}$. Under the system (\ref{app:fast}), we have
\begin{eqnarray*}
\dot V_t
&=&\,\dot{\mathcal Q}_t^T\v O(\mathcal X,\widehat{\mathcal X})\left(\mathcal Q_t-\boldsymbol\lambda(\mathcal X,\widehat{\mathcal X})\right)+\left(\mathcal Q_t-\boldsymbol\lambda(\mathcal X,\widehat{\mathcal X})\right)^T\v O(\mathcal X,\widehat{\mathcal X})\dot{\mathcal Q}_t\\
&=&\left(\mathcal Q_t-\boldsymbol\lambda(\mathcal X,\widehat{\mathcal X})\right)^T
    \cdot\left[
        \v M^T(\mathcal X,\widehat{\mathcal X})\,\boldsymbol{\vartheta}\,\v O(\mathcal X,\widehat{\mathcal X}) +\v O(\mathcal X,\widehat{\mathcal X})\,\boldsymbol{\vartheta}\,\v M(\mathcal X,\widehat{\mathcal X})
    \right]\cdot\left(\mathcal Q_t-\boldsymbol\lambda(\mathcal X,\widehat{\mathcal X})\right)\\
&=&-\left(\mathcal Q_t-\boldsymbol\lambda(\mathcal X,\widehat{\mathcal X})\right)^T\left(\mathcal Q_t-\boldsymbol\lambda(\mathcal X,\widehat{\mathcal X})\right)\le0
\end{eqnarray*}
for all $\mathcal{X}$, $\widehat{\mathcal{X}}$ and $\mathcal{Q}$. Furthermore, the equality holds in the above inequality if and only if $(\mathcal{X}_0, \widehat{\mathcal{X}}_0, \mathcal{Q}_0) \in \Lambda$. In other words, we have shown that $V$ is a Lyapunov function of the dynamics (\ref{app:fast}) for $\Lambda$ according to Definition \ref{app:dfn_Lyapunov}.

Invoking Lemma \ref{lem:kb2018_lem10}, we know that $(\v X_m, \widehat{\v X}_m, \v Q_m)$ should converge to the limit set $\Lambda$. In other words, we obtain
\begin{equation}
\label{eq:q_tracking}
\lim_{m\rightarrow\infty}\Vert\v Q_m-\boldsymbol\lambda(\v X_m,\widehat{\v X}_m)\Vert=0.
\end{equation}

\noindent \textbf{Step II: Zooming out to the dynamics of $\v X_m$ and $\widehat{\v X}_m$ and  at the slow timescale}

\noindent Now, we rescale the process $\{\v X_{m+1}^{k}\}$ and $\{\widehat{\v X}_{m+1}^{k} \}$ in the slow time scale induced by $1/N_m$. To this end, we need to introduce more notations. First, for the given $\eta>0$ satisfying (\ref{eq:condition_eta}), define
\begin{eqnarray}
\label{eq:f_eta}
\v f^{x, k}_{\eta}(\mathcal{X}, \widehat{\mathcal{X}}) = \theta_k \left[ \left(\rho^k(\v b; \v s,\widehat{\mathcal{X}}^{-k}, \boldsymbol{\lambda^k}(\mathcal{X}, \widehat{\mathcal{X}})), \v s\in \mathbb{S}, \v b \in \mathbb{A}^k \right)-\mathcal{X}^k\right]
\end{eqnarray}
for $k \in \mathbb{N}$; see \eqref{softmax} for the definition of $\rho^k$. The value of $\v f^{x, k}_{\eta}(\mathcal{X}, \widehat{\mathcal{X}})$ is an $|\mathbb{S}| \times |\mathbb{A}^k|$-dim vector indexed by $(\v s, \v b) \in \mathbb{S} \times \mathbb{A}^k$. Let $\v f^x_{\eta}=(\v f_{\eta}^{x,k}, k \in \mathbb N)^T$. Note that we substitute $\v Q^k_m$ with $\boldsymbol{\lambda^k}(\mathcal{X}, \widehat{\mathcal{X}})$ in $\v h^{x, k}$ (cf. \eqref{eq:h^1}) to define the above $\v f$. Second, using \eqref{eq:h^2}, define $\v h^{\hat x}(\mathcal X,\widehat{\mathcal X}) = \left(\v h^{\hat x, k}(\mathcal X, \widehat{\mathcal X})^T, k \in \mathbb N \right)^{T}$, with $\v h^{\hat x, k}(\mathcal X, \widehat{\mathcal X}) = \left(\theta_k(\mathcal X^j - \widehat{\mathcal X}^{k, j})^T, j \in \mathbb N, \ j \ne k\right)^{T}$.

With the help of all these notations, we may represent \eqref{x-dyn-1} and \eqref{hat_x-dyn-fast-1} by
\begin{eqnarray}
\label{eq:dym_x_hat-x}
\nonumber
\left( \begin{array}{cc}
     & \v X_{m+1}^{k} - \v X_{m}^{k} \\
     & \widehat{\v X}_{m+1}^{-k} - \widehat{\v X}_{m}^{-k}
\end{array} \right)
&=& \frac{1}{cN_m} \cdot
\text{diag}\left(\v D_{\v s_m}^k, (\v D_{\v s_m}^j, j \in \mathbb{N}, j\neq k)
\right)
\left(
\begin{array}{cc}
& \v f_{\eta}^{x, k} (\v X_m, \widehat{\v X}_m) \\
& \v h^{\hat x, k}(\v X_m, \widehat{\v X}_m)
\end{array} \right)\\
&+& \frac{1}{cN_m}\left(
\begin{array}{cc}
& \v M^{x, k}_{m+1} \\
& \v M^{\hat x, k}_{m+1}
\end{array} \right)
+\frac{1}{cN_m}
\left(
\begin{array}{cc}
& \v U^{k}_{m+1} \\
& \v 0
\end{array} \right),
\end{eqnarray}
where $\v M_{m+1}^{\hat{x}, k} = \left(\v M_{m+1}^{\hat x, k, 1}, \cdots, \v M_{m+1}^{\hat x, k, n} \right)^T$ and
\begin{eqnarray*}
\v U^{k}_{m+1} =\theta_k \v D^k_{\v s_m} \left(\rho^k(\v b; \v s,\widehat{\v X}^{-k}_m, \v Q^{k}_m)-\rho^k(\v b; \v s,\widehat{\v X}^{-k}_m, \boldsymbol{\lambda}^{k}_m(\v X_m, \widehat{\v X}_m)): \v b \in \mathbb{A}^k, \v s \in \mathbb{S}\right)^T.
\end{eqnarray*}
In light of the new representation \eqref{eq:dym_x_hat-x}, for any $\mathcal{X} \in \prod_{k=1}^n \mathbb{R}^{\mathbb{S} \times \mathbb{A}^k}$ and $\widehat{ \mathcal{X}} \in \prod_{k=1}^n \prod_{j \neq k} \mathbb{R}^{\mathbb{S} \times \mathbb{A}^j}$ satisfying \eqref{app:x}, we define a new function
\begin{eqnarray*}
\widehat{\Upsilon}(\mathcal{X}, \widehat{\mathcal{X}}, \v s)
&&= \v D_{\v s}\left(\begin{array}{cc}
     & \v f^{x}_{\eta}(\mathcal{X}, \widehat{\mathcal{X}})\\
     & \v h^{\hat x}(\mathcal{X}, \widehat{\mathcal{X}})
\end{array} \right).
\end{eqnarray*}
Here,
\begin{equation*}
\v D_{\v s}=\operatorname{diag}\left((\v D_{\v s}^k)_{k\in\mathbb N},\ (\v D_{\v s}^j)_{k,j\in\mathbb N,\ j\ne k}\right).
\end{equation*}

Part (iv) of Lemma \ref{prop:assumptions} ensures that the state process $\{\v s_m, m \geq 0\}$ driven by $(\mathcal{X}, \widehat{\mathcal{X}}, \boldsymbol{\lambda}(\mathcal{X}, \widehat{\mathcal{X}}))$ admits a unique stationary distribution $v_{\mathcal{X}}$. In it, the scalar $v_{\mathcal{X}}(\v s)$ records the value of this stationary distribution at a particular state $\v s$. We know that $\min_{\v s \in \mathbb{S}}v_{\mathcal{X}}(\v s)>0$. Consider
\begin{equation*}
v_{\mathcal{X}}(\v s)\cdot\v D_{\v s},
\end{equation*}
where $\cdot$ is the multiplication operator between a scalar and a matrix. Through this operation, we change all the diagonal entries of matrix $\v D_{\v s}$ to $v_{\mathcal{X}}(\v s)$. Let $\v V(\mathcal{X}, \widehat{\mathcal{X}})$ be such a matrix that
\begin{equation*}
\v V(\mathcal{X}, \widehat{\mathcal{X}})=\sum_{s \in \mathbb{S}}v_{\mathcal{X}}(\v s)\cdot\v D_{\v s}.
\end{equation*}
Using it, we define the following dynamic system
\begin{equation}
\label{eq:slow_timescale_ode}
\begin{pmatrix}
\dot{\mathcal{X}}\\
\dot{\widehat{\mathcal{X}}}
\end{pmatrix}
= \v V(\mathcal{X}, \widehat{\mathcal{X}})
\begin{pmatrix}
\v f^{x}_{\eta}(\mathcal{X}, \widehat{\mathcal{X}})\\
\v h^{\hat x}(\mathcal{X}, \widehat{\mathcal{X}})
\end{pmatrix}
= \Upsilon(\mathcal{X}, \widehat{\mathcal{X}}).
\end{equation}

We intend to use the asymptotic behavior of dynamic \eqref{eq:slow_timescale_ode} to investigate the convergence properties of the discrete-time system \eqref{eq:dym_x_hat-x}. The key observations are established in the following lemma:
\begin{lem}
\label{lem:step3}
Suppose that Assumption \ref{asm:lyap} holds at a fixed point $(\mathcal{X}^*, \widehat{\mathcal{X}}^*)$ of the dynamic system \eqref{eq:slow_timescale_ode}. Then, we can find a neighborhood $\mathcal{W}$ of $(\mathcal{X}^*, \widehat{\mathcal{X}}^*)$ and a continuous differentiable function $\Phi: \prod_{k=1}^n [0, 1]^{|\mathbb{S}| \times |\mathbb{A}^k|} \times \prod_{k=1}^n [0, 1]^{|\mathbb{S}| \times |\mathbb{A}^k|} \rightarrow \mathbb{R}$ such that\\ (i) $\lambda_1 \left( \|\mathcal{X}-\mathcal{X}^*\|^2 + \|\widehat{\mathcal{X}}-\widehat{\mathcal{X}}^*\|^2 \right) \leq \Phi(\mathcal{X}, \widehat{\mathcal{X}}) \leq \lambda_2 \left( \|\mathcal{X}-\mathcal{X}^*\|^2 + \|\widehat{\mathcal{X}}-\widehat{\mathcal{X}}^*\|^2 \right)$ for some $\lambda_2 > \lambda_1 > 0$;\\ (ii) for any $(\mathcal{X}, \widehat{\mathcal{X}}) \in \mathcal{W}$, let
\begin{equation*}
\dot{\Phi}(\mathcal{X}, \widehat{\mathcal{X}})\stackrel{\textrm{def}}{=}\left\langle\nabla \Phi (\mathcal{X}, \widehat{\mathcal{X}}), \left(\begin{array}{cc}
   \dot{\mathcal{X}}  &  \\
   \dot{\widehat{\mathcal{X}}}  &
\end{array}\right)\right \rangle
=\langle\nabla \Phi (\mathcal{X}, \widehat{\mathcal{X}}),\Upsilon(\mathcal X, \widehat{\mathcal{X}})\rangle.
\end{equation*}
For any given $r$, $\sup_{(\mathcal{X}, \widehat{\mathcal{X}}) \in \mathcal{W}\backslash \mathcal{B}((\mathcal{X}^*, \widehat{\mathcal{X}}^*), r)}\dot{\Phi}(\mathcal{X}, \widehat{\mathcal{X}})\leq B(r)<0$, where $\mathcal{B}((\mathcal{X}^*, \widehat{\mathcal{X}}^*), r)$ is a ball centering at $(\mathcal{X}^*, \widehat{\mathcal{X}}^*)$ with radius $r$, and $B(r)$ is a constant.
\end{lem}

In the sequel, we plan to use Lemma \ref{lem:step3} to show that the sequence $(\v X_m, \widehat{\v X}_m)$ converges to the stationary point $(\mathcal{X}^*, \widehat{\mathcal{X}}^*)$ of the dynamic (\ref{eq:slow_timescale_ode}) with high probability, i.e.,
\begin{eqnarray}
\label{eq:step2_goal}
    \mathbb{P}((\v X_m, \widehat{\v X}_m) \rightarrow (\mathcal{X}^*, \widehat{\mathcal{X}}^*) \ \textrm{as}\ m \rightarrow +\infty)> 1- p,
\end{eqnarray}
for some positive $p$. For this purpose, we will establish the following two facts. First, define an event
\begin{eqnarray*}
\mathcal{E}\stackrel{\textrm{def}}{=}\{(\v X_m, \widehat{\v X}_m) \in \mathcal{W}\ \textrm{for all}\ m\},
\end{eqnarray*}
where $\mathcal W$ is the neighborhood in Lemma \ref{lem:step3}, and we will show that
\begin{eqnarray}
\label{step3_2}
\mathbb{P}((\v X_m, \widehat{\v X}_m) \rightarrow (\mathcal{X}^*, \widehat{\mathcal{X}}^*) \ \textrm{as}\ m \rightarrow +\infty|\mathcal{E})=1.
\end{eqnarray}
Second, we proceed to prove that $\mathbb{P}(\mathcal{E})>1-p$ for the probability level $p$ given at the beginning of the proof. Once the above two can be proved, \eqref{eq:step2_goal} follows because
\begin{eqnarray*}
\mathbb{P}((\v X_m, \widehat{\v X}_m) \rightarrow (\mathcal{X}^*, \widehat{\mathcal{X}}^*) \ \textrm{as}\ m \rightarrow +\infty) &\ge& \mathbb{P}((\v X_m, \widehat{\v X}_m) \rightarrow (\mathcal{X}^*, \widehat{\mathcal{X}}^*) \ \textrm{as}\ m \rightarrow +\infty|\mathcal{E})\mathbb{P}(\mathcal{E})\\
&=&\mathbb{P}(\mathcal{E}) > 1-p.
\end{eqnarray*}

Now, we turn to show the above two facts. Take the local Lyapunov function $\Phi$ in Lemma \ref{lem:step3}; see \eqref{phi} for detailed construction. Given $\v y$ and $\v y'$, by Taylor's expansion theorem with Lagrange remainder, we know
\begin{eqnarray*}
\Phi(\v y')=\Phi(\v y)+\langle\nabla\Phi(\v y), \v y'-\v y\rangle + \frac{1}{2}(\v y'-\v y)^T \v H\left(\v y+\varsigma(\v y' -\v y)\right) (\v y'-\v y)
\end{eqnarray*}
for some $\varsigma \in [0, 1]$, where $\v H\left(\v y+\varsigma(\v y' -\v y)\right)$ is the Hessian matrix of $\Phi$ at $\v y+\varsigma(\v y' -\v y)$. Invoking the construction presented in \eqref{phi}, it is easy to see that the Hessian matrix of $\Phi$ must be bounded. Hence, we can find a sufficiently large $\gamma>0$ such that
\begin{eqnarray}
\label{step3_1}
\Phi(\v y')\le \Phi(\v y)+\langle\nabla\Phi(\v y), \v y'-\v y\rangle + \frac13\gamma\|\v y'-\v y\|^2.
\end{eqnarray}
Applying this inequality to the sequence $\{(\v X_m, \widehat{\v X}_m), m \ge 0\}$ leads to
\begin{eqnarray}
\label{step3_3}
\Phi(\v X_{m+1}, \widehat{\v X}_{m+1})
&\leq & \Phi(\v X_m, \widehat{\v X}_m)
        + \frac{1}{cN_m} \left\langle \nabla \Phi(\v X_m, \widehat{\v X}_m), \left(
        \begin{array}{c}
        \v M^{x}_{m+1} + \v U_{m+1} \\
        \v M^{\hat{x}}_{m+1}
        \end{array} \right)
        \right\rangle\nonumber
        \\
& + & \frac{1}{cN_m} \left\langle \nabla \Phi(\v X_m, \widehat{\v X}_m), \widehat\Upsilon(\v X_m,\widehat{\v X}_m,\v s_m)\right\rangle
      + \frac{\gamma}{c^2N^2_m} \| \widehat\Upsilon(\v X_m,\widehat{\v X}_m,\v s_m)\|^2\nonumber\\
      &+& \frac{\gamma}{c^2N^2_m}\| \v M^{x}_{m+1}\|^2+\frac{\gamma}{c^2N^2_m}\| \v M^{\hat{x}}_{m+1}\|^2+ \frac{\gamma}{c^2N^2_m}\| \v U_{m+1}\|^2.
      \end{eqnarray}

We build the proof of (\ref{step3_2}) by utilizing a technique developed in \cite{d2023} and \cite{mhc2024}. Telescoping (\ref{step3_3}), we have
\begingroup\small
\begin{eqnarray}
\Phi(\v X_m, \widehat{\v X}_m)
&\leq& \Phi(\v X_0, \widehat{\v X}_0) + \sum_{l=0}^{m-1} \frac{1}{cN_l} \left\langle \nabla \Phi(\v X_l, \widehat{\v X}_l),
        \left(
        \begin{array}{c}
        \v M^{x}_{l+1} + \v U_{l+1} \\
        \v M^{\hat{x}}_{l+1}
        \end{array} \right)
        \right\rangle \nonumber\\
&& + \sum_{l=0}^{m-1}\frac{\gamma}{c^2N^2_l} \left(\|\v U_{l+1}\|^2 +\| \v M^{x}_{l+1}\|^2+\| \v M^{\hat{x}}_{l+1}\|^2+ \|\widehat\Upsilon(\v X_l,\widehat{\v X}_l,\v s_l)\|^2 \right) \nonumber\\
&& + \sum_{l=0}^{m-1} \frac{1}{cN_l} \left\langle\nabla \Phi(\v X_l, \widehat{\v X}_l), \widehat\Upsilon(\v X_l,\widehat{\v X}_l,\v s_l)\right\rangle \nonumber\\
&=&\Phi(\v X_0, \widehat{\v X}_0)
+ \textrm{I}_m+\textrm{II}_m+\textrm{III}_m
+\sum_{l=0}^{m-1} \frac{1}{cN_l}\left\langle\nabla \Phi (\v X_l, \widehat{\v X}_l), \Upsilon(\v X_{l}, \widehat{\v X}_{l})+
    \begin{pmatrix}
        \v b^x_{l+1}+\v U_{l+1}\\
        \v b^{\hat x}_{l+1}
    \end{pmatrix} \right\rangle ,\nonumber\\
\label{step3_4}
\end{eqnarray}
\endgroup
where %
\begin{equation}\label{eq:step2_I}
\textrm{I}_m\stackrel{\textrm{def}}{=}\sum_{l=0}^{m-1} \frac{1}{cN_l} \left\langle \nabla \Phi(\v X_l, \widehat{\v X}_l),
        \left(
        \begin{array}{c}
        \widetilde{\v M}^{x}_{l+1} \\
        \widetilde{\v M}^{\hat{x}}_{l+1}
        \end{array} \right)
        \right\rangle
\end{equation}
\begin{equation}\label{eq:step2_II}
\textrm{II}_m=\sum_{l=0}^{m-1}\frac{\gamma}{c^2N_l^2}\left(\|\v U_{l+1}\|^2+\|\v M^x_{l+1}\|^2+\|\v M^{\hat x}_{l+1}\|^2+\|\widehat\Upsilon(\v X_l,\widehat{\v X}_l,\v s_l)\|^2\right),
\end{equation}
and
\begin{equation}\label{eq:step2_III}
\textrm{III}_m=\sum_{l=0}^{m-1}\frac1{cN_l}\left\langle\nabla\Phi(\v X_l,\widehat{\v X}_l),\widehat\Upsilon(\v X_l,\widehat{\v X}_l,\v s_l)-\Upsilon(\v X_l,\widehat{\v X}_l)\right\rangle.
\end{equation}
By Assumption \ref{asm:learning rate}(i), \eqref{eq:bias_x}, \eqref{eq:bias_hat_x}, \eqref{eq:q_tracking}, and the continuity of $\rho$ in the Q-values (see \eqref{softmax}), we obtain
\begin{equation}\label{eq:slow_bias_convergence}
\begin{pmatrix}
\v b^x_{l+1}+\v U_{l+1}\\
\v b^{\hat x}_{l+1}
\end{pmatrix}\longrightarrow0\quad\text{ as }l\to\infty.
\end{equation}
On the event $\mathcal E$, suppose that $\liminf_m\Phi(\v X_m,\widehat{\v X}_m)>0$ and choose $0<a<\liminf_m\Phi(\v X_m,\widehat{\v X}_m)$. Then, for all sufficiently large $l$, we have $\Phi(\v X_l,\widehat{\v X}_l)\ge a$, so by part (i) of Lemma \ref{lem:step3},
\begin{equation*}
\|\v X_l-\mathcal X^*\|^2+\|\widehat{\v X}_l-\widehat{\mathcal X}^*\|^2
\ge\frac{\Phi(\v X_l,\widehat{\v X}_l)}{\lambda_2}\ge\frac a{\lambda_2}.
\end{equation*}
In other words, $(\v X_l,\widehat{\v X}_l)$ therefore belongs to $\mathcal W\backslash\mathcal B((\mathcal X^*,\widehat{\mathcal X}^*),\sqrt{a/\lambda_2})$. Part (ii) of Lemma \ref{lem:step3} then gives
\begin{equation*}
\left\langle\nabla\Phi(\v X_l,\widehat{\v X}_l),\Upsilon(\v X_l,\widehat{\v X}_l)\right\rangle
\le B\left(\sqrt{a/\lambda_2}\right)<0,
\end{equation*}
which, together with \eqref{eq:slow_bias_convergence} and the boundedness of $\nabla\Phi$ on $\mathcal W$, implies that for all sufficiently large $l$,
\begin{equation*}
\left\langle\nabla\Phi(\v X_l,\widehat{\v X}_l),\Upsilon(\v X_l,\widehat{\v X}_l)+\begin{pmatrix}\v b^x_{l+1}+\v U_{l+1}\\\v b^{\hat x}_{l+1}\end{pmatrix}\right\rangle\le\frac12 B\left(\sqrt{a/\lambda_2}\right)<0.
\end{equation*}
Since $\sum_l1/(cN_l)=\infty$, we have
\begin{equation}\label{eq:proof_II_infty}
\sum_{l=0}^{m-1}\frac1{cN_l}\left\langle\nabla\Phi(\v X_l,\widehat{\v X}_l),\Upsilon(\v X_l,\widehat{\v X}_l)+\begin{pmatrix}\v b^x_{l+1}+\v U_{l+1}\\\v b^{\hat x}_{l+1}\end{pmatrix}\right\rangle\longrightarrow-\infty.
\end{equation}

Furthermore, we can establish
\begin{lem}
\label{lem:step3_2}
On the event $\mathcal E$, the following statements hold:
\begin{enumerate}[(i)]
    \item $\textrm{I}_m$ converges almost surely to some finite random variable.
    \item $\textrm{II}_m$ is nondecreasing and bounded above by a positive constant.
    \item $\textrm{III}_m$ converges almost surely to a finite random variable.
\end{enumerate}
\end{lem}

Combining \mbox{\eqref{step3_4}}, \mbox{\eqref{eq:proof_II_infty}}, and Lemma \mbox{\ref{lem:step3_2}}, we know that $\Phi(\v X_m,\widehat{\v X}_m)\to-\infty$ as $m\to\infty$ when $\mathcal E\cap\{\liminf_m\Phi(\v X_m,\widehat{\v X}_m)>0\}$ occurs. On the other hand, $\Phi(\v X_m,\widehat{\v X}_m)\ge0$ for all $m$ on the event $\mathcal E$. Contradiction. Therefore, we have
\begin{equation*}
\mathbb P\left(\mathcal E\cap\left\{\liminf_{m\to\infty}\Phi(\v X_m,\widehat{\v X}_m)=0\right\}\right)=\mathbb P(\mathcal E).
\end{equation*}
and
\begin{equation}\label{eq:step2_liminf_zero}
\mathbb{P}\left(\liminf_{m\rightarrow +\infty}\Phi(\v X_m, \widehat{\v X}_m)=0\Big|\mathcal{E}\right)=1.
\end{equation}
We can enhance this conclusion to the following lemma.
\begin{lem}
\label{lem:step3_3}
\begin{eqnarray*}
\mathbb{P}\left(\lim_{m\rightarrow +\infty}\Phi(\v X_m, \widehat{\v X}_m)=0\Big|\mathcal{E}\right)=1.
\end{eqnarray*}
\end{lem}
Using part (i) of Lemma \ref{lem:step3}, we know that
\begin{eqnarray*}
\|\v X_m - \mathcal{X}^*\|^2 + \|\widehat{\v X}_m - \widehat{\mathcal{X}}^*\|^2 \le \Phi(\v X_m, \widehat{\v X}_m)/\lambda_1 \rightarrow 0,
\end{eqnarray*}
which indicates that \eqref{step3_2} must hold.

We next proceed to show that $\mathbb{P}(\mathcal{E}) \ge 1-p$. From the proof of Lemma \ref{lem:step3}, it is easy to see that we can find a $b>0$ such that $\{\mathcal{X}: \Phi(\mathcal{X}, \widehat{\mathcal{X}}) \le b\} \subseteq \mathcal{W}$. Let
\begin{equation*}
\mathcal{E}'=\{\Phi(\v X_m, \widehat{\v X}_m) \le b\ \textrm{for all}\ m\}.
\end{equation*}
It suffices to prove that $\mathbb{P}(\mathcal{E}')\ge 1-p$. We first establish the following estimate.
\begin{lem}\label{lem:U_cumulative}
There exist constants $c_0\ge1$ and $C_U<\infty$ such that, for all $c\ge c_0$ and $(\v X_0,\widehat{\v X}_0)$ satisfying $\Phi(\v X_0,\widehat{\v X}_0)\le b/4$,
\begin{equation}\label{eq:U_cumulative}
\mathbb E\left[\sum_{l=0}^\infty
\frac{1}{cN_l}
\|\v U_{l+1}\|^2\mathbb I_{\{\Phi(\v X_j,\widehat{\v X}_j)\le b,\ 0\le j\le l\}}\right]\le\frac{C_U}{c}.
\end{equation}
\end{lem}

We claim that
\begin{equation}\label{eq:step3_1}
\mathcal E_{\textrm I}\cap\mathcal E_{\textrm{II}}\cap\mathcal E_{\textrm{III}}
\cap\{\Phi(\v X_0,\widehat{\v X}_0)\le b/4\}\subseteq\mathcal E',
\end{equation}
where
\begin{eqnarray*}
\mathcal E_{\textrm I}&=&\left\{\sup_{m\ge0}\textrm I_m\le b/4\right\},\qquad
\mathcal E_{\textrm{II}}=\left\{\sup_{m\ge0}\textrm{II}_m\le b/4\right\},\\
\mathcal E_{\textrm{III}}&=&\Biggl\{\sup_{m\ge0}\Biggl[\textrm{III}_m+\sum_{l=0}^{m-1}\frac1{cN_l}
\left\langle\nabla\Phi(\v X_l,\widehat{\v X}_l),\Upsilon(\v X_l,\widehat{\v X}_l)+
\begin{pmatrix}\v b^x_{l+1}+\v U_{l+1}\\\v b^{\hat x}_{l+1}\end{pmatrix}\right\rangle\Biggr]\le b/4\Biggr\}.
\end{eqnarray*}
Indeed, on the intersection in \eqref{eq:step3_1}, \eqref{step3_4} gives
\begin{equation}\label{step3_6}
\Phi(\v X_m,\widehat{\v X}_m)
\le\Phi(\v X_0,\widehat{\v X}_0)+b/4+b/4+b/4\le b,\qquad m\ge0.
\end{equation}

We now estimate the probabilities of $\mathcal{E}_{\textrm{I}}$, $\mathcal{E}_{\textrm{II}}$, and $\mathcal{E}_{\textrm{III}}$. Since $\textrm I_m$ is a square-integrable martingale, invoking Kolmogorov's inequality (cf. Corollary 2.1 of \mbox{\citet{hh1980}}) yields
\begin{equation}\label{eq:step2_2}
\begin{aligned}
1-\mathbb P(\mathcal E_{\textrm I})=\mathbb P(\mathcal E_{\textrm I}^c)
\le\lim_{m\to\infty}\frac{\mathbb E\left[\textrm I_m^2\right]}{b^2/16}\le\frac{C_{\textrm{I}}^2}{b^2/16}\sum_{l=0}^\infty\frac1{c^2N_l^2}.
\end{aligned}
\end{equation}
As for $\mathcal E_{\textrm{II}}$, Markov's inequality gives
\begin{equation}\label{eq:step2_3}
\begin{aligned}
1 - \mathbb P (\mathcal E_{\textrm{II}}) = \mathbb P(\mathcal E_{\textrm{II}}^c) \le \lim_{m\to\infty}\frac{\mathbb E\left[\textrm{II}_m\right]}{b/4} \le \frac{\gamma C_{\textrm{II}}}{b/4} \sum_{l=0}^\infty \frac1{c^2N_l^2}.
\end{aligned}
\end{equation}

For the third probability,
\begin{equation*}
\mathbb P (\mathcal E_{\textrm{III}}^c) \le \mathbb P (\mathcal E_{\textrm I}^c) + \mathbb P(\mathcal E_{\textrm{II}}^c) + \mathbb P(\mathcal E_{\textrm I} \cap \mathcal E_{\textrm{II}} \cap \mathcal E_{\textrm{III}}^c).
\end{equation*}
On $\mathcal E_{\textrm I}\cap\mathcal E_{\textrm{II}}\cap\mathcal E_{\textrm{III}}^c$, let
\begin{equation*}
\tau:=\min\Biggl\{j\ge1:\ \textrm{III}_j+\sum_{l=0}^{j-1}\frac1{cN_l}\left\langle\nabla\Phi(\v X_l,\widehat{\v X}_l),\Upsilon(\v X_l,\widehat{\v X}_l)+\begin{pmatrix}\v b^x_{l+1}+\v U_{l+1}\\\v b^{\hat x}_{l+1}\end{pmatrix}\right\rangle>\frac b4\Biggr\}.
\end{equation*}
and define
\begin{equation*}
C_b:=\sum_{l=0}^\infty\frac1{N_l}\sum_{k=1}^n\left|\frac{N_l}{N_l^k}-\theta_k\right|^2.
\end{equation*}
We have $\Phi(\v X_j,\widehat{\v X}_j)\le b$ for every $j<\tau$ when $\Phi(\v X_0,\widehat{\v X}_0)\le b/4$ by \eqref{step3_4}. Furthermore, \eqref{eq:slow_ratio_rate} and Assumption \ref{asm:learning rate}(ii) imply $C_b < \infty$. Note that
\begin{equation*}
\sum_{l=0}^\infty\frac1{cN_l}
\left(\|\v b^x_{l+1}\|^2+\|\v b^{\hat x}_{l+1}\|^2\right)
\le\frac{2nC_b}{c}.
\end{equation*}
By $\nabla\Phi=2\v P(\mathcal X-\mathcal X^*,\widehat{\mathcal X}-\widehat{\mathcal X}^*)^T$, and Young's inequality, we have
\begin{eqnarray*}
\frac b4
&<&\textrm{III}_{\tau}+\sum_{l=0}^{\tau-1}\frac1{cN_l}
\left\langle\nabla\Phi(\v X_l,\widehat{\v X}_l),\Upsilon(\v X_l,\widehat{\v X}_l)+\begin{pmatrix}\v b^x_{l+1}+\v U_{l+1}\\\v b^{\hat x}_{l+1}\end{pmatrix}\right\rangle\\
&\le&\sup_{m\ge0}\left|\sum_{l=0}^{m-1}
\frac{1}{cN_l}
\left\langle\nabla\Phi(\v X_l,\widehat{\v X}_l),\widehat\Upsilon(\v X_l,\widehat{\v X}_l,\v s_l)-\Upsilon(\v X_l,\widehat{\v X}_l)\right\rangle\mathbb I_{\{\Phi(\v X_j,\widehat{\v X}_j)\le b,\ 0\le j\le l\}}\right|\\
&&\quad+4\|\v P\|^2\sum_{l=0}^{\infty}
\frac{1}{cN_l}
\left(\|\v U_{l+1}\|^2+\|\v b^x_{l+1}\|^2+\|\v b^{\hat x}_{l+1}\|^2\right)\mathbb I_{\{\Phi(\v X_j,\widehat{\v X}_j)\le b,\ 0\le j\le l\}}.
\end{eqnarray*}
Markov's inequality, Lemma \ref{lem:U_cumulative}, and \eqref{eq:slow_markov_max} yield
\begin{equation}\label{eq:prob_third_event}
\begin{aligned}
\mathbb P(\mathcal E_{\textrm I}\cap\mathcal E_{\textrm{II}}\cap\mathcal E_{\textrm{III}}^c)
\le\frac4{bc}\left[C_{\textrm{III}}+4\|\v P\|^2(C_U+2nC_b)\right].
\end{aligned}
\end{equation}
and thus,
\begin{equation*}
\mathbb P(\mathcal E_{\textrm{III}}^c)
\le\left(\frac{C_{\textrm{I}}^2}{b^2/16}+\frac{\gamma C_{\textrm{II}}}{b/4}\right)\sum_{l=0}^\infty\frac1{c^2N_l^2}+\frac4{bc}\left[C_{\textrm{III}}+4\|\v P\|^2(C_U+2nC_b)\right].
\end{equation*}
Set
\begin{equation}\label{eq:constant_tilde_C}
\tilde C:=\max\left\{c_0,\;2\left(\frac{C_{\textrm{I}}^2}{b^2/16}+\frac{\gamma C_{\textrm{II}}}{b/4}\right)\sum_{l=0}^\infty\frac1{N_l^2},\;\frac4b\left[C_{\textrm{III}}+4\|\v P\|^2(C_U+2nC_b)\right]\right\}.
\end{equation}
For $(\v X_0,\widehat{\v X}_0)$ satisfying $\Phi(\v X_0,\widehat{\v X}_0)\le b/4$, \eqref{eq:step3_1} and \eqref{eq:condition_c} therefore give
\begin{equation*}
\mathbb P(\mathcal E')
\ge1-\mathbb P(\mathcal E_{\textrm I}^c)-\mathbb P(\mathcal E_{\textrm{II}}^c)-\mathbb P(\mathcal E_{\textrm{III}}^c)
\ge1-\tilde C\left(\frac1{c^2}+\frac1c\right)>1-p.
\end{equation*}

\noindent \textbf{Step III: Establishing the connection with Nash equilibrium}

So far we have shown that $(\v X_m, \widehat{\v X}_m)$ converges to the stationary point $(\mathcal{X}^*, \mathcal{X}^*)$ of the ODE \eqref{eq:slow_timescale_ode} with a high probability. By its functional definition, $\Upsilon(\mathcal{X}^*, \widehat{\mathcal{X}}^*)=0$ implies both $\v f^{x}_{\eta}(\mathcal{X}^*, \widehat{\mathcal{X}}^*)=0$ and $\v h^{\hat x}(\mathcal{X}^*, \widehat{\mathcal{X}}^*)=0$. From the latter, we know that $\widehat{\mathcal{X}}^{*, k, j} = \mathcal{X}^{*, j}$ for $1 \leq k \leq n$ and $j \neq k$; by the former one, for $k=1, \cdots, n$, the $(\v s, \v b)$-element of the vector $\mathcal{X}^{*, k}$ satisfies
\begin{eqnarray}
\label{app:xstar}
\mathcal{X}^{*, k}(\v s, \v b)=\rho^k(\v b; \v s,\mathcal{X}^{*, -k}, \boldsymbol{\lambda^k}
(\mathcal{X}^*)).
\end{eqnarray}
where, for simplicity, we use $\boldsymbol{\lambda^k}(\mathcal{X}^*)$ to denote $\boldsymbol{\lambda^k}(\mathcal{X}^*, \widehat{\mathcal{X}}^*)$.

Using the optimization-based interpretation of $\rho^k$ given by \eqref{entropy_penal}, we know that, for any given $\v s$, $\{\mathcal{X}^{k}(\v s, \v b): \v b \in \mathbb{A}^k\}$ in the probability simplex over $\mathbb{A}^k$, and
\begin{eqnarray*}
&&\sum_{\v b \in \mathbb{A}^k}\mathcal{X}^{*, k}(\v s, \v b) F^k(\v b; \v s,\mathcal{X}^{*, -k}
(\v s), \boldsymbol{\lambda^k}(\mathcal{X}^*)) -\eta\sum_{\v b \in \mathbb{A}^k}\mathcal{X}^{*, k}(\v s, \v b)\log \mathcal{X}^{*, k}(\v s, \v b)\\
&\ge&\sum_{\v b \in \mathbb{A}^k}\mathcal{X}^{k}(\v s, \v b) F^k(\v b; \v s,\mathcal{X}^{*, -k}
(\v s), \boldsymbol{\lambda^k}(\mathcal{X}^*)) -\eta\sum_{\v b \in \mathbb{A}^k}\mathcal{X}^{k}(\v s, \v b)\log \mathcal{X}^{k}(\v s, \v b).
\end{eqnarray*}
By the fact that function $x\log x$, $x \in [0, 1]$, is bounded between $-1/e$ and $0$, we can easily see that
\begin{eqnarray}
\label{step4_1}
&&\sum_{\v b \in \mathbb{A}^k}\mathcal{X}^{*, k}(\v s, \v b) F^k(\v b; \v s,\mathcal{X}^{*, -k}
(\v s), \boldsymbol{\lambda^k}(\mathcal{X}^*))\nonumber\\
&\ge&\sum_{\v b \in \mathbb{A}^k}\mathcal{X}^{k}(\v s, \v b) F^k(\v b; \v s,\mathcal{X}^{*, -k}
(\v s), \boldsymbol{\lambda^k}(\mathcal{X}^*)) -\eta |\mathbb{A}^k|/e\nonumber\\
&\ge&\sum_{\v b \in \mathbb{A}^k}\mathcal{X}^{k}(\v s, \v b) F^k(\v b; \v s,\mathcal{X}^{*, -k}
(\v s), \boldsymbol{\lambda^k}(\mathcal{X}^*)) -(1-\beta)\epsilon,
\end{eqnarray}
where the last inequality is due to \eqref{eq:condition_eta}.

From the discussion in Step I, we know that $\boldsymbol{\lambda^k}(\mathcal{X}^*)$ records the policy value for agent $k$ in the original stochastic game when every agent sticks to the joint policy given by $\mathcal{X}^*$. Therefore, the left-hand side of (\ref{step4_1}) is indeed $v^k_{\mathcal{X}^*}(\v s)$. Plugging the definition of $F^k$ into the right-hand side of (\ref{step4_1}) yields
\begin{eqnarray}
\label{step4_2}
v^k_{\mathcal{X}^*}(\v s)\ge\sum_{\v b \in \mathbb{A}^k}\sum_{\v a^{-k} \in \mathbb{A}^{-k}}
\mathcal{X}^k(\v s, \v b)\left(\prod_{j\neq k} \mathcal{X}^{*, j}(\v s,\v a^{j})\right)\cdot
Q^{*,k}(\v s,\v a^1,...\v a^{k-1},\v b, \v a^{k+1},..., \v a^n)-(1-\beta)\epsilon\nonumber\\
\end{eqnarray}
for all states $\v s \in \mathbb{S}$, where $Q^{*, k}$ is the $Q$-value of the game when all the agents choose to play $\mathcal{X}^*$. Note that
\begin{eqnarray}
\label{step4_3}
&&Q^{*,k}(\v s,\v a^1,...\v a^{k-1},\v b, \v a^{k+1},..., \v a^n)\\
&=&\mathbb{E}\left[r^k(\v s,\v a^1,...\v a^{k-1},\v b, \v a^{k+1},..., \v a^n)\right]+\beta \sum_{\v s^\prime\in
\mathbb{S}}\mathbb{P}(\v s^\prime|\v s,\v a^1,...\v a^{k-1},\v b, \v a^{k+1},..., \v a^n)v^k_{\mathcal{X}^*}
(\v s^\prime)\nonumber.\nonumber
\end{eqnarray}
Substituting (\ref{step4_3}) into the right-hand side of (\ref{step4_2}), we obtain
\begin{eqnarray}
\label{step4_4}
v^k_{\mathcal{X}^*}(\v s)\ge\mathbb{E}\left[r^k(\v s_0)|\v s_0=\v s, (\mathcal{X}^k, \mathcal{X}^{*, -k})\right]+\beta
\mathbb{E}\left[v^k_{\mathcal{X}^*}(\v s')|\v s, (\mathcal{X}^k, \mathcal{X}^{*, -k})\right]-(1-\beta)\epsilon,
\end{eqnarray}
where $\mathbb{E}\left[\cdot|\v s_0=\v s, \mathcal{X}^k, \mathcal{X}^{*, -k}\right]$ represents the expectation of a given random variable under the joint policy $(\mathcal{X}^k, \mathcal{X}^{*, -k})$ and the state $\v s_0$. Iterating using (\ref{step4_4}), we could obtain the following lower bound on $v^k_{\mathcal{X}^*}$:
\begin{eqnarray}
v^k_{\mathcal{X}^*}(\v s)\ge\sum_{t=0}^{+\infty}\beta^t\mathbb{E}\left[r^k_t(\v s_t)|\v s_0=\v s, (\mathcal{X}^k, \mathcal{X}^{*, -k})\right]-\epsilon.
\end{eqnarray}
In other words, we have shown that $\mathcal{X}^*$ constitutes an $\epsilon$-approximate Nash equilibrium of the original stochastic game. Combining with the convergence result obtained in the previous steps, we conclude that the population state and corresponding Q-functions $(\v X_m,\v Q_m)$ will converge with a high probability to the $\epsilon$-approximate Nash equilibrium policy of the multi-agent system and the approximate Nash Q-values.

\subsection{Proofs of Technical Lemmas}
\label{app_sec:proof}
\noindent \textit{Proof of Lemma \ref{prop:assumptions}:}

For (i), since $\v X$ is the policy distribution, we know that the infinity norm is bounded by 1. So $\v X$ is bounded. Similarly, one can check the above condition (i) for the belief $\widehat{\v X}$. We show the boundedness of $\v Q$ by induction. We choose $\|\v Q_0^k\|\le \sup\|r(a,s)\|/(1-\beta)$ and suppose the argument is valid for $m-1$, then we have
\begin{eqnarray*}
\|\v Q_m^k\|&\leq& (1-\alpha_{m-1}^k)\|\v Q_{m-1}^k\|+\alpha_{m-1}^k\left(\sup\|r^k(\v s,\v a)\|+\beta\|\v Q_{m-1}^k\|\right)\\
&\leq&(1-\alpha_{m-1}^k)\frac{\sup\|r(\v s,\v a)\|}{1-\beta}+\alpha_{m-1}^k\left(\sup\|r^k(\v s,\v a)\|+\beta\frac{\sup\|r^k(\v s,\v a)\|}{1-\beta}\right)\\
&=&\frac{\sup\|r^k(\v s,\v a)\|}{1-\beta}.
\end{eqnarray*}

For (ii), it is easy to check that $\widetilde{\v M}_{m+1}^{x, k}, \widetilde{\v M}_{m+1}^{\hat{x}, k, j}, \widetilde{\v M}_{m+1}^{q, k}$ are martingale difference terms. Meanwhile, by Assumption \ref{asm:learning rate} (i) and the boundedness of unit vector, belief $\widehat{\v X}$, reward $r^k$, and $\operatorname{Popu}_m^k$, we know that $\v b_{m+1}^{x,k},\, \v b_{m+1}^{\hat{x}, k, j},\, \v b_{m+1}^{q, k}$ are asymptotically negligible. Furthermore, note that $\| \widetilde{\v M}_{m+1}^{x, k}\| \leq 4 \theta_k$, we have
\begin{eqnarray*}
\sup_{m}\mathbb{E}\left[\| \widetilde{\v M}_{m+1}^{x, k}\|^2 \middle| \mathcal{F}_{m} \right] \le 16 \theta_k^2.
\end{eqnarray*}
Similarly, one can check the boundedness condition for $\widetilde{\v M}_{m+1}^{\hat{x}, k, j}$ using the same argument. For the process of $\widetilde{\v M}_{m+1}^{q, k}$, we know that
\begin{eqnarray*}
\|\widetilde{\v M}^{q, k}_{m+1}\|
\leq 2\vartheta_k \left(\sup|r^k(\v s,\v a)| + (1+\beta) \|\v Q_m^k\|_{\infty} \right),
\end{eqnarray*}
which yields the second argument in (ii).

For (iii), by the definition of function $\v h^{x,k}$, with the boundedness in (i), we can find that the gradient of $\v h^{x,k}$ with respect to $\widehat{\v X}_m^{-k}$ and $\v Q_m^k$ is bounded by $\sup \left\|r^k(\v s, \v a)\right\|/[(1-\beta)\eta]$ and $1/\eta$, respectively. The Lipschitz continuity follows by the Mean Value Theorem. Since $\v h^{\hat x, k, j}$ is linear in $\v X_m^k$ and $\widehat{\v X}_m^k$, its Lipschitz constant is $\theta_k$. One can check the Lipschitz condition for $g^k$ using an argument similar to that for $\v h^{x,k}$.

For (iv), given $\v X = (\v X^k(\v s, \v a^k), \v s \in \mathbb{S}, \v a^k \in \mathbb{A}^k, k=1,\cdots, n)$, the transition probabilities of the Markov process $\{\v s_m\}$ are thereby determined. According to Assumptions \mbox{\ref{asm:finite}} and \mbox{\ref{asm:irreducible}}, this Markov process is finite-state and irreducible, hence condition (iv) follows.

\medskip

\noindent \textit{Proof of Lemma \ref{lem:step3}:}

Assume that the dynamics \eqref{eq:ODE_slow_policy} and \eqref{eq:ODE_slow_belief} admit one stationary point $(\mathcal{X}^*, \widehat{\mathcal{X}}^*)$ and denote by $\v L(\mathcal{X}^*, \widehat{\mathcal{X}}^*)$ the Jacobian matrix of $\Upsilon(\mathcal{X}^*, \widehat{\mathcal{X}}^*)$. By Assumption \ref{asm:lyap}, all the eigenvalues of $\v L(\mathcal{X}^*, \widehat{\mathcal{X}}^*)$ have strictly negative real parts. Hence, we know that there exists a positive definite matrix $\v P$ such that
\begin{eqnarray}
\label{eq:P_1}
    \v P \v L(\mathcal{X}^*, \widehat{\mathcal{X}}^*) + \v L(\mathcal{X}^*, \widehat{\mathcal{X}}^*)^T \v P = - \v I,
\end{eqnarray}
where $\v I$ is an identity matrix (cf. Theorem 3.6 in \citet{khalil1995}). Meanwhile, the minimum and maximum eigenvalues of the matrix $\v P$ are denoted $\lambda_1$ and $\lambda_2$, respectively. The positive definiteness of $\v P$ implies $\lambda_2 \geq \lambda_1>0$.

We consider $\Phi$ satisfying the following formula:
\begin{eqnarray}
    \label{phi}
    \Phi(\mathcal{X}, \widehat{\mathcal{X}})=
    \left(\begin{array}{cc}
         & \mathcal{X} - \mathcal{X}^* \\
         & \widehat{\mathcal{X}} - \widehat{\mathcal{X}}^*
    \end{array}\right)^T \v P \left(\begin{array}{cc}
         & \mathcal{X} - \mathcal{X}^* \\
         & \widehat{\mathcal{X}} - \widehat{\mathcal{X}}^*
    \end{array}\right).
\end{eqnarray}
Obviously, $\Phi(\mathcal{X}, \widehat{\mathcal{X}}) \ge 0$. We can easily check that the first argument of Lemma \ref{lem:step3} holds with $\lambda_1, \lambda_2$.

We rewrite the dynamics as
\begin{eqnarray*}
&\left(\begin{array}{cc}
     \dot{{\mathcal{X}}} & \\
     \dot{\widehat{\mathcal{X}}} &
\end{array}\right) = \v L(\mathcal{X}^*,\widehat{\mathcal{X}}^*)
\left(\begin{array}{cc}
    & \mathcal{X} - \mathcal{X}^* \\
    & \widehat{\mathcal{X}} - \widehat{\mathcal{X}}^*
    \end{array}
\right) + \xi({\mathcal{X}},\widehat{\mathcal{X}}),
\end{eqnarray*}
where
\begin{equation*}
\xi(\mathcal{X},\widehat{\mathcal{X}})\stackrel{\textrm{def}}{=}\Upsilon(\mathcal{X},\widehat{\mathcal{X}})-\v L(\mathcal{X}^*,\widehat{\mathcal{X}}^*)
\begin{pmatrix}
\mathcal{X}-\mathcal{X}^*\\
\widehat{\mathcal{X}}-\widehat{\mathcal{X}}^*
\end{pmatrix}.
\end{equation*}
Since $\Upsilon$ is differentiable at $(\mathcal{X}^*,\widehat{\mathcal{X}}^*)$ with Jacobian $\v L(\mathcal{X}^*,\widehat{\mathcal{X}}^*)$, and $\Upsilon(\mathcal{X}^*,\widehat{\mathcal{X}}^*)=0$, the definition of differentiability yields
\begin{equation*}
\frac{\|\xi(\mathcal{X},\widehat{\mathcal{X}})\|}{\left\|\begin{pmatrix}
\mathcal{X}-\mathcal{X}^*\\
\widehat{\mathcal{X}}-\widehat{\mathcal{X}}^*
\end{pmatrix}\right\|}\longrightarrow0
\quad\text{as }(\mathcal{X},\widehat{\mathcal{X}})\longrightarrow(\mathcal{X}^*,\widehat{\mathcal{X}}^*).
\end{equation*}
Therefore, there exists a $C(r)\downarrow0$ as $r\to0$ such that
\begin{eqnarray}
\label{leq:hx}
\|\xi({\mathcal{X}},\widehat{\mathcal{X}})\|\leq C(r)\left\| \left(\begin{array}{cc}
    & \mathcal{X} - \mathcal{X}^* \\
    & \widehat{\mathcal{X}} - \widehat{\mathcal{X}}^*
    \end{array}
\right) \right\|,\quad \forall \left\| \left(\begin{array}{cc}
    & \mathcal{X} - \mathcal{X}^* \\
    & \widehat{\mathcal{X}} - \widehat{\mathcal{X}}^*
    \end{array}
\right) \right\| < r.
\end{eqnarray}
It is easy to see that $\Phi(\mathcal{X}^*, \widehat{\mathcal{X}}^*)=0$ and $\Phi(\mathcal{X}, \widehat{\mathcal{X}})>0$ for $(\mathcal{X}, \widehat{\mathcal{X}}) \in \mathcal{W}$ but $(\mathcal{X}, \widehat{\mathcal{X}}) \ne (\mathcal{X}^*, \widehat{\mathcal{X}}^*)$. In addition, we have
\begin{eqnarray*}
\dot{\Phi}(\mathcal{X}, \widehat{\mathcal{X}}) &=& \left(\begin{array}{cc}
    & \mathcal{X} - \mathcal{X}^* \\
    & \widehat{\mathcal{X}} - \widehat{\mathcal{X}}^*
    \end{array}
\right)^T \left[\v P\v L(\mathcal{X}^*, \widehat{\mathcal{X}}^*)+\v L(\mathcal{X}^*, \widehat{\mathcal{X}}^*)^T \v P\right]\left(\begin{array}{cc}
    & \mathcal{X} - \mathcal{X}^* \\
    & \widehat{\mathcal{X}} - \widehat{\mathcal{X}}^*
    \end{array}
\right) \\
&& {}+ 2 \left(\begin{array}{cc}
    & \mathcal{X} - \mathcal{X}^* \\
    & \widehat{\mathcal{X}} - \widehat{\mathcal{X}}^*
    \end{array}
\right)^T \v P \xi(\mathcal{X}, \widehat{\mathcal{X}}) \\
&=& -\left\| \left(\begin{array}{cc}
    & \mathcal{X} - \mathcal{X}^* \\
    & \widehat{\mathcal{X}} - \widehat{\mathcal{X}}^*
    \end{array}
\right) \right\|^2 +  2 \left(\begin{array}{cc}
    & \mathcal{X} - \mathcal{X}^* \\
    & \widehat{\mathcal{X}} - \widehat{\mathcal{X}}^*
    \end{array}
\right)^T \v P \xi(\mathcal{X}, \widehat{\mathcal{X}})
\end{eqnarray*}
where the second equality is due to (\ref{eq:P_1}). Therefore, using the inequality (\ref{leq:hx}), we know
\begin{eqnarray*}
\dot{\Phi}(\mathcal{X}, \widehat{\mathcal{X}}) &\leq& -\left\| \left(\begin{array}{cc}
    & \mathcal{X} - \mathcal{X}^* \\
    & \widehat{\mathcal{X}} - \widehat{\mathcal{X}}^*
    \end{array}
\right) \right\|^2 + 2 C(r) \| \v P \| \left\| \left(\begin{array}{cc}
    & \mathcal{X} - \mathcal{X}^* \\
    & \widehat{\mathcal{X}} - \widehat{\mathcal{X}}^*
    \end{array}
\right) \right\|^2, \quad \forall \left\| \left(\begin{array}{cc}
    & \mathcal{X} - \mathcal{X}^* \\
    & \widehat{\mathcal{X}} - \widehat{\mathcal{X}}^*
    \end{array}
\right) \right\| < r.
\end{eqnarray*}
Therefore,
\begin{eqnarray*}
\dot{\Phi}(\mathcal{X}, \widehat{\mathcal{X}})\leq -\left(1 - 2C(r)\|\v P\|\right)\left\| \left(\begin{array}{cc}
    & \mathcal{X} - \mathcal{X}^* \\
    & \widehat{\mathcal{X}} - \widehat{\mathcal{X}}^*
    \end{array}
\right) \right\|^2 < 0,
\end{eqnarray*}
for sufficiently small $r$. Taking $2C(r)\|\v P\|\le1/2$ and shrinking $\mathcal W$ accordingly gives
\begin{equation}\label{eq:phi_dissipation}
\left\langle\nabla\Phi(\mathcal X,\widehat{\mathcal X}),\Upsilon(\mathcal X,\widehat{\mathcal X})\right\rangle
\le-\frac12\left(\|\mathcal X-\mathcal X^*\|^2+\|\widehat{\mathcal X}-\widehat{\mathcal X}^*\|^2\right),\qquad(\mathcal X,\widehat{\mathcal X})\in\mathcal W.
\end{equation}
In other words, we have shown that $\Phi$ is a Lyapunov candidate function of the dynamics \eqref{eq:slow_timescale_ode} for $\mathcal{W}$ according to Definition \ref{app:dfn_Lyapunov}. The second argument in Lemma \ref{lem:step3} follows.

\noindent \textit{Proof of Lemma \ref{lem:step3_2}:} For (i), we work on $\mathcal E$. Note that
\begin{eqnarray*}
&&\sum_{l=0}^{\infty}\mathbb E\left[\left(\frac1{cN_l}\left\langle\nabla\Phi(\v X_l,\widehat{\v X}_l),
\begin{pmatrix}
    \widetilde{\v M}^{x}_{l+1}\\
    \widetilde{\v M}^{\hat x}_{l+1}
\end{pmatrix}
\right\rangle\right)^2\,\middle|\,\mathcal F_l\right]\\
&&\quad\le\sum_{l=0}^{\infty}\frac1{c^2N_l^2}\mathbb E\left[\|\nabla\Phi(\v X_l,\widehat{\v X}_l)\|^2\left\|
\begin{pmatrix}
    \widetilde{\v M}^{x}_{l+1}\\
    \widetilde{\v M}^{\hat x}_{l+1}
\end{pmatrix}\right\|^2\,\middle|\,\mathcal F_l\right].
\end{eqnarray*}
By \eqref{phi} and Lemma \ref{prop:assumptions}(i)--(ii), $\nabla\Phi$ and the martingale differences are bounded. Choose a sufficiently large $C_{\textrm{I}}$, such that, almost surely,
\begin{equation*}
\sum_{l=0}^{\infty}\mathbb{E}\left[\left.\left( \frac{1}{cN_l}\left\langle\nabla\Phi(\v X_l, \widehat{\v X}_l),
\begin{pmatrix}
    \widetilde{\v M}^{x}_{l+1}\\
    \widetilde{\v M}^{\hat x}_{l+1}
\end{pmatrix}
\right\rangle\right)^2
\right| \mathcal F_l
\right] \leq \sum_{l=0}^{\infty} \frac{C^2_{\textrm{I}}}{c^2N^2_l} < \infty,
\end{equation*}
The martingale convergence theorem therefore implies that $\textrm I_m$ converges almost surely to a finite random variable on $\mathcal E$.

For (ii), choose a fixed $C_{\textrm{II}}$ bounding the sum of squared norms in \eqref{eq:step2_II} for all $l$ and all allowed initial values. Then, almost surely,
\begin{equation*}
\textrm{II}_m \leq \sum_{l=0}^{\infty} \frac{\gamma}{c^2N_l^2} C_{\textrm{II}} < \infty.
\end{equation*}
Each term in $\textrm{II}_m$ is nonnegative, so $\textrm{II}_m$ is nondecreasing and has a finite limit.

For (iii), let $\psi_\Phi$ solve
\begin{equation}\label{eq:phi_poisson}
\begin{aligned}
&\psi_\Phi(\mathcal X,\widehat{\mathcal X},\v s)-\sum_{\v s'\in\mathbb S,\v a\in\mathbb A}\mathbb P(\v s'\mid\v s,\v a)\prod_{k=1}^n\mathcal X^k(\v s,\v a^k)\psi_\Phi(\mathcal X,\widehat{\mathcal X},\v s')\\
=&\left\langle\nabla\Phi(\mathcal X,\widehat{\mathcal X}),\widehat\Upsilon(\mathcal X,\widehat{\mathcal X},\v s)-\Upsilon(\mathcal X,\widehat{\mathcal X})\right\rangle,
\end{aligned}
\end{equation}
with $\sum_{\v s\in\mathbb S}v_{\mathcal X}(\v s)\psi_\Phi(\mathcal X,\widehat{\mathcal X},\v s)=0$. By \eqref{eq:slow_timescale_ode}, the right-hand side of \eqref{eq:phi_poisson} has zero $v_{\mathcal X}$-mean. Assumptions \ref{asm:finite} and \ref{asm:irreducible} then imply that \eqref{eq:phi_poisson} has a unique solution, which is bounded and Lipschitz on $\overline{\mathcal W}$, uniformly in $\v s$. We extend $\psi_\Phi$ to a bounded, globally Lipschitz function and define
\begin{equation*}
C_{\textrm{III}}:=2\|\psi_\Phi\|_\infty\left[\left(\sum_{l=0}^\infty\frac1{N_l^2}\right)^{1/2}+\frac1{N_0}\right]+\sqrt{3C_{\textrm{II}}}\operatorname{Lip}(\psi_\Phi)\sum_{l=0}^\infty\frac1{N_l^2},
\end{equation*}
where $\operatorname{Lip}(\psi_\Phi)$ is the Lipschitz constant of the extension of $\psi_\Phi$. On $\mathcal E$, \eqref{eq:phi_poisson} gives
\begin{equation}\label{eq:step2_III_decomposition}
\begin{aligned}
\textrm{III}_m
&=\sum_{l=0}^{m-1}\frac1{cN_l}\left[\psi_\Phi(\v X_l,\widehat{\v X}_l,\v s_{l+1})-\mathbb E\left[\psi_\Phi(\v X_l,\widehat{\v X}_l,\v s_{l+1})\mid\mathcal F_l\right]\right]\\
&\quad+\sum_{l=0}^{m-1}\frac1{cN_l}\left[\psi_\Phi(\v X_l,\widehat{\v X}_l,\v s_l)-\psi_\Phi(\v X_l,\widehat{\v X}_l,\v s_{l+1})\right].
\end{aligned}
\end{equation}
The first sum is an $L^2$-bounded martingale and therefore converges almost surely. For the second sum, summation by parts gives
\begin{equation*}
\begin{aligned}
\sum_{l=0}^{m-1}\frac1{cN_l}\left[\psi_\Phi(\v X_l,\widehat{\v X}_l,\v s_l)-\psi_\Phi(\v X_l,\widehat{\v X}_l,\v s_{l+1})\right]
=&\frac{\psi_\Phi(\v X_0,\widehat{\v X}_0,\v s_0)}{cN_0}-\frac{\psi_\Phi(\v X_{m-1},\widehat{\v X}_{m-1},\v s_m)}{cN_{m-1}}\\
&+\sum_{l=1}^{m-1}\left(\frac1{cN_l}-\frac1{cN_{l-1}}\right)\psi_\Phi(\v X_{l-1},\widehat{\v X}_{l-1},\v s_l)\\
&+\sum_{l=1}^{m-1}\frac1{cN_l}\left[\psi_\Phi(\v X_l,\widehat{\v X}_l,\v s_l)-\psi_\Phi(\v X_{l-1},\widehat{\v X}_{l-1},\v s_l)\right].
\end{aligned}
\end{equation*}
By \eqref{eq:dym_x_hat-x} and the definition of $C_{\textrm{II}}$, we know
\begin{equation}\label{eq:U_policy_increment}
\left\|\begin{pmatrix}
\v X_{l+1}-\v X_l\\
\widehat{\v X}_{l+1}-\widehat{\v X}_l
\end{pmatrix}
\right\|\le\frac{\sqrt{3C_{\textrm{II}}}}{cN_l}.
\end{equation}
Hence, on $\mathcal E$ and for $c\ge1$,
\begin{eqnarray*}
&&\sum_{l=0}^\infty\left|\left(\frac1{cN_{l+1}}-\frac1{cN_l}\right)\psi_\Phi(\v X_l,\widehat{\v X}_l,\v s_{l+1})\right|+\sum_{l=0}^\infty\frac1{cN_{l+1}}\left|\psi_\Phi(\v X_{l+1},\widehat{\v X}_{l+1},\v s_{l+1})-\psi_\Phi(\v X_l,\widehat{\v X}_l,\v s_{l+1})\right|\\
&\le&\frac{\|\psi_\Phi\|_\infty}{cN_0}+\frac{\sqrt{3C_{\textrm{II}}}\operatorname{Lip}(\psi_\Phi)}{c^2}\sum_{l=0}^\infty\frac1{N_l^2}\le\frac{C_{\textrm{III}}}{c}<\infty,
\end{eqnarray*}
and $\psi_\Phi(\v X_{m-1},\widehat{\v X}_{m-1},\v s_m)/(cN_{m-1}) \rightarrow 0$ by boundedness and Lipschitz continuity of $\psi_\Phi$, \eqref{eq:dym_x_hat-x}, and Assumption \ref{asm:learning rate}. Hence the second sum in \eqref{eq:step2_III_decomposition} converges on $\mathcal E$, proving (iii).

\medskip \noindent \textit{Proof of Lemma \ref{lem:step3_3}:} We first note that almost surely on $\mathcal E$, $\textrm I_m$, $\textrm{II}_m$, and $\textrm{III}_m$ converge, \eqref{eq:slow_bias_convergence} holds, and $\liminf_m\Phi(\v X_m,\widehat{\v X}_m)=0$. In the following, we consider the sample paths on which these properties hold. Fix $a>0$. Choose $m$ with $\Phi(\v X_m,\widehat{\v X}_m)\le a$ such that, for every $l\ge m$,
\begin{equation}\label{eq:step3_tail_bounds}
\begin{aligned}
&|\textrm I_l-\textrm I_m|+|\textrm{II}_l-\textrm{II}_m|+|\textrm{III}_l-\textrm{III}_m|\le a,\\
&\frac1{cN_l}\left|\left\langle\nabla\Phi(\v X_l,\widehat{\v X}_l),\Upsilon(\v X_l,\widehat{\v X}_l)+\begin{pmatrix}\v b^x_{l+1}+\v U_{l+1}\\\v b^{\hat x}_{l+1}\end{pmatrix}\right\rangle\right|\le a
\end{aligned}
\end{equation}
and, whenever $\Phi(\v X_l,\widehat{\v X}_l)>a$,
\begin{equation}\label{eq:step3_negative_drift}
\left\langle\nabla\Phi(\v X_l,\widehat{\v X}_l),\Upsilon(\v X_l,\widehat{\v X}_l)+
\begin{pmatrix}
    \v b^x_{l+1}+\v U_{l+1}\\
    \v b^{\hat x}_{l+1}
\end{pmatrix}
\right\rangle\le\frac12 B\!\left(\sqrt{a/\lambda_2}\right)<0.
\end{equation}
Such a choice is possible because Lemma \ref{lem:step3_2} and the boundedness of
\begin{equation*}
\left\langle\nabla\Phi(\v X_l,\widehat{\v X}_l),\Upsilon(\v X_l,\widehat{\v X}_l)+\begin{pmatrix}\v b^x_{l+1}+\v U_{l+1}\\\v b^{\hat x}_{l+1}\end{pmatrix}\right\rangle
\end{equation*}
imply \eqref{eq:step3_tail_bounds} for every sufficiently large $m$. Lemma \ref{lem:step3}, the boundedness of $\nabla\Phi$ on $\mathcal W$, and \eqref{eq:slow_bias_convergence} imply \eqref{eq:step3_negative_drift} for all sufficiently large $l$ with $\Phi(\v X_l,\widehat{\v X}_l)>a$. Finally, \eqref{eq:step2_liminf_zero} provides arbitrarily large $m$ with $\Phi(\v X_m,\widehat{\v X}_m)\le a$.

Recall that \eqref{step3_3}, together with \eqref{eq:step2_I}--\eqref{eq:step2_III}, gives,
\begin{eqnarray*}
\Phi(\v X_{l+1},\widehat{\v X}_{l+1})
&\le&\Phi(\v X_l,\widehat{\v X}_l)+(\textrm I_{l+1}-\textrm I_l)+(\textrm{II}_{l+1}-\textrm{II}_l)+(\textrm{III}_{l+1}-\textrm{III}_l)\\
&&\quad+\frac1{cN_l}\left\langle\nabla\Phi(\v X_l,\widehat{\v X}_l),\Upsilon(\v X_l,\widehat{\v X}_l)+\begin{pmatrix}\v b^x_{l+1}+\v U_{l+1}\\\v b^{\hat x}_{l+1}\end{pmatrix}\right\rangle.
\end{eqnarray*}
In the following, we prove by induction that for every $l\ge m$,
\begin{equation*}
\Phi(\v X_l,\widehat{\v X}_l)\le3a+(\textrm I_l-\textrm I_m)+(\textrm{II}_l-\textrm{II}_m)+(\textrm{III}_l-\textrm{III}_m).
\end{equation*}
The claim holds at $l=m$ by the choice of $m$. Suppose it holds at $l$. If $\Phi(\v X_l,\widehat{\v X}_l)>a$, \eqref{eq:step3_negative_drift} implies
\begin{eqnarray*}
\Phi(\v X_{l+1},\widehat{\v X}_{l+1})
&\le&\Phi(\v X_l,\widehat{\v X}_l)+(\textrm I_{l+1}-\textrm I_l)+(\textrm{II}_{l+1}-\textrm{II}_l)+(\textrm{III}_{l+1}-\textrm{III}_l)\\
&&\le3a+(\textrm I_{l+1}-\textrm I_m)+(\textrm{II}_{l+1}-\textrm{II}_m)+(\textrm{III}_{l+1}-\textrm{III}_m).
\end{eqnarray*}
If $\Phi(\v X_l,\widehat{\v X}_l)\le a$, \eqref{eq:step3_tail_bounds} instead gives
\begin{eqnarray*}
\Phi(\v X_{l+1},\widehat{\v X}_{l+1})
&&\le2a+(\textrm I_{l+1}-\textrm I_l)+(\textrm{II}_{l+1}-\textrm{II}_l)+(\textrm{III}_{l+1}-\textrm{III}_l)\\
&&\le3a+(\textrm I_{l+1}-\textrm I_m)+(\textrm{II}_{l+1}-\textrm{II}_m)+(\textrm{III}_{l+1}-\textrm{III}_m).
\end{eqnarray*}
This completes the induction. Consequently,
\begin{equation*}
0\le\Phi(\v X_l,\widehat{\v X}_l)\le3a+(\textrm I_l-\textrm I_m)+(\textrm{II}_l-\textrm{II}_m)+(\textrm{III}_l-\textrm{III}_m)\le4a,\qquad l\ge m.
\end{equation*}
Therefore, we obtain
\begin{equation*}
0\le\liminf_{l\to\infty}\Phi(\v X_l,\widehat{\v X}_l)\le\limsup_{l\to\infty}\Phi(\v X_l,\widehat{\v X}_l)\le\inf_{a>0}4a=0,
\end{equation*}
and $\Phi(\v X_l,\widehat{\v X}_l)\to0$ almost surely on $\mathcal E$, which proves the lemma.

\medskip \noindent \textit{Proof of Lemma \ref{lem:U_cumulative}:} The Lipschitz continuity of \eqref{softmax} gives, for some $C_0\ge1$,
\begin{equation}\label{eq:U_tracking_bound}
\|\v U_{l+1}\|^2\le C_0^2\|\v Q_l-\boldsymbol\lambda(\v X_l,\widehat{\v X}_l)\|^2.
\end{equation}
Since $\sup_l1/(N_l\alpha_l)<\infty$ by Assumption \ref{asm:learning rate}(iii), to prove \eqref{eq:U_cumulative} it suffices to bound
\begin{equation*}
\mathbb E\left[\sum_{l=0}^\infty
\mathbb I_{\{\Phi(\v X_j,\widehat{\v X}_j)\le b,\ 0\le j\le l\}}
\alpha_l\|\v Q_l-\boldsymbol\lambda(\v X_l,\widehat{\v X}_l)\|^2\right].
\end{equation*}
Consider $\Phi+V$ to obtain this bound, with $\Phi$ from \eqref{phi} and $V$ from Step I. By \eqref{eq:U_policy_increment}, we can choose $c_0\ge1$ and increase $C_0$ so that, whenever $c\ge c_0$ and $\Phi(\v X_l,\widehat{\v X}_l)\le b$, the line segment joining $(\v X_l,\widehat{\v X}_l)$ and $(\v X_{l+1},\widehat{\v X}_{l+1})$ lies in a fixed compact subset of $\mathcal W$, and \eqref{eq:U_local_bounds}--\eqref{eq:U_remainder_bound} and \eqref{eq:fast_markov_bound} hold uniformly in $l$.

The definition of $V$, the Lipschitz continuity of \eqref{softmax}, and $\widehat\Upsilon(\mathcal X^*,\widehat{\mathcal X}^*,\v s)=0$ give
\begin{equation}\label{eq:U_local_bounds}
\begin{aligned}
\|\nabla_{(\mathcal X,\widehat{\mathcal X})}V\|&\le C_0\|\mathcal Q-\boldsymbol\lambda(\mathcal X,\widehat{\mathcal X})\|,\\
\|\widehat\Upsilon(\mathcal X,\widehat{\mathcal X},\v s)\|
&\le C_0\left\|\begin{pmatrix}\mathcal X-\mathcal X^*\\\widehat{\mathcal X}-\widehat{\mathcal X}^*\end{pmatrix}\right\|.
\end{aligned}
\end{equation}
For $\Phi(\v X_l,\widehat{\v X}_l)\le b$ and $c\ge c_0$, applying Taylor's formula to $\Phi+V$ and taking conditional expectations given $\mathcal F_l$, we obtain
\begin{equation}\label{eq:U_conditional_taylor}
\begin{aligned}
&\mathbb E\left[\Phi(\v X_{l+1},\widehat{\v X}_{l+1})+V(\v X_{l+1},\widehat{\v X}_{l+1},\v Q_{l+1})\mid\mathcal F_l\right]-\Phi(\v X_l,\widehat{\v X}_l)-V(\v X_l,\widehat{\v X}_l,\v Q_l)\\
\le & \frac1{cN_l}\left\langle\nabla\Phi+\nabla_{(\mathcal X,\widehat{\mathcal X})}V,
\widehat\Upsilon(\v X_l,\widehat{\v X}_l,\v s_l)+
    \begin{pmatrix}
        \v U_{l+1}\\
        \v0
    \end{pmatrix}\right\rangle +\frac1{cN_l}\left\langle\nabla\Phi+\nabla_{(\mathcal X,\widehat{\mathcal X})}V,
\mathbb E\left[\begin{pmatrix}\v b^x_{l+1}\\\v b^{\hat x}_{l+1}\end{pmatrix}\middle|\mathcal F_l\right]\right\rangle\\
&+\alpha_l\sum_k\left\langle\nabla_{\mathcal Q^k}V, g^k(\v X_l,\widehat{\v X}_l^{-k},\v Q_l^k,\v s_l)+\mathbb E\left[\v b^{q,k}_{l+1}\mid\mathcal F_l\right]\right\rangle +C_0\left(\alpha_l^2+\frac1{c^2N_l^2}\right).
\end{aligned}
\end{equation}
We treat these terms separately.

For the first term, \eqref{phi}, \eqref{eq:phi_dissipation}, \eqref{eq:U_tracking_bound}--\eqref{eq:U_local_bounds}, and Young's inequality give
\begin{eqnarray}
\label{eq:U_cross_terms_bound}
&&\frac1{cN_l}\left\langle\nabla\Phi+\nabla_{(\mathcal X,\widehat{\mathcal X})}V,
\widehat\Upsilon(\v X_l,\widehat{\v X}_l,\v s_l)+
    \begin{pmatrix}
        \v U_{l+1}\\
        \v0
    \end{pmatrix}
    \right\rangle\\
&\le &-\frac1{4cN_l} \left\|\begin{pmatrix}\v X_l - \mathcal X^*\\\widehat{\v X}_l-\widehat{\mathcal X}^* \end{pmatrix}\right\|^2
+ \frac{C_0 + C_0^2}{cN_l}\|\v Q_l - \boldsymbol\lambda(\v X_l, \widehat{\v X}_l)\|^2 + \frac1{c N_l} \left \langle \nabla \Phi, \widehat \Upsilon(\v X_l, \widehat{\v X}_l,\v s_l) - \Upsilon(\v X_l,\widehat{\v X}_l)\right\rangle. \nonumber
\end{eqnarray}
For the second term, \eqref{eq:bias_x}, and \eqref{eq:bias_hat_x} give
\begin{equation}\label{eq:U_slow_ratio_bound}
\frac1{cN_l}\left|\left\langle\nabla\Phi+\nabla_{(\mathcal X,\widehat{\mathcal X})}V, \mathbb E\left[\begin{pmatrix}\v b^x_{l+1}\\\v b^{\hat x}_{l+1}\end{pmatrix}\middle|\mathcal F_l\right]\right\rangle\right| \le \frac{C_0}{cN_l}\sum_k\left|\frac{N_l}{N_l^k}-\theta_k\right|.
\end{equation}
For the third term, \eqref{eq:popu_conditional} and \eqref{eq:lambda} give
\begin{equation*}
\mathbb E\left[\v b^{q,k}_{l+1}\mid\mathcal F_l\right] = \frac1{\vartheta_k}\left(\frac{\alpha_l^k}{\alpha_l} - \vartheta_k\right) g^k(\v X_l,\widehat{\v X}_l^{-k},\v Q_l^k,\v s_l),
\end{equation*}
and $g^k(\mathcal X,\widehat{\mathcal X}^{-k},\boldsymbol{\lambda^k}(\mathcal X,\widehat{\mathcal X}),\v s)=\v0$ for all $k\in\mathbb N$ and $\v s\in\mathbb S$. Since $\nabla_{\mathcal Q}V=2\v O(\mathcal Q-\boldsymbol\lambda)$ and $\sum_k\langle\nabla_{\mathcal Q^k}V,\widehat{\v G}^k\rangle=-\|\mathcal Q-\boldsymbol\lambda(\mathcal X,\widehat{\mathcal X})\|^2$, we have
\begin{eqnarray}
\label{eq:U_fast_ratio_bound}
&&\sum_k\left\langle\nabla_{\mathcal Q^k}V,
g^k(\v X_l,\widehat{\v X}_l^{-k},\v Q_l^k,\v s_l)+\mathbb E\left[\v b^{q,k}_{l+1}\mid\mathcal F_l\right]\right\rangle\\
&\le & - \left(1-C_0\max_k\left|\frac{\alpha_l^k}{\alpha_l}-\vartheta_k\right|\right) \|\v Q_l-\boldsymbol\lambda(\v X_l,\widehat{\v X}_l)\|^2 \nonumber\\
&& {}+ \sum_k \left \langle \nabla_{\mathcal Q^k}V, g^k(\v X_l,\widehat{\v X}_l^{-k}, \v Q_l^k,\v s_l) - \widehat{\v G}^k(\v X_l, \widehat{\v X}_l, \v Q_l) \right \rangle. \nonumber
\end{eqnarray}

By Assumption \ref{asm:learning rate}(i), (iii), there is a fixed integer $m$ such that, for every $l\ge m$ and $c\ge1$,
\begin{equation*}
C_0\max_k\left|\frac{\alpha_l^k}{\alpha_l}-\vartheta_k\right|
+\frac{C_0+C_0^2}{cN_l\alpha_l}\le\frac12.
\end{equation*}
Substituting \eqref{eq:U_cross_terms_bound}--\eqref{eq:U_fast_ratio_bound} into \eqref{eq:U_conditional_taylor} and rearranging, we obtain, for every $n\ge1$ and $c\ge c_0$,
\begin{equation}\label{eq:U_energy_finite}
\begin{aligned}
&\frac12\mathbb E\left[\sum_{l=0}^{n-1}
\mathbb I_{\{\Phi(\v X_j,\widehat{\v X}_j)\le b,\ 0\le j\le l\}}
\alpha_l\|\v Q_l-\boldsymbol\lambda(\v X_l,\widehat{\v X}_l)\|^2\right]\\
\le &C_V+\mathbb E\left[\sum_{l=0}^{n-1}
\frac{1}{cN_l}
\left\langle\nabla\Phi,\widehat\Upsilon(\cdot,\v s_l)-\Upsilon\right\rangle\mathbb I_{\{\Phi(\v X_j,\widehat{\v X}_j)\le b,\ 0\le j\le l\}}\right]\\
&+\mathbb E\left[\sum_{l=0}^{n-1}
\mathbb I_{\{\Phi(\v X_j,\widehat{\v X}_j)\le b,\ 0\le j\le l\}}
\alpha_l\sum_k\left\langle\nabla_{\mathcal Q^k}V,g^k(\cdot,\v s_l)-\widehat{\v G}^k\right\rangle\right],
\end{aligned}
\end{equation}
where we use the fact that the indicator $\mathbb I_{\{\Phi(\v X_j,\widehat{\v X}_j)\le b,\ 0\le j\le l\}}$ is nonincreasing in $l$, and $\Phi(\v X_{l+1},\widehat{\v X}_{l+1})+V(\v X_{l+1},\widehat{\v X}_{l+1},\v Q_{l+1})\ge0$ whenever $\Phi(\v X_l,\widehat{\v X}_l)\le b$. And the constant $C_V$ satisfies
\begin{equation}\label{eq:U_remainder_bound}
\begin{aligned}
&\Phi(\v X_0,\widehat{\v X}_0)+V(\v X_0,\widehat{\v X}_0,\v Q_0)
+C_0\sum_{l=0}^{m-1}\left(\alpha_l+\frac1{N_l}\right)+C_0\sum_{l=0}^\infty\left[\alpha_l^2+\frac1{N_l^2}+\frac1{N_l}\sum_k\left|\frac{N_l}{N_l^k}-\theta_k\right|\right]\le C_V.
\end{aligned}
\end{equation}
Such a constant exists by Assumption \ref{asm:learning rate}(ii), \eqref{eq:slow_ratio_rate}, and boundedness of the initial values.

For the first expectation on the right-hand side of \eqref{eq:U_energy_finite}, use $\psi_\Phi$ and $C_{\textrm{III}}$ from the proof of Lemma \ref{lem:step3_2}(iii). Doob's inequality and summation by parts in \eqref{eq:step2_III_decomposition} give
\begin{equation}\label{eq:slow_markov_max}
\begin{aligned}
&\mathbb E\left[\sup_{n\ge0}\left|
\sum_{l=0}^{n-1}\frac{1}{cN_l}
\left\langle \nabla\Phi(\v X_l,\widehat{\v X}_l),
\widehat\Upsilon(\v X_l,\widehat{\v X}_l,\v s_l) - \Upsilon(\v X_l,\widehat{\v X}_l) \right\rangle \mathbb I_{\{\Phi(\v X_j, \widehat{\v X}_j)\le b,\ 0\le j\le l\}} \right|\right]\\
\le &\frac{2\|\psi_\Phi\|_\infty}{c}\left[\left(\sum_{l=0}^\infty\frac1{N_l^2}\right)^{1/2}+\frac1{N_0}\right]
+\frac{\sqrt{3C_{\textrm{II}}}\operatorname{Lip}(\psi_\Phi)}{c^2}\sum_{l=0}^\infty\frac1{N_l^2}\le\frac{C_{\textrm{III}}}{c}.
\end{aligned}
\end{equation}
For the second, define $\psi_V$ by
\begin{equation}\label{eq:V_poisson}
\begin{aligned}
&\psi_V(\mathcal X,\widehat{\mathcal X},\mathcal Q,\v s) -\sum_{\v s',\v a}\mathbb P(\v s'\mid\v s,\v a) \prod_k\mathcal X^k(\v s,\v a^k) \psi_V(\mathcal X,\widehat{\mathcal X},\mathcal Q,\v s')\\
= &\sum_k\left\langle\nabla_{\mathcal Q^k}V, g^k(\mathcal X,\widehat{\mathcal X}^{-k},\mathcal Q^k,\v s) -\widehat{\v G}^k(\mathcal X,\widehat{\mathcal X},\mathcal Q)\right\rangle,
\end{aligned}
\end{equation}
with $\sum_{\v s}v_{\mathcal X}(\v s)\psi_V(\mathcal X,\widehat{\mathcal X},\mathcal Q,\v s)=0$. As in the construction of $\psi_\Phi$ in the proof of Lemma \ref{lem:step3_2}(iii), take a bounded Lipschitz extension of the solution of \eqref{eq:V_poisson}. Moreover, \eqref{q-dyn-fast} and \eqref{eq:U_policy_increment} give
\begin{eqnarray*}
&&\sum_{l=1}^\infty\alpha_l\mathbb I_{\{\Phi(\v X_j,\widehat{\v X}_j)\le b,\ 0\le j\le l\}}
\left(\|\v Q_l-\v Q_{l-1}\|+\|\v X_l-\v X_{l-1}\|+\|\widehat{\v X}_l-\widehat{\v X}_{l-1}\|\right)\\
&\le & C_0\sum_{l=1}^\infty\alpha_l\left(\alpha_{l-1}+\frac1{cN_{l-1}}\right)
\le C_0\left[\sum_{l=0}^\infty\alpha_l^2+\frac1c\sum_{l=0}^\infty\frac{\alpha_l}{N_l}\right].
\end{eqnarray*}
We therefore have
\begin{equation}\label{eq:fast_markov_bound}
\begin{aligned}
&\sup_{n\ge1}\left|\mathbb E\left[\sum_{l=0}^{n-1}
\mathbb I_{\{\Phi(\v X_j,\widehat{\v X}_j)\le b,\ 0\le j\le l\}}
\alpha_l\sum_k\left\langle\nabla_{\mathcal Q^k}V,
 g^k(\cdot,\v s_l)-\widehat{\v G}^k\right\rangle\right]\right|\\
\le & C_0\left[\alpha_0+\sum_l\alpha_l^2+\frac1c\sum_l\frac{\alpha_l}{N_l}\right].
\end{aligned}
\end{equation}

Combining \eqref{eq:U_energy_finite}, \eqref{eq:slow_markov_max}, and \eqref{eq:fast_markov_bound} and applying monotone convergence yields
\begin{equation}\label{eq:Q_energy}
\begin{aligned}
\mathbb E\left[\sum_{l=0}^\infty
\frac{1}{cN_l}
\|\v Q_l-\boldsymbol\lambda(\v X_l,\widehat{\v X}_l)\|^2\mathbb I_{\{\Phi(\v X_j,\widehat{\v X}_j)\le b,\ 0\le j\le l\}}\right]
\le \frac{C_U}{cC_0^2}.
\end{aligned}
\end{equation}
where the constant $C_U < \infty$ is given by
\begin{equation*}
C_U:=2C_0^2\sup_l\frac1{N_l\alpha_l}\left\{C_V+C_0\left[\alpha_0+\sum_l\alpha_l^2+\sum_l\frac{\alpha_l}{N_l}\right]+C_{\textrm{III}}\right\}.
\end{equation*}
Finally, \eqref{eq:U_tracking_bound} and \eqref{eq:Q_energy} give
\begin{equation*}
\mathbb E\left[\sum_{l=0}^\infty
\frac{1}{cN_l}\|\v U_{l+1}\|^2\mathbb I_{\{\Phi(\v X_j,\widehat{\v X}_j)\le b,\ 0\le j\le l\}}\right]
\le\frac{C_U}{c},
\end{equation*}
which proves \eqref{eq:U_cumulative}.

\section{Supplementary Material for Numerical Experiments }
\subsection{Bertrand Oligopoly Competition with More Actions}
\label{sec:PD_moreactions}
In this section, we extend the 2-player Bertrand oligopoly game from Section \ref{sec:pd} to include larger action spaces.

The action space is constructed by discretizing the price interval $[p_N, p_M]$ into $|\mathbb A^1| = |\mathbb A^2|$ evenly spaced grid points. Each action corresponds to selecting one price from this grid. The AD and GT policies are defined analogously to those in Table \ref{tab:nash_PD}. We run 500 sample paths, each with $T=500,000$ episodes. Table~\ref{tab:PD_moreactions} reports the discounted extra-profit index $\tilde \Delta_\beta$ as in Table \ref{tab:PD_moreagents}. Across all initializations, collusive profits decline as the number of feasible price levels grows, consistent with the pattern in Table~\ref{tab:PD_moreagents}.

\begin{table}[!ht]
\centering
\begin{tabular}{@{}cccccc@{}}
\toprule
 & \multicolumn{4}{c}{Initial Policies} \\ \cmidrule(lr){2-5}
& $\theta=0.6$ & $\theta=0.7$ & $\theta=0.8$ & $\theta=0.9$ \\
\midrule
2 actions & 0.16\% & 0.45\% & 20.37\% & 24.86\% \\
3 actions & 0.15\% & 0.20\% & 0.27\% & 7.06\% \\
5 actions & 0.10\% & 0.14\% & 0.19\% & 0.47\% \\
10 actions & 0.04\% & 0.06\% & 0.09\% & 0.18\% \\
\bottomrule
\end{tabular}
\caption{Discounted extra-profit index $\tilde \Delta_\beta$ for different number of actions and different $\theta$. The other learning parameters are identical to Table \ref{tab:PD_moreagents}.}
\label{tab:PD_moreactions}
\end{table}

\subsection{Additional Results for Algorithm Market-Making Experiments}
\label{sec:amm_nomemory_appendix}

In this appendix, we report the experimental parameters and additional benchmark results for the AMM specification without lagged-price states, and visualize the learning process of average greedy prices under different parameter configurations in the state-dependent setting. These results complement Section~\ref{subsec:AMMs} by documenting the no-lagged-state benchmark and its comparison with Q-learning.

\paragraph{Experimental parameters}

Table~\ref{tab:model_parameters} summarizes the model and algorithm parameters used in the AMM experiments.

\begin{table}[!ht]
\centering
\small
\renewcommand{\arraystretch}{1.05}
\setlength{\tabcolsep}{6pt}
\begin{tabular*}{\textwidth}{@{\extracolsep{\fill}} l c l c @{}}
\toprule
\multicolumn{2}{c}{\textbf{Model parameters}} & \multicolumn{2}{c}{\textbf{Algorithm parameters}} \\
\cmidrule(r){1-2}\cmidrule(l){3-4}
\textbf{Parameter} & \textbf{Value} & \textbf{Parameter} & \textbf{Value} \\
\midrule
High payoff $v_H$                         & $4$
& Fast scale $\alpha_m$                   & $(100+m)^{-0.55}$ \\

High-state probability $\mu_H$            & $0.5$
& Slow scale $1/N_m$                      & $(100+m)^{-0.65}$ \\

Low payoff $v_L$                          & $0$
& Number of experiments $K$               & $100$ \\

Low-state probability $\mu_L$             & $0.5$
& Number of updates $T$                   & $500000$ \\

Number of dealers $N$                     & $2$
& Disturbance s.d.\ $\eta$                & $0.001$ \\

Offer price set                           & $\{1,2,\ldots,15\}$
& Initial Q-values $Q_0$                  & $[0,10]$ \\

Private valuation mean $\mu$              & $0$
&                                          &  \\

Private valuation s.d.\ $\sigma$          & $5$
&                                          &  \\
\bottomrule
\end{tabular*}
\caption{Parameters of the market maker model and the learning algorithm}
\label{tab:model_parameters}
\end{table}

\paragraph{Benchmark dynamics without lagged-price states}

\begin{figure}[!htbp]
  \centering
  \begin{subfigure}[b]{0.47\textwidth}
    \centering
    \includegraphics[width=\linewidth]{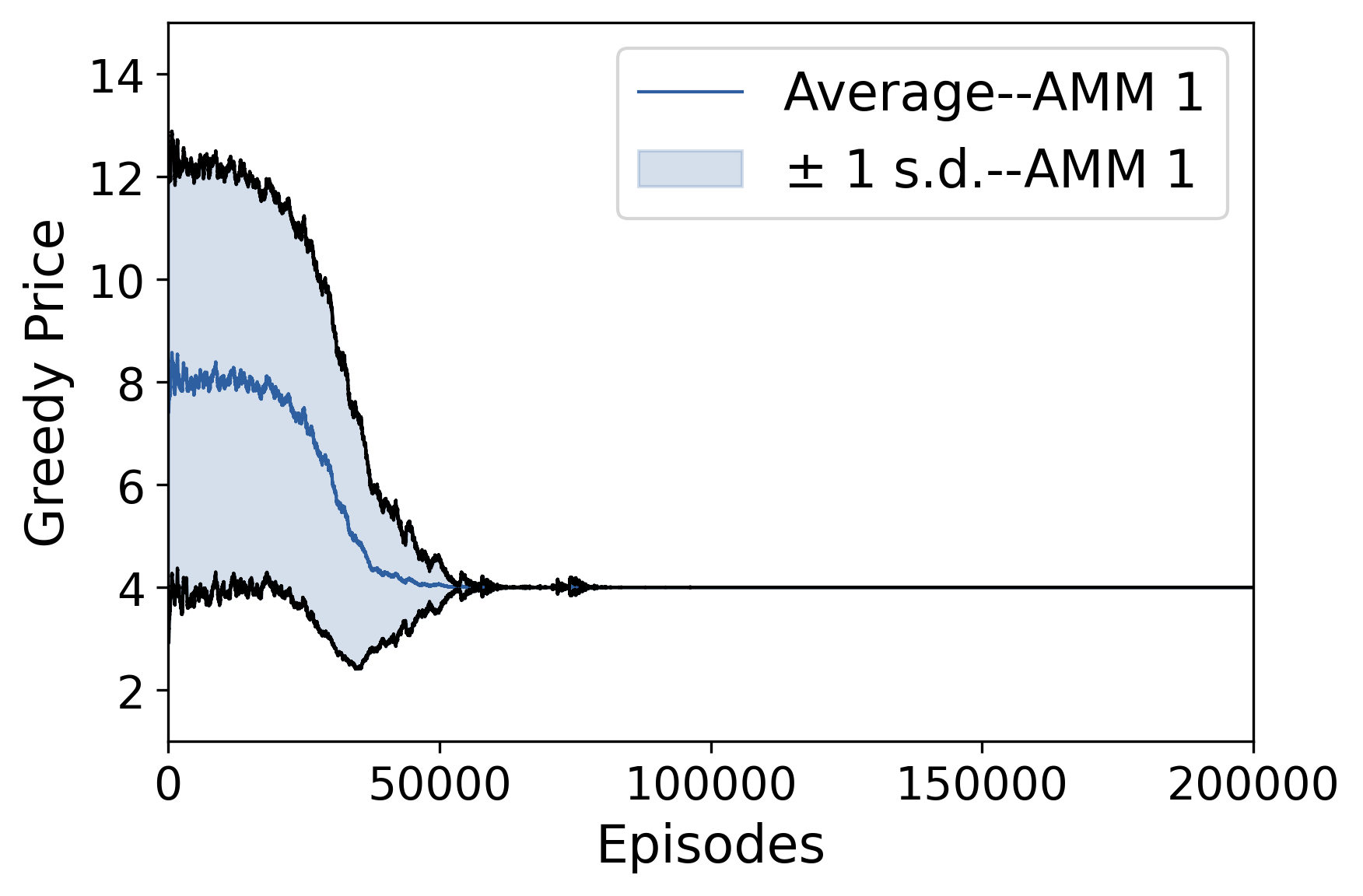}
    \caption{Our MARL: Greedy price of AMM 1 over episode}
    \label{fig:duopoly-greedy-price1-MARL}
  \end{subfigure}\hspace{.025\linewidth}
  \begin{subfigure}[b]{0.47\textwidth}
    \centering
    \includegraphics[width=\linewidth]{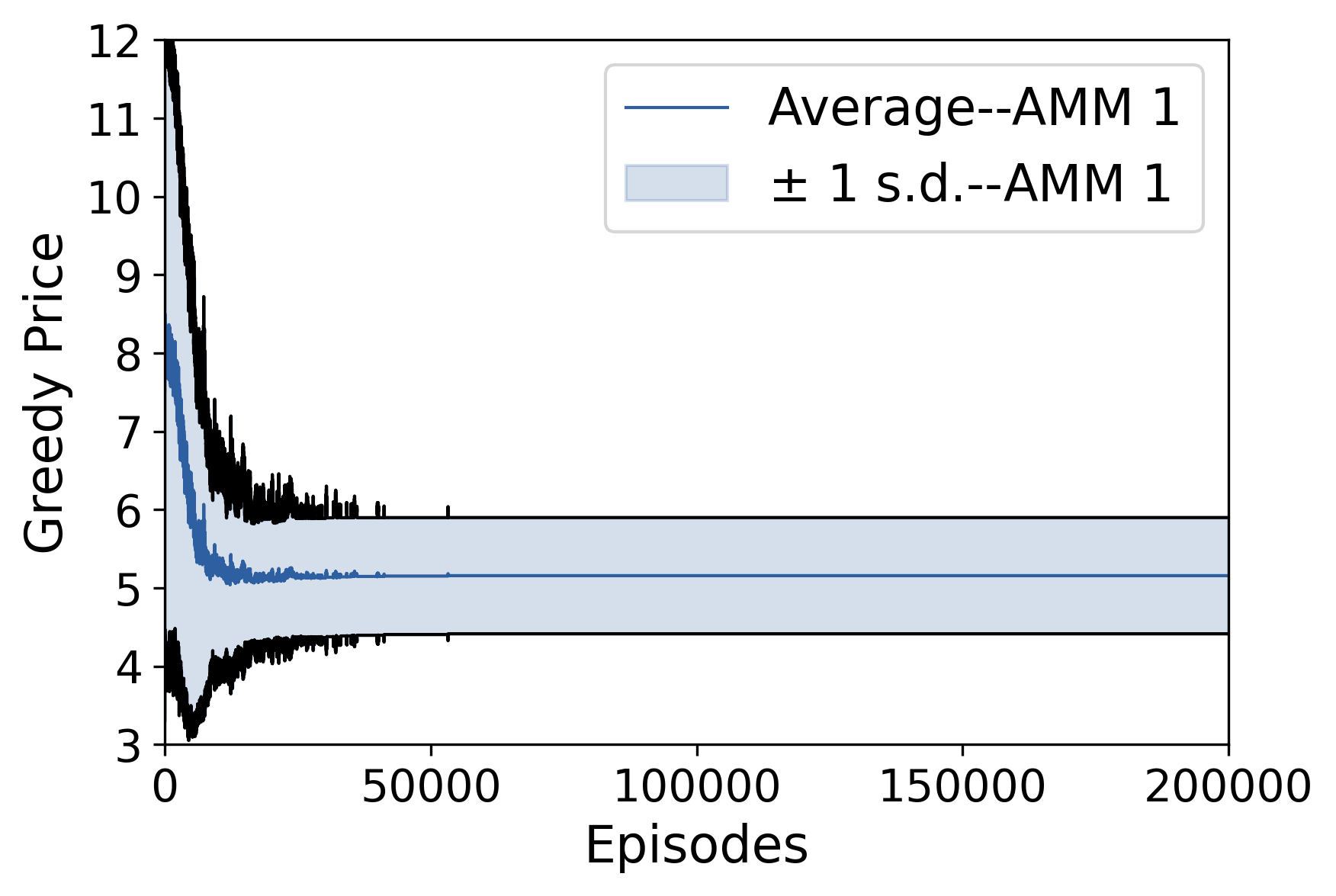}
    \caption{Q-learning: Greedy price of AMM 1 over episode}
    \label{fig:duopoly-greedy-price1-Colliard}
  \end{subfigure}\par\medskip
  \begin{subfigure}[b]{0.47\textwidth}
    \centering
    \includegraphics[width=\linewidth]{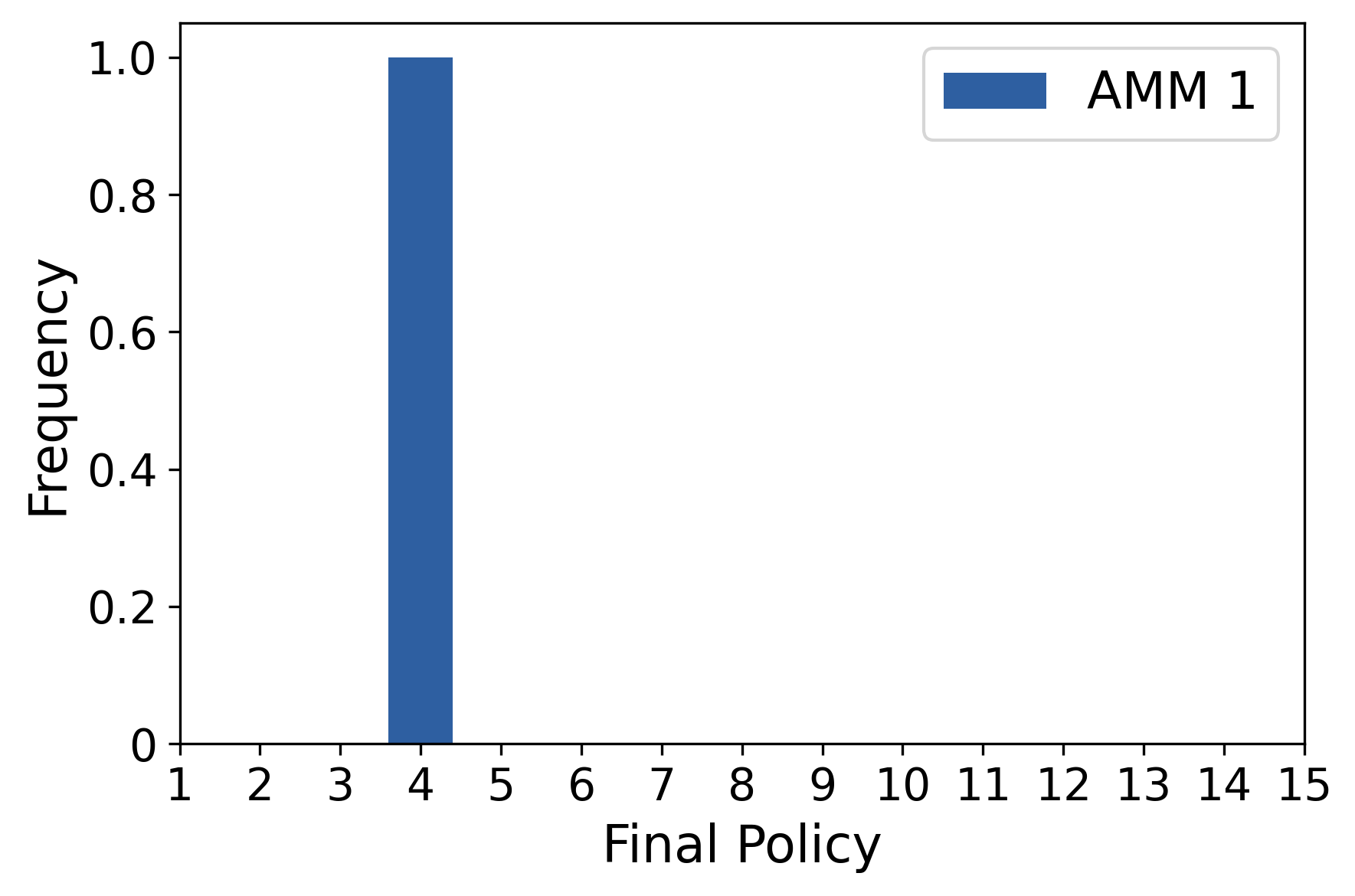}
    \caption{Our MARL: Final policy distribution of AMM 1}
    \label{fig:duopoly-policy-distribution}
  \end{subfigure}\hspace{.025\linewidth}
  \begin{subfigure}[b]{0.47\textwidth}
    \centering
    \includegraphics[width=\linewidth]{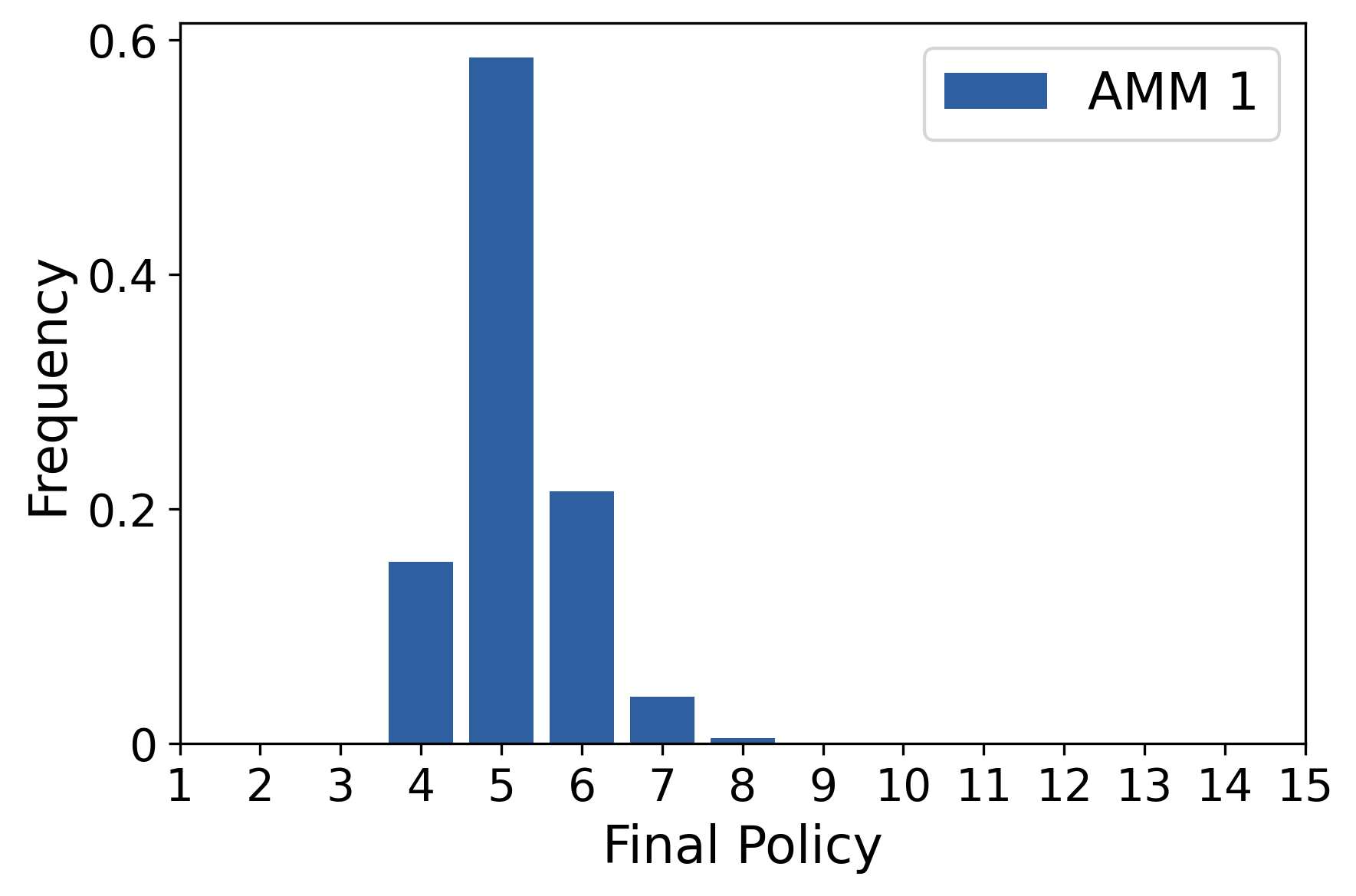}
    \caption{Q-learning: Final policy distribution of AMM 1}
    \label{fig:duopoly-policy-distribution-Qlearning}
  \end{subfigure}
  \caption{Greedy-price dynamics and final-policy distribution in the no-lagged-state environment: panels (a) and (b) report the average greedy price and the corresponding one-standard-deviation band of AMM 1 over episodes; panels (c) and (d) report the average final policy distribution of AMM 1 across 100 experiments.}
  \label{fig:duopoly-greedy-price and final-policy-distribution}
\end{figure}

In the no-lagged-state setting, current pricing does not condition on past quotes, although dealers still update beliefs, Q-values, and policies over time while strategically responding to the opponent. We use the discrete action space $\{1,2,\cdots,15\}$. Table~\ref{tab:nash_equilibrium_sigma_delta} reports the relevant static benchmark under different values of $\sigma$ and $\Delta v$, and Figure~\ref{fig:duopoly-greedy-price and final-policy-distribution} compares the greedy-price dynamics and final-policy distributions generated by our algorithm and Q-learning in the no-lagged-state environment.

\begin{table}[!ht]
\centering
\small
\begin{tabular*}{\textwidth}{@{\extracolsep{\fill}} lccccc @{}}
\toprule
\multicolumn{6}{c}{\textbf{Panel A: Nash equilibrium for different $\sigma$}} \\
\midrule
$\sigma$ & 0.5 & 1 & 3 & 5 & 7 \\
G-M price (Continuous) & 4.00 & 4.00 & 3.24 & 2.68 & 2.47 \\
G-M price (Discrete) & 4.00 or 5.00 & 4.00 or 5.00 & 4.00 & 3.00 or 4.00 & 3.00 or 4.00 \\
\midrule
\multicolumn{6}{c}{\textbf{Panel B: Nash equilibrium for different $\Delta v$}} \\
\midrule
$\Delta v$ & 0 & 2 & 4 & 6 & 8 \\
G-M price (Continuous) & 2.00 & 2.16 & 2.68 & 3.65 & 5.02 \\
G-M price (Discrete) & 2.00 or 3.00 & 3.00 & 3.00 or 4.00 & 4.00 or 5.00 & 6.00 \\
\bottomrule
\end{tabular*}
\caption{Glosten-Milgrom (G-M) prices (both continuous and discrete) under different values of $\sigma$ and $\Delta v$. We fix $\sigma=5$ when varying $\Delta v$, and $\Delta v=4$ when varying $\sigma$.}
\label{tab:nash_equilibrium_sigma_delta}
\end{table}

In the absence of lagged-price states, MARL converges to the static competitive benchmark, whereas Q-learning can remain at supra-competitive prices. Relative to this benchmark, Figure~\ref{fig:duopoly-state-baseline-example} shows that once lagged quotes enter the policy, supra-competitive pricing is no longer explained solely by noisy one-shot learning, but also by state transitions and continuation values. This result isolates the algorithmic difference that underlies the state-dependent results in the main text.

\paragraph{The impact of liquidity shock ($\sigma$) in the no-lagged-state environment}

\begin{figure}[!htbp]
  \centering
  \begin{subfigure}[b]{0.35\textwidth}
    \centering
    \includegraphics[width=\linewidth]{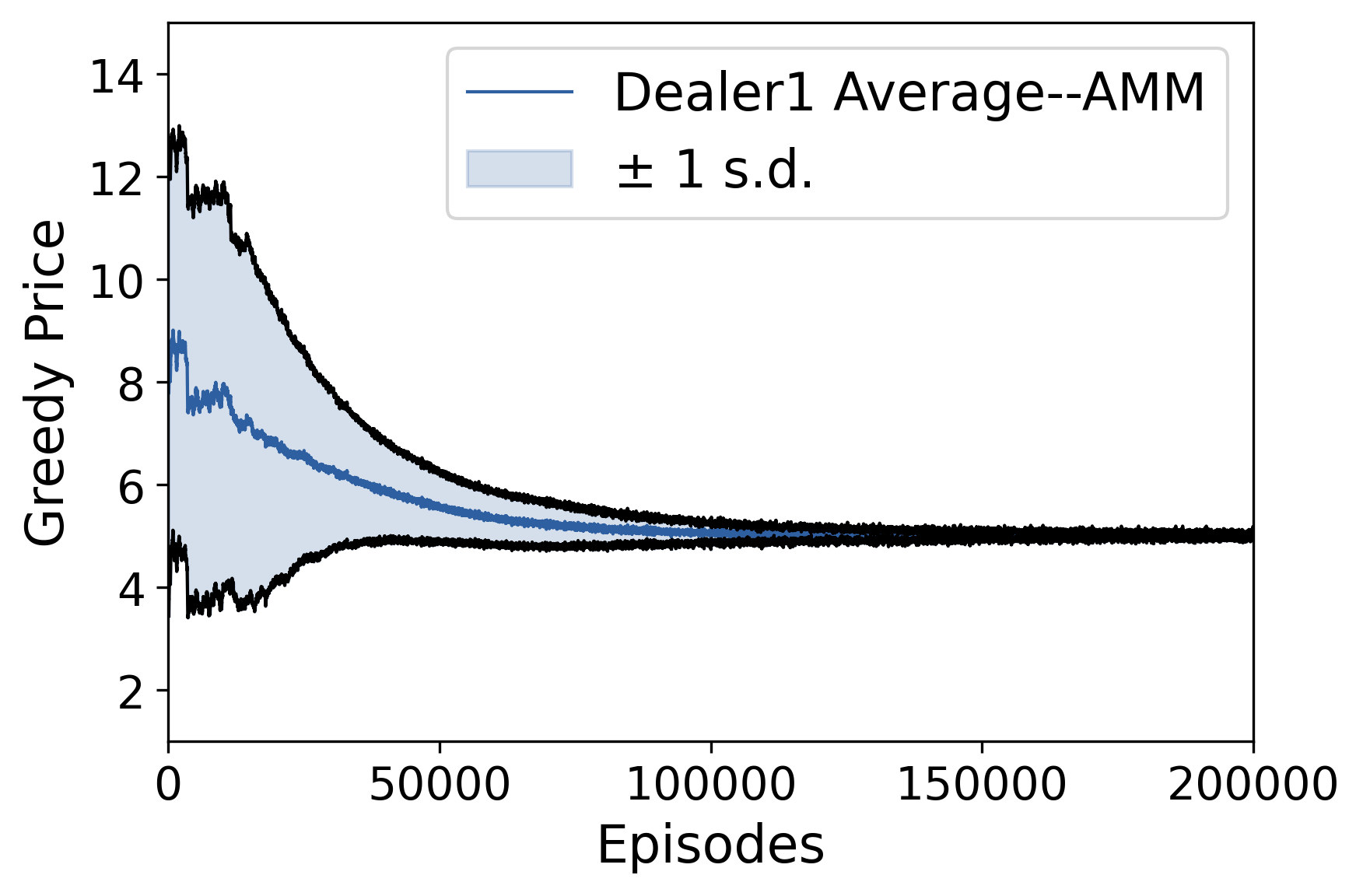}
    \caption{Our MARL: $\sigma = 0.5$}
    \label{fig:duopoly-greedy-price1-sigma0.5-analysis}
  \end{subfigure}\hspace{.025\linewidth}
  \begin{subfigure}[b]{0.35\textwidth}
    \centering
    \includegraphics[width=\linewidth]{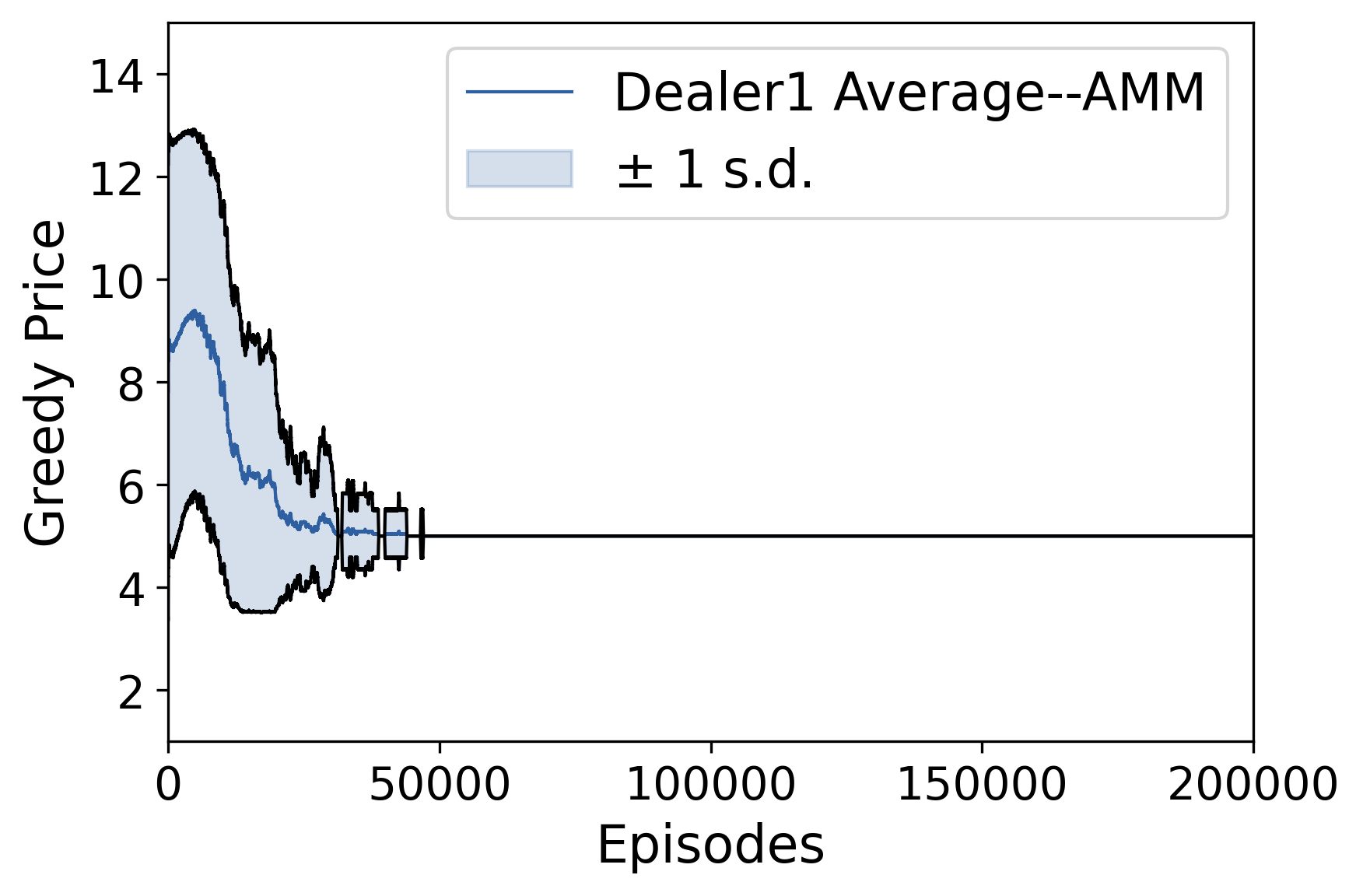}
    \caption{Q-learning: $\sigma = 0.5$}
    \label{fig:duopoly-qlearning-greedy-price1-sigma0.5-analysis}
  \end{subfigure}\par\medskip
  \begin{subfigure}[b]{0.35\textwidth}
    \centering
    \includegraphics[width=\linewidth]{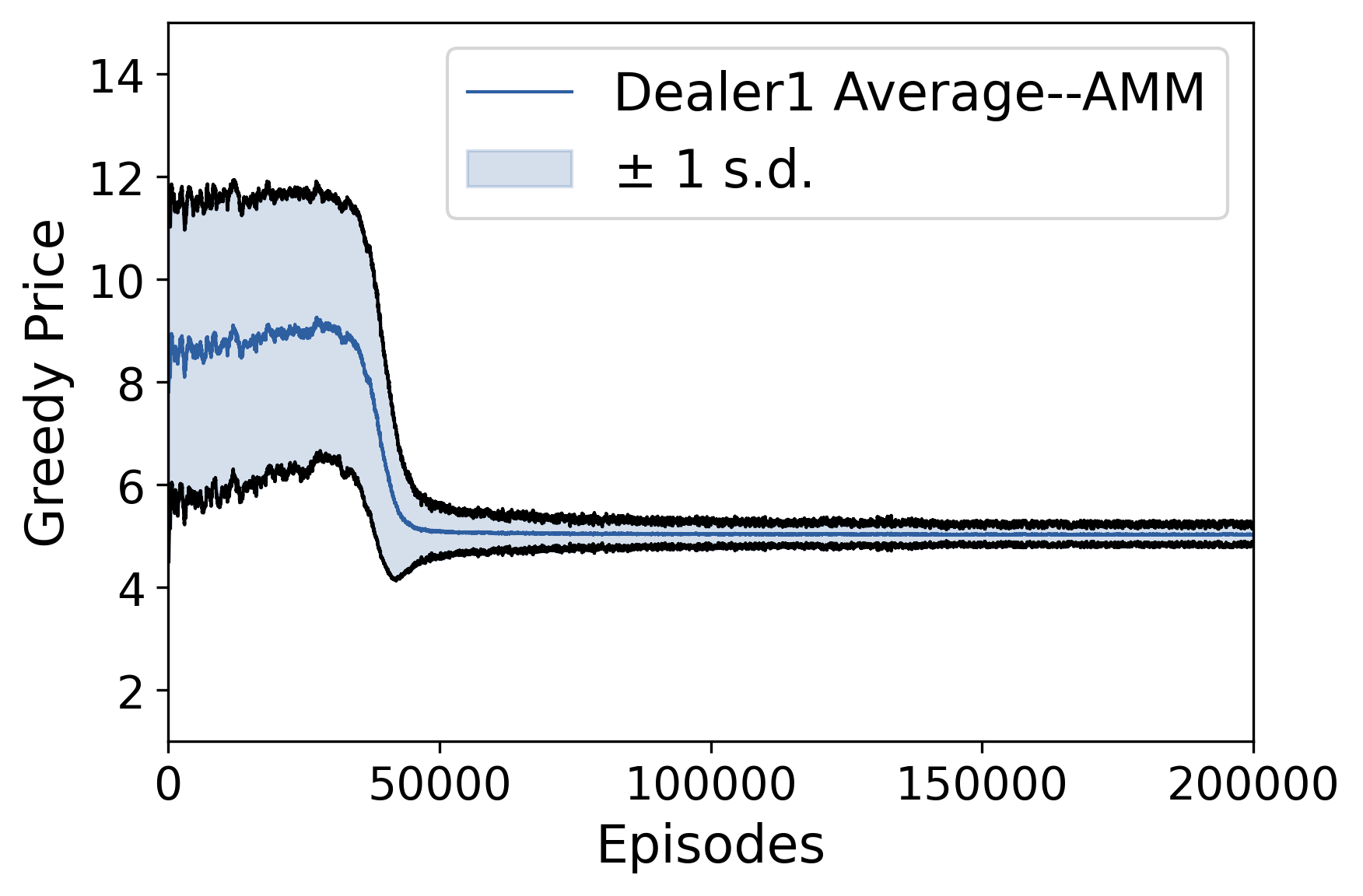}
    \caption{Our MARL: $\sigma = 1$}
    \label{fig:duopoly-greedy-price1-sigma1-analysis}
  \end{subfigure}\hspace{.025\linewidth}
  \begin{subfigure}[b]{0.35\textwidth}
    \centering
    \includegraphics[width=\linewidth]{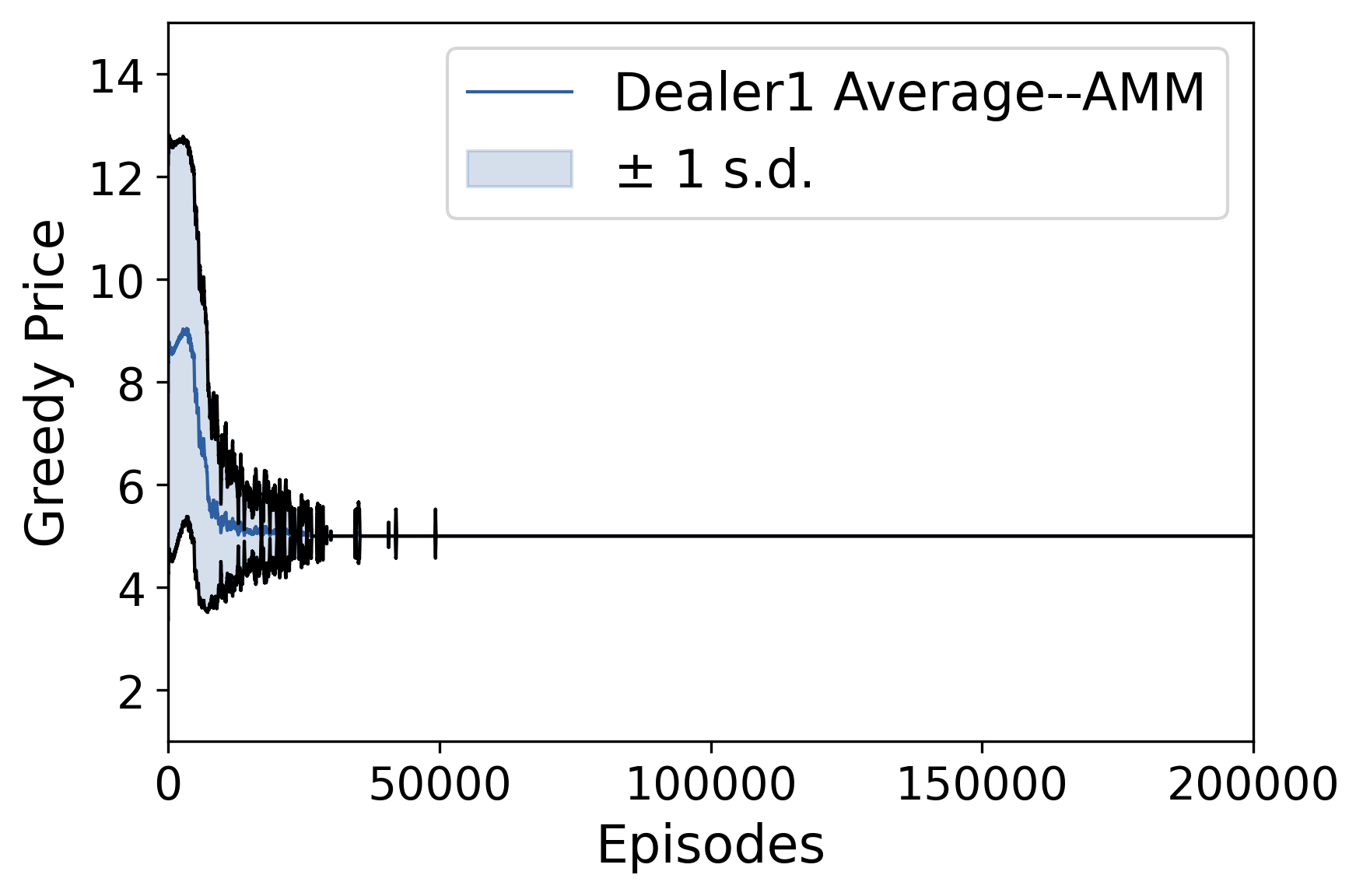}
    \caption{Q-learning: $\sigma = 1$}
    \label{fig:duopoly-qlearning-greedy-price1-sigma1-analysis}
  \end{subfigure}\par\medskip
  \begin{subfigure}[b]{0.35\textwidth}
    \centering
    \includegraphics[width=\linewidth]{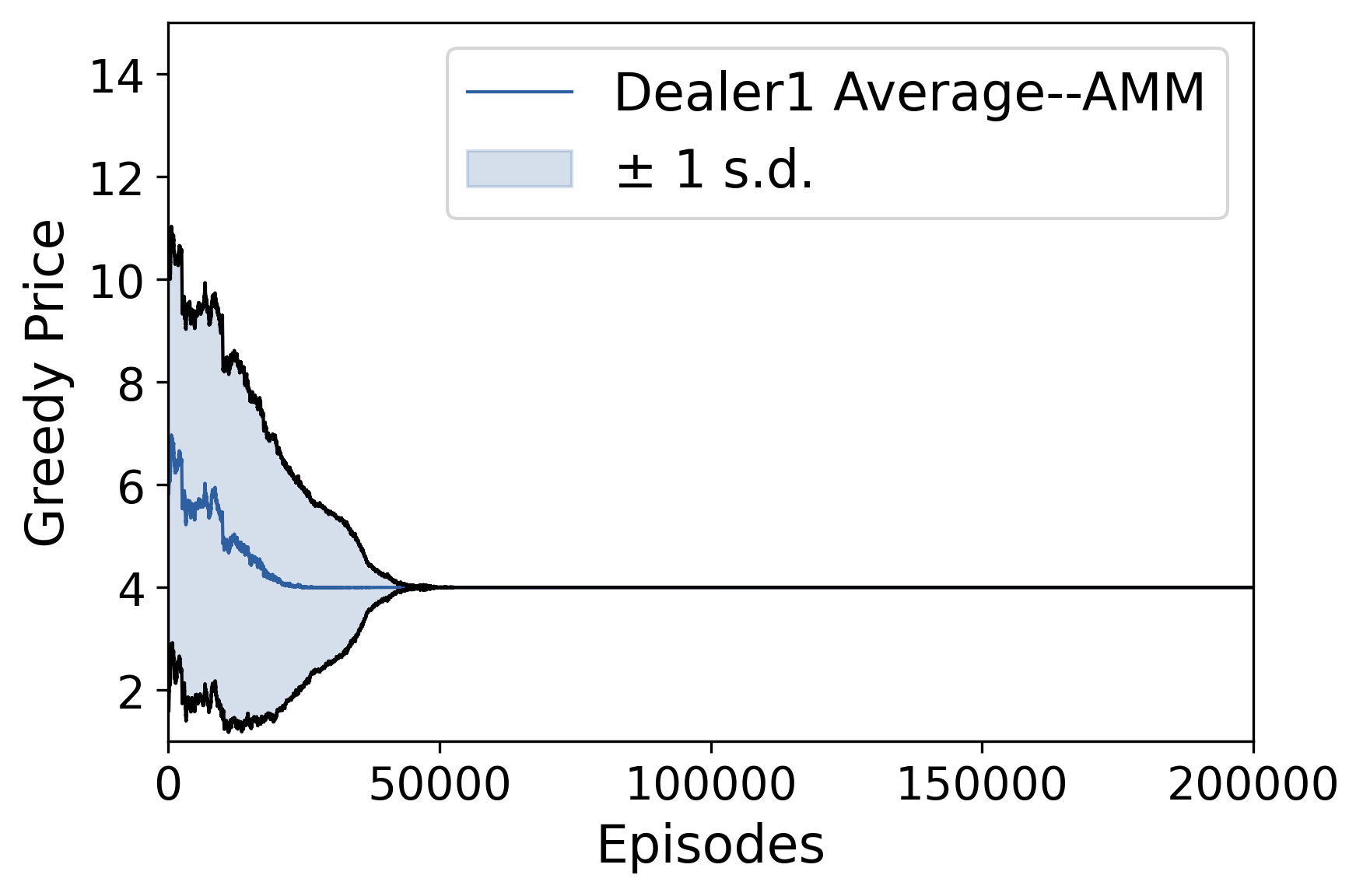}
    \caption{Our MARL: $\sigma = 3$}
    \label{fig:duopoly-greedy-price1-sigma3-analysis}
  \end{subfigure}\hspace{.025\linewidth}
  \begin{subfigure}[b]{0.35\textwidth}
    \centering
    \includegraphics[width=\linewidth]{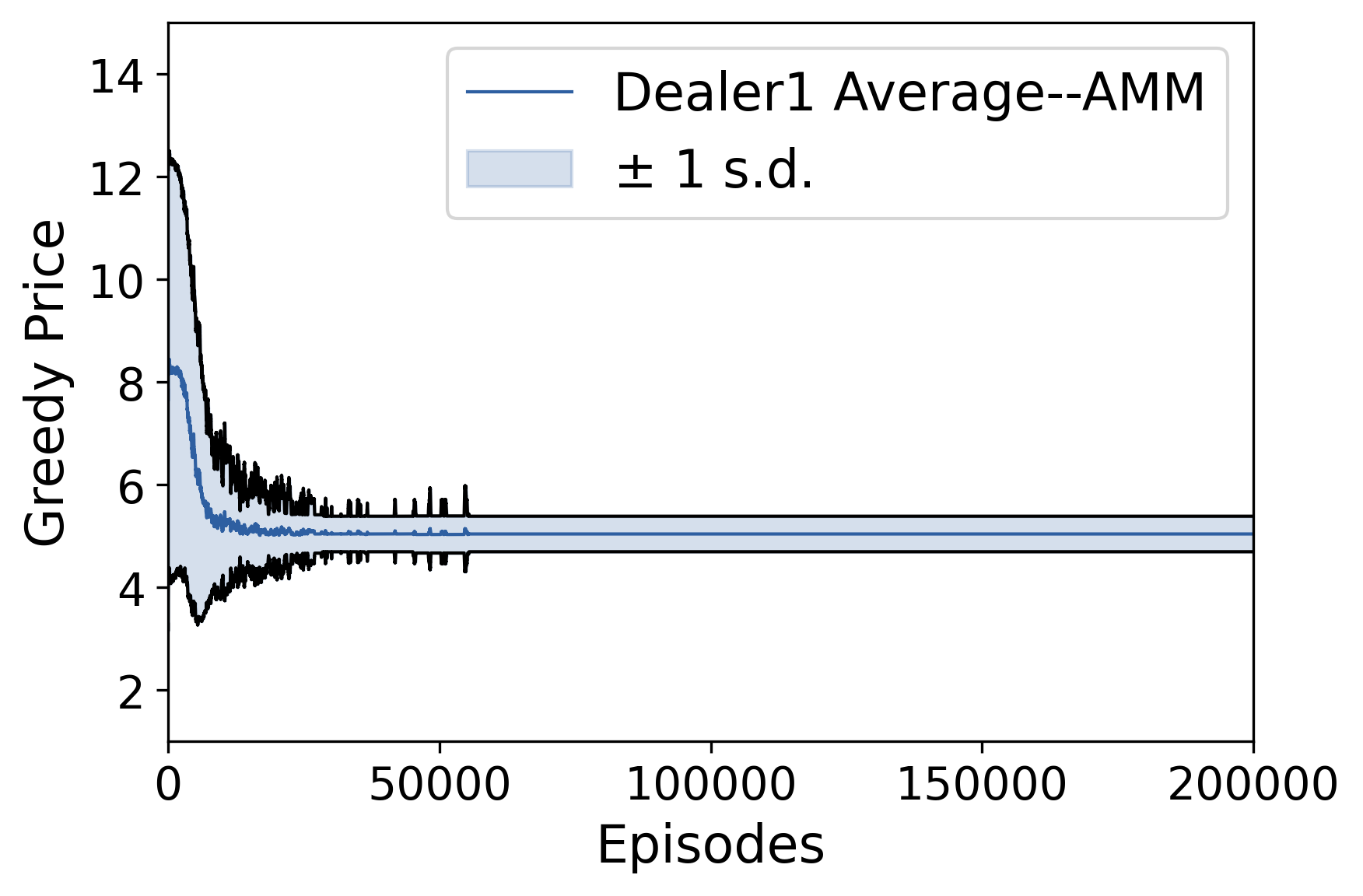}
    \caption{Q-learning: $\sigma = 3$}
    \label{fig:duopoly-qlearning-greedy-price1-sigma3-analysis}
  \end{subfigure}\par\medskip
  \begin{subfigure}[b]{0.35\textwidth}
    \centering
    \includegraphics[width=\linewidth]{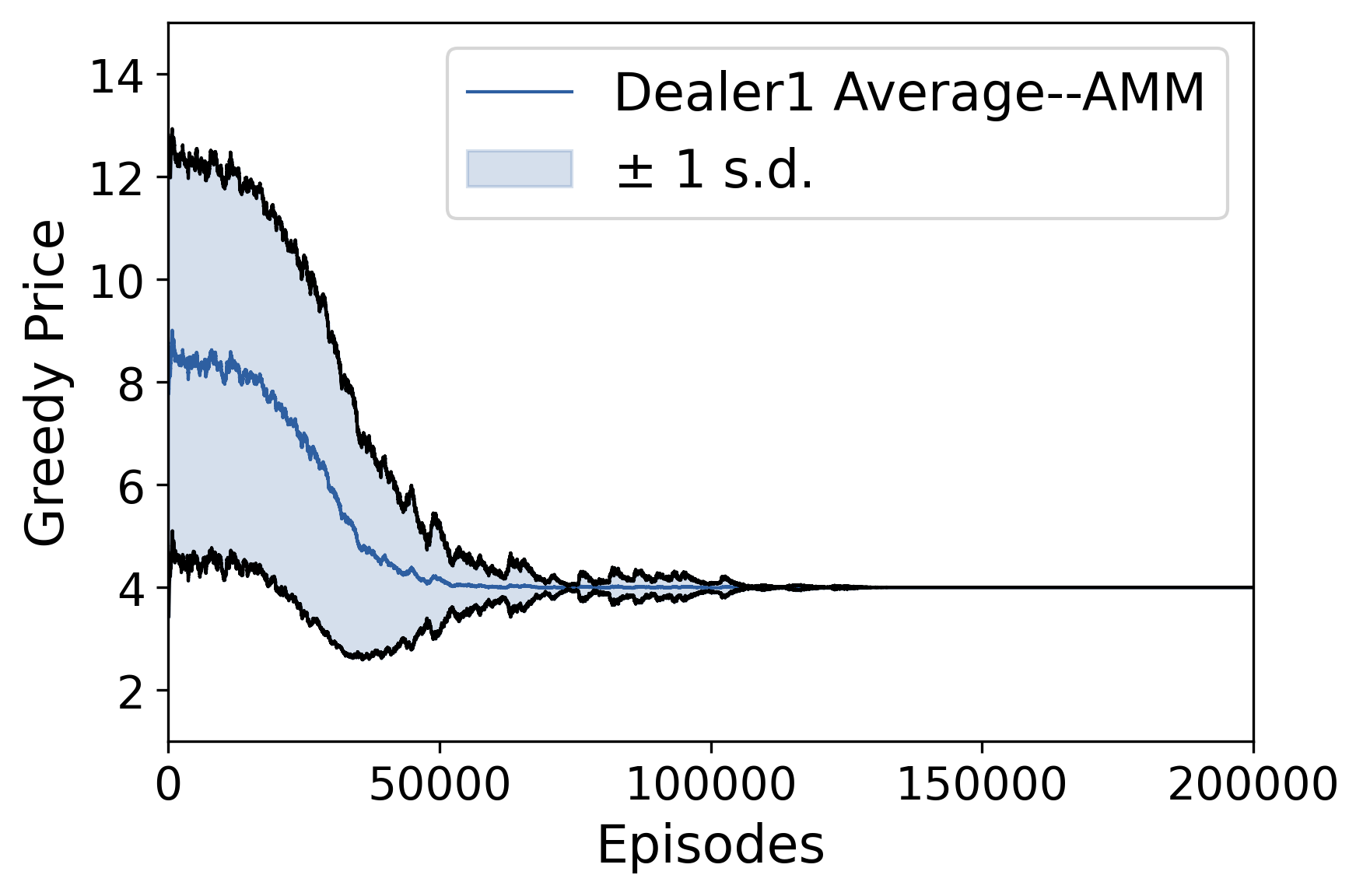}
    \caption{Our MARL: $\sigma = 7$}
    \label{fig:duopoly-greedy-price1-sigma7-analysis}
  \end{subfigure}\hspace{.025\linewidth}
  \begin{subfigure}[b]{0.35\textwidth}
    \centering
    \includegraphics[width=\linewidth]{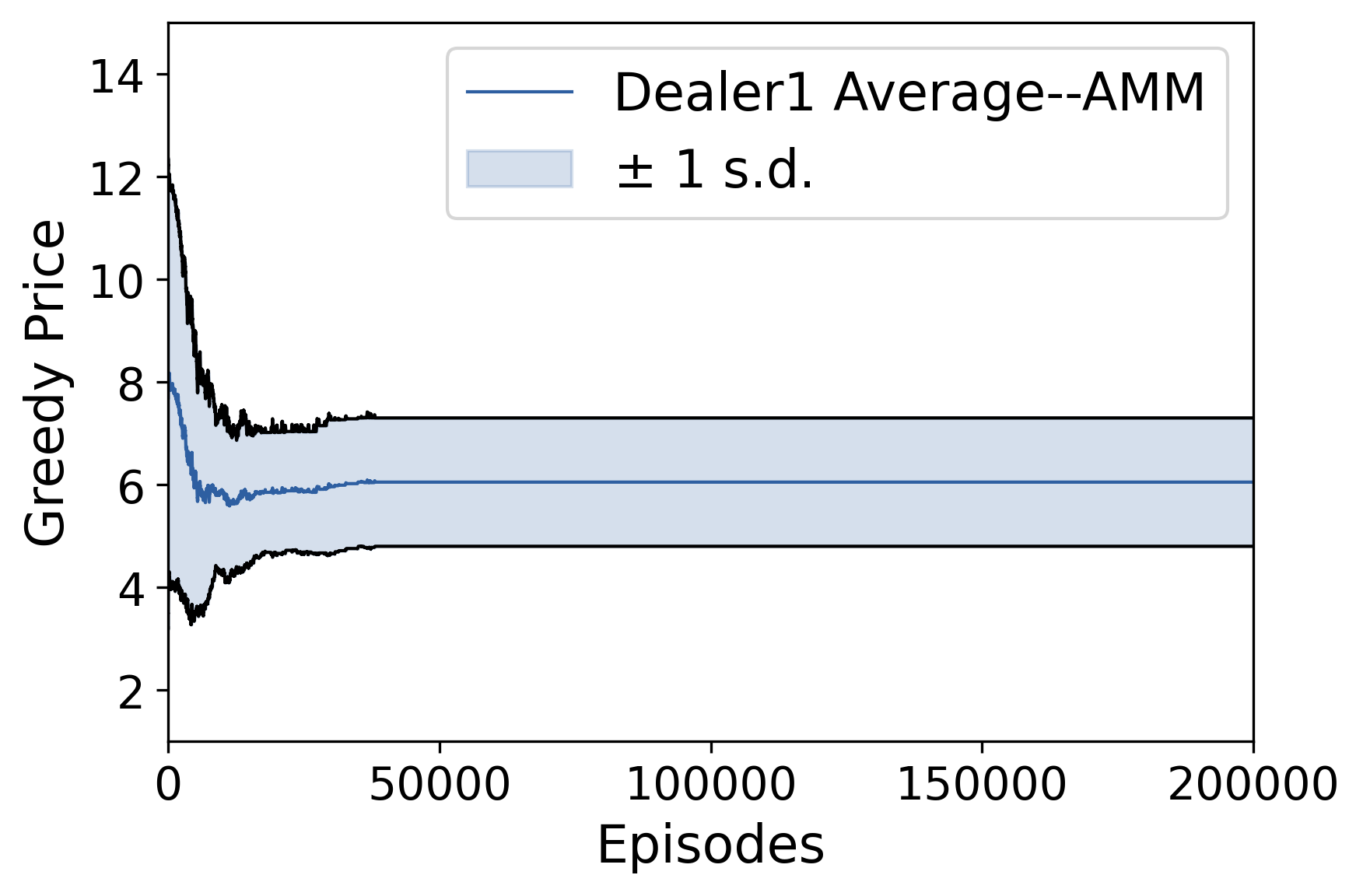}
    \caption{Q-learning: $\sigma = 7$}
    \label{fig:duopoly-qlearning-greedy-price1-sigm7-analysis}
  \end{subfigure}

  \caption{Average greedy-price dynamics in the no-lagged-state environment for different $\sigma$ given $\Delta v=4$: average greedy prices with the corresponding mean plus/minus one-standard-deviation band of AMM 1 over episodes.}
  \label{fig:duopoly-greedy-price-sigma-analysis}
\end{figure}

In the no-lagged-state environment, higher liquidity shock affects pricing primarily through learning noise rather than through state transitions. To study this comparative static, we conduct 100 experimental runs, each with 200,000 episodes, varying $\sigma$ across $\{0.5,1,3,7\}$ while fixing $\Delta v=4$. Figure~\ref{fig:duopoly-greedy-price-sigma-analysis} reports the corresponding greedy-price dynamics and Table~\ref{tab:qs_rs_sigma_without_memory} reports the corresponding results of QS, RS, and their differences.

\begin{table}[!htbp]
\centering
\small
\setlength{\tabcolsep}{2pt}
\begin{tabular*}{\textwidth}{@{\extracolsep{\fill}}llccccc@{}}
\toprule
\textbf{Method} & \textbf{Metric} & $\sigma=0.5$ & 1.0 & 3.0 & 5.0 & 7.0 \\
\midrule
MARL & QS & 3.00
   & 3.04
   & 2.00
   & 2.00
   & 2.00 \\
   & & $(0.00)$ & $(0.26)$ & $(0.00)$ & $(0.00)$ & $(0.00)$ \\
\addlinespace[2pt]
& RS & 1.00
   & 1.04
   & 0.62
   & 1.19
   & 1.45 \\
   & & $(0.00)$ & $(0.26)$ & $(0.00)$ & $(0.00)$ & $(0.00)$ \\
\addlinespace[2pt]
& QS$-$RS & 2.00
   & 2.00
   & 1.38
   & 0.81
   & 0.55 \\
   & & $(0.00)$ & $(0.00)$ & $(0.00)$ & $(0.00)$ & $(0.00)$ \\
\addlinespace[2pt]
\hline
\hline
\addlinespace[2pt]
Q-learning & QS & 3.00
   & 3.00
   & 3.04
   & 3.16
   & 4.05 \\
   & & $(0.00)$ & $(0.00)$ & $(0.34)$ & $(0.81)$ & $(1.25)$ \\
\addlinespace[2pt]
& RS & 1.00
   & 1.00
   & 1.49
   & 2.24
   & 3.39 \\
   & & $(0.00)$ & $(0.00)$ & $(0.30)$ & $(0.74)$ & $(1.18)$ \\
\addlinespace[2pt]
& QS$-$RS & 2.00
   & 2.00
   & 1.55
   & 0.92
   & 0.66 \\
   & & $(0.00)$ & $(0.00)$ & $(0.05)$ & $(0.08)$ & $(0.07)$ \\
\addlinespace[2pt]
\hline
\hline
\addlinespace[2pt]
Ground truth & G-M price (Continuous) & 4.00
   & 4.00
   & 3.24
   & 2.68
   & 2.47 \\
& G-M price (Discrete)
   & $4.00/5.00$
   & $4.00/5.00$
   & $4.00$
   & $3.00/4.00$
   & $3.00/4.00$ \\
& Expected fundamental value ($\mathbb{E}\left[v\right]$)
   & 2.00
   & 2.00
   & 2.00
   & 2.00
   & 2.00 \\
\bottomrule
\end{tabular*}
\caption{QS, RS, and their differences in the no-lagged-state environment: varying $\sigma$ and fixing $\Delta v=4$. MARL and Q-learning entries are reported as mean with one standard deviation (in parentheses) across runs. The benchmark reports the corresponding continuous and discrete Glosten-Milgrom (G-M) prices.}
\label{tab:qs_rs_sigma_without_memory}
\end{table}

Across different $\sigma$'s, MARL continues to select prices close to the discrete Nash benchmark, whereas Q-learning generates systematically wider spreads and larger rents. The benchmark spread results align with the no-state mechanism in \citet{Colliard2026}. Under Q-learning, larger $\sigma$ weakens local undercutting incentives through noisier realized-profit feedback, whereas under MARL the static benchmark is recovered throughout.

\paragraph{The impact of payoff dispersion ($\Delta v$) in the no-lagged-state environment}

\begin{figure}[!htbp]
  \centering
  \begin{subfigure}[b]{0.35\textwidth}
    \centering
    \includegraphics[width=\linewidth]{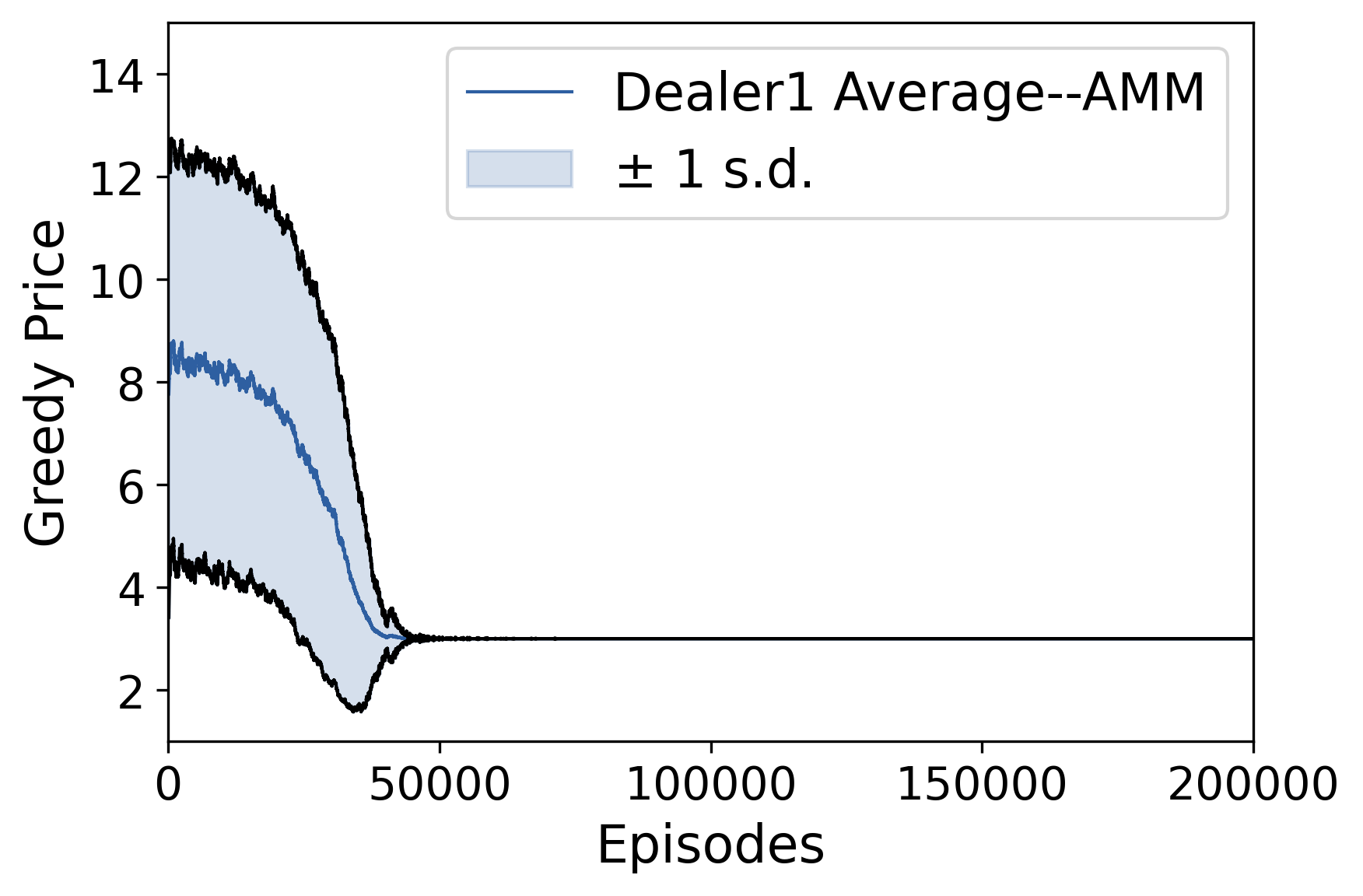}
    \caption{Our MARL: $\Delta v = 0$}
    \label{fig:duopoly-greedy-price1-delta0-analysis}
  \end{subfigure}\hspace{.025\linewidth}
  \begin{subfigure}[b]{0.35\textwidth}
    \centering
    \includegraphics[width=\linewidth]{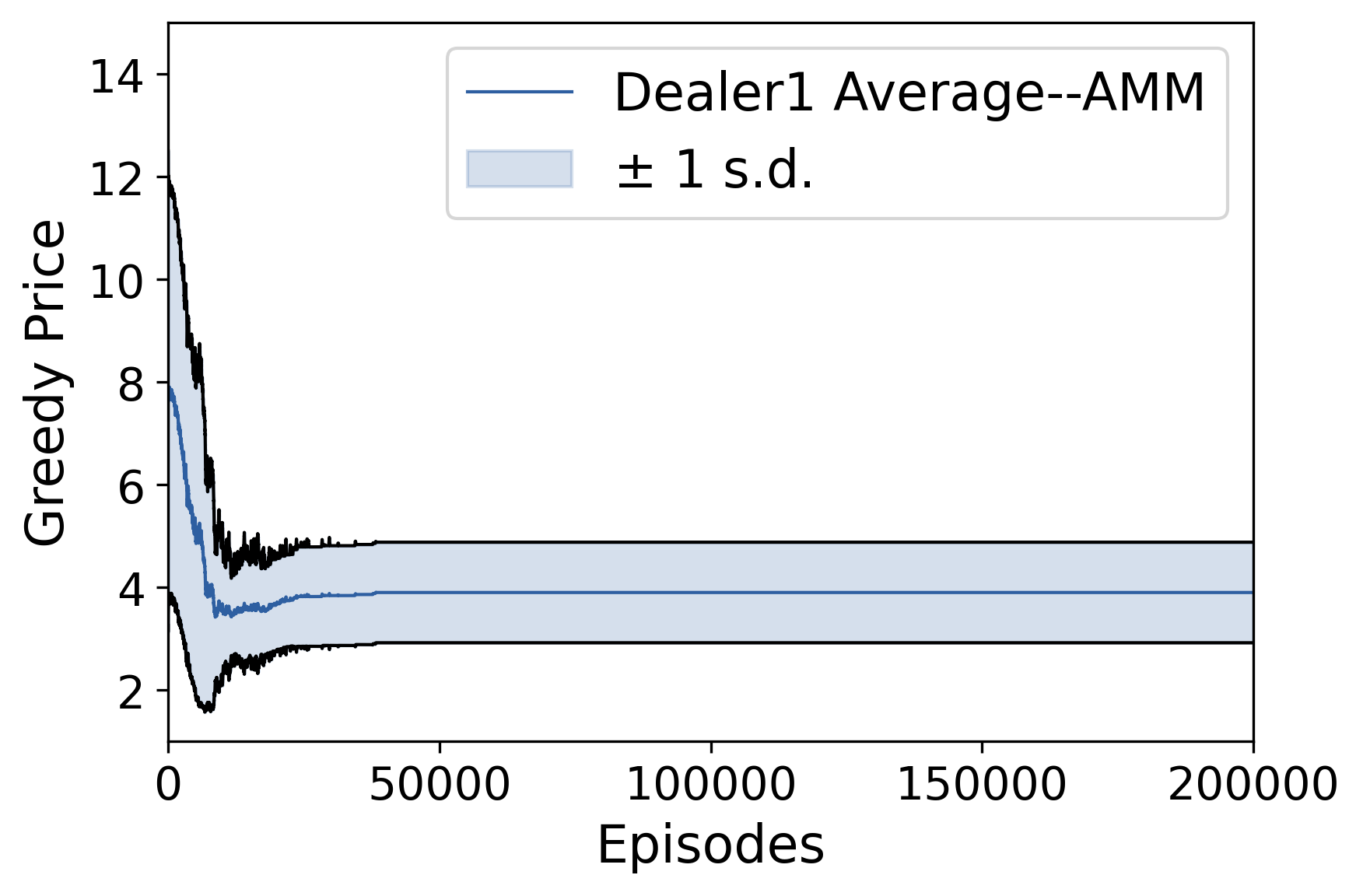}
    \caption{Q-learning: $\Delta v = 0$}
    \label{fig:duopoly-qlearning-greedy-price1-delta0-analysis}
  \end{subfigure}\par\medskip
  \begin{subfigure}[b]{0.35\textwidth}
    \centering
    \includegraphics[width=\linewidth]{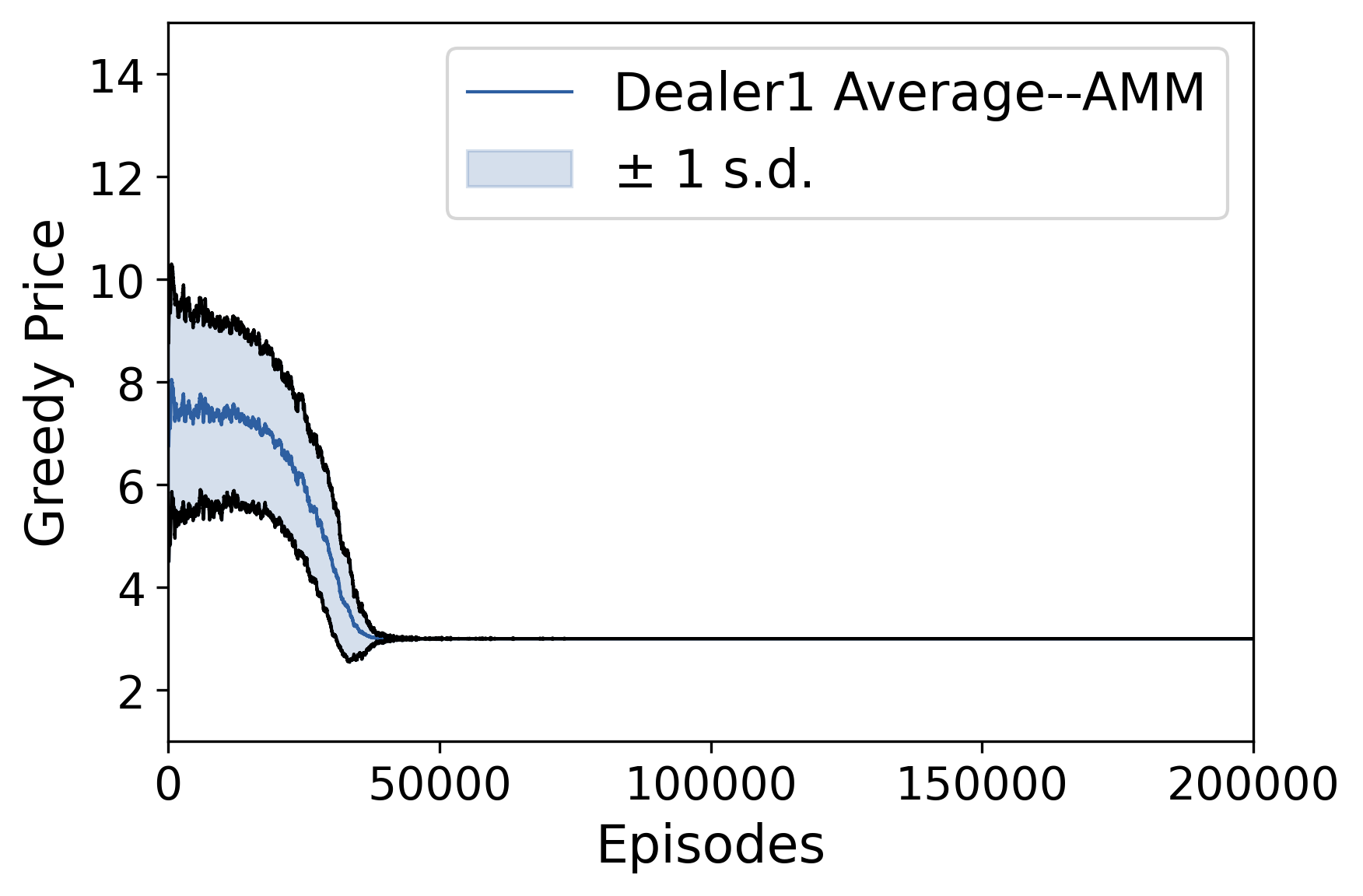}
    \caption{Our MARL: $\Delta v = 2$}
    \label{fig:duopoly-greedy-price1-delta2-analysis}
  \end{subfigure}\hspace{.025\linewidth}
  \begin{subfigure}[b]{0.35\textwidth}
    \centering
    \includegraphics[width=\linewidth]{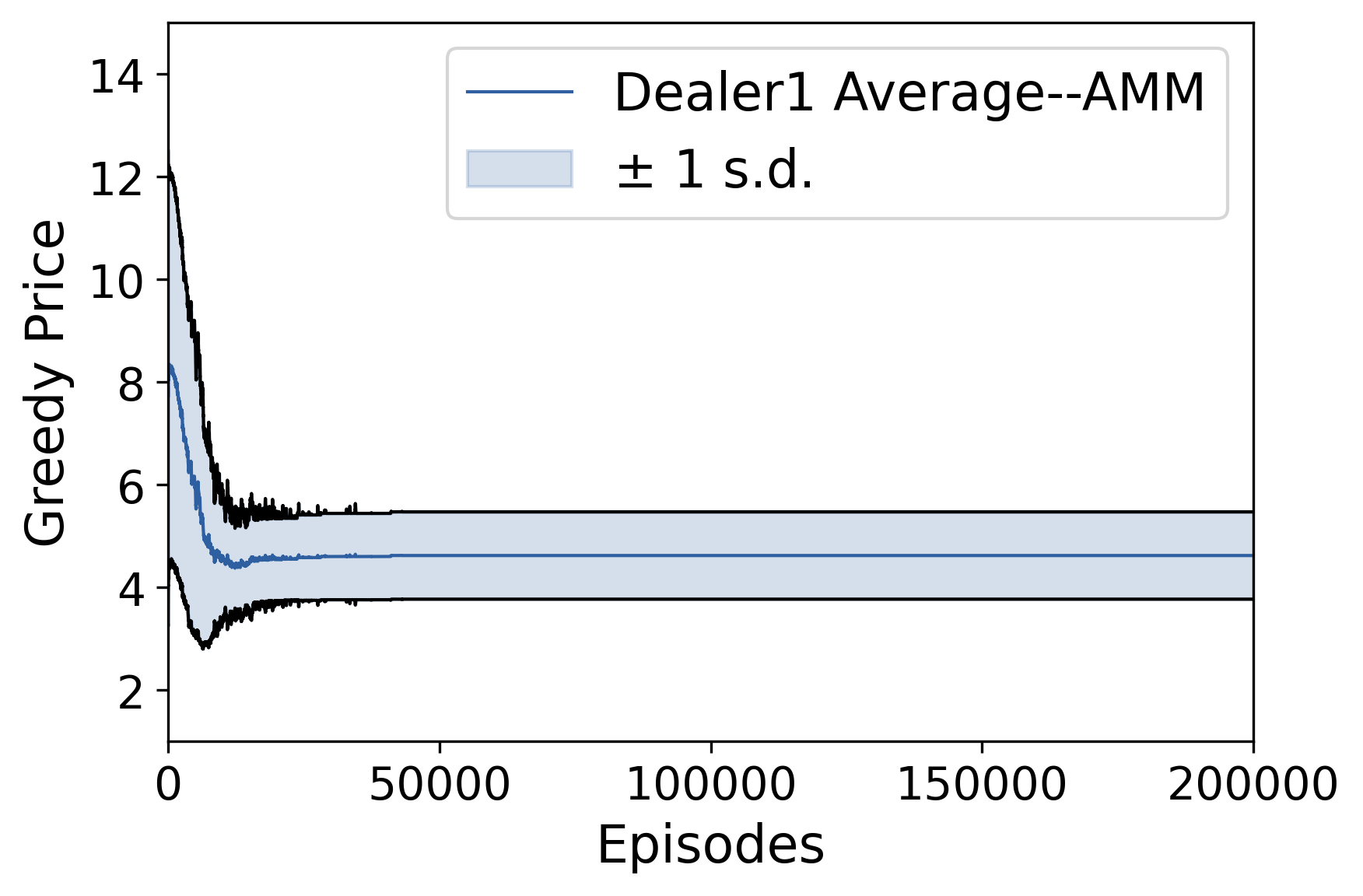}
    \caption{Q-learning: $\Delta v = 2$}
    \label{fig:duopoly-qlearning-greedy-price1-delta2-analysis}
  \end{subfigure}\par\medskip
  \begin{subfigure}[b]{0.35\textwidth}
    \centering
    \includegraphics[width=\linewidth]{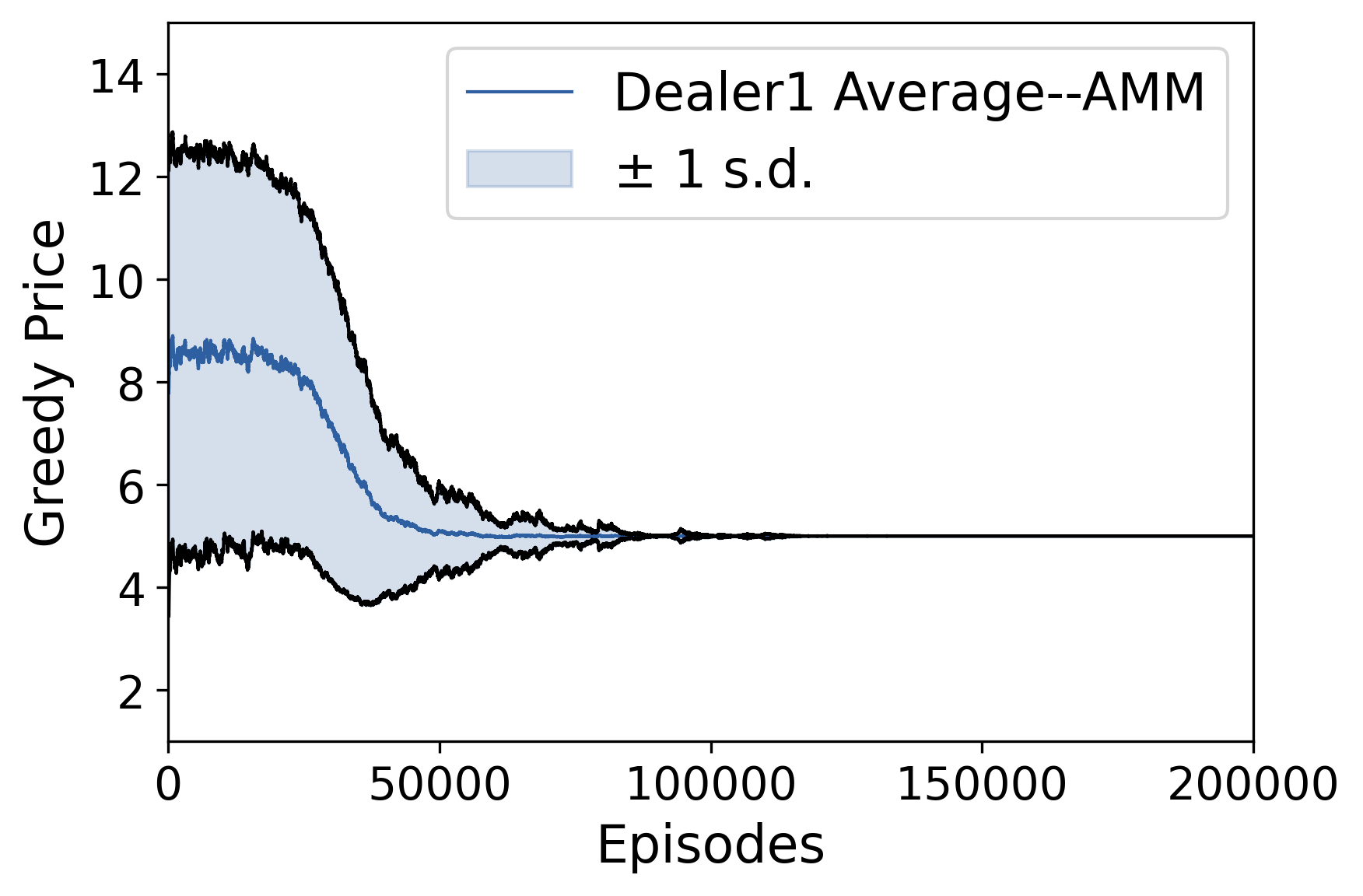}
    \caption{Our MARL: $\Delta v = 6$}
    \label{fig:duopoly-greedy-price1-delta6-analysis}
  \end{subfigure}\hspace{.025\linewidth}
  \begin{subfigure}[b]{0.35\textwidth}
    \centering
    \includegraphics[width=\linewidth]{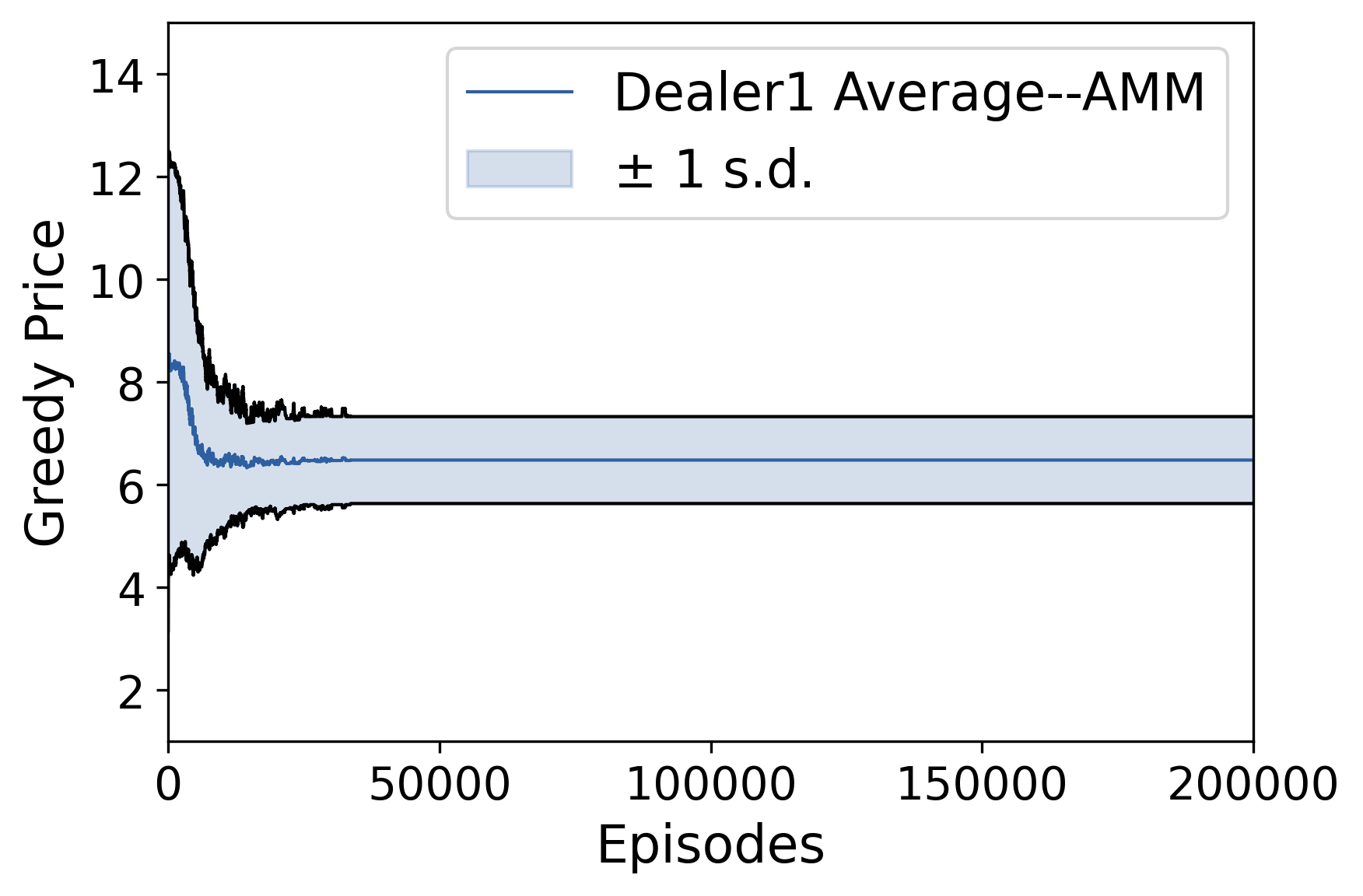}
    \caption{Q-learning: $\Delta v = 6$}
    \label{fig:duopoly-qlearning-greedy-price1-delta6-analysis}
  \end{subfigure}\par\medskip
  \begin{subfigure}[b]{0.35\textwidth}
    \centering
    \includegraphics[width=\linewidth]{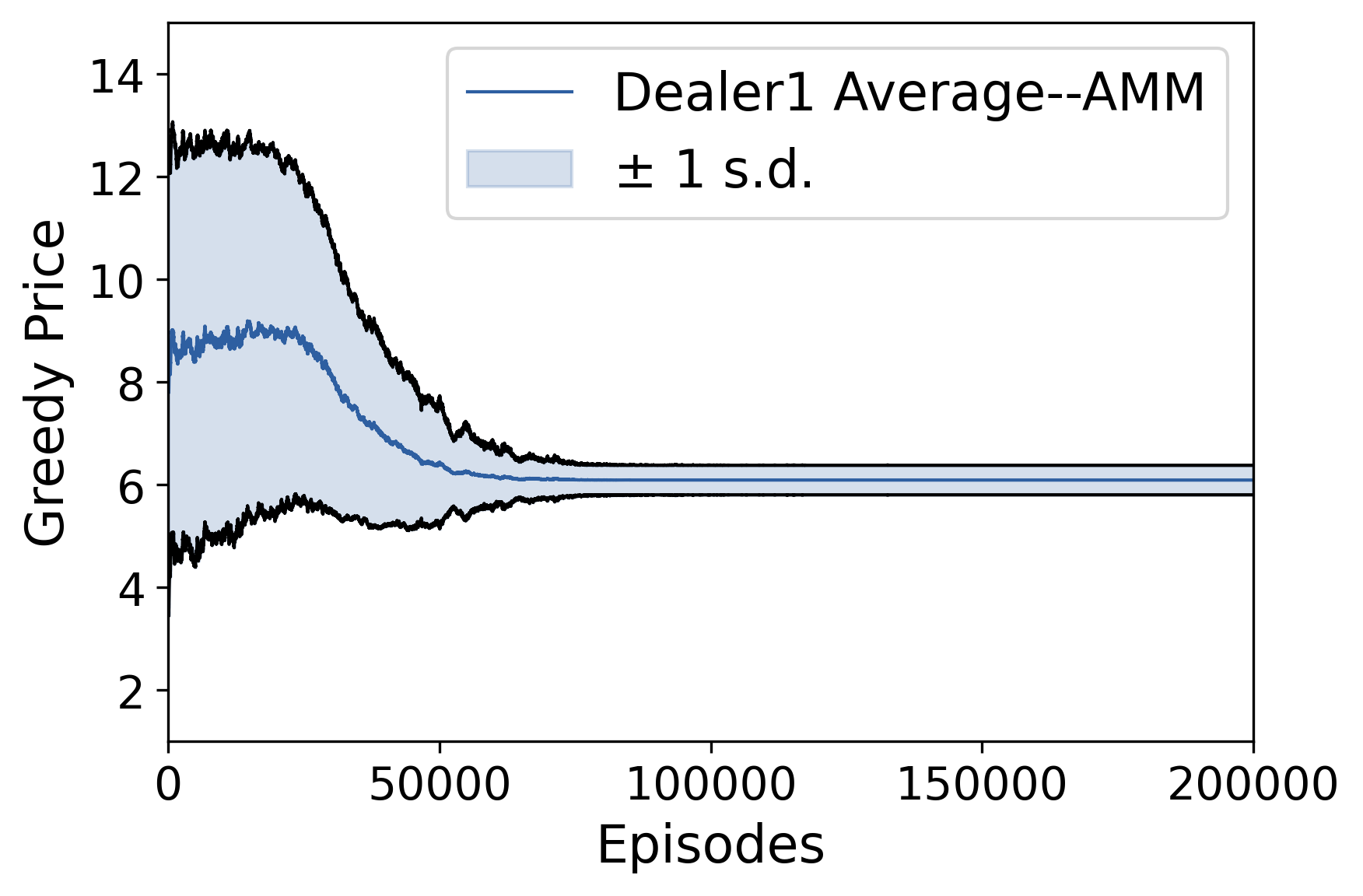}
    \caption{Our MARL: $\Delta v = 8$}
    \label{fig:duopoly-greedy-price1-delta8-analysis}
  \end{subfigure}\hspace{.025\linewidth}
  \begin{subfigure}[b]{0.35\textwidth}
    \centering
    \includegraphics[width=\linewidth]{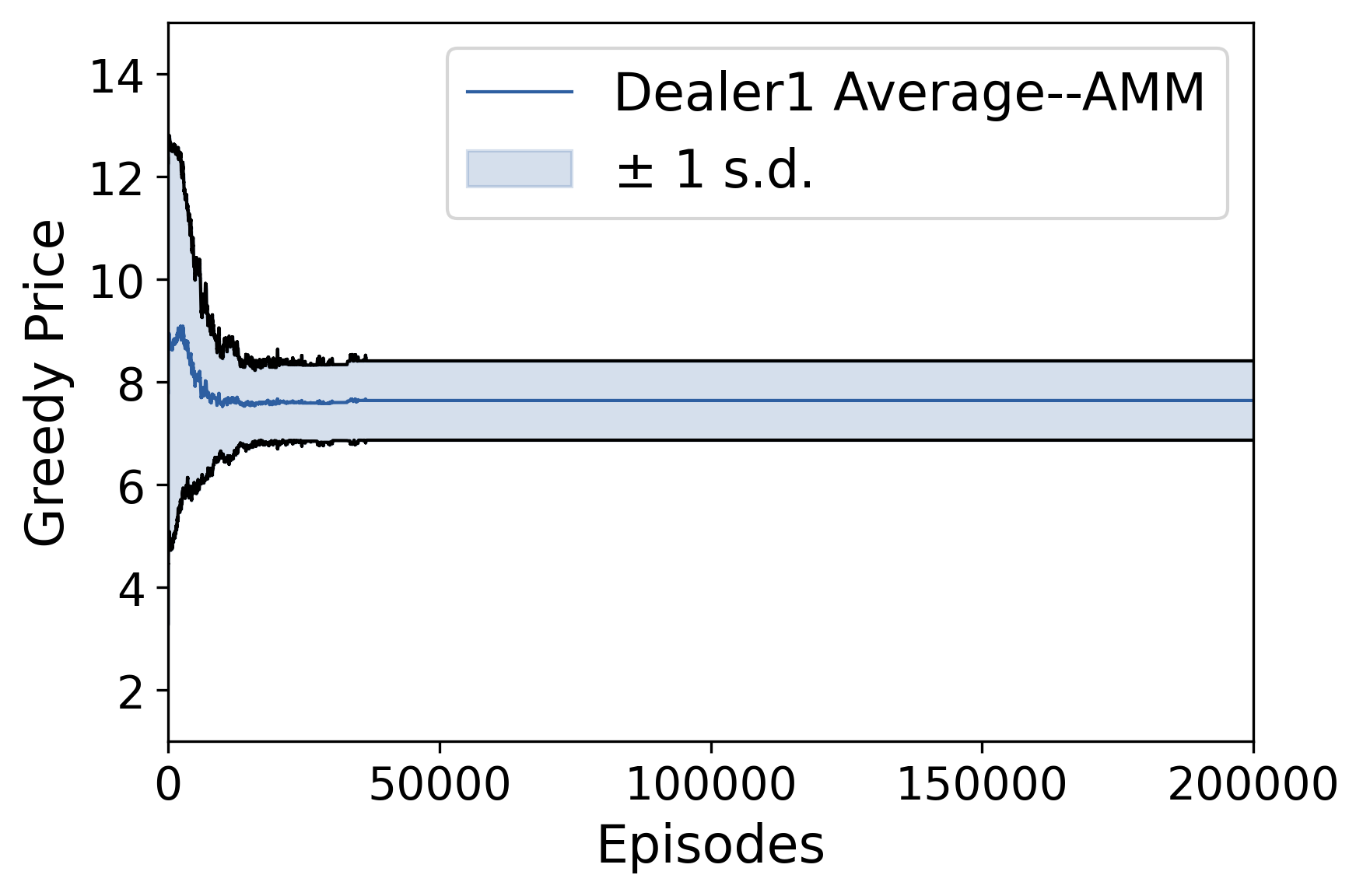}
    \caption{Q-learning: $\Delta v = 8$}
    \label{fig:duopoly-qlearning-greedy-price1-delta8-analysis}
  \end{subfigure}

  \caption{Average greedy-price dynamics in the no-lagged-state environment for different $\Delta v$ given $\sigma=5$: average greedy prices with the corresponding mean plus/minus one-standard-deviation band of AMM 1 over episodes.}
  \label{fig:duopoly-greedy-price-delta-analysis}
\end{figure}

In the no-lagged-state benchmark, higher payoff dispersion again influences pricing solely through learning noise, without the confounding effect of future-state considerations. To study this comparative static, we conduct 100 experimental runs, each with 200,000 episodes, varying $\Delta v$ across $\{0,2,6,8\}$ while fixing $\sigma=5$. Figure~\ref{fig:duopoly-greedy-price-delta-analysis} reports the corresponding greedy-price dynamics and Table~\ref{tab:qs_rs_delta_without_memory} reports the corresponding spread metrics.

\begin{table}[!htbp]
\centering
\small
\setlength{\tabcolsep}{2pt}
\begin{tabular*}{\textwidth}{@{\extracolsep{\fill}}llccccc@{}}
\toprule
\textbf{Method} & \textbf{Metric} & $\Delta v=0$ & 2 & 4 & 6 & 8 \\
\midrule
MARL & QS & 1.00
   & 1.00
   & 2.00
   & 3.00
   & 4.09 \\
   & & $(0.00)$ & $(0.00)$ & $(0.00)$ & $(0.00)$ & $(0.29)$ \\
\addlinespace[2pt]
& RS & 1.00
   & 0.82
   & 1.19
   & 1.12
   & 0.87 \\
   & & $(0.00)$ & $(0.00)$ & $(0.00)$ & $(0.00)$ & $(0.24)$ \\
\addlinespace[2pt]
& QS$-$RS & 0.00
   & 0.18
   & 0.81
   & 1.88
   & 3.22 \\
   & & $(0.00)$ & $(0.00)$ & $(0.00)$ & $(0.00)$ & $(0.05)$ \\
\addlinespace[2pt]
\hline
\hline
\addlinespace[2pt]
Q-learning & QS & 1.90
   & 2.62
   & 3.16
   & 4.48
   & 5.64 \\
   & & $(0.98)$ & $(0.85)$ & $(0.81)$ & $(0.84)$ & $(0.77)$ \\
\addlinespace[2pt]
& RS & 1.90
   & 2.39
   & 2.24
   & 2.38
   & 2.19 \\
   & & $(0.98)$ & $(0.82)$ & $(0.74)$ & $(0.73)$ & $(0.68)$ \\
\addlinespace[2pt]
& QS$-$RS & 0.00
   & 0.23
   & 0.92
   & 2.10
   & 3.45 \\
   & & $(0.00)$ & $(0.02)$ & $(0.08)$ & $(0.11)$ & $(0.09)$ \\
\addlinespace[2pt]
\hline
\hline
\addlinespace[2pt]
Ground truth & G-M price (Continuous) & 2.00
   & 2.16
   & 2.68
   & 3.65
   & 5.02 \\
& G-M price (Discrete)
   & $2.00/3.00$
   & $3.00$
   & $3.00/4.00$
   & $4.00/5.00$
   & $6.00$ \\
& Expected fundamental value ($\mathbb{E}\left[v\right]$)
   & 2.00
   & 2.00
   & 2.00
   & 2.00
   & 2.00 \\
\bottomrule
\end{tabular*}
\caption{QS, RS, and their differences in the no-lagged-state environment: varying $\Delta v$ and fixing $\sigma=5$. MARL and Q-learning entries are reported as mean with one standard deviation (in parentheses) across runs. The benchmark reports the corresponding continuous and discrete Glosten-Milgrom (G-M) prices.}
\label{tab:qs_rs_delta_without_memory}
\end{table}

Across different $\Delta v$'s, MARL again remains aligned with the discrete Nash benchmark, whereas Q-learning yields wider spreads and larger rents as $\Delta v$ increases. Moreover, without lagged-price states, supra-competitive outcomes are attributable to the learning rule rather than to the static game itself.

These comparisons between no-lagged-state and lagged-state environments further highlight the key interpretation in the main-text results of Section~\ref{subsec:AMMs}: once memory is introduced, departures from the static benchmark can no longer be attributed to noisy learning alone, because lagged quotes directly affect continuation values.

\paragraph{Convergence under different $\sigma$ and $\Delta v$}

\begin{figure}[!ht]
  \centering
  \begin{subfigure}[b]{0.43\textwidth}
    \centering
    \includegraphics[width=\linewidth]{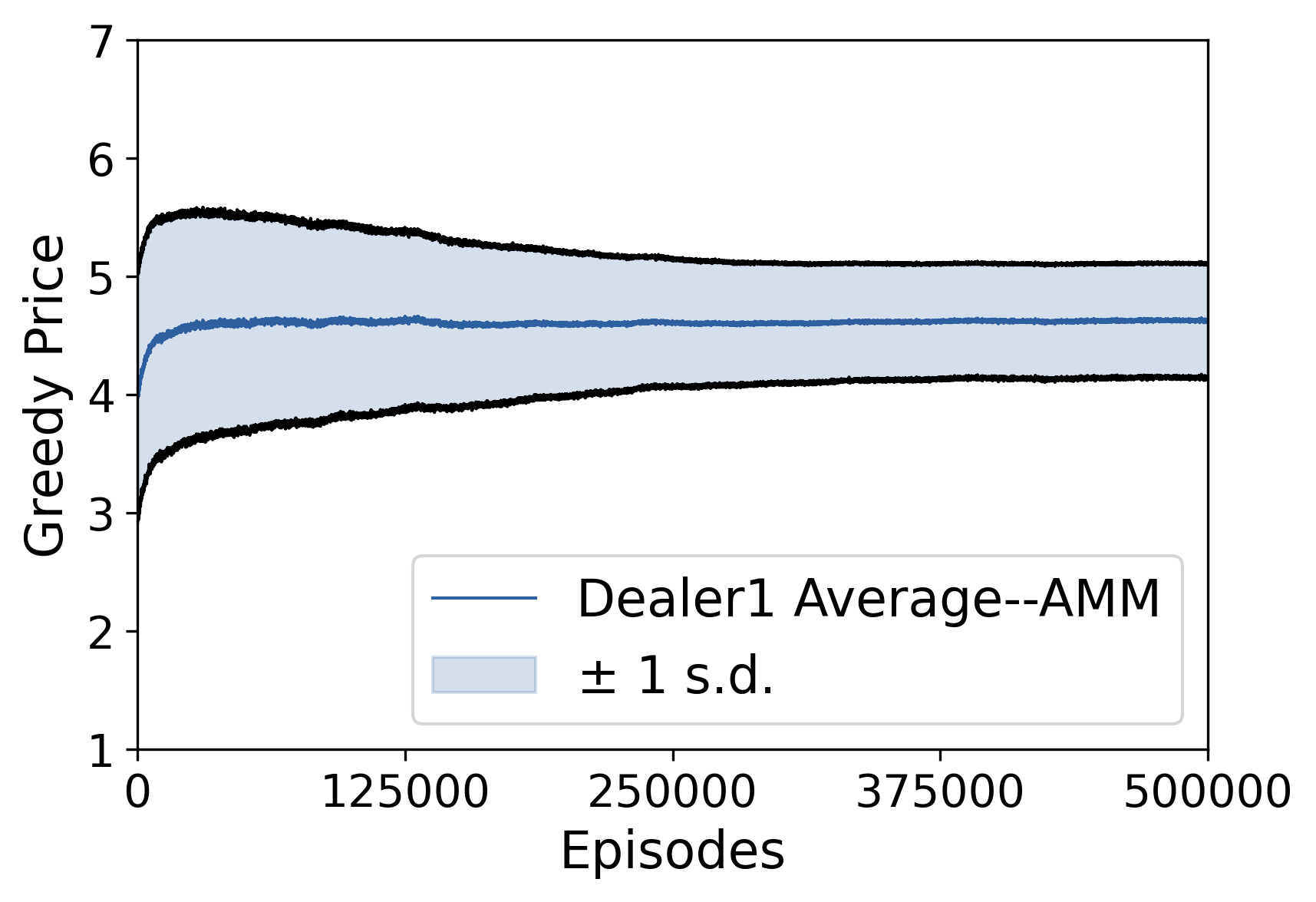}
    \caption{$\sigma = 0.5$}
    \label{fig:duopoly-state-greedy-price1-sigma0.5-analysis}
  \end{subfigure}\hspace{.025\linewidth}
  \begin{subfigure}[b]{0.43\textwidth}
    \centering
    \includegraphics[width=\linewidth]{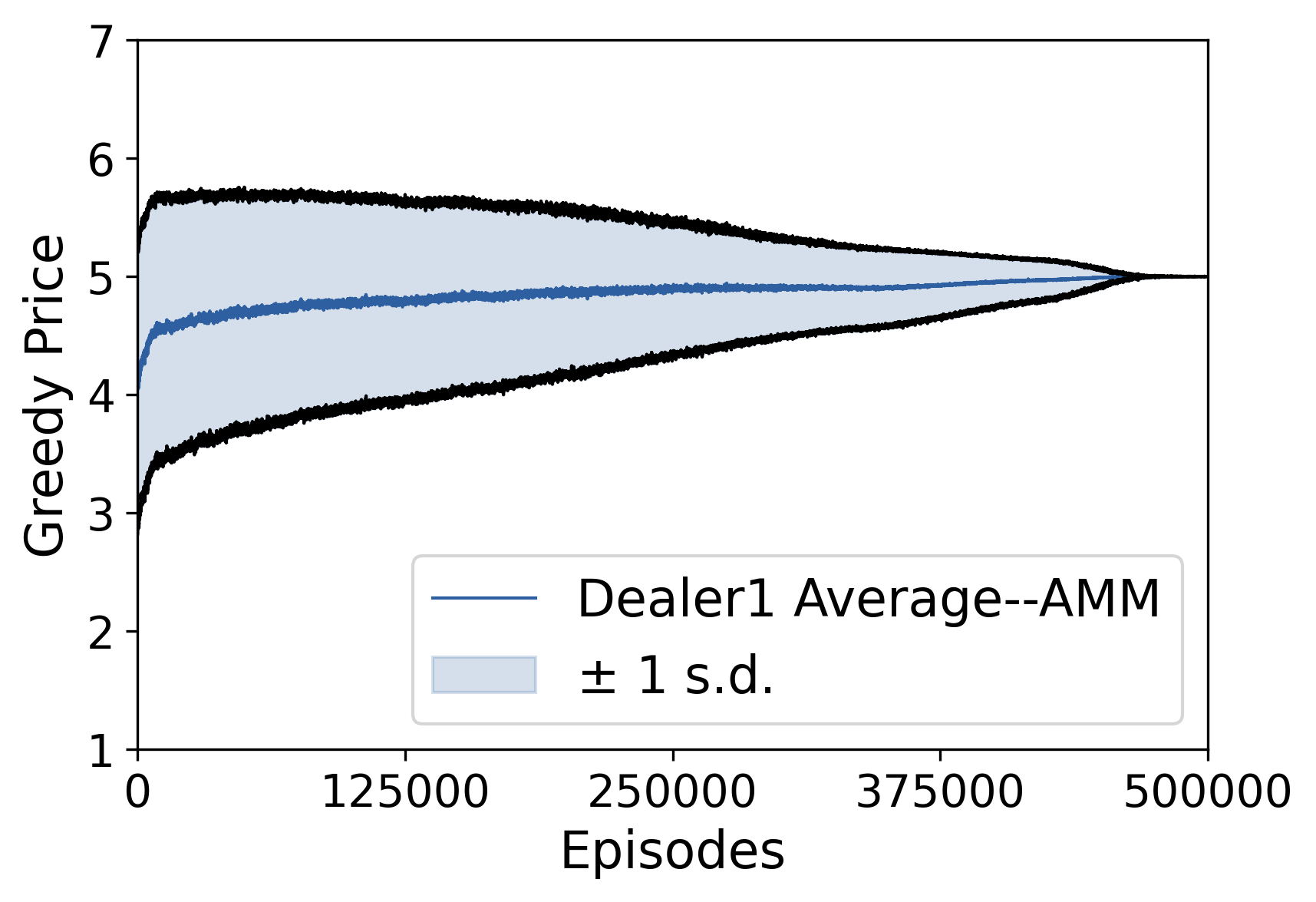}
    \caption{$\sigma = 1$}
    \label{fig:duopoly-state-greedy-price1-sigma1-analysis}
  \end{subfigure}\par\medskip
  \begin{subfigure}[b]{0.43\textwidth}
    \centering
    \includegraphics[width=\linewidth]{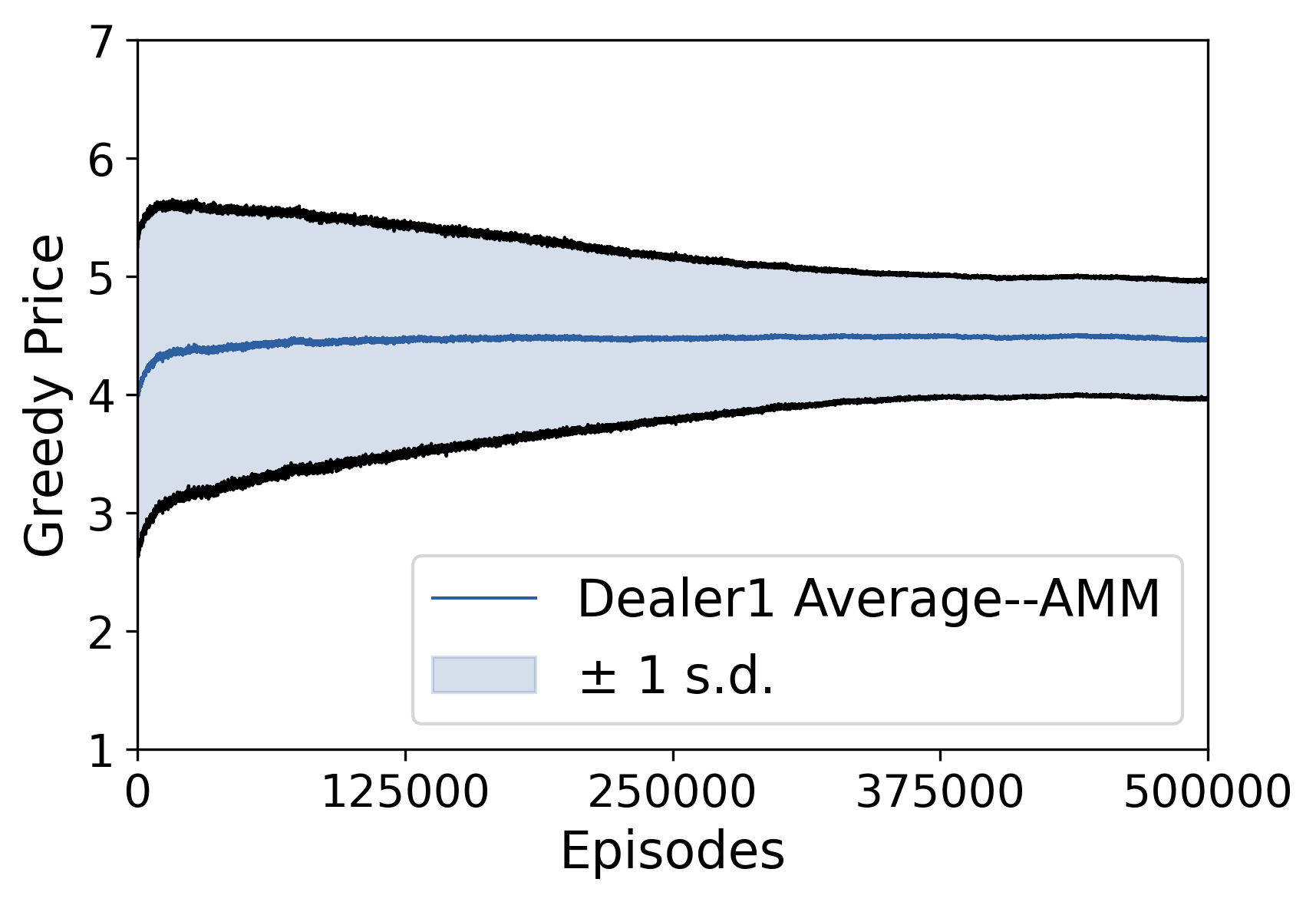}
    \caption{$\sigma = 3$}
    \label{fig:duopoly-state-greedy-price1-sigma3-analysis}
  \end{subfigure}\hspace{.025\linewidth}
  \begin{subfigure}[b]{0.43\textwidth}
    \centering
    \includegraphics[width=\linewidth]{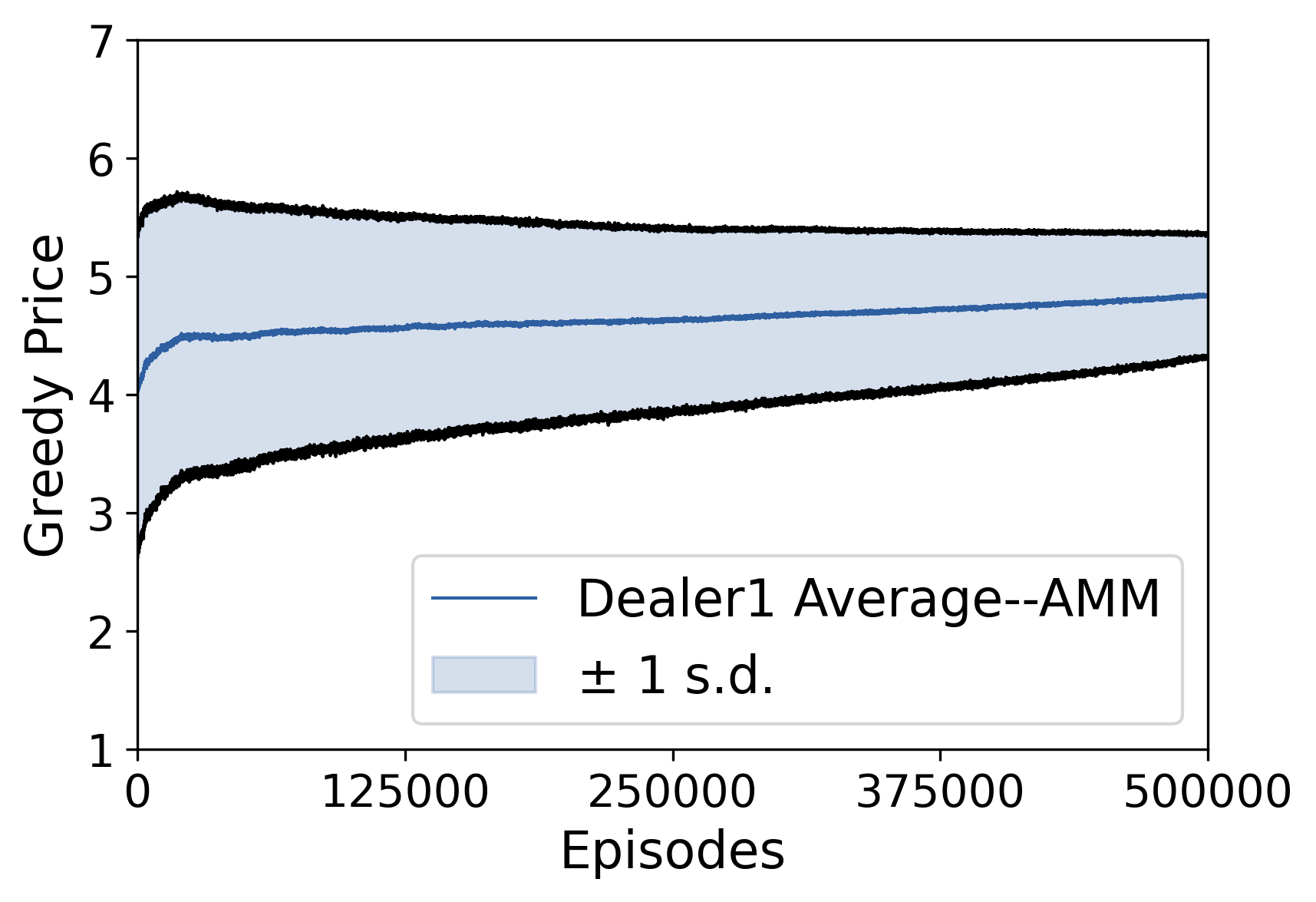}
    \caption{$\sigma = 7$}
    \label{fig:duopoly-state-greedy-price1-sigma7-analysis}
  \end{subfigure}
  \caption{Average greedy-price dynamics in the state-dependent environment for varying $\sigma$. Each panel plots the average greedy price of AMM 1 across 100 runs; the shaded band is mean plus/minus one standard deviation.}
  \label{fig:duopoly-state-greedy-price-sigma-analysis}
\end{figure}

\begin{figure}[!ht]
  \centering
  \begin{subfigure}[b]{0.43\textwidth}
    \centering
    \includegraphics[width=\linewidth]{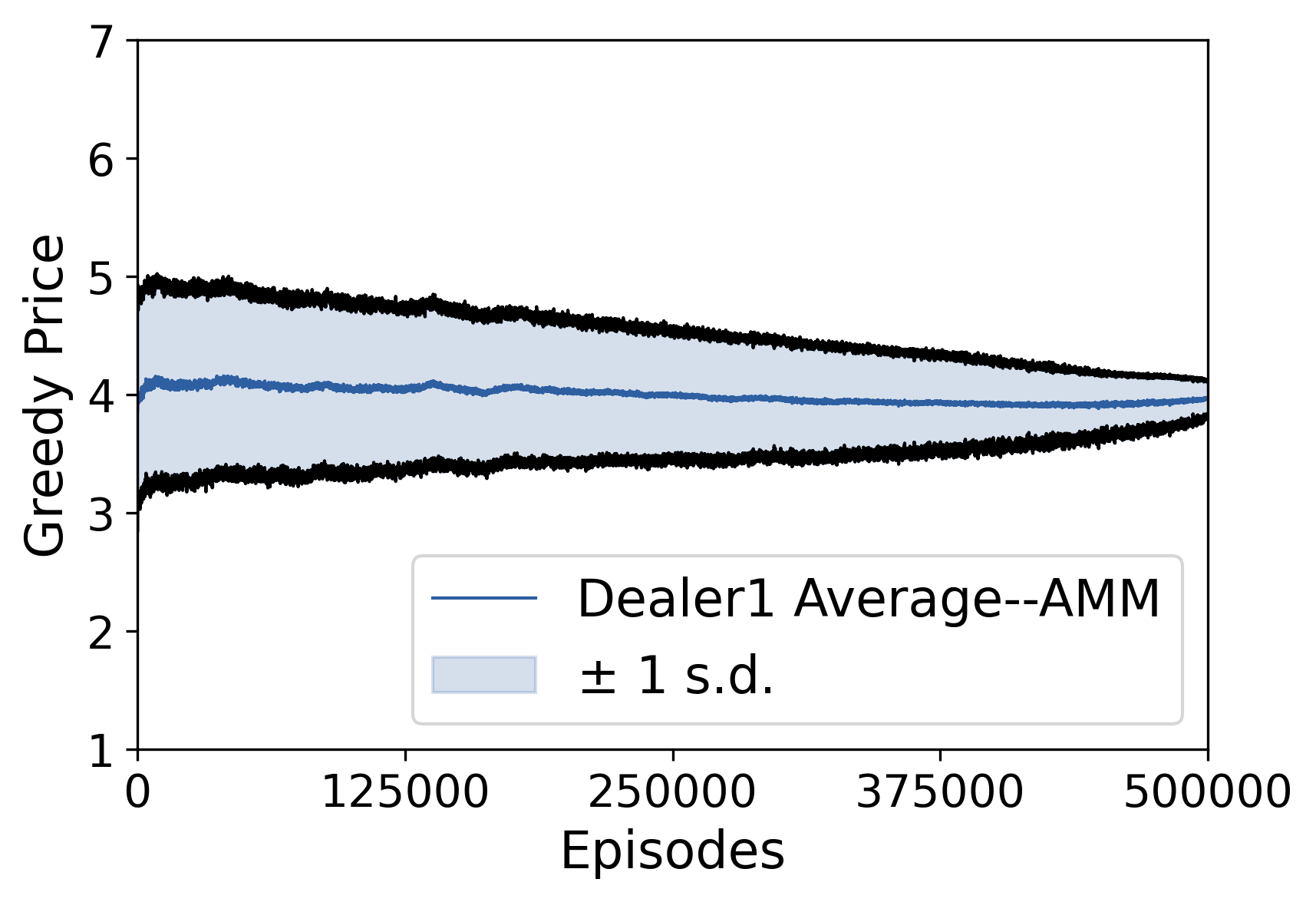}
    \caption{$\Delta v = 0$}
    \label{fig:duopoly-state-greedy-price1-delta0-analysis}
  \end{subfigure}\hspace{.025\linewidth}
  \begin{subfigure}[b]{0.43\textwidth}
    \centering
    \includegraphics[width=\linewidth]{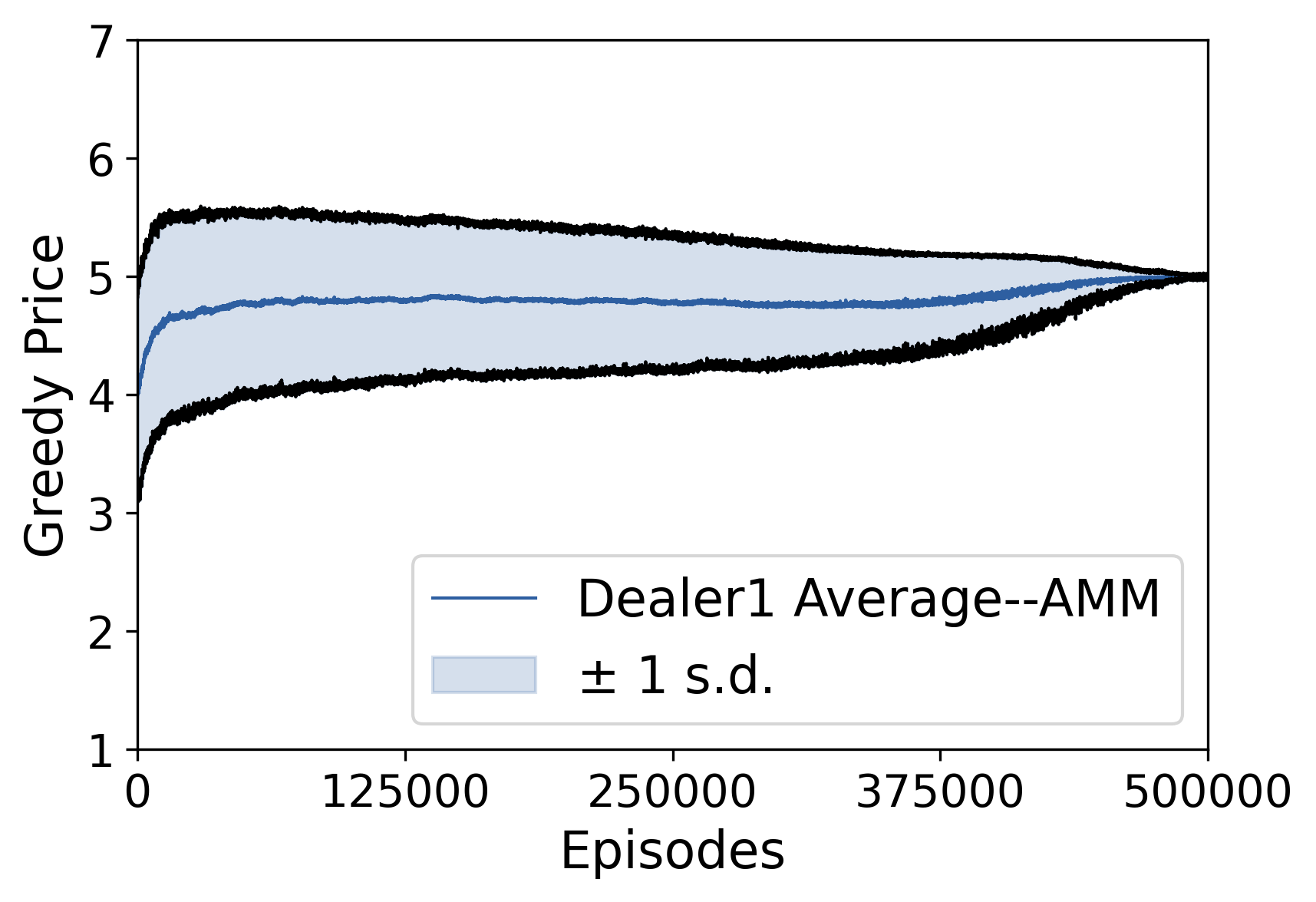}
    \caption{$\Delta v = 2$}
    \label{fig:duopoly-state-greedy-price1-delta2-analysis}
  \end{subfigure}\par\medskip
  \begin{subfigure}[b]{0.43\textwidth}
    \centering
    \includegraphics[width=\linewidth]{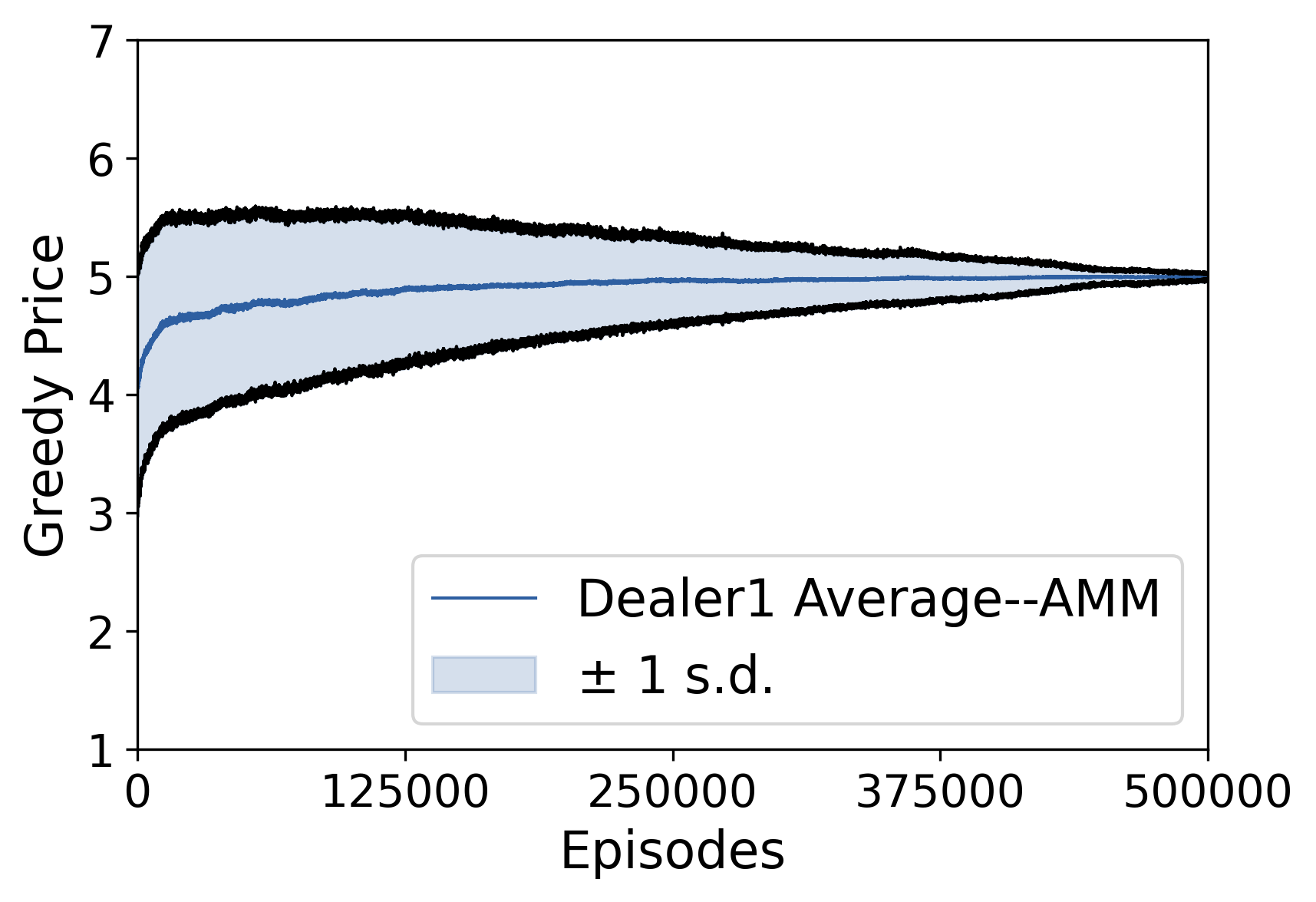}
    \caption{$\Delta v = 6$}
    \label{fig:duopoly-state-greedy-price1-delta6-analysis}
  \end{subfigure}\hspace{.025\linewidth}
  \begin{subfigure}[b]{0.43\textwidth}
    \centering
    \includegraphics[width=\linewidth]{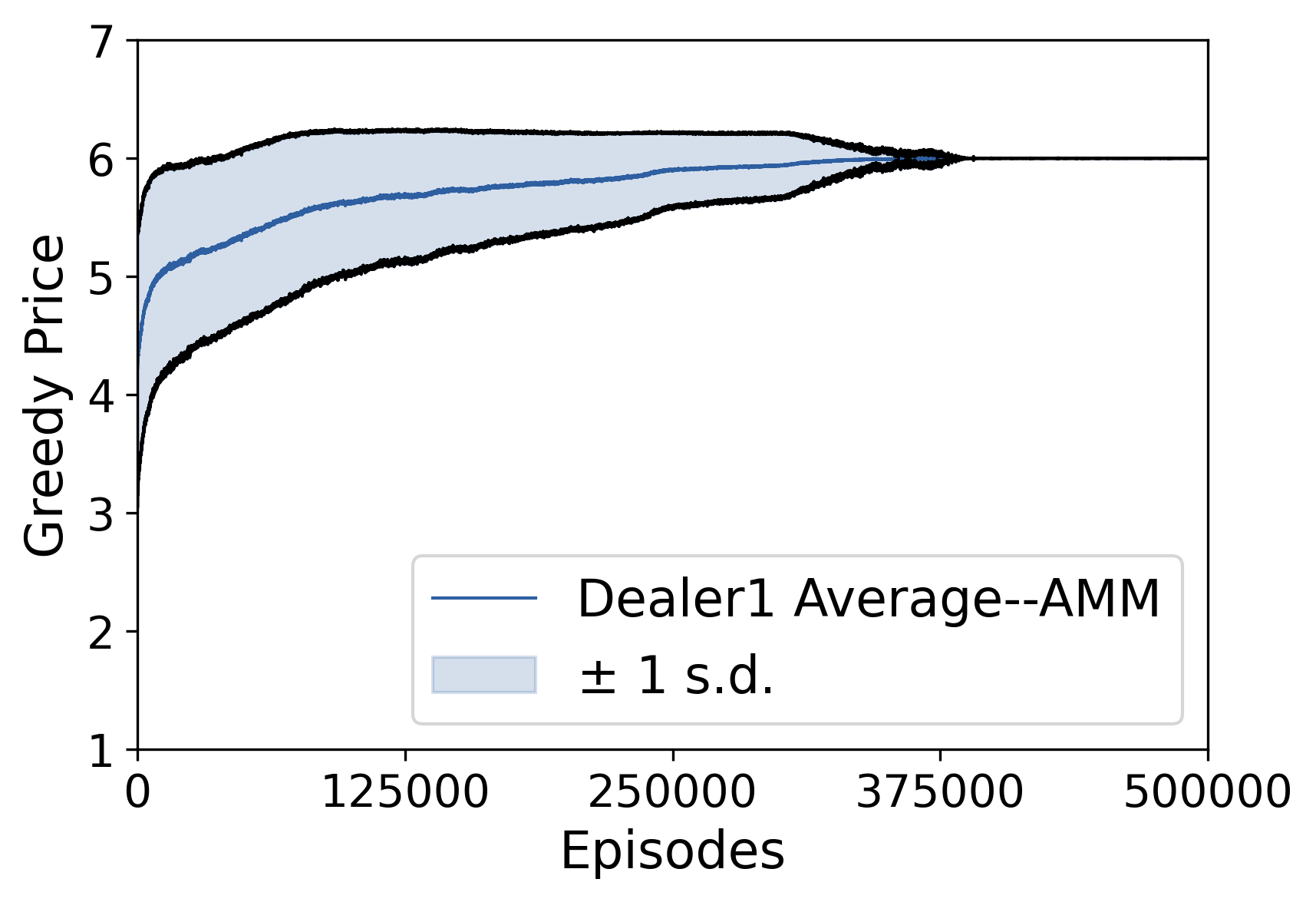}
    \caption{$\Delta v = 8$}
    \label{fig:duopoly-state-greedy-price1-delta8-analysis}
  \end{subfigure}
  \caption{Average greedy-price dynamics in the state-dependent environment for varying $\Delta v$. Each panel plots the average greedy price of AMM 1 across 100 runs; the shaded band is mean plus/minus one standard deviation.}
  \label{fig:duopoly-state-greedy-price-delta-analysis}
\end{figure}

Additionally, we visualize the learning process in Figures~\ref{fig:duopoly-state-greedy-price-sigma-analysis} and~\ref{fig:duopoly-state-greedy-price-delta-analysis} showing the average greedy prices with a standard deviation for different specifications of $\sigma = 0.5, 1, 3, 7$ given $\Delta v=4$ and $\Delta v = 0, 2, 6, 8$ given $\sigma=5$ in Section~\ref{subsec:AMMs}. As shown in Figures~\ref{fig:duopoly-state-greedy-price-sigma-analysis} and~\ref{fig:duopoly-state-greedy-price-delta-analysis}, under different parameter specifications, the average greedy price converges after 500,000 episodes using our algorithm.

\end{document}